\documentclass[12pt]{article}
\usepackage[letterpaper, margin=1.25in]{geometry}
\usepackage{amsmath, amssymb, bm, amsthm}  % Math
\usepackage{graphicx}
\usepackage{euscript}
\usepackage{lmodern}
\usepackage[T1]{fontenc}
\usepackage{float}
\usepackage{relsize}
\usepackage{natbib}
\usepackage{setspace}  % Load before hyperref (footnote links)
\usepackage[colorlinks=true, linkcolor=darkred, citecolor=darkred, urlcolor=darkred]{hyperref}   % Add links
\hypersetup{pdftitle={Testing for Omitted Heterogeneity}, pdfauthor={Eric Qian}}
\usepackage[capitalise,noabbrev,nosort]{cleveref}
\crefname{equation}{Equation}{Equations}
\creflabelformat{equation}{#2#1#3}
\usepackage{ragged2e}  % Justify
\usepackage[inline]{enumitem}
\usepackage{microtype}
\usepackage[normalem]{ulem}  % Fix right margin of justify
\usepackage[font=footnotesize]{caption}
\usepackage{subcaption}
\usepackage{booktabs}
\usepackage{tikz}
\usetikzlibrary {arrows.meta}
\usepackage{pgfplots}

\makeatletter
\g@addto@macro\normalsize{%
  \setlength\abovedisplayskip{6pt plus 2pt minus 2pt}%
  \setlength\belowdisplayskip{6pt plus 2pt minus 2pt}%
  \setlength\abovedisplayshortskip{0pt plus 2pt}%
  \setlength\belowdisplayshortskip{4pt plus 2pt minus 2pt}}
\makeatother
\usepackage{titlesec}
\titlespacing*{\section}{0pt}{2.2ex plus .5ex minus .2ex}{1.2ex plus .2ex}
\titlespacing*{\subsection}{0pt}{1.8ex plus .4ex minus .2ex}{0.8ex plus .2ex}
\titlespacing*{\subsubsection}{0pt}{1.5ex plus .4ex minus .2ex}{0.6ex plus .2ex}
\setlist{itemsep=0pt, parsep=0pt, topsep=2pt, partopsep=0pt}
\definecolor{demph}{HTML}{969696}  % Emphasis color
\definecolor{emph}{HTML}{E77500}  % Emphasis color
\definecolor{emph2}{HTML}{4B9CD3}  % Emphasis color
\definecolor{emph3}{HTML}{C3A200}
\definecolor{LightCyan}{RGB}{255, 235, 201}
\definecolor{Green}{RGB}{0,109,44}
\definecolor{darkred}{rgb}{0.5,0,0}
\definecolor{cmtcolor}{RGB}{200,0,200}
\newif\ifshowcomments\showcommentstrue

\newcommand{\Var}{\mathrm{Var}}
\newcommand{\Cov}{\mathrm{Cov}}
\let\muchless\ll

\def\EE{{\mathbb E}}

\def\PP{{\mathbb P}}\def\RR{{\mathbb R}}

\def\ll{{\EuScript L}}
\def\nn{{\EuScript N}}\def\pp{{\mathcal P}}
\def\teststat{{\EuScript T}}

\newtheorem{theorem}{Theorem}
\newtheorem{proposition}{Proposition}
\newtheorem{corollary}{Corollary}
\newtheorem{lemma}{Lemma}
\newtheorem{assumption}{Assumption}
\newtheorem{definition}{Definition}
\theoremstyle{remark}

\theoremstyle{plain}

\setlist*{leftmargin=*, align=left}
\SetLabelAlign{inline}{#1}

\title{Testing for Omitted Heterogeneity\thanks{I am deeply grateful to my advisors Mikkel Plagborg-Møller, Mark Watson, and John Grigsby for their guidance and support. I also thank Ulrich Müller, Michal Kolesár, and Bo Honoré for their comments that substantially improved the paper. Thanks to Adrien Auclert, Luigi Bocola, Jeff Campbell, Andrew Chesher, Guido Kuersteiner, Lixiong Li,  Tai Otsu, Jonathan Wright, Andrei Zeleneev, the participants of the Princeton Student Macroeconomics Workshop, and Princeton Student Econometrics Workshop for their helpful comments. All errors are my own.}}
\author{Eric Qian\thanks{Johns Hopkins University. Email: \href{mailto:ericqian@jhu.edu}{\texttt{ericqian@jhu.edu}}.}}
\date{\today}

\begin{document}
\onehalfspacing
\maketitle
\justifying

\begin{abstract}
\noindent Structural estimation often requires treating some parameters as homogeneous across units. Incorrectly imposing homogeneity, however, can lead to parameter estimates that lack a clear interpretation. As a diagnostic, we develop a test for moment condition models that directs power toward detecting unit-level heterogeneity. The test does not specify the distribution of the underlying shocks, requiring only the expected Hessian of the moment conditions beyond standard GMM output. The test is asymptotically admissible among tests that control size under the moment conditions alone. For the special case of scalar heterogeneity, the test is asymptotically uniformly most powerful. Through simulations, we show that the test controls size, while likelihood-based tests can severely over-reject under misspecification. Applied to income dynamics, we find evidence of heterogeneity in the persistence of income shocks that remains within education groups.
\end{abstract}

\clearpage\newpage

\section{Introduction}
\label{sec:intro}
The assumption of unit-level parameter homogeneity is common and often unavoidable in econometric models with nonlinear moment conditions. Examples include homogeneity in the persistence of income processes across households \citep{Guvenen2009}, the dynamic response of investment to monetary shocks across firms \citep{Ottonello2020a}, and output elasticities of inputs for production functions within industries \citep{Ackerberg2015}. While these moment conditions are often theoretically motivated by a representative agent, researchers face the difficult task of accounting for unit-level heterogeneity in the data; incorrectly imposing parameter homogeneity across units can give rise to an estimand that need not be a convex combination of individual parameters. In light of this issue, this paper's main contribution is a statistical test of parameter heterogeneity for moment condition models.

Concretely, this paper's application considers the estimation of income processes, which requires the estimation of the persistence of income shocks. Here, the researcher is unwilling to fully specify the distribution of the random variables in the household's income process (e.g.\ unwilling to impose Gaussianity) but is willing to specify a set of moment conditions. However, neglecting household-level heterogeneity in income processes gives rise to estimates of the persistence of income shocks that, in the limit, are not centered at an average value and otherwise lack a clear interpretation. While it is common to address parameter heterogeneity by estimating income processes for subsamples of households, the test allows the researcher to assess the presence of leftover parameter heterogeneity \emph{within} these subsamples.

The proposed test takes the form of a test of over-identifying restrictions. Starting with moment conditions that are valid under parameter homogeneity, the test exploits Jensen's inequality. Parameter heterogeneity is detectable through over-identifying moment conditions that are nonlinear in the parameter under test. The test is then constructed using a second-derivative weighted sum of the normalized fitted moment conditions and admits the interpretation as an estimate of the variance of the heterogeneous coefficient. Thus, the second derivative matrix is the only required object beyond those typically computed for the estimation of moment condition models. Moreover, the test does not depend asymptotically on the GMM weight matrix so no re-estimation is needed. Unlike other moment-based specification tests, the proposed test directs power toward the alternative hypotheses that arise from parameter heterogeneity, increasing power. Relative to the omnibus $J$ test specifically, power is directed by placing higher weight on the moment conditions expected to be misspecified under parameter heterogeneity and using critical values that exploit the structure of the alternative hypothesis parameter space. Unlike likelihood-based specification tests, the procedure does not require for there to be a correct and fully specified likelihood function for size to be controlled under the null hypothesis of no parameter heterogeneity.

The test can be viewed as an asymmetric score test on the limiting distribution of the fitted moment conditions. The test is based on a moment condition model. Here, heterogeneity is modeled as a random coefficient, independent of the covariates and shocks, whose standard deviation shrinks with the sample size. Under this framework, the amount of misspecification is large enough to affect the coverage of conventional GMM confidence intervals for the mean parameter yet small enough for the power of specification tests to be nontrivial. The test is based on studying the limiting distribution of the fitted moment conditions under this local parameter heterogeneity. A nonstandard feature of this problem is that the alternative hypothesis parameter space is asymmetric, consisting of the set of positive semidefinite matrices rather than all nonzero matrices. The test achieves power gains by exploiting this asymmetry through a likelihood ratio test for the score vector of the limiting fitted moment conditions \citep{Silvapulle1995}, giving a mixture chi-squared null distribution. In the special case of testing for scalar heterogeneity, the null distribution is Gaussian giving a one-sided test that rejects for negative values. Like any other specification test, rejection can be viewed as evidence against the null hypothesis of moment condition validity (which includes parameter homogeneity in this case).

The proposed test is an asymptotically admissible test for detecting parameter heterogeneity. Adapting the framework of \citet{vanderVaart1998}, we derive the efficient score, restricting study to the class of densities that satisfy a set of moment conditions absent parameter heterogeneity. The composite test for multivariate heterogeneity inevitably requires trading off power in detecting heterogeneity among the parameters under test. We show that the proposed test is asymptotically admissible---in the limit experiment, the test has the weighted average power optimality property for distant alternatives of \citet{Andrews1996}. Specifically, the test is \emph{directed admissible} in that for a researcher-chosen cone of heterogeneity patterns to search (for instance, all positive semidefinite matrices), no level-$\alpha$ test matches the heterogeneity test's power on that cone while improving somewhere on it. The result applies even when there are fewer over-identifying restrictions than entries of the covariance matrix under test---so long as every heterogeneity pattern in the search cone remains detectable from the fitted moments. For the special case of testing for scalar heterogeneity, we show that the test is asymptotically uniformly most powerful.

These results complement existing specification tests, which either require a fully specified parametric model (necessarily imposing strong assumptions on the distribution of shocks), have no known optimality properties for detecting parameter heterogeneity (omnibus misspecification tests like the $J$ test), or are optimal within narrow classes of tests (e.g.\ \citet{Hahn2014} is optimal among tests with limiting chi-squared distributions under the null hypothesis).

The test is most useful when economic theory gives restrictions on a generating model but is uninformative about the particular distribution of the random variables. As a result, the test's power comes from measuring disagreement in a set of moment conditions. In contrast, textbook parametric tests of the presence of mixtures, like Neyman's $C(\alpha)$ test, require moment conditions that are distinct from those used in estimation to also be satisfied under the null. These moments are derived from second-order derivatives of the log likelihood function \citep{Lindsay1995}. For example, the maximum likelihood estimators of the mean and variance of a normal random variable are their respective sample analogues. The corresponding $C(\alpha)$ test of parameter heterogeneity in both parameters however rejects when the third and fourth moments of the data are incompatible with normality. Therefore, a test with correct size would require the stronger assumption that the third and fourth moments are compatible with a normal distribution under the null hypothesis of no parameter heterogeneity.

The test complements existing practice in applied work, which often tests for particular violations of identifying assumptions that would undermine a paper's conclusions. A researcher using difference-in-differences, for example, may test for differential pre-trends while a researcher using instrumental variables may run placebo tests on outcomes that their instrument should not affect. For moment conditions that impose a common parameter across units, homogeneity is one such assumption. Its violation is plausible, as heterogeneity is a common feature of economic data \citep{Heckman2001,Browning2007}, and neglecting it leaves the estimate without a clear interpretation. The heterogeneity test is a directed test for this violation.

In a Monte Carlo exercise, we show that our proposed test has good finite sample properties in a short panel AR(2) model. Serving as a benchmark, the AR(2) is a relatively simple model where it is not known how to estimate the amount of heterogeneity of the autoregressive parameters absent strong distributional restrictions. By only assuming white noise errors and without restricting fixed effects, we can derive moment conditions that are valid under parameter homogeneity. When testing for heterogeneity in both autoregressive parameters, the empirical size is near its nominal size for Gaussian, skew-$t$, and ARCH(1) shocks. Varying the degree of parameter heterogeneity, the test has higher power than the $J$ test and the test of \citet{Hahn2014}. The simulations demonstrate that a likelihood-based $C(\alpha)$ test for parameter heterogeneity exhibits a power-robustness tradeoff. While the power of the $C(\alpha)$ test is higher than the preceding moment-based tests when the shocks are indeed Gaussian, the $C(\alpha)$ test severely over-rejects otherwise. Consistent with this paper's theoretical results, ignoring parameter heterogeneity causes the conventional confidence intervals to severely under-cover the mean of the autoregressive parameters.

In an empirical application, we show that household-level heterogeneity in the persistence of income shocks is detectable even in public survey data. We estimate a model of income dynamics using the Panel Study of Income Dynamics based on \citet{Guvenen2009} that includes a transitory shock, persistent shock, and income profile heterogeneity. On the full sample, the $J$ test fails to reject at 5\% while the test for heterogeneity in the persistence of the persistent shock rejects. This result suggests that a researcher concerned about parameter heterogeneity may fail to detect it if reliant solely on the $J$ test. Within education groups, the test rejects for the ``Some college or less'' group but not, at 5\%, for the finer ``Some college'' and ``HS or less'' groups. The estimated variances (though imprecise at these sample sizes) attribute about half of the total variance implied by the group-level estimates to the ``Some college'' group, although that group makes up less than a quarter of the sample.

\noindent\textsc{Literature.} The proposed test is most useful in cases where modeling a random coefficient is difficult, like short dynamic panel models \citep{Arellano1991,Arellano1995,Ahn1995,Blundell1998a} and the estimation of production functions \citep{Olley1996,Blundell2000,Levinsohn2003,Ackerberg2015,Gandhi2020}. These short dynamic panel methods are often used in characterizing income dynamics \citep{MaCurdy1982,Guvenen2009}. 

The test can be viewed as a diagnostic before proceeding to technically sophisticated methods for estimating parameter heterogeneity, especially in the context of dynamic panels. These techniques require additional assumptions and can be computationally intensive. Examples include restricting heterogeneity to a finite number of types or limiting heterogeneity to particular distributional families \citep{Browning2010,Gu2017,Alan2018,Bonhomme2015,Bonhomme2019}. Alternatively, \citet{Lee2026} gives a methodology applied to dynamic panels for computing identified sets. Under further restrictions to the random coefficient, \citet{Pesaran2024a} give conditions for estimating moments of the autoregressive coefficient of a panel AR(1). For richer models however, like the panel AR(2) considered in the simulation section, it is not known how to estimate the heterogeneity of the autoregressive parameters without restricting the distribution of shocks.

Our proposed test builds on the work of statistical tests for the presence of mixture distributions in a likelihood-based framework \citep{Neyman1959,Chesher1984,Lindsay1995,Gu2016}. Like these tests, our test is designed to detect local parameter heterogeneity, is based on a framework where parameter heterogeneity shrinks with the sample size, and requires the study of second-order expansions that lie outside of classical testing frameworks (like those described in Section 9 of \citet{Newey1994} in our case). Unlike these likelihood-based statistical tests, we focus on moment condition models. In particular, our testing framework is closely related to \citet{Gu2016}, which analyzes the $C(\alpha)$ test for parameter heterogeneity in a Le Cam framework with a fully specified parametric likelihood function. The moment condition model featured in this paper can be viewed as a semiparametric version where the distribution of the data is an infinite-dimensional nuisance parameter. To test for multivariate heterogeneity, \citet{Gu2016} also proposes a likelihood ratio test on a score vector (following \citealp{Silvapulle1995}). The arguments developed in this paper apply to their limit experiment as well.

Like this paper, \citet{Hahn2014} propose a test for parameter heterogeneity in a moment-based framework. Their test also relies on a second-derivative weighted sum of normalized moment conditions. Their test however maximizes power relative to the narrow class of tests with limiting chi-squared distributions. This paper's test in contrast achieves gains in power by directing power to alternative hypotheses that would arise from parameter heterogeneity, giving asymptotic admissibility, which follows from a weighted average power optimality property against distant alternatives in the limit experiment.

This paper's test is a special case of testing problems where the parameter under test is on the boundary of the parameter space under the null hypothesis \citep{Chernoff1954,Bartholomew1959,Perlman1969,Chant1974,Robertson1988,Andrews2001}. The limit experiment of our test reduces to a test of an unknown mean in a multivariate Gaussian shift experiment with a known variance. Specifically, the null hypothesis is simple while the alternative hypothesis is a convex cone---included in the framework of \citet{Andrews1996}, which applies after reducing the limit experiment to the subspace on which the information is nonsingular. As in these references, the limiting distribution of the test statistic is non-Gaussian.

Like prior work on local misspecification in moment condition models \citep{Kitamura2013,Andrews2017,Armstrong2021a,Bonhomme2022}, parameter heterogeneity in this framework induces asymptotic bias of the same order as the standard errors. Unlike these papers, however, this paper focuses on constructing an admissible test for the specific alternatives that arise from parameter heterogeneity (giving rise to gains in power) rather than studying model misspecification in general. The Taylor expansions used in this paper are similar to those featured in \citet{Evdokimov2023}, who correct for scalar errors-in-variables bias for nonlinear moment condition models. This paper instead uses a multivariate expansion to motivate the construction of an admissible test of parameter heterogeneity that applies to cases where estimation is not possible (like with insufficiently many over-identifying restrictions).

\noindent \textsc{Outline.} Section~\ref{sec:ill} illustrates the main ideas of the proposed heterogeneity test in two motivating examples. Section~\ref{sec:testing} introduces the heterogeneity test. Section~\ref{sec:semipar} presents a framework for admissibility of the test. Through simulations, Section~\ref{sec:simulations} examines the finite sample properties of the proposed test. Section~\ref{sec:applications} applies the test to income dynamics. Section~\ref{sec:conclusion} concludes.

\noindent\textsc{Notation.} $\odot$ denotes the elementwise product. The half-vectorization operator $\mathrm{vech}(\cdot)$ stacks the lower triangular portion of a square symmetric matrix into a column vector.

\section{Motivating examples}
\label{sec:ill}

Section~\ref{subsec:ar2} describes why heterogeneity is difficult to model in wide dynamic panel models. Section~\ref{subsec:meas_error} illustrates requirements for a test of parameter heterogeneity in a stylized measurement error model that will be used as a running example.

\subsection{Example: Wide panel AR(2)}
\label{subsec:ar2}

This subsection considers a relatively simple stationary wide panel AR(2). We will revisit the model in Section~\ref{sec:simulations} in a Monte Carlo exercise.

Setting up, the researcher observes an outcome variable $y_{it}$ for units $i=1,\dots,n$ and time $t = 1,\dots,T$. The number of units is large while the number of time periods is small. The outcome variable is a function of its previous two lags
\begin{align}
y_{it} = \delta_i + \phi_1 y_{it-1} + \phi_2 y_{it-2}+\varepsilon_{it} \label{eq:AR2}
\end{align}
for innovations $\varepsilon_{it}\sim (0, \sigma^2)$ (i.i.d.\ over units and white noise over time) and unit fixed effect $\delta_i$. Notably, the autoregressive parameters $\phi_1$ and $\phi_2$ are taken to be homogeneous over units. This assumption will be the focus of study for this paper. In addition, the researcher is unwilling to impose further restrictions on the distribution of the innovations (like Gaussianity) or restrictions of higher-order moments. Consistent with the estimation of models of income dynamics \citep{MaCurdy1982,Guvenen2009}, the researcher estimates by matching the empirical autocovariances in first differences (differencing removes the unit fixed effect) with those implied by Equation~\ref{eq:AR2}. The procedure is a form of nonlinear GMM since the moment conditions are nonlinear in the autoregressive parameters. While simple, the model is useful to study because it shares attributes with richer models used in practice (like those described in the first paragraph of Section~\ref{sec:intro}).

Analogously, the assumption of unit-level homogeneity in the autoregressive coefficients $\phi_1$ and $\phi_2$ is potentially problematic when taken to the data. In the limit, Section~\ref{sec:testing} will show that ignoring parameter heterogeneity gives rise to estimates of the autoregressive coefficients that are asymptotically biased for their average values and otherwise lack a clear interpretation. Moreover, even in this relatively simple AR(2), it is unknown how to write valid moment conditions for unit-specific (random coefficients) autoregressive parameters.\footnote{\citet{Pesaran2024a} give moment conditions derived from the autocovariances of a random coefficient panel AR(1) in first differences. In a random coefficient panel AR(2) in first differences, the autoregressive coefficients would enter the autocovariances jointly, preventing the AR(1) construction from extending.} The short panel also rules out long panel methodologies like estimating and pooling unit-specific AR(2) processes \citep{Pesaran1995}.

Challenges remain in two common solutions for addressing parameter heterogeneity. First, it is often unclear whether there is leftover heterogeneity after splitting the sample by observables and estimating the model on these subgroups. Second, additional statistical restrictions---like restricting parameter heterogeneity to discrete types or likelihood-based approaches---potentially require specialized knowledge (e.g.\ the choice of functional forms and tuning parameters) with intensive computing resources \citep{Bonhomme2019,Browning2010}. Conclusions from these approaches often rest on these restrictions, which can be difficult to verify in practice.

A test with power directed toward detecting parameter heterogeneity is a step toward addressing these challenges. Such a test can help detect departures from parameter homogeneity within a subgroup, helping a researcher determine whether there is sufficient heterogeneity to justify the tradeoffs associated with more sophisticated modeling approaches.

\subsection{Example: Illustrative measurement error model}
\label{subsec:meas_error}

Having outlined the situations in which a test with power directed toward parameter heterogeneity would be useful, this subsection gives intuition for such a test through an illustrative measurement error model.

Suppose the researcher observes an i.i.d.\ sample $\mathbf{y}_i = (y_{1i}, y_{2i}, y_{3i})'$ where
\begin{align*}
\mathbf{y}_i = \mathbf{h}(\theta_i) + \boldsymbol{\varepsilon}_i = \begin{bmatrix} \theta_i & \theta_i^2 & \sqrt{\theta_i} \end{bmatrix}' + \begin{bmatrix} \varepsilon_{1i} & \varepsilon_{2i} & \varepsilon_{3i} \end{bmatrix}'
\end{align*}
for $\mathbf{h}(\theta) = (h_1(\theta), h_2(\theta), h_3(\theta))'$. The mean-zero measurement error $\boldsymbol{\varepsilon}_i$ is jointly uncorrelated, i.i.d.\ over $i$, and independent of $\theta_i$. Random coefficient $\theta_i$ takes the values $\theta_L$ and $\theta_H$ with equal probability so that the random coefficient's mean is $\theta^* = (\theta_L + \theta_H)/2$. Data $y_{1i}$, $y_{2i}$, and $y_{3i}$ can be interpreted as noisy observations of $\theta_i$, $\theta_{i}^2$, and $\sqrt{\theta_i}$ respectively.

	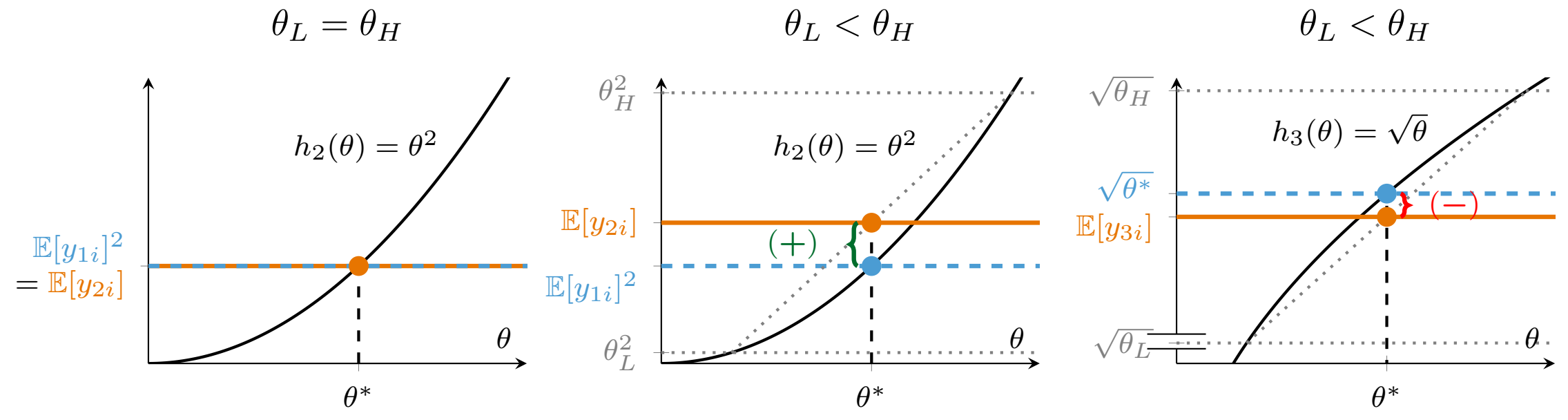
\begin{figure}[!t]
	\centering
	\begin{subfigure}[t]{.333\textwidth}
	\begin{tikzpicture}
		\begin{axis}[
			title = {$\theta_L = \theta_H$},
			tick label style={font=\scriptsize},
		title style={font=\footnotesize},
			axis lines = middle,
			domain = 0:3,
			ymin = 0, ymax = 1.65,
			xmin = 0, xmax = 1.35,
			samples = 200,
			width=2.05in,
			height=1.7in,
			xtick={.75},
			xticklabels = {$\theta^*$},
			ytick={.5625},
			yticklabels={$\textcolor{emph2}{\EE[y_{1i}]^2}$\\$=\textcolor{emph}{\EE[y_{2i}]}$},
yticklabel style={align=right,font=\scriptsize},
			xlabel = $\theta$,
		x label style={font=\scriptsize},
			ylabel style={yshift=-0.2cm},
			]
			% Curve y = x^2 + 5
			\addplot[thick, black] {x^2 };

			% Horizontal lines
			\addplot[domain=0:10,very thick,emph] {.5625};
		\addplot[domain=0:10,very thick, emph2, dashed]{.5625};
			% Points
			\addplot[only marks, mark=*, mark size=2.5pt, emph] coordinates {(.75,.5625)};

			% vertical lines
			\addplot[dashed, black, domain=3:15,thick] coordinates {(.75,0) (.75,.5625)};

			\node[anchor=east, black] at (axis cs:1.09,1.25) {\scriptsize$h_2(\theta) = \theta^2$};
		\end{axis}
	\end{tikzpicture}
\end{subfigure}%
\hfill
\begin{subfigure}[t]{.333\textwidth}
\begin{tikzpicture}
	\begin{axis}[
		title = {$\theta_L< \theta_H$},
		tick label style={font=\scriptsize},
		title style={font=\footnotesize},
		axis lines = middle,
		domain = 0:3,
		ymin = 0, ymax = 1.65,
		xmin = 0, xmax = 1.35,
		samples = 200,
		width=2.05in,
		height=1.7in,
		xtick={.75},
		xticklabels = { $\theta^*$} ,
		ytick={.0625,.5625, .8125,1.5625},
		yticklabels={\textcolor{gray}{$\theta_L^2$}, \raisebox{-6pt}[\height][\depth]{\textcolor{emph2}{$\EE[y_{1i}]^2$}}\hspace{-4pt},\textcolor{emph}{$\EE[y_{2i}]$} ,\textcolor{gray}{$\theta_H^2$}},
		xlabel = $\theta$,
		x label style={font=\scriptsize},
		ylabel style={yshift=-0.2cm},
		]
		\addplot[thick, black] {x^2 };
		% Horizontal lines
		\addplot[domain=0:10, dotted, gray,thick] {.0625};
		\addplot[domain=0:10, very thick, emph2, dashed]{.5625};
		\addplot[domain=0:10, very thick, emph] {.8125};
		\addplot[domain=0:10, dotted, gray,thick] {1.5625};
		% Points
		\addplot[only marks, mark=*, mark size=2.5pt, emph2] coordinates {(.75,.5625)};
		\addplot[only marks, mark=*, mark size=2.5pt, emph] coordinates {(.75,.8125)};
		% vertical lines

		\addplot[dashed, black,thick, domain=3:15] coordinates {(.75,0) (.75,.8125)};

		\addplot[dotted,gray,thick] coordinates {(.25, .0625) (1.25,1.5625)};  % Diagonal

		% Brace (with color replaced)
		\draw [decorate, decoration={brace,amplitude=2pt},very thick,draw=Green] (axis cs:.7,0.5625) -- (axis cs:.7,0.8125)
		node [left=6pt, pos=0.5, font=\scriptsize] {$\textcolor{Green}{(\boldsymbol{+})}$};
		\node[anchor=east, black] at (axis cs:0.97,1.25) {\scriptsize$h_2(\theta) = \theta^2$};
	\end{axis}
\end{tikzpicture}
\end{subfigure}%
\hfill
\begin{subfigure}[t]{.333\textwidth}
\begin{tikzpicture}
	\begin{axis}[
		title = {$\theta_L< \theta_H$},
		tick label style={font=\scriptsize},
		title style={font=\footnotesize},
		axis lines = middle,
		domain = 0:3,
		ymin = .45, ymax = 1.15,
		xmin = 0, xmax = 1.35,
		samples = 400,
		width=2.05in,
		height=1.7in,
		xtick={.75},
		xticklabels = { $\theta^*$},
		ytick={.5,.809,.866,1.118},
		yticklabels={\textcolor{gray}{$\sqrt{\theta_L}$}, \raisebox{-3pt}[\height][\depth]{\textcolor{emph}{$\EE[y_{3i}]$}}, \raisebox{5pt}{\textcolor{emph2}{$\sqrt{\theta^*}$}}, \textcolor{gray}{$\sqrt{\theta_H}$}},
		xlabel = $\theta$,
		x label style={font=\scriptsize},
		ylabel style={yshift=-0.2cm},
		axis y discontinuity=parallel,
		]
		\addplot[thick, black, samples=400] {sqrt(x)};
		% Horizontal lines
		\addplot[domain=0:10, dotted, gray, thick] {.5};
		\addplot[domain=0:10, very thick, emph] {.809};
		\addplot[domain=0:10, very thick, emph2, dashed] {.866};
		\addplot[domain=0:10, dotted, gray, thick] {1.118};
		% Points
		\addplot[only marks, mark=*, mark size=2.5pt, emph] coordinates {(.75,.809)};
		\addplot[only marks, mark=*, mark size=2.5pt, emph2] coordinates {(.75,.866)};
		% vertical line
		\addplot[dashed, black, thick, domain=3:15] coordinates {(.75,0) (.75,.866)};

		\addplot[dotted,gray,thick] coordinates {(.25, .5) (1.25,1.118)};  % Diagonal

		% Brace
		\draw [decorate, decoration={brace,amplitude=2pt}, very thick, draw=red] (axis cs:.8,0.866) -- (axis cs:.8,0.809)
		node [right=3pt, pos=0.5, font=\scriptsize] {$\textcolor{red}{(\boldsymbol{-})}$};
		\node[anchor=east, black] at (axis cs:0.95,1.02) {\scriptsize$h_3(\theta) = \sqrt{\theta}$};
	\end{axis}
\end{tikzpicture}
\end{subfigure}
	\caption{Plots of $h_2(\theta) = \theta^2$ and $\EE[y_{2i}]$ under parameter homogeneity (left panel) and under parameter heterogeneity (middle panel). The right panel plots the concave moment $h_3(\theta)=\sqrt{\theta}$ and $\EE[y_{3i}]$ under parameter heterogeneity. The signs mark the gap between the horizontal lines and curves at $\theta^*$.}
	\label{fig:illustrate}
	\end{figure}

Analogous to the more complicated moment condition models used in practice, the specific distribution of the measurement errors is unknown, ruling out likelihood-based approaches. Consider a researcher who seeks to answer two questions using only the mean of $\mathbf{y}_i$. First, what is $\theta^*$? Second, can parameter heterogeneity be detected? Using only the means of $\mathbf{y}_i$, there are three moments ($\EE[y_{1i}]$, $\EE[y_{2i}]$, and $\EE[y_{3i}]$) and one unknown ($\theta^*$).

Beginning with the first question, the first moment gives $\theta^*$. Since the measurement error is mean-zero, $\EE[y_{1i}] = \EE[\theta_i] + \EE[\varepsilon_{1i}] = h_1(\theta^*) = \theta^*$. From linearity of $h_1(\theta)$, $\theta^*$ is identified under both the null and alternative hypotheses. The researcher can take $\theta^*$ to be known. Moving to the second question, the second moment can be used to check for parameter heterogeneity. The left panel of Figure~\ref{fig:illustrate} plots $\EE[y_{2i}]$ against $h_2(\theta) = \theta^2$ absent parameter heterogeneity. $\EE[y_{2i}]$ is given by the orange horizontal line, which meets the curve $h_2(\theta)$ at $\EE[y_{1i}] = \theta^*$. Thus, $\EE[y_{2i}]$ exactly coincides with the blue line $\EE[y_{1i}]^2$. With parameter heterogeneity (middle panel), $\EE[y_{2i}]$ now equals $\frac{\theta^2_L + \theta^2_H}{2}$. Since $h_2(\theta)=\theta^2$ is convex about $\theta^*$, Jensen's inequality implies $\EE[y_{2i}] = \frac{\theta_L^2 + \theta_H^2}{2} > \EE[y_{1i}]^2.$ Thus, contrasting $\EE[y_{1i}]^2$ with $\EE[y_{2i}]$ gives a testable restriction.

In fact, the gap's magnitude is determined by the curvature of $h_2(\theta)$ about $\theta^*$, and the gap's sign is determined by whether $h_2(\theta)$ is convex or concave about $\theta^*$. Starting with the magnitude, the gap between $\EE[y_{2i}]$ and $\EE[y_{1i}]^2$ would widen if $h_2(\theta)$ were more convex about $\theta^*$ and would shrink if $h_2(\theta)$ were more linear. Under concavity, as in the right panel of Figure~\ref{fig:illustrate}, Jensen's inequality would run in the opposite direction. Here, $\EE[y_{3i}]$ is less than $\sqrt{\theta^*}$.

\noindent \textsc{Taking stock.} This simple example presents two lessons for more general analysis. First, parameter heterogeneity is detectable without fully specifying the density of $\boldsymbol{\varepsilon}_i$. Economic theory often restricts the generating model ($\mathbf{h}(\theta)$ in this simple example), but is uninformative about the specific distribution. Second, over-identifying restrictions and nonlinearity of the moment condition in the parameter of interest are key ingredients for a test of parameter heterogeneity. Jensen's inequality implies that the sign of the misspecification of a nonlinear moment about $\theta^*$ is informative of the presence of parameter heterogeneity, and the magnitude of misspecification grows with the moment's curvature.

The following section will outline a test of over-identifying restrictions with power directed toward parameter heterogeneity for a general nonlinear moment condition model. Unlike the special case of the simple example, the proposed test will consider environments without a clear separation between ``estimation'' and ``test'' moments. Absent a clear separation, misspecification arising from the nonlinear moment conditions is partially absorbed in the estimation of the parameter. In addition, we will show that the GMM estimator lacks a clear interpretation when unit-level parameter heterogeneity is present.

\section{Testing for parameter heterogeneity}
\label{sec:testing}

This section describes the assumptions required for the test of heterogeneity and the construction of the test.

\subsection{Model}
\label{subsec:framework}

Suppose the researcher observes an i.i.d.\ sample $(\mathbf{x}_i', \mathbf{y}_i')'$ for covariates $\mathbf{x}_i$ and $T$-dimensional outcome variable $\mathbf{y}_i$. Outcome variable $\mathbf{y}_i$ is determined by a smooth generating model that depends on a $p$-dimensional unit-specific parameter vector $\boldsymbol{\theta}_i$ and vector of unobserved shocks $\boldsymbol{\varepsilon}_i$:
\begin{align}
\label{eq:general_model} \mathbf{y}_i &= \mathbf{f}(\mathbf{x}_i, \boldsymbol{\varepsilon}_i; \boldsymbol{\theta}_i) \text{ and }\theta_{ki} = \theta^*_{k} + u_{ki}\sigma_{k} \text{ for } k = 1,\dots,p.
\end{align}
Random vector $\mathbf{u}_i = (u_{1i}, \dots, u_{pi})'$ has mean zero with covariance matrix $\mathbf{C}$ with 1's along its diagonal and is independent of both the covariates $\mathbf{x}_i$ and unobserved shocks $\boldsymbol{\varepsilon}_i$. The $p$-dimensional vector $\boldsymbol{\sigma} = (\sigma_{1}, \dots, \sigma_{p})' $ has nonnegative elements. All random variables are i.i.d.\ across units. The generating model is potentially unknown and is subject to restrictions governed by a set of moment conditions to be described later. Vector $\boldsymbol{\theta}^* = (\theta_1^*, \dots, \theta_p^*)'$ is the mean of $\boldsymbol{\theta}_i$. It is typically difficult \emph{a priori} to establish a relationship between parameter heterogeneity and the covariates or unobserved shocks $\boldsymbol{\varepsilon}_i$. The assumption of independence can be viewed as a starting point for a statistical test.

The framework allows for the elements of the parameter vector $\boldsymbol{\theta}_i$ to be correlated, a relevant feature for empirical applications. In production function estimation for instance, capital-intensive firms in sub-industries with advanced manufacturing technologies are potentially efficient users of both capital and materials. This efficiency may induce correlation among the output elasticity of capital and the output elasticity of materials.

The researcher has access to an $m$-dimensional moment vector $\mathbf{g}(\mathbf{x}, \mathbf{y}; \boldsymbol{\theta})$ that has a mean of zero absent parameter heterogeneity when evaluated in a neighborhood $\nn$ of the true parameter $\boldsymbol{\theta}^*$
\begin{align}
\label{eq:moment_conditions} \EE[\mathbf{g}(\mathbf{x}, \mathbf{f}(\mathbf{x}, \boldsymbol{\varepsilon}; \boldsymbol{\theta}); \boldsymbol{\theta})] = \mathbf{0}_{m \times 1}   \text{ for all } \boldsymbol{\theta} \in \nn.
\end{align}
That is, the moment conditions hold whenever the data are generated with a common parameter $\boldsymbol{\theta}$ near $\boldsymbol{\theta}^*$. The neighborhood is needed because the test evaluates the moments at $\widehat{\boldsymbol{\theta}}$.

The setup captures the scenario that a researcher has a set of moment conditions that would be correct for a representative agent, but is concerned about the assumption of parameter homogeneity. The researcher is willing to assume only these moment conditions for two leading reasons:
\begin{enumerate}
\item The researcher is unwilling to fully specify the distributions of $\mathbf{x}_i$ and $\boldsymbol{\varepsilon}_i$. The underlying economic argument yields implications for the generating model but is uninformative about the specific form of the underlying random variables.
\item Deriving moment conditions that would be valid under parameter heterogeneity either is not possible or would require additional implausible restrictions.
\end{enumerate}

To establish the properties of the GMM estimator and the testing procedure to follow, Assumption~\ref{ass:local} below characterizes the parameter heterogeneity process:
\begin{assumption}
\label{ass:local}
$\boldsymbol{\sigma} = \mathbf{s}n^{-1/4}$ where $p$-dimensional vector $\mathbf{s}$ is nonnegative.
\end{assumption}
The assumption states that parameter heterogeneity shrinks with the sample size. The assumption enables the theoretical study of a practically relevant phenomenon: the amount of heterogeneity is large enough to threaten the coverage of conventional GMM confidence intervals yet small enough such that no test can detect it with certainty. The specific rate of $n^{-1/4}$ is consistent with the literature of testing for the presence of mixtures in parametric models \citep{Lindsay1995,Gu2016}. The assumption also implies that the variance of the parameter vector shrinks at a root-$n$ rate $\Var(\boldsymbol{\theta}_i) = \boldsymbol{\Lambda}/\sqrt{n}$ where the covariance matrix is $\boldsymbol{\Lambda} := \mathbf{s}\mathbf{s}' \odot \mathbf{C}$.\footnote{Local alternatives are used in other parts of economics, like in the study of weak instruments, unit roots, and misspecification in moment condition models \citep{Staiger1997,Elliott1996,Andrews2017,Armstrong2021a,Bonhomme2022}.}

\subsection{Setup}
\label{subsec:setup}

Equipped with Equation~\ref{eq:moment_conditions}, the researcher proceeds with estimating $\boldsymbol{\theta}^*$ using the generalized method of moments. The GMM estimator is defined as $\widehat{\boldsymbol{\theta}} = \linebreak\arg\min_{\boldsymbol{\theta }\in \boldsymbol{\Theta}} \Big[\frac{1}{n} \sum_{i=1}^n \mathbf{g}(\mathbf{x}_i, \mathbf{y}_i; \boldsymbol{\theta})\Big]' \widehat{\mathbf{W}} \Big[\frac{1}{n} \sum_{i=1}^n\mathbf{g}(\mathbf{x}_i, \mathbf{y}_i; \boldsymbol{\theta})\Big]$ for positive semidefinite weight matrix estimator $\widehat{\mathbf{W}}$.

To establish the upcoming results on the asymptotic behavior of the GMM estimator and heterogeneity test, Assumption~\ref{ass:NM} found in Appendix~\ref{subsec:app_multihet} adapts the conditions of \citet{Newey1994} to our context. These assumptions restate textbook conditions required for GMM estimation for data $\mathbf{y}^0 =\mathbf{f}(\mathbf{x}, \boldsymbol{\varepsilon}; \boldsymbol{\theta}^*)$ generated absent parameter heterogeneity. For example, Assumption~\ref{ass:NM}\ref{ass:NM_id} states that absent parameter heterogeneity, parameter $\boldsymbol{\theta}^*$ is identified by the moment condition. Based on these conditions, we define the expected Jacobian matrix $\mathbf{G} = \EE[\frac{\partial}{\partial \boldsymbol{\theta}'} \mathbf{g}(\mathbf{x}, \mathbf{y}^0; \boldsymbol{\theta}^*)]$ and the (positive definite) moment covariance matrix $\boldsymbol{\Sigma} = \EE[\mathbf{g}(\mathbf{x}, \mathbf{y}^0; \boldsymbol{\theta}^*)\mathbf{g}(\mathbf{x}, \mathbf{y}^0; \boldsymbol{\theta}^*)']$ using $\mathbf{y}^0$.

The $p \times p$ expected Hessian matrix $\mathbf{H}_r$ is the only new population object relative to what is required for constructing confidence intervals in moment condition models:
\begin{align*}
\mathbf{H}_r &= \EE\Big[\frac{\partial^2}{\partial \boldsymbol{\theta} \partial \boldsymbol{\theta}'}g_r(\mathbf{x}_i, \mathbf{y}_i^0; \boldsymbol{\theta}^*)\Big] \text{ for } r = 1,\dots, m.
\end{align*}
The $m \times \tfrac12p(p+1)$ matrix $\mathbf{H}$ stacks these Hessians. Its $r$th row lists the lower triangular entries of $\mathbf{H}_r$ in the order of $\mathrm{vech}(\cdot)$ (with each off-diagonal entry doubled) so that the $r$th entry of $\mathbf{H}\,\mathrm{vech}(\boldsymbol{\Lambda})$ is $\mathrm{tr}(\mathbf{H}_r\boldsymbol{\Lambda})$ for any symmetric $\boldsymbol{\Lambda}$. These matrices measure the local curvature of the $r$th moment condition about $\boldsymbol{\theta}^*$ and are scalars when $\theta$ is a scalar. Assumption~\ref{ass:multi_regularity} of Appendix~\ref{subsec:app_multihet} includes regularity conditions that are required for the consistency of $\widehat{\boldsymbol{\theta}}, \widehat{\mathbf{H}}_r$, and $\widehat{\boldsymbol{\Sigma}}$ under the local alternative.

The framework applies to smooth moment conditions and smooth generating models (common in models of income dynamics and production function estimation):
\begin{assumption}[Smoothness]
\label{ass:multi_smooth_general}
For the model described in Section~\ref{subsec:framework}, the following conditions also hold:
\begin{enumerate}[label=(\roman*), ref=(\roman*)]
\item For all $\boldsymbol{\theta} \in \boldsymbol{\Theta}$, $\mathbf{f}(\mathbf{x}, \boldsymbol{\varepsilon}; \boldsymbol{\theta})$ is twice continuously differentiable in $(\boldsymbol{\theta}, \boldsymbol{\varepsilon})$ jointly with probability 1. \label{ass:multi_smooth_general_psi}

\item For all $\boldsymbol{\theta}\in\boldsymbol{\Theta}$, $\mathbf{g}(\mathbf{x}, \mathbf{y}; \boldsymbol{\theta})$ is three times continuously differentiable in $\mathbf{y}$ and $\boldsymbol{\theta}$ with probability 1. \label{ass:multi_smooth_general_g}
\item For moment $r$, $\mathbf{0}_{T \times p}=\frac{\partial^2g_r(\mathbf{x},\mathbf{y};\boldsymbol{\theta})}{\partial \mathbf{y}\partial \boldsymbol{\theta}'}$. \label{ass:multi_smooth_general_crosspartial}
\end{enumerate}
\end{assumption}
The conditions are required for the Taylor expansions used in proving consistency and asymptotic normality of the GMM estimator under local parameter heterogeneity. In particular, the stronger requirement of three times continuous differentiability of the moment function imposed by the second condition is used in \Cref{lemma:multivar_consistency_H_Sigma} of Appendix~\ref{subsec:matrix} for proving consistency of the sample expected Hessian matrix estimator $\widehat{\mathbf{H}}_r$ under local parameter heterogeneity. The requirement $\mathbf{0}_{T \times p}=\frac{\partial^2g_r(\mathbf{x},\mathbf{y};\boldsymbol{\theta})}{\partial \mathbf{y}\partial \boldsymbol{\theta}' }$ in Assumption~\ref{ass:multi_smooth_general}\ref{ass:multi_smooth_general_crosspartial} is a common feature of dynamic panel applications. Simplifying expressions, the assumption allows the bias induced by parameter heterogeneity to be summarized by $\mathbf{H}_r$ alone (see the forthcoming results).\footnote{Assumption~\ref{ass:multi_smooth_general}\ref{ass:multi_smooth_general_crosspartial} can be relaxed. Without it, $\mathbf{H}_r$ in the population results can be replaced by the expression of \Cref{lemma:moment_chainrule}(ii), which adds two cross-partial terms involving $\partial\mathbf{f}/\partial\boldsymbol{\theta}$.}

\noindent\textbf{Example.} (Illustrative measurement error model, continued from Section~\ref{subsec:meas_error}.) Written in a moment condition framework, the moment function, expected Jacobian matrix, and expected Hessian matrix are
\begin{align*}
\mathbf{g}(\mathbf{y}; \theta) = \begin{bmatrix} y_{1} - \theta \\ y_{2} - \theta^2 \\ y_{3} - \sqrt{\theta} \end{bmatrix}, \mathbf{G} = \begin{bmatrix} -1 \\ -2 \theta^* \\ -\tfrac12 (\theta^*)^{-1/2} \end{bmatrix}, \mathbf{H} = \begin{bmatrix} 0\\ -2 \\ \tfrac14 (\theta^*)^{-3/2} \end{bmatrix}.
\end{align*}
The moment condition contrasts the data with the model under parameter homogeneity. The first element of the expected Hessian matrix is zero since the first moment condition is linear in the parameter $\theta$. To ease exposition, we will take the moment covariance matrix for this example to equal the identity matrix $\boldsymbol{\Sigma} = \mathbf{I}_3$.

Local parameter heterogeneity induces asymptotic bias in the GMM estimator, which ultimately affects inference:

\begin{proposition}[Asymptotic normality]
\label{prop:gmm}
Impose Assumptions~\ref{ass:local}, \ref{ass:multi_smooth_general}, \ref{ass:NM}, and \ref{ass:multi_regularity}. Then,
\begin{align*}
\sqrt{n}(\widehat{\boldsymbol{\theta}} - \boldsymbol{\theta}^*) \xrightarrow{d} \nn(\tfrac12(\mathbf{G}'\mathbf{W}\mathbf{G})^{-1}\mathbf{G}'\mathbf{W}\mathbf{H}\,\mathrm{vech}(\boldsymbol{\Lambda}), \mathrm{avar}(\widehat{\boldsymbol{\theta}}) )
\end{align*}
where $\mathrm{avar}(\widehat{\boldsymbol{\theta}}) = (\mathbf{G}'\mathbf{W}\mathbf{G})^{-1}\mathbf{G}'\mathbf{W}\boldsymbol{\Sigma} \mathbf{W}'\mathbf{G}(\mathbf{G}' \mathbf{W}\mathbf{G})^{-1}$.
\end{proposition}

Through $\mathbf{H}\,\mathrm{vech}(\boldsymbol{\Lambda})$, \Cref{prop:gmm} shows that the asymptotic bias of the GMM estimator increases with parameter heterogeneity and in nonlinearity in the moment condition about $\boldsymbol{\theta}^*$. The asymptotic bias is of the same order as the standard errors, ultimately affecting coverage of the average parameter. To see this, consider a $(1-\alpha)\times 100$ percent conventional confidence interval for $\boldsymbol{\theta}^*$, which is computed as $\widehat{\boldsymbol{\theta}} \pm z_{1-\alpha/2}\sqrt{\mathrm{avar}(\widehat{\boldsymbol{\theta}})/n}$ for the $1-\alpha/2$ quantile of a standard normal distribution $z_{1-\alpha/2}$. Since the asymptotic variance is the same as it would be under parameter homogeneity, the conventional confidence interval under-covers.

\noindent\textbf{Example.} (Illustrative measurement error model, continued) Deviating from the illustration, now suppose that the researcher attempts to estimate $\theta^*$ using all three moments rather than solely the linear one. Under local heterogeneity, the GMM estimator with an identity weight matrix is asymptotically biased:
\begin{align*}
\sqrt{n}(\widehat{\theta} - \theta^*) \xrightarrow{d} \nn\Big(\frac{2\theta^*-\tfrac{1}{16}(\theta^*)^{-2}}{1+4(\theta^*)^2+\tfrac14(\theta^*)^{-1}} \Lambda, \frac{1}{1+4(\theta^*)^2+\tfrac14(\theta^*)^{-1}}\Big).
\end{align*}
The bias depends on the value of $\theta^*$ and increases with parameter heterogeneity.

\subsection{Test for parameter heterogeneity}
\label{subsec:general_test}

The testing problem compares the null hypothesis $H_0\colon\boldsymbol{\Lambda}=\mathbf{0}$ to the alternative hypothesis $H_1\colon \boldsymbol{\Lambda} \in \mathcal{C}\setminus\{\mathbf{0}\}$, where $\mathcal{C}=\{\boldsymbol{\Lambda}:\boldsymbol{\Lambda}\succeq\mathbf{0}\}$ is the positive semidefinite cone of symmetric $p\times p$ matrices. This subsection introduces the test in the scalar case to fix ideas before generalizing to the multivariate case. Throughout, hats denote the sample analogues of the corresponding population quantities evaluated at $\widehat{\boldsymbol{\theta}}$. In addition, define the idempotent matrix $\widehat{\mathbf{M}}=\mathbf{I}_m-\widehat{\mathbf{G}}(\widehat{\mathbf{G}}'\widehat{\boldsymbol{\Sigma}}^{-1}\widehat{\mathbf{G}})^{-1}\widehat{\mathbf{G}}'\widehat{\boldsymbol{\Sigma}}^{-1}$ and fitted moments $\bar{\mathbf{g}}_n=\frac{1}{\sqrt{n}}\sum_{i=1}^n\mathbf{g}(\mathbf{x}_i,\mathbf{y}_i;\widehat{\boldsymbol{\theta}})$.

\noindent\textsc{Test for scalar heterogeneity}. First suppose $\theta$ is a scalar. Here, the heterogeneity test is based on the scalar score $S_n=\widehat{\mathbf{H}}'\widehat{\boldsymbol{\Sigma}}^{-1}\widehat{\mathbf{M}}\bar{\mathbf{g}}_n$, which is the second-derivative weighted sum of the normalized moment conditions. Matrix $\widehat{\mathbf{M}}$ accounts for estimation uncertainty in $\theta$, and the score is asymptotically normal $S_n \xrightarrow{d} \nn(-\tfrac12 \Omega \Lambda, \Omega)$ for variance $\Omega =\mathbf{H}'\boldsymbol{\Sigma}^{-1}\mathbf{MH}$. Under the null hypothesis, the score is asymptotically mean zero while under the alternative, the mean of the limiting distribution is negative when the variance $\Omega>0$. Then, the heterogeneity test is one-sided, rejecting when $S_n/\sqrt{\widehat{\Omega}} < z_{\alpha}$ where $z_{\alpha}$ is the $\alpha$-quantile of the standard normal distribution. 

Where do power gains from such a test come from? Just as in the visual illustration (and as will be formalized in Section~\ref{sec:semipar}), the power gains come from re-weighting the fitted moment conditions and from using a one-sided rejection region. Through $\widehat{H}_r$, moments that would be misspecified under local parameter heterogeneity receive higher weight---formalizing the Jensen's inequality of the visual illustration. Concurrently, the one-sided rejection region preserves the sign of the misspecification.

\noindent\textbf{Example.} (Illustrative measurement error model, continued) The sample analogue of the scalar score is
\begin{align*}
S_n = \widehat{\mathbf{H}}' \boldsymbol{\Sigma}^{-1} \bar{\mathbf{g}}_n = \frac{1}{\sqrt{n}}\sum_{i=1}^n \Big[-2\big(y_{2i} - \widehat{\theta}^2\big) + \tfrac14 \widehat{\theta}^{-3/2}\big(y_{3i} - \sqrt{\widehat{\theta}}\big)\Big] \xrightarrow{d} \nn(-\tfrac12 \Omega \Lambda, \Omega)
\end{align*}
since the first-order condition of the identity-weighted GMM estimator sets $\widehat{\mathbf{G}}'\bar{\mathbf{g}}_n = \mathbf{0}$ so $\widehat{\mathbf{M}}$ drops out. The linear moment receives no weight since the first element of the expected Hessian matrix is zero. The nonlinear moments are weighted by their local curvature, $-2$ for the convex moment and $\tfrac14\widehat{\theta}^{-3/2}$ for the concave one. The weights are consistent with the lessons of the visual illustration. By Jensen's inequality, parameter heterogeneity raises $\EE[y_{2i}]$ above $\theta^{*2}$ and lowers $\EE[y_{3i}]$ below $\sqrt{\theta^*}$. Therefore, both weighted gaps are negative, and the test rejects for $S_n/\sqrt{\widehat{\Omega}}<z_\alpha$.

\noindent\textsc{Test for multivariate heterogeneity}. For multivariate $\boldsymbol{\theta}$, heterogeneity is represented by a covariance matrix $\boldsymbol{\Lambda}$. Analogous to the one-sided rejection region in the scalar case, the multivariate test restricts the search to alternatives $\boldsymbol{\Lambda}$ lying in a researcher-specified, nonempty closed convex cone $\mathcal{K}$. The cone allows the researcher to direct power according to what is known about the setting. The cone $\mathcal{C}$ of valid covariance matrices places no restriction on the pattern of heterogeneity. In contrast, a narrower cone (such as heterogeneity in a subset of parameters or in the total variance) allows the researcher to concentrate power on pre-specified patterns of heterogeneity---useful when particular patterns would alter an application's economic conclusions or are suggested by theory.

The scalar score generalizes to the vector $\mathbf{S}_n=\widehat{\mathbf{H}}'\widehat{\boldsymbol{\Sigma}}^{-1}\widehat{\mathbf{M}}\bar{\mathbf{g}}_n$ and information $\boldsymbol{\Omega}=\mathbf{H}'\boldsymbol{\Sigma}^{-1}\mathbf{M}\mathbf{H}$ (with estimator $\widehat{\boldsymbol{\Omega}}$). For a vector $\mathbf{s}$, a positive semidefinite matrix $\boldsymbol{\Gamma}$, and a closed convex cone $\mathcal{D}$, let
\begin{align*}
\mathrm{LR}_{\mathcal{D}}(\mathbf{s};\boldsymbol{\Gamma})=-\inf_{\boldsymbol{\nu}\in\mathcal{D}}\Big[\boldsymbol{\nu}'\mathbf{s}+\tfrac14\boldsymbol{\nu}'\boldsymbol{\Gamma}\boldsymbol{\nu}\Big].
\end{align*}
As will be discussed in Section~\ref{subsec:asymptoticbias}, $\mathrm{LR}_{\mathcal{D}}(\mathbf{s};\boldsymbol{\Gamma})$ is the likelihood ratio statistic for testing $\boldsymbol{\nu}=\mathbf{0}$ against $\boldsymbol{\nu}\in\mathcal{D}$ when $\mathbf{s}\sim\nn(-\tfrac12\boldsymbol{\Gamma}\boldsymbol{\nu},\boldsymbol{\Gamma})$. We generalize the scalar test below:

\begin{definition}[Heterogeneity test]
\label{def:test_multi}
Let $\mathcal{K}$ be a closed convex cone of symmetric $p\times p$ matrices other than $\{\mathbf{0}\}$, and write $\mathrm{vech}(\mathcal{K})=\{\mathrm{vech}(\boldsymbol{\Lambda}):\boldsymbol{\Lambda}\in\mathcal{K}\}$. For $\alpha\in(0,1/2)$, the level-$\alpha$ \textbf{heterogeneity test} rejects when the statistic $\mathrm{LR}_{\mathrm{vech}(\mathcal{K})}(\mathbf{S}_n;\widehat{\boldsymbol{\Omega}})$ exceeds $\widehat{c}^{\,\mathcal{K}}_{1-\alpha}$, the $1-\alpha$ quantile of $\mathrm{LR}_{\mathrm{vech}(\mathcal{K})}(\mathbf{S}_0;\widehat{\boldsymbol{\Omega}})$ for $\mathbf{S}_0\sim\nn(\mathbf{0},\widehat{\boldsymbol{\Omega}})$ with $\widehat{\boldsymbol{\Omega}}$ held fixed.
\end{definition}

\noindent The previously presented scalar test is a special case of the above test. In this case, $\mathcal{K} = [0,\infty)$, and the statistic equals $\max(0, -S_n/\sqrt{\widehat{\Omega}})^2$ where the critical value is $z_{1-\alpha}^2$. The scalar test's second-derivative weighting appears in the multivariate test through the expected Hessian estimator $\widehat{\mathbf{H}}$.

The asymptotic results to follow require the assumption of cone-definiteness:
\begin{assumption}[Cone-definiteness]
\label{ass:cone_def}
For the search cone $\mathcal{K}$ of \Cref{def:test_multi}, $\boldsymbol{\lambda}'\boldsymbol{\Omega}\boldsymbol{\lambda}>0$ for every nonzero $\boldsymbol{\lambda}\in\mathrm{vech}(\mathcal{K})$.
\end{assumption}
\noindent The condition ensures heterogeneity in cone $\mathcal{K}$ can be detected by the fitted moments. Like rank stability conditions often required for the pseudo-inverse of estimators of positive semidefinite matrices \citep{Andrews1987}, \Cref{ass:cone_def} ensures that estimation uncertainty in $\widehat{\boldsymbol{\Omega}}$ does not affect the limit. The condition allows $\boldsymbol{\Omega}$ to be singular and holds whenever $\boldsymbol{\Omega}$ is positive definite. \Cref{lemma:psd} of \Cref{sec:aux} shows that the condition is equivalent to $\mathbf{M}\mathbf{H}\,\mathrm{vech}(\boldsymbol{\Lambda})\neq\mathbf{0}$ for every nonzero $\boldsymbol{\Lambda}\in\mathcal{K}$.\footnote{In addition, the condition holds exactly when $\omega(\boldsymbol{\Omega})=\min\{\boldsymbol{\nu}'\boldsymbol{\Omega}\boldsymbol{\nu}:\boldsymbol{\nu}\in\mathrm{vech}(\mathcal{K}),\ \|\boldsymbol{\nu}\|=1\}>0$ (\Cref{lemma:conemargin}), a Rayleigh--Ritz problem restricted to the cone (a quadratic form over a compact set).}

\Cref{thm:level} establishes the validity of the heterogeneity test. The null hypothesis maintains the moment conditions of Equation~\ref{eq:moment_conditions}. In practice, rejection can be viewed as evidence against the joint hypothesis of valid moment conditions and parameter homogeneity:

\begin{theorem}[Asymptotic level]
\label{thm:level}
Impose Assumptions~\ref{ass:local}, \ref{ass:multi_smooth_general}, \ref{ass:cone_def}, \ref{ass:NM}, and~\ref{ass:multi_regularity} and the null hypothesis $H_0\colon\boldsymbol{\Lambda}=\mathbf{0}$, with $\mathcal{K}$ the search cone of \Cref{def:test_multi}. Let $c^{\mathcal{K}}_{1-\alpha}$ denote the $1-\alpha$ quantile of $\mathrm{LR}_{\mathrm{vech}(\mathcal{K})}(\mathbf{S};\boldsymbol{\Omega})$ for $\mathbf{S}\sim\nn(\mathbf{0},\boldsymbol{\Omega})$. Then
\begin{align*}
\mathrm{LR}_{\mathrm{vech}(\mathcal{K})}(\mathbf{S}_n;\widehat{\boldsymbol{\Omega}})\xrightarrow{d}\mathrm{LR}_{\mathrm{vech}(\mathcal{K})}(\mathbf{S};\boldsymbol{\Omega}) \text{ and } \widehat{c}^{\,\mathcal{K}}_{1-\alpha}\xrightarrow{p}c^{\mathcal{K}}_{1-\alpha},
\end{align*}
where the limit $\mathrm{LR}_{\mathrm{vech}(\mathcal{K})}(\mathbf{S};\boldsymbol{\Omega})$ follows a chi-bar-square distribution. The heterogeneity test of \Cref{def:test_multi} is asymptotically level $\alpha$: $\lim_{n \to \infty} \PP\Big(\mathrm{LR}_{\mathrm{vech}(\mathcal{K})}(\mathbf{S}_n;\widehat{\boldsymbol{\Omega}}) > \widehat{c}^{\,\mathcal{K}}_{1-\alpha}\Big) = \alpha.$
\end{theorem}

The chi-bar-square distribution of $\mathrm{LR}_{\mathrm{vech}(\mathcal{K})}(\mathbf{S};\boldsymbol{\Omega})$ is formed as a mixture of chi-squared random variables. This null distribution also appears in order-restricted inference (see \citealp{Robertson1988} and \citealp{Silvapulle2001}) and more generally in tests on the boundary of the parameter space (see \citealp{Chernoff1954} and \citealp{Andrews1996}). The results are pointwise in the null distribution, and uniform size control under the moment conditions alone is not studied.

\subsection{Implementation of the test}
\label{subsec:implementation}

The test is computed in the following steps:
\begin{enumerate}[label=Step \arabic*., leftmargin=*]
\item Estimate $\boldsymbol{\theta}^*$ by GMM with any weight matrix. Compute $\widehat{\mathbf{G}}$, $\widehat{\boldsymbol{\Sigma}}$, and the sample Hessian $\widehat{\mathbf{H}}$ (analytically or by numerical differentiation). Compute $\mathbf{S}_n=\widehat{\mathbf{H}}'\widehat{\boldsymbol{\Sigma}}^{-1}\widehat{\mathbf{M}}\bar{\mathbf{g}}_n$ and $\widehat{\boldsymbol{\Omega}}=\widehat{\mathbf{H}}'\widehat{\boldsymbol{\Sigma}}^{-1}\widehat{\mathbf{M}}\widehat{\mathbf{H}}$.
\item Choose the parameters under test and the heterogeneity patterns to search through the cone $\mathcal{K}$.
\item Verify that $\omega(\widehat{\boldsymbol{\Omega}})$ is positive.
\item Compute the statistic $\mathrm{LR}_{\mathrm{vech}(\mathcal{K})}(\mathbf{S}_n;\widehat{\boldsymbol{\Omega}})$. For the critical value, compute the statistic using $\widehat{\boldsymbol{\Omega}}$ and draws of $\mathbf{S}_0\sim\nn(\mathbf{0},\widehat{\boldsymbol{\Omega}})$, taking the $1-\alpha$ quantile. Reject when the statistic exceeds the critical value.
\end{enumerate}

In Step 1, the choice of weight matrix affects neither the statistic nor the critical value asymptotically (\Cref{lemma:Winvariance}). In Step 3, the condition states that every pattern in $\mathcal{K}$ moves some fitted moment and holds when $\widehat{\boldsymbol{\Omega}}$ is positive definite. For a cone that selects a subset of the parameter vector, it suffices that the block of $\widehat{\boldsymbol{\Omega}}$ corresponding to the tested entries of $\mathrm{vech}(\boldsymbol{\Lambda})$ is positive definite.\footnote{In other cases, the condition can be verified analytically or numerically (Appendix~\ref{sec:AR2design}).} In Step 4, the positive semidefiniteness constraint can be imposed as nonnegativity of the eigenvalues, so the statistic is the value of a convex program and is computable using standard optimization software.

\subsection{Derivation of the test}
\label{subsec:asymptoticbias}

This subsection shows that the test of \Cref{def:test_multi} is the feasible version of a likelihood-ratio test based on the large-sample distribution of the fitted GMM moments. The derivation also shows how the positive semidefiniteness of the candidate heterogeneity directs the test's power. Readers interested primarily in applying the test may skip ahead to Section~\ref{sec:simulations} without loss of continuity.

The moment conditions evaluated at $\boldsymbol{\theta}^*$ are asymptotically biased:
\begin{lemma}
\label{lemma:multi_misspec}
Impose Assumptions~\ref{ass:local}, \ref{ass:multi_smooth_general}, \ref{ass:NM}, and \ref{ass:multi_regularity}. Then,
\begin{align*}
\frac{1}{\sqrt{n}} \sum_{i=1}^n \mathbf{g}(\mathbf{x}_i, \mathbf{y}_i; \boldsymbol{\theta}^*) = \frac{1}{\sqrt{n}} \sum_{i=1}^n \mathbf{g}( \mathbf{x}_i, \mathbf{f}(\mathbf{x}_i, \boldsymbol{\varepsilon}_i; \boldsymbol{\theta}^*); \boldsymbol{\theta}^*) -\tfrac12\mathbf{H}\,\mathrm{vech}(\boldsymbol{\Lambda}) + o_p(1).
\end{align*}
\end{lemma}
The rate of $n^{-1/4}$ in Assumption~\ref{ass:local} gives rise to a second-order term in the Taylor expansion of $\mathbf{y}_i = \mathbf{f}(\mathbf{x}_i, \boldsymbol{\varepsilon}_i; \boldsymbol{\theta}_i)$ about $\boldsymbol{\theta}^*$. Notably, the first-order Taylor expansion term disappears because $\mathbf{u}_i$ is mean zero and is independent of $\mathbf{x}_i$ and $\boldsymbol{\varepsilon}_i$.\footnote{An alternative approach considers a rate of $n^{-1/2}$ on the reparametrized $\eta_k = \sigma_k^2$ and uses L'H\^opital's rule \citep{Chesher1984,Hahn2014}. Such an approach would give rise to a similar asymptotic expansion but would require the additional assumption of symmetry on the heterogeneity distribution as discussed in \citet{Lindsay1995}.} The $n^{-1/4}$ rate, disappearance of a first-order term, and reliance on the second-order term also appear in heterogeneity tests in fully specified parametric models \citep{Lindsay1995,Gu2016}.

\Cref{prop:moment} gives the limiting distribution of the fitted GMM moment conditions evaluated at the GMM estimator.
\begin{proposition}[Fitted moments]
\label{prop:moment}
Impose Assumptions~\ref{ass:local}, \ref{ass:multi_smooth_general}, \ref{ass:NM}, and \ref{ass:multi_regularity}. Then,
\begin{align*}
\bar{\mathbf{g}}_n \xrightarrow{d} \nn(-\tfrac12\mathbf{M}_{\mathbf{W}}\mathbf{H}\,\mathrm{vech}(\boldsymbol{\Lambda}), \mathbf{M}_{\mathbf{W}} \boldsymbol{\Sigma}\mathbf{M}_{\mathbf{W}}') \text{ for } \mathbf{M}_{\mathbf{W}} = \mathbf{I}_m-\mathbf{G}(\mathbf{G}'\mathbf{W}\mathbf{G})^{-1}\mathbf{G}'\mathbf{W}.
\end{align*}
\end{proposition}
The result shows that local parameter heterogeneity is detectable in the fitted moment conditions with over-identification and when the moment conditions are nonlinear in $\boldsymbol{\theta}^*$. Specifically, the asymptotic mean is the residual of a generalized least squares regression of $\mathbf{H}\,\mathrm{vech}(\boldsymbol{\Lambda})$ on $\mathbf{G}$ (with precision matrix $\mathbf{W}$). For the residual to be nonzero, it is required for there to be more moments than parameters through $\mathbf{G}$ and for there to be sufficient curvature in the moment condition through $\mathbf{H}$.

\noindent\textsc{Limit experiment}. \Cref{prop:moment} suggests that, asymptotically, the testing problem reduces to testing for the mean of a multivariate normal distribution with a known covariance matrix for a single draw $\mathbf{X}$
\begin{align}
\label{eq:limit_fitted_gmm} \mathbf{X} \sim \nn(-\tfrac12\mathbf{M}_{\mathbf{W}}\mathbf{H}\,\mathrm{vech}(\boldsymbol{\Lambda}), \mathbf{M}_{\mathbf{W}} \boldsymbol{\Sigma}\mathbf{M}_{\mathbf{W}}').
\end{align}
Here, $\mathbf{M}_{\mathbf{W}}, \mathbf{H}$, and $\boldsymbol{\Sigma}$ are known (since their corresponding estimators are consistent under the alternative from \Cref{prop:multi_consistency} and \Cref{lemma:multivar_consistency_H_Sigma}) while the unique elements of the heterogeneity covariance matrix, $\boldsymbol{\lambda}=\mathrm{vech}(\boldsymbol{\Lambda})$, are under test.

The heterogeneity test uses the score vector for testing $\boldsymbol{\lambda} = \mathbf{0}$ in Equation~\ref{eq:limit_fitted_gmm}. \Cref{prop:lm} of Appendix~\ref{subsec:matrix} shows that the score vector is equal with probability one (up to the constant $-\tfrac12$) to the Hessian-weighted sum of the normalized fitted GMM moments
\begin{align}
\label{eq:multi_score_teststat} \mathbf{S} = \mathbf{H}' \boldsymbol{\Sigma}^{-1}\mathbf{M} \mathbf{X} \sim \nn(-\tfrac12\boldsymbol{\Omega}\boldsymbol{\lambda}, \boldsymbol{\Omega})
\end{align}
where $\boldsymbol{\Omega} = \mathbf{H}' \boldsymbol{\Sigma}^{-1} \mathbf{MH}$ and $\mathbf{M} = \mathbf{M}_{\boldsymbol{\Sigma}^{-1}}$. The idempotent matrix $\mathbf{M}$ makes the score invariant to the weight matrix used in estimation and the score is sufficient for $\boldsymbol{\lambda}$ in Equation~\ref{eq:limit_fitted_gmm}.

\noindent\textsc{Score-based likelihood ratio test}. The heterogeneity test of \Cref{def:test_multi} is based on a feasible, inverse-free version of the score-based likelihood ratio test. When $\boldsymbol{\Omega}$ is nonsingular, the generalized likelihood ratio test statistic for Equation~\ref{eq:multi_score_teststat} for testing $\boldsymbol{\lambda} = \mathbf{0}$ against cone-constrained alternatives takes on a quadratic form
\begin{align}
\label{eq:limiting_score_LR} \teststat &= \mathbf{S}' \boldsymbol{\Omega}^{-1} \mathbf{S} - \inf_{\boldsymbol{\lambda}:\, \mathrm{vech}^{-1}(\boldsymbol{\lambda} )\in \mathcal{K}} \Big[\mathbf{S} + \tfrac12 \boldsymbol{\Omega}\boldsymbol{\lambda}\Big]' \boldsymbol{\Omega}^{-1} \Big[\mathbf{S} + \tfrac12 \boldsymbol{\Omega} \boldsymbol{\lambda}\Big]
\end{align}
where $\mathrm{vech}^{-1}$ reconstructs a symmetric matrix from its half-vectorized form. A level-$\alpha$ test rejects when $\teststat>c^{\mathcal{K}}_{1-\alpha}$. The first term measures general deviations of the score vector from zero, which can be viewed as the traditional Rao score test statistic. See standard references such as Section 14.4.3 of \citet{Lehmann2022}. The second term directs power toward the specific alternative hypothesis of parameter heterogeneity. This procedure is similar to the likelihood-based tests of \citet{Silvapulle1995} and \citet{Gu2016}. Expanding Equation~\ref{eq:limiting_score_LR} and replacing $(\mathbf{S},\boldsymbol{\Omega})$ by $(\mathbf{S}_n,\widehat{\boldsymbol{\Omega}})$ exactly recovers the statistic of \Cref{def:test_multi}.

When $\boldsymbol{\Omega}$ is full rank, a normalized version of the score vector can be interpreted as a single draw from a multivariate normal distribution centered at $\boldsymbol{\lambda}$
\begin{align}
\label{eq:normalized_score} -2 \boldsymbol{\Omega}^{-1} \mathbf{S}\sim \nn(\boldsymbol{\lambda}, 4\boldsymbol{\Omega}^{-1}).
\end{align}
Rescaling, $-2\boldsymbol{\Omega}^{-1}\mathbf{S}/\sqrt n$ in Equation~\ref{eq:normalized_score} is an estimate of the unique elements of $\Var(\boldsymbol{\theta}_i)=\boldsymbol{\Lambda}/\sqrt n$. In the scalar case, the heterogeneity test rejects exactly when the one-sided confidence interval for this variance excludes zero. In the multivariate case, inverting the heterogeneity test applied to Equation~\ref{eq:normalized_score} gives a confidence region for $\boldsymbol{\Lambda}$. When $\boldsymbol{\Omega}$ is singular, only linear combinations $\mathbf{B}\boldsymbol{\lambda}$ with $\mathrm{col}(\mathbf{B}')\subseteq\mathrm{col}(\boldsymbol{\Omega})$ can be estimated (Section~\ref{sec:semipar}), while the test remains valid under cone-definiteness. Analogous to the ``Moderate Measurement Error'' condition of \citet{Evdokimov2023}, the interpretation of the normalized score as an estimate of parameter heterogeneity is most appropriate when the true data generating process is well approximated by the generating model of Section~\ref{subsec:framework}---in particular, that parameter heterogeneity is not too large and that parameter heterogeneity is independent of the underlying shocks and control variables. \label{rk:testing_noisymeasure}

\subsection{Comparison to other tests}
\label{subsec:comparison}

\begin{figure}
	\centering
	\includegraphics[width=.55\textwidth]{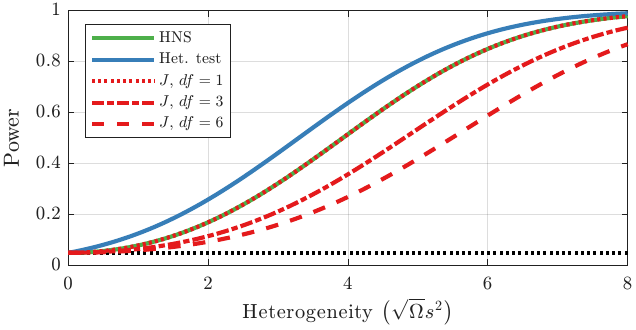}
	\caption{Asymptotic power of scalar tests. The horizontal axis gives the local heterogeneity in standardized units, $\sqrt{\Omega}s^2$. The vertical axis gives asymptotic power at the 5\% level. ``Het.\ test'' gives this paper's heterogeneity test, ``HNS'' gives the test of \citet{Hahn2014}, and ``$J$, $df$'' gives the $J$ test with the indicated degrees of freedom.}
	\label{fig:scalar_Jall_HNS_het}
\end{figure}

Figure~\ref{fig:scalar_Jall_HNS_het} decomposes the power gains of the scalar heterogeneity test under the local framework described in this section. The $J$ test, which considers quadratic deviations of the fitted moments, serves as an omnibus benchmark with degrees of freedom equal to the number of over-identifying restrictions. As the number of over-identifying restrictions increases, however, its power is spread across alternatives that do not arise from parameter heterogeneity. In comparison, the test of \citet{Hahn2014} (HNS) instead weights the fitted moments by the expected Hessian matrix $\mathbf{H}$. Thus, the gap between HNS and the $J$ test is the gain from weighting the fitted moments by $\mathbf{H}$. Recall that the heterogeneity test also weights by $\mathbf{H}$, but rejects only for negative values. Therefore, the gap between HNS and the heterogeneity test is the gain from restricting attention to alternatives compatible with parameter heterogeneity. The ordering in Figure~\ref{fig:scalar_Jall_HNS_het} extends to the multivariate case. In the limit experiment of Equation~\ref{eq:limit_fitted_gmm}, the $J$ test and the HNS test are chi-squared tests with the common noncentrality $\tfrac14\boldsymbol{\lambda}'\boldsymbol{\Omega}\boldsymbol{\lambda}$ where HNS has weakly fewer degrees of freedom. HNS is therefore at least as powerful as the $J$ test. On the search cone, the heterogeneity test is strictly more powerful than HNS (see \Cref{prop:power_comparison} of Appendix~\ref{subsubsec:power} for details).

\section{Asymptotic admissibility}
\label{sec:semipar}

How does the heterogeneity test compare to tests that asymptotically control size under the moment conditions alone?

In this section, we show that the heterogeneity test is directed admissible on the search cone. Section~\ref{subsec:semipar_limitexperiment} discusses optimality in the limit experiment and Section~\ref{subsec:semipar_paths} connects the limit experiment to the moment condition model. Readers interested in applying the test can safely skip to Section~\ref{sec:simulations}.

\subsection{Optimality in the limit experiment}
\label{subsec:semipar_limitexperiment}

This subsection studies optimal tests in the limit experiment, moving from a scalar search cone, to multivariate cones, before closing with singular information.

Start with the limit experiment of \Cref{eq:multi_score_teststat}, which is a single draw $\mathbf{S}\sim\nn(-\tfrac12\boldsymbol{\Omega}\boldsymbol{\lambda},\boldsymbol{\Omega})$ with $\boldsymbol{\Omega}$ known and a researcher-chosen closed convex cone $\mathcal{K}$. The results are easiest to state in coordinates where the search cone has a nonempty interior. A single variance, for example, has an empty interior in $\RR^{p(p+1)/2}$ but has a nonempty interior in $\RR$. Changing coordinates, there exists an $r\times\tfrac{p(p+1)}{2}$ matrix $\mathbf{E}$ (whose rows form an orthonormal basis of the linear span of $\mathrm{vech}(\mathcal{K})$) such that $\mathcal{K}_E=\mathbf{E}\,\mathrm{vech}(\mathcal{K})\subseteq\RR^{r}$ is a closed convex cone with a nonempty interior.\footnote{Since $\mathbf{E}\mathbf{E}'=\mathbf{I}_r$ and $\mathbf{E}'\mathbf{E}$ projects onto the linear span of $\mathrm{vech}(\mathcal{K})$, $\mathrm{vech}(\mathcal{K})=\mathbf{E}'\mathcal{K}_E$ and $\mathcal{K}_E$ spans $\RR^{r}$. The convex cone $\mathcal{K}_E$ is closed by Part~\ref{lemma:coercivity_closed} of \Cref{lemma:coercivity}. Because $\mathcal{K}_E$ spans $\RR^{r}$, it contains linearly independent $\mathbf{v}_1,\dots,\mathbf{v}_r$, and hence the open set $\{\sum_{j=1}^{r}c_j\mathbf{v}_j:c_j>0\}$. Thus, its interior is nonempty.} When testing heterogeneity in a subset of parameters for example, $\mathbf{E}$ is a selection matrix that selects the elements of $\boldsymbol{\lambda}$ under test. Then, for $\boldsymbol{\nu}\in\mathcal{K}_E$ such that $\boldsymbol{\lambda}=\mathbf{E}'\boldsymbol{\nu}$, we will study the properties of the following limit experiment
\begin{align}
\label{eq:limit_experiment_E} \mathbf{S}^{E} &= \mathbf{E}\mathbf{S}\sim\nn(-\tfrac12\boldsymbol{\Omega}^{E}\boldsymbol{\nu},\boldsymbol{\Omega}^{E}) \text{ where } \boldsymbol{\Omega}^{E}=\mathbf{E}\boldsymbol{\Omega}\mathbf{E}',
\end{align}
with sample analogues $\mathbf{S}_n^{E}=\mathbf{E}\mathbf{S}_n$ and $\widehat{\boldsymbol{\Omega}}^{E}=\mathbf{E}\widehat{\boldsymbol{\Omega}}\mathbf{E}'$. Section~\ref{subsec:semipar_paths} will extend admissibility results from this limit experiment to our moment condition model.

\noindent\textsc{Scalar cone}. For a scalar cone $\mathcal K_E=[0,\infty)$, the heterogeneity test is the uniformly most powerful test. Here, Equation~\ref{eq:limit_experiment_E} is a scalar Gaussian shift experiment, and the heterogeneity test reduces to the one-sided test of Section~\ref{subsec:general_test}. Testing for heterogeneity in a single parameter is a leading case. The Neyman--Pearson lemma, for $\Omega^E>0$, implies that this test is uniformly most powerful among level-$\alpha$ tests for the experiment of Equation~\ref{eq:limit_experiment_E}.

\noindent\textsc{Multivariate cone, nonsingular information}. When $r>1$ and $\boldsymbol{\Omega}^E$ is positive definite, no uniformly most powerful test exists as different directions have different most powerful tests. We instead consider the weighted average power criterion of \citet{Andrews1994a}, which weights the power of a test across alternatives. Then, when $\boldsymbol{\Omega}^E$ is positive definite, Theorem 1(c) of \citet{Andrews1996} (specialized as Part~\ref{lemma:gaussadmiss_wap} of \Cref{lemma:gaussadmiss} below) applies to our limit experiment:

\begin{lemma}[\citealp{Andrews1996}]
\label{lemma:gaussadmiss}
Let $\boldsymbol{\Gamma}$ be a $k\times k$ positive definite matrix, and let $\mathcal{D}\subseteq\RR^k$ be a closed convex cone with a nonempty interior. For $\mathbf{s}\sim\nn(-\tfrac12\boldsymbol{\Gamma}\boldsymbol{\delta},\boldsymbol{\Gamma})$ where $\boldsymbol{\delta}\in\RR^k$, let $\EE_{\boldsymbol{\delta}}$ be the expectation under $\boldsymbol{\delta}$ and let $\varphi^{\mathrm{LR}}$ be the test that rejects when $\mathrm{LR}_{\mathcal{D}}(\mathbf{s};\boldsymbol{\Gamma})$ exceeds its $1-\alpha$ quantile under $\boldsymbol{\delta}=\mathbf{0}$, for $\alpha\in(0,1)$. Then:
\begin{enumerate}[label=(\roman*), ref=(\roman*), widest=ii]
\item\label{lemma:gaussadmiss_wap} \emph{(Weighted average power for distant alternatives)} For $\rho>0$, let $Q^{\rho}$ be the distribution of $2\rho \boldsymbol{\Gamma}^{-1/2}\boldsymbol{\xi}$ for $\boldsymbol{\xi}$ uniform on the unit sphere of $\RR^{k}$. For every test $\varphi$ of $\mathbf{s}$ that accepts with positive probability under $\boldsymbol{\delta}=\mathbf{0}$ where $\varphi^{\mathrm{LR}}$ rejects ($\EE_{\mathbf{0}}[(1-\varphi)\mathbf{1}\{\varphi^{\mathrm{LR}}=1\}]>0$), there exists $\rho_0<\infty$ such that for all $\rho\ge\rho_0$,
\begin{align*}
\int\mathbf{1}\{\boldsymbol{\delta}\in\mathcal{D}\}\EE_{\boldsymbol{\delta}}[\varphi]dQ^{\rho}(\boldsymbol{\delta})<\int\mathbf{1}\{\boldsymbol{\delta}\in\mathcal{D}\}\EE_{\boldsymbol{\delta}}[\varphi^{\mathrm{LR}}]dQ^{\rho}(\boldsymbol{\delta}).
\end{align*}
\item\label{lemma:gaussadmiss_admiss} \emph{(Directed admissibility)} If $\alpha\in(0,1/2)$, no level-$\alpha$ test of $\mathbf{s}$ has power at least that of $\varphi^{\mathrm{LR}}$ at every $\boldsymbol{\delta}\in\mathcal{D}$, with strict inequality at some $\boldsymbol{\delta}\in\mathcal{D}$.
\end{enumerate}
\end{lemma}
\Cref{lemma:gaussadmiss} applies to our multivariate cone with nonsingular information with $\mathbf s=\mathbf S^E$, $\boldsymbol\Gamma=\boldsymbol\Omega^E$, $\mathcal D=\mathcal K_E$, and $\boldsymbol\delta=\boldsymbol\nu$ where $\varphi^{\mathrm{LR}}$ is the heterogeneity test in the limit experiment. Part~\ref{lemma:gaussadmiss_wap} is the sense in which the heterogeneity test maximizes weighted average power for distant alternatives. For each distinct level-$\alpha$ competitor, the heterogeneity test has higher weighted average power once weight is placed sufficiently far from the null. Part~\ref{lemma:gaussadmiss_admiss} implies that no level-$\alpha$ test matches the heterogeneity test's power at every alternative on the cone $\mathcal{K}_E$ with strict improvement elsewhere on the cone. For the special case of $\mathcal{K}=\mathcal{C}$, the cone is the entire set of heterogeneity matrices giving admissibility over all heterogeneity matrices. At the same time, the result makes no claim on power for alternatives outside the search cone.

\noindent\textsc{Multivariate cone, singular information}. Admissibility extends to singular information when no alternative in the search cone is indistinguishable from the null. The information $\boldsymbol{\Omega}^E$ can be singular for two leading reasons. First, a researcher may have an insufficient number of over-identifying restrictions relative to the number of estimated parameters and parameters under test. For example, consider a researcher searching over all heterogeneity patterns $\mathcal{K}=\mathcal{C}$ with fewer than $p + p(p+1)/2$ moments. Second, even with enough over-identifying restrictions, insufficient curvature after accounting for the estimation of $\boldsymbol{\theta}$ could give rise to linear dependence among the columns of $\mathbf{M}\mathbf{H}\mathbf{E}'$, also giving rank-deficiency.

Under \Cref{ass:cone_def}, \Cref{lemma:gaussadmiss} extends to singular information after restricting the score to the column space of $\boldsymbol{\Omega}^{E}$. Specifically, let $\mathbf{E}_V$ have orthonormal rows spanning this column space. Since $\mathbf{S}^{E}$ lies in the column space almost surely, every test of $\mathbf{S}^{E}$ is a test of $\mathbf{E}_V \mathbf{S}^E$ (since $\mathbf{S}^E = \mathbf{E}_V'\mathbf{E}_V\mathbf{S}^{E}$) and
\begin{align*}
\mathbf{E}_V\mathbf{S}^{E}\sim\nn\big(-\tfrac12\boldsymbol{\Omega}^{E_V}\mathbf{E}_V\boldsymbol{\nu},\boldsymbol{\Omega}^{E_V}\big) \text{ where } \boldsymbol{\Omega}^{E_V}=\mathbf{E}_V\boldsymbol{\Omega}^{E}\mathbf{E}_V'\succ\mathbf{0}.
\end{align*}
The above display gives a Gaussian shift with nonsingular information and parameter $\mathbf{E}_V\boldsymbol{\nu}$. From \Cref{ass:cone_def}, every direction in the search cone is an alternative in the reduced problem (nonzero alternatives with $\mathbf{E}_V\boldsymbol{\nu}=\mathbf{0}$ are ruled out), and \Cref{lemma:gaussadmiss} gives admissibility on the search cone.

\subsection{Connecting to the moment condition model}
\label{subsec:semipar_paths}

The infinite-dimensional nuisance parameter arising from the density of $(\mathbf{x}', \mathbf{y}')'$ is the main difficulty in connecting Section~\ref{subsec:semipar_limitexperiment} to the moment condition model. Since the density of the data is restricted only by the moment conditions, the relevant competitors are all tests that are asymptotically level $\alpha$ under the moment conditions alone (including tests that are not functions of $\mathbf{S}_n$). In this section, we connect these competitors to Section~\ref{subsec:semipar_limitexperiment}.

\noindent\textsc{Semiparametric model}. We treat the generating model of Section~\ref{subsec:framework} as a semiparametric model. The parametric part of the model includes the parameter $\boldsymbol{\theta}$, heterogeneity standard deviation $\mathbf{s}$, and heterogeneity correlation matrix $\mathbf{C}$ (giving heterogeneity covariance matrix $\boldsymbol{\Lambda}$). The nonparametric part of the model includes the distribution $P_{x\varepsilon}$ of $(\mathbf{x}', \boldsymbol{\varepsilon}')'$, with Lebesgue density $p_{x\varepsilon}$, and the distribution $P_u$ of $\mathbf{u}$. Local alternatives are smooth one-dimensional paths that pass through the null model at $t=0$, just as in Chapter 25 of \citet{vanderVaart1998}. Along the path (indexed by $t\ge0$), $\boldsymbol{\theta}_t=\boldsymbol{\theta}^*+\mathbf{c}t$ and $\boldsymbol{\sigma}_t=\mathbf{s}\sqrt{t}$ for $\mathbf{c}\in\RR^p$ and a nonnegative vector $\mathbf{s}$. The density $p_{x\varepsilon,t}$ of $(\mathbf{x},\boldsymbol{\varepsilon})$ and the distribution $P_{u,t}$ of $\mathbf{u}$ (with mean zero and correlation $\mathbf{C}$) may also vary with $t$, and they equal $p_{x\varepsilon}$ and $P_u$ at $t=0$. The moment condition holds at $\boldsymbol{\theta}_t$ along the path. Such a path is a \emph{submodel}. \Cref{def:submodel} of Appendix~\ref{subsec:semipar_appendix} states the precise requirements, which include differentiability in quadratic mean of $p_{x\varepsilon,t}$ with score $\eta_{x\varepsilon}$. The standard deviation moves at rate $\sqrt{t}$ to allow for the random coefficient framework's second-order expansion and implies that the covariance matrix $\boldsymbol{\Lambda} $ moves linearly. Later, we will study local alternatives taken at $t = n^{-1/2}$, which matches the scaling of Section~\ref{sec:testing}.

The density of the data along the path $t$ is 
\begin{align*}
q_t(\mathbf{x}, \mathbf{y}) = \int p_{xy, t}(\mathbf{x}, \mathbf{y}; \boldsymbol{\theta}_t + \mathrm{diag}(\mathbf{u}) \boldsymbol{\sigma}_t)\,dP_{u,t}(\mathbf{u}).	
\end{align*}
 Under the null, the data have the density $p_{xy}(\mathbf{x}, \mathbf{y}; \boldsymbol{\theta}^*)$. Under the alternative, $p_{xy}$ mixes over the distribution of $\boldsymbol{\theta}_i$. Like the classical problem of testing for heterogeneity in the fully parametric case, the parameter collapses to a point under the null and disperses under the alternative \citep{Chesher1984,Lindsay1995,Gu2016}. Unlike the classical problem, the density of $(\mathbf{x}', \mathbf{y}')'$ is unknown and must be treated as a nuisance parameter.

\noindent\textsc{Score and efficient score}. The score is formed by differentiating the log mixture density along the path and reflects the three unknowns of the model: $\boldsymbol{\theta}$, $\boldsymbol{\Lambda}$ and the distribution of the data. Specifically, \Cref{prop:tangent} of the appendix shows that every submodel is differentiable in quadratic mean at $t=0$, with score
{\begin{align*}
\frac{\mathbf{c}'\,\frac{\partial}{\partial \boldsymbol{\theta}}\, p_{xy}(\mathbf{x}, \mathbf{y}; \boldsymbol{\theta}^*) + \tfrac12\,\mathrm{tr}\!\left(\boldsymbol{\Lambda}\,\frac{\partial^2}{\partial \boldsymbol{\theta}\,\partial \boldsymbol{\theta}'}\, p_{xy}(\mathbf{x}, \mathbf{y}; \boldsymbol{\theta}^*)\right)}{p_{xy}(\mathbf{x}, \mathbf{y}; \boldsymbol{\theta}^*)} + \eta(\mathbf{x}, \mathbf{y})
\end{align*}}
where $\eta(\mathbf{x}, \mathbf{y})=\EE[\eta_{x\varepsilon}(\mathbf{x},\boldsymbol{\varepsilon})\mid\mathbf{x},\mathbf{y}]$. For $\mathbf{a}=(\mathbf{c}',\boldsymbol{\lambda}')'$, write the score more compactly as $\mathbf{a}'\dot{\boldsymbol{\ell}}+\eta$. Since $\mathbf{u}$ is mean-zero, the first-order heterogeneity term vanishes and heterogeneity enters as the second derivative of the density. Write $P_{t,\mathbf{a}'\dot{\boldsymbol{\ell}}+\eta}$ for any submodel with this score \citep[Lemma~25.14]{vanderVaart1998}. The technical condition of differentiability in quadratic mean (see \Cref{def:diffpath}) is required for local asymptotic normality to hold. The score of a submodel is a \emph{tangent direction}.

The efficient score then gives an informational bound for $\boldsymbol{\lambda}$ and is formed as the residual from projecting the score for $\boldsymbol{\lambda}$ on the scores for $\boldsymbol{\theta}$ and for the distribution of the data. This can be viewed as the semiparametric analogue for the score in the $C(\alpha)$ heterogeneity test for parametric models, which is orthogonalized against the score of $\boldsymbol{\theta}$ alone \citep{Gu2016}. \Cref{lemma:semipar_influence} shows that the efficient score is $-\tfrac12\mathbf{H}'\boldsymbol{\Sigma}^{-1}\mathbf{M}\mathbf{g}(\mathbf{x},\mathbf{y};\boldsymbol{\theta}^*)$, which is proportional to the population counterpart of the score $\mathbf{S}_n$.

\noindent \textsc{Asymptotic admissibility}. The admissibility claim defines the competitors as test sequences $\varphi_n$ (each with values in $[0,1]$) with power function $P\mapsto\pi_n(P)=\EE_{P}[\varphi_n]$ where the expectation is taken under $n$ i.i.d.\ draws from $P$. A test sequence is \emph{level $\alpha$} if $\limsup_{n\to\infty}\pi_n(P_{n^{-1/2},\,\mathbf{a}'\dot{\boldsymbol{\ell}}+\eta})\le\alpha$ for every tangent direction with $\boldsymbol{\lambda}=\mathbf{0}$. \Cref{thm:rankdef}, which also requires the rank and dominance conditions of Assumptions~\ref{ass:R} and~\ref{ass:score_dom}, gives the heterogeneity test's limiting power and directed admissibility among level-$\alpha$ test sequences:

\begin{theorem}[Asymptotic admissibility of the heterogeneity test]
\label{thm:rankdef}
Impose Assumptions~\ref{ass:multi_smooth_general}, \ref{ass:cone_def}, \ref{ass:NM}, \ref{ass:multi_regularity}, \ref{ass:R}, and~\ref{ass:score_dom} with $\mathcal{K}\subseteq\mathcal{C}$. Let $\varphi_n^{\mathrm{het}}=1$ when the heterogeneity test of \Cref{def:test_multi} rejects and $0$ otherwise. For $\boldsymbol{\lambda}\in\mathrm{vech}(\mathcal{C})$, let
\begin{align*}
\pi^{\mathrm{het}}(\boldsymbol{\lambda})=\PP\big(\mathrm{LR}_{\mathrm{vech}(\mathcal{K})}(\mathbf{S};\boldsymbol{\Omega})>c^{\mathcal{K}}_{1-\alpha}\big)\text{ for }\mathbf{S}\sim\nn(-\tfrac12\boldsymbol{\Omega}\boldsymbol{\lambda},\boldsymbol{\Omega}),
\end{align*}
where $c^{\mathcal{K}}_{1-\alpha}$ is as in \Cref{thm:level}. Then:
\begin{enumerate}[label=(\roman*), ref=(\roman*), widest=ii]
\item\label{thm:rankdef_power} \emph{(Local power)} For every tangent direction $(\mathbf{c}',\boldsymbol{\lambda}')\dot{\boldsymbol{\ell}}+\eta$, $\lim_{n\to\infty}\EE_{n^{-1/2},(\mathbf{c}',\boldsymbol{\lambda}')\dot{\boldsymbol{\ell}}+\eta}[\varphi_n^{\mathrm{het}}]\linebreak=\pi^{\mathrm{het}}(\boldsymbol{\lambda}).$ In particular, $\pi^{\mathrm{het}}(\mathbf{0})=\alpha$, so the test has asymptotic size $\alpha$ along every null direction.
\item\label{thm:rankdef_admissibility} \emph{(Directed admissibility)} No level-$\alpha$ sequence $P\mapsto\pi_n(P)$ satisfies \linebreak $\liminf_{n\to\infty}\pi_n\big(P_{n^{-1/2},(\mathbf{c}',\boldsymbol{\lambda}')\dot{\boldsymbol{\ell}}+\eta}\big)\ge\pi^{\mathrm{het}}(\boldsymbol{\lambda})$ for every tangent direction with $\boldsymbol{\lambda}\in\mathrm{vech}(\mathcal{K})$, with strict inequality for at least one such direction.
\end{enumerate}

\end{theorem}

Part~\ref{thm:rankdef_power} shows that the local asymptotic power of the heterogeneity test depends only on $\boldsymbol{\lambda}$, not on the nuisance parameters $(\mathbf{c}, \eta)$. Part~\ref{thm:rankdef_admissibility} connects the directed admissibility result of \Cref{subsec:semipar_limitexperiment} to the moment condition model. In words, no test that is asymptotically level $\alpha$ under the moment conditions alone has power that matches the heterogeneity test everywhere on the search cone and beats it somewhere on the search cone.

The proof of \Cref{thm:rankdef} reduces the testing problem to the limit experiment of Section~\ref{subsec:semipar_limitexperiment} in two steps. First, within the limit experiment, sufficiency matches the power of any level-$\alpha$ test of the full score $\mathbf{S}$ to that of a level-$\alpha$ test of $\mathbf{S}^{E}$. Second, the asymptotic representation theorem (Theorem 15.1 of \citealp{vanderVaart1998}) matches the limiting power of any level-$\alpha$ test sequence, along a subsequence, to that of a level-$\alpha$ test of $\mathbf{S}$.

When the search cone is a single ray, the heterogeneity test is a one-sided test. From the Neyman--Pearson lemma, it is also the uniformly most powerful test:
\begin{corollary}[Power envelope and uniform optimality for a single direction]
\label{cor:power_envelope}
Impose the assumptions of \Cref{thm:rankdef} with the ray $\mathcal{K}=\{\kappa\bar{\boldsymbol{\Lambda}}:\kappa\ge0\}$ for a nonzero $\bar{\boldsymbol{\Lambda}}\succeq\mathbf{0}$ (so that \Cref{ass:cone_def} reads $\bar{\boldsymbol{\lambda}}'\boldsymbol{\Omega}\bar{\boldsymbol{\lambda}}>0$ for $\bar{\boldsymbol{\lambda}}=\mathrm{vech}(\bar{\boldsymbol{\Lambda}})$). Then, for every tangent direction $(\mathbf{c}',\boldsymbol{\lambda}')\dot{\boldsymbol{\ell}}+\eta$ with $\boldsymbol{\lambda}=\kappa\bar{\boldsymbol{\lambda}}$ and $\kappa>0$, every level-$\alpha$ sequence $P\mapsto\pi_n(P)$ satisfies $\limsup_{n\to\infty}\pi_n\big(P_{n^{-1/2},(\mathbf{c}',\boldsymbol{\lambda}')\dot{\boldsymbol{\ell}}+\eta}\big)\le1-\Phi\big(z_{1-\alpha}-\tfrac12(\boldsymbol{\lambda}'\boldsymbol{\Omega}\boldsymbol{\lambda})^{1/2}\big)$, where $\Phi$ is the standard normal cumulative distribution function. The heterogeneity test attains this bound.
\end{corollary}
\noindent The corollary covers any single direction $\bar{\boldsymbol{\Lambda}}\succeq\mathbf{0}$, including a single variance and equal, uncorrelated heterogeneity in all parameters ($\bar{\boldsymbol{\Lambda}}=\mathbf{I}$). The scalar test of Section~\ref{subsec:general_test} is the case $p=1$.

\noindent\textsc{Relation to estimation}. The rank of the information $\boldsymbol{\Omega}$ separates what can be estimated from what can be tested. When $\boldsymbol{\Omega}$ is nonsingular, the sample counterpart of the rescaled score of Equation~\ref{eq:normalized_score} is asymptotically linear with the efficient influence function of the full vector $\boldsymbol{\lambda}$---giving an asymptotically efficient estimator of $\boldsymbol{\lambda}$ in the sense of Section 25.3 of \citet{vanderVaart1998}. When $\boldsymbol{\Omega}$ is singular, only linear combinations $\mathbf{B}\boldsymbol{\lambda}$ with $\mathrm{col}(\mathbf{B}')\subseteq\mathrm{col}(\boldsymbol{\Omega})$ have efficient influence functions (Section~25.3 of \citealp{vanderVaart1998}). The rescaled selected score $-2(\widehat{\boldsymbol{\Omega}}^{E})^{-1}\mathbf{S}_n^{E}$ estimates the combination $(\boldsymbol{\Omega}^{E})^{-1}\mathbf{E}\boldsymbol{\Omega}\boldsymbol{\lambda}$, which satisfies this column space condition whenever $\boldsymbol{\Omega}^{E}$ is nonsingular and equals $\boldsymbol{\nu}$ when heterogeneity is confined to the selected pattern $\boldsymbol{\lambda}=\mathbf{E}'\boldsymbol{\nu}$. Estimating the full heterogeneity covariance matrix is therefore infeasible when $\boldsymbol{\Omega}$ is singular while testing remains available under cone-definiteness.

\section{Simulations}
\label{sec:simulations}

In this section, we show that the moment-based testing procedure has good finite sample properties in a panel AR(2) like that considered in Section~\ref{subsec:ar2}. While the Gaussian $C(\alpha)$ test has higher power when the shocks are indeed Gaussian, it over-rejects when they are not. Furthermore, the simulations illustrate that neglecting parameter heterogeneity can lead to severe under-coverage of the mean autoregressive coefficient under conventional confidence intervals.

\noindent\textsc{Setup.} We consider a stationary random coefficients panel AR(2) $y_{it} = \phi_{1i} y_{it-1} + \phi_{2i} y_{it-2} + \varepsilon_{it}$ with $T=10$ periods and $n=6000$ units. The autoregressive coefficients $\phi_{1i}$ and $\phi_{2i}$ have means $0.5$ and $0.3$ respectively with a common standard deviation $\delta$ (which ranges from 0 to 0.16). These autoregressive coefficients are uncorrelated, drawn independently over units, and drawn from a bounded, non-Gaussian distribution that enforces stationarity (see Appendix~\ref{sec:additional} for details). Mean zero and unit variance shocks $\varepsilon_{it}$ are independent over units $i$ and are white noise over time $t$.

Motivated by features of the data in macroeconomic applications, we consider shocks $\varepsilon_{it}$ that are (1) i.i.d.\ Gaussian, (2) i.i.d.\ skew-$t$ with 8 degrees of freedom and shape parameter of $-0.5$ \citep{Hansen1994}, and (3) ARCH(1) (with ARCH parameter 0.4) shocks. Shocks of the first type serve as a benchmark. Shocks of the second type are skewed and have tails that are heavier than those of a normal distribution. Shocks of the third type are conditionally heteroskedastic, mimicking features found in time series datasets. We consider a two-step efficient GMM estimator (that neglects parameter heterogeneity) whose moments are formed by matching the lag 0 through lag 8 autocovariances of $\EE[\Delta y_{it} \Delta y_{it-\ell}]$. Just as in the illustration, we consider the model in first differences, as dynamic panel applications do so to eliminate unit-specific fixed effects. The test targets heterogeneity in the autoregressive parameters $(\phi_{1},\phi_{2})$ and omits the innovation variance. Appendix~\ref{sec:additional} verifies cone-definiteness for this case (the condition under which \Cref{thm:level} and \Cref{thm:rankdef} apply). Tests are at the 10\% level, critical values are computed using 500 simulated draws, and results average over 1000 Monte Carlo repetitions for each shock type and $\delta$.

We compare this paper's test to three alternative testing procedures. The first test is the $C(\alpha)$ test of \citet{Gu2016}. For comparability, the likelihood-based test is based on this section's stationary panel AR(2) in first differences under the assumption of homogeneous autoregressive coefficients and i.i.d.\ Gaussian shocks. The test represents a researcher who is interested in testing for parameter heterogeneity where shocks are potentially non-Gaussian, but proceeds anyway with a Gaussian likelihood-based test. The second test is a standard $J$ test of over-identifying restrictions, and represents a textbook procedure for model misspecification. The third test is the heterogeneity test of \citet{Hahn2014} (HNS), formed as a GMM Lagrange multiplier test with a chi-squared distribution under the null. HNS serves as a comparison for the value of the one-sided, cone-restricted rejection region over a two-sided test that does not exploit the structure of the alternative hypothesis parameter space.

\begin{figure}[!t]
	\centering
	\includegraphics[width=.55\textwidth]{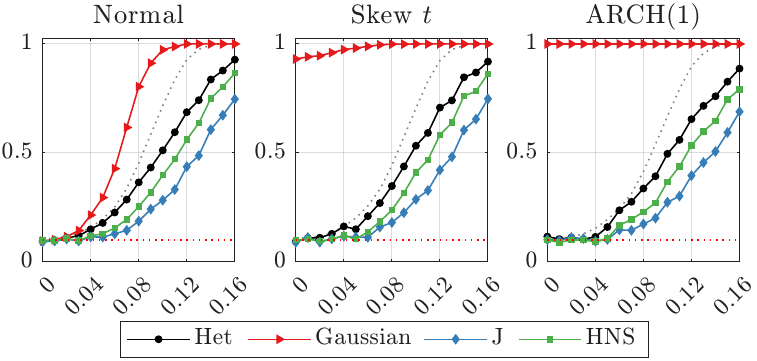}
	\caption{Empirical rejection probabilities by test and shock distribution. Tests are at the 10\% level. The horizontal axis gives the standard deviation of the random coefficient $\delta$ and the vertical axis gives the empirical rejection probability. ``Het'' gives this paper's moment-based heterogeneity test, ``Gaussian'' gives a Gaussian likelihood $C(\alpha)$ test, ``J'' gives a GMM Sargan--Hansen $J$ test, and ``HNS'' gives the \citet{Hahn2014} test. The dotted line extrapolates the local asymptotic power of \Cref{thm:rankdef}.}
	\label{fig:rp_subplot}
\end{figure}

From Figure~\ref{fig:rp_subplot}, all four tests have rejection rates near the nominal level at $\delta=0$ under Gaussian shocks. Exploiting deviations in higher-order moments (like kurtosis), the Gaussian $C(\alpha)$ test is also more powerful across $\delta$ under Gaussian shocks. Unlike the GMM tests, the $C(\alpha)$ test loses size control under skew-$t$ and ARCH(1) shocks, rejecting over 90\% of the time at $\delta=0$. The same sensitivity to higher-order moments that gives rise to power gains in the Gaussian case makes the test vulnerable to misspecification of the shock distribution. The three GMM tests have rejection rates near the nominal level at $\delta=0$ under non-Gaussian shocks.

For $\delta>0$, the heterogeneity test has the highest power among the GMM tests, followed by the HNS test and then the $J$ test across shock types. The $J$ test's power is spread across many possible alternatives (not just parameter heterogeneity). The power gains of our proposed test over the $J$ test and HNS illustrate the value of taking into account the specific alternative of parameter heterogeneity and the constraint of positive semidefiniteness. The dotted line extrapolates the local asymptotic power of \Cref{thm:rankdef}. For small $\delta$, the heterogeneity test's empirical power matches this line---this is the regime that the limit experiment is designed to approximate. For larger $\delta$, the empirical power falls below the dotted line because the limit experiment omits higher-order bias and dispersion terms that grow with $\delta$. Even here, the heterogeneity test remains the most powerful of the GMM tests considered at every $\delta$.\footnote{Closing the gap would require a limit experiment that retains these higher-order terms. Such an experiment would likely require additional over-identifying restrictions, specifically moment conditions on the skewness and kurtosis of the heterogeneity. In practice, such a limit experiment would be a good approximation when the sample size is large enough so that these higher-order moments can be reliably estimated.}

\begin{figure}[!t]
	\centering
	\includegraphics[width=.55\textwidth]{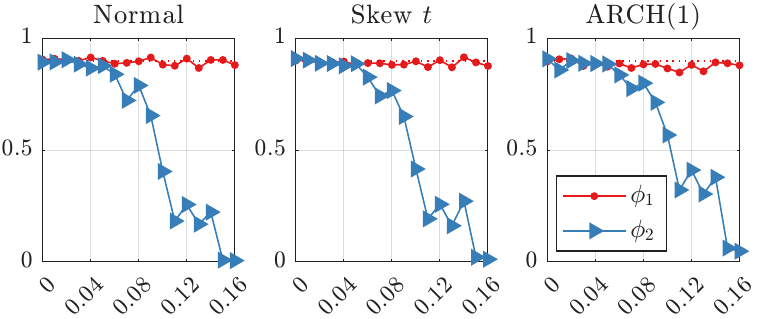}
	\caption{Empirical coverage by parameter (first autoregressive coefficient $\phi_1$ and second autoregressive coefficient $\phi_2$) and shock type. The horizontal axis gives the standard deviation of the random coefficient $\delta$ and the vertical axis gives the empirical coverage for 90\% confidence intervals.}
	\label{fig:covg}
\end{figure}

Consistent with the theoretical results on the asymptotic bias of GMM estimators described in Section~\ref{sec:testing}, Figure~\ref{fig:covg} shows that parameter heterogeneity affects the estimator's finite sample properties. Under the three choices of shocks, the estimator's empirical coverage for pointwise conventional confidence intervals is near the nominal level for small amounts of parameter heterogeneity. As parameter heterogeneity increases (particularly above $\delta=0.08$), the confidence intervals under-cover severely. These results illustrate that neglecting parameter heterogeneity leads to severely distorted inference for the mean autoregressive parameter.

\section{Application: Income dynamics}
\label{sec:applications}

We apply the test to the estimation of income dynamics. Under incomplete markets, earnings risk is critical for a range of economic topics, including consumption and wealth inequality \citep{Heathcote2010a}, tax policy \citep{Conesa2009}, and asset prices \citep{Constantinides1996a}. The persistence of income shocks is central to these topics, as it helps determine a household's marginal propensity to consume. It is commonly estimated under the assumption of a common persistence across households, with heterogeneity allowed only across observable groups such as education \citep{Hubbard1994,Carroll1997,Guvenen2009}.

Whether households within such groups share a common persistence is the question the test addresses. The model and data of \citet{Guvenen2009} provide a testing ground: the autocovariance-matching estimator is standard, simple enough for the test's mechanics to be transparent, and stands in for richer specifications. We find that heterogeneity in persistence is detectable in a survey panel of modest size and examine the extent to which education subgroups account for it.

\noindent\textsc{Data and estimation.} Following \citet{Guvenen2009}, our sample is the Panel Study of Income Dynamics.\footnote{The sample covers 1980--1992, includes household heads who worked between 520 and 5110 hours per year with average hourly earnings between \$2 and \$400 (in 1992 dollars), and excludes the poverty sample. Labor income includes wages, bonuses, commissions, and the labor portion of farm/business income.} For log labor income $y_{it}$, consider a model for income dynamics with income profile heterogeneity
\begin{align*}
y_{it} &= \delta_i + \delta_t + \beta_i h_{it} + \eta_{it} +z_{it}, \quad z_{it} = \rho z_{it-1} + \varepsilon_{it}
\end{align*}
for transitory shock $\eta_{it}$, autoregressive income shock $z_{it}$, unit fixed effect $\delta_i$, and time fixed effect $\delta_t$. $h_{it}$ is tenure (proxied by age) where $\beta_i$ is a random coefficient that varies by individual with variance $\Var(\beta_i) = \sigma^2_\beta$. Mean zero shocks $\eta_{it}$ and $\varepsilon_{it}$ are independent across units, are jointly independent, and white noise over time. The white noise condition allows for conditional heteroskedasticity (like ARCH dynamics). Unlike likelihood-based tests, we do not need to commit to a specific model for modeling heteroskedasticity or to the shock's specific distribution. Averaging over units, let $\EE[\eta_{it}^2] = \sigma^2_{\eta}$ and $\EE[\varepsilon_{it}^2] = \sigma^2_\varepsilon$.

Similar to \citet{Guvenen2009}, we estimate parameters $(\rho, \sigma^2_\varepsilon, \sigma^2_\beta, \sigma^2_\eta)'$ by matching empirical and model-implied autocovariances. For $\widetilde{y}_{it} = y_{it} - \frac{1}{n}\sum_{i=1}^n y_{it}$, we consider the lag 0 through lag 11 autocovariances of $\Delta \widetilde{y}_{it} = \widetilde{y}_{it} - \widetilde{y}_{it-1}$ for $\ell\ge 1$:
\begin{align*}
\EE[(\Delta \widetilde{y}_{it})^2] &= \sigma^2_{\beta}+ 2\sigma^2_\eta+ 2 \frac{\sigma^2_\varepsilon}{1+\rho},\quad \EE[\Delta \widetilde{y}_{it}\Delta \widetilde{y}_{it-\ell}] = \sigma^2_\beta - 1[\ell=1]\sigma^2_\eta + \rho^{\ell-1}\frac{\sigma^2_\varepsilon(\rho-1)}{\rho+1}.
\end{align*}
For the $m=12$ moments, the $p=4$ model parameters are estimated using two-step efficient GMM. We estimate on the 1980--1992 subsample.\footnote{Extending the analyses to richer administrative data, like that of \citet{Guvenen2021a}, with more granular sample splits and alternative estimators would be a valuable area of future work.}

\noindent\textsc{Results.} We test whether $\rho$ is homogeneous across households, first on the full sample and then within education groups.

\begin{table}[!t]
	\centering
	\begin{tabular}{l|ccc|ccc|c}
		&\multicolumn{3}{c}{Specification tests} &&&&\\
		&	$p$  &$p_{HNS}$ &$p_J$ &$\rho$& SE& $n$& $\widehat{\Var}(\rho_i)$\\\hline
		All 					  &	0.025   &0.050  &0.401  &0.74   &0.05	&1022	&0.09\\
		\quad Some college or less& 0.043	&0.086  &0.351  &0.74   &0.06   &645	&0.10\\
		\quad\quad HS or less	  & 0.265	&0.529	&0.634	&0.73	&0.07   &399	&0.05\\
		\quad\quad Some college & 0.055	&0.109	&0.523	&0.78	&0.10   &246	&0.16\\
		\quad Bachelor's or more  & 0.158	&0.317  &0.385  &0.71   &0.07   &377	&0.06\\
	\end{tabular}
	\caption{Estimation results for the model of income dynamics by education group. The first three columns give $p$-values for this paper's heterogeneity test, the \citet{Hahn2014} procedure, and the $J$ test respectively. The next three columns give point estimates for persistence $\rho$ (under the assumption of within-group parameter homogeneity), the associated standard error, and sample size $n$. The final column gives an estimate for the variance of the random coefficient.}
	\label{tab:psid}
\end{table}

Including all households, Table~\ref{tab:psid} shows that the estimated persistence is around 0.7. Moreover, the $J$ test fails to reject the null hypothesis of correct specification at 5\%. However, both this paper's test and the test of \citet{Hahn2014} reject the null hypothesis of homogeneity across households at 5\% ($p=0.025$ and $p=0.0498$ respectively). These results suggest that a researcher interested in testing for parameter heterogeneity using only the $J$ test would potentially miss it in this context. Rescaling this paper's heterogeneity test statistic (see \Cref{eq:normalized_score}) gives an estimate of the parameter heterogeneity itself. The variance of the persistence parameter across units is estimated to be 0.09 (with a 90\% confidence interval\footnote{Confidence intervals for parameter heterogeneity are reported at the 90\% level since their lower bounds correspond to the one-sided 5\% test.} of $[0.02, 0.17]$), subject to the caveat of Section~\ref{subsec:asymptoticbias}.

We next apply the test within education groups, a common split in the income dynamics literature \citep{Hubbard1994,Carroll1997,Guvenen2009}. The heterogeneity test fails to reject for the ``Bachelor's or more'' group at 5\% yet rejects for the ``Some college or less'' group. Consistent with the loss in power from its two-sided rejection region, the test of \citet{Hahn2014} fails to reject for the latter group. For even finer groups, the heterogeneity test fails to reject at 5\% for the ``Some college'' and ``HS or less'' groups, as might be expected with the smaller sample size.\footnote{As with the use of specification tests in applied work, multiple testing (arising from comparing $p$-values across subsamples) is also a concern in this application. See Chapter 9 of \citet{Lehmann2022}.}

To what extent does heterogeneity lie between groups or within them? We next decompose the total variance implied by the group-level estimates (0.079) by the ``HS or less'', ``Some college'', and ``Bachelor's or more'' groups. Between-group variation accounts for about one percent of the point estimate of the variance while within-group variation accounts for the rest. Of this, the ``Some college'' group accounts for about half of the variation despite making up roughly a quarter of the sample. Thus, the point estimates attribute the vast majority of the heterogeneity to within-group variation, with about half concentrated in the ``Some college'' group, though imprecisely (its 90\% confidence interval is $[0.00,0.33]$).

\section{Conclusion}
\label{sec:conclusion}
This paper proposes a test of over-identifying restrictions with power directed toward parameter heterogeneity. The test is computationally tractable, requiring only one object (the expected Hessian matrix) beyond what is needed for computing conventional GMM confidence intervals. The test is also asymptotically admissible for detecting parameter heterogeneity, satisfying a weighted average power optimality property against distant alternatives in its limit experiment. In practice, the test can be used as a diagnostic for assessing the presence of unmodeled parameter heterogeneity.

We conclude by noting three directions for future research. First, the framework takes heterogeneity to be independent of the covariates and shocks. Under dependence, as in correlated random coefficient models, the first-order term of the expansion no longer vanishes and the local framework would need to be reformulated. Second, the local framework is first-order in the heterogeneity covariance matrix. A higher-order expansion, which would likely require moment conditions on the skewness and kurtosis of the heterogeneity, could improve the approximation for larger heterogeneity. Third, the results assume independent units. Allowing cross-sectional dependence would enlarge the set of macroeconomic applications to which the test applies.

\appendix

% Appendix numbering: results indexed by appendix section
\setcounter{theorem}{0}\setcounter{lemma}{0}\setcounter{proposition}{0}\setcounter{definition}{0}\setcounter{remark}{0}
\renewcommand{\thetheorem}{\thesection.\arabic{theorem}}
\renewcommand{\thelemma}{\thesection.\arabic{lemma}}
\renewcommand{\theproposition}{\thesection.\arabic{proposition}}
\renewcommand{\thedefinition}{\thesection.\arabic{definition}}
\renewcommand{\theremark}{\thesection.\arabic{remark}}
\makeatletter\@addtoreset{theorem}{section}\@addtoreset{lemma}{section}\@addtoreset{proposition}{section}\@addtoreset{definition}{section}\@addtoreset{remark}{section}\makeatother

\section{Proofs of the main results}
\label{sec:proofs}

Appendix~\ref{sec:proofs} contains the proofs of the results stated in the text. Appendix~\ref{sec:aux} contains the auxiliary results they cite. Appendix~\ref{sec:additional} contains additional results.

\noindent\textsc{Notation for the appendices.} $\|\cdot\|$ is the Euclidean norm for a vector and the spectral norm for a matrix. For a positive semidefinite matrix $\mathbf{A}$, $\mathbf{A}^{1/2}$ denotes its symmetric positive semidefinite square root, and $\mathbf{A}^{+}$ is the Moore--Penrose inverse. For the heterogeneity draws $\mathbf{u}_i$ of Equation~\ref{eq:general_model}, let $\mathbf{U}_i=\mathrm{diag}(\mathbf{u}_i)$, so that $\boldsymbol{\theta}_i=\boldsymbol{\theta}^*+\mathbf{U}_i\mathbf{s}n^{-1/4}$ under Assumption~\ref{ass:local} and $\EE[\mathbf{U}_i\mathbf{s}\mathbf{s}'\mathbf{U}_i']=\boldsymbol{\Lambda}$. $B$ denotes a bound on $\|\mathbf{U}_i\mathbf{s}\|$, finite by Assumption~\ref{ass:NM}\ref{ass:NM_cpt}. For $r\in\{1,\dots,m\}$, $h_r(\mathbf{x},\boldsymbol{\varepsilon};\boldsymbol{\theta})=g_r(\mathbf{x},\mathbf{f}(\mathbf{x},\boldsymbol{\varepsilon};\boldsymbol{\theta});\boldsymbol{\theta})$, in which $\boldsymbol{\theta}$ enters through both arguments and stacked as $\mathbf{h}(\mathbf{x},\boldsymbol{\varepsilon};\boldsymbol{\theta})=(h_1(\mathbf{x},\boldsymbol{\varepsilon};\boldsymbol{\theta}),\dots,h_m(\mathbf{x},\boldsymbol{\varepsilon};\boldsymbol{\theta}))'$. $\nn$ is a closed ball around $\boldsymbol{\theta}^*$. $\mathbf{D}$ is the duplication matrix. $P^n_{t,\cdot}$ denotes the $n$-fold product of $P_{t,\cdot}$ (the law of an i.i.d.\ sample of size $n$).

\subsection{Proofs for Section~\ref{sec:testing}}
\label{subsec:app_multihet}

\begin{assumption}[GMM conditions]
\label{ass:NM}
Let $\nn$ be a neighborhood of $\boldsymbol{\theta}^*$. Then:
\begin{enumerate}[label=(\roman*)]
\item $\mathbf{W}\EE[\mathbf{g}(\mathbf{x}, \mathbf{y}^0; \boldsymbol{\theta})] = \mathbf{0}$ only if $\boldsymbol{\theta} = \boldsymbol{\theta}^*$.\label{ass:NM_id}
\item $\boldsymbol{\theta}_i \in \mathrm{interior}(\boldsymbol{\Theta})$ for $\boldsymbol{\Theta}$ compact.\footnote{The assumption implies that under Assumption~\ref{ass:local}, $\mathbf{u}_i\odot\mathbf{s}$ has bounded support since the distribution of $\mathbf{u}_i$ does not depend on $n$.}\label{ass:NM_cpt}
\item $\EE[\sup_{\boldsymbol{\theta} \in \boldsymbol{\Theta}} \|\mathbf{g}(\mathbf{x}, \mathbf{y}^0; \boldsymbol{\theta}) \|] < \infty$.\label{ass:NM_gfinite}
\item $\EE[\mathbf{g}(\mathbf{x}, \mathbf{y}^0; \boldsymbol{\theta}^*)] = \mathbf{0}$, $\EE[\| \mathbf{g}(\mathbf{x}, \mathbf{y}^0;\boldsymbol{\theta}^*) \|^2]< \infty$, and $\boldsymbol{\Sigma}$ is positive definite.\label{ass:NM_g2finite}
\item $\EE[\sup_{\boldsymbol{\theta} \in \nn}\| \frac{\partial}{\partial \boldsymbol{\theta}'} \mathbf{g}(\mathbf{x}, \mathbf{y}^0; \boldsymbol{\theta})\|]< \infty$.\label{ass:NM_jac_finite}

\item $\widehat{\mathbf{W}}\xrightarrow{p}\mathbf{W}$ with $\mathbf{G} '\mathbf{W}\mathbf{G}$ nonsingular.\label{ass:NM_GWG}
\item $\EE[\sup_{\boldsymbol{\theta} \in \nn }\|\mathbf{g}(\mathbf{x}, \mathbf{y}^0; \boldsymbol{\theta}) \|^2] < \infty$.\label{ass:NM_gg}

\item For $r\in \{1,\dots,m\}$, $\EE[\sup_{\boldsymbol{\theta} \in \nn }\|\frac{\partial^2 }{\partial \boldsymbol{\theta} \partial \boldsymbol{\theta}'}g_r(\mathbf{x}, \mathbf{y}^0; \boldsymbol{\theta}) \|] < \infty.$\label{ass:NM_D2g}
\end{enumerate}
\end{assumption}

\begin{assumption}[Regularity conditions]
\label{ass:multi_regularity}
Let $\nn$ be a neighborhood of $\boldsymbol{\theta}^*$. Then, the following are bounded:
\begin{enumerate}[label=(\roman*), widest=iii]
\item For $r \in \{1,\dots,m\}$, with $h_r$ as in the appendix notation, $\EE[\sup_{\boldsymbol{\theta} \in \boldsymbol{\Theta}}\| \frac{\partial h_r(\mathbf{x},\boldsymbol{\varepsilon};\boldsymbol{\theta})}{\partial \boldsymbol{\theta}'}\| ]$ and $\EE[\sup_{\boldsymbol{\theta} \in \boldsymbol{\Theta}}\|\frac{\partial^2 h_r(\mathbf{x},\boldsymbol{\varepsilon};\boldsymbol{\theta})}{\partial \boldsymbol{\theta}\partial \boldsymbol{\theta}'} \|]$.\label{ass:multi_regularity_dominance}

\item $\EE[\sup_{\boldsymbol{\tau} \in \nn}\|\frac{\partial^2}{\partial \boldsymbol{\tau}\partial \boldsymbol{\tau}'} g_r(\mathbf{x}, \mathbf{f}(\mathbf{x}, \boldsymbol{\varepsilon}; \boldsymbol{\tau}); \boldsymbol{\theta}^*) \|^2]$.\label{ass:multi_regularity_tautau}

\item $\EE[\sup_{\boldsymbol{\theta} \in \boldsymbol{\Theta},\boldsymbol{\tau}\in\nn}\|\frac{\partial}{\partial \boldsymbol{\tau}'} \mathbf{g}(\mathbf{x}, \mathbf{f}(\mathbf{x}, \boldsymbol{\varepsilon}; \boldsymbol{\tau}); \boldsymbol{\theta}) \|^2]$ and $\EE[\sup_{\boldsymbol{\theta},\boldsymbol{\tau} \in \nn}\|\frac{\partial}{\partial \boldsymbol{\tau}'} \mathbf{g}(\mathbf{x}, \mathbf{f}(\mathbf{x}, \boldsymbol{\varepsilon}; \boldsymbol{\tau}); \boldsymbol{\theta}) \|^4]$.\label{ass:multi_regularity_tau}

\item $\EE[\sup_{\boldsymbol{\theta},\boldsymbol{\tau} \in \nn}\|\frac{\partial}{\partial \boldsymbol{\tau}'}\Big(\frac{\partial g_r(\mathbf{x}, \mathbf{f}(\mathbf{x}, \boldsymbol{\varepsilon}; \boldsymbol{\tau}); \boldsymbol{\theta})}{\partial \boldsymbol{\theta}}\Big) \|^2]$.\label{ass:multi_regularity_Dtau}

\item $\EE[\sup_{\boldsymbol{\theta},\boldsymbol{\tau} \in \nn}\|\frac{\partial^3}{\partial \theta_j \partial \theta_{j'}\partial \boldsymbol{\tau}'}g_r(\mathbf{x}, \mathbf{f}(\mathbf{x}, \boldsymbol{\varepsilon}; \boldsymbol{\tau}); \boldsymbol{\theta}) \|^2]$.\label{ass:multi_regularity_dtaud2theta}

\end{enumerate}
\end{assumption}

\begin{proof}[Proof of \Cref{lemma:multi_misspec}]
Throughout, Assumption~\ref{ass:multi_smooth_general} allows for differentiability of the moment function and generating model. Let the $r$th moment condition be $g_r(\mathbf{x}, \mathbf{y} ;\boldsymbol{\theta})$. Then, consider the moment's Taylor expansion about $\boldsymbol{\theta}^*$:
\begin{align}
\label{eq:misspec_expand} \frac{1}{\sqrt{n}}& \sum_{i=1}^n g_r(\mathbf{x}_i,\mathbf{y}_i; \boldsymbol{\theta}^*) = \frac{1}{\sqrt{n}} \sum_{i=1}^n g_r(\mathbf{x}_i, \mathbf{f}(\mathbf{x}_i, \boldsymbol{\varepsilon}_i; \boldsymbol{\theta}^*); \boldsymbol{\theta}^*) \nonumber\\
&+ \frac{1}{\sqrt{n}} \sum_{i=1}^n \frac{\partial}{\partial \boldsymbol{\tau}'}\Big[g_r(\mathbf{x}_i, \mathbf{f}(\mathbf{x}_i, \boldsymbol{\varepsilon}_i; \boldsymbol{\tau}); \boldsymbol{\theta}^*)\Big]\Big|_{\boldsymbol{\tau}=\boldsymbol{\theta}^*} \mathbf{U}_i \mathbf{s} n^{-1/4} \nonumber\\
&+ \frac{1}{\sqrt{n}} \sum_{i=1}^n \tfrac12\mathbf{s}' \mathbf{U}_i' \frac{\partial^2}{\partial \boldsymbol{\tau}\partial \boldsymbol{\tau}'}\Big[g_r(\mathbf{x}_i, \mathbf{f}(\mathbf{x}_i, \boldsymbol{\varepsilon}_i; \boldsymbol{\tau}); \boldsymbol{\theta}^*)\Big] \mathbf{U}_i \mathbf{s} n^{-1/2}|_{\boldsymbol{\tau} = \widetilde{\boldsymbol{\theta}}_i}.
\end{align}
The first-order term will drop from the expansion in the above display since $\mathbf{U}_i$ is mean zero and independent of $(\mathbf{x}_i, \boldsymbol{\varepsilon}_i)$. Using Assumption~\ref{ass:multi_smooth_general}, the second-order term follows from a second-order mean value theorem expansion where $\widetilde{\boldsymbol{\theta}}_i$ is on the line segment connecting $\boldsymbol{\theta}^*$ and $\boldsymbol{\theta}^* + \mathbf{U}_i \mathbf{s}n^{-1/4}$.

Let $\mathbf{A}_i(\boldsymbol{\tau})=\frac{\partial^2}{\partial\boldsymbol{\tau}\partial\boldsymbol{\tau}'}g_r(\mathbf{x}_i,\mathbf{f}(\mathbf{x}_i,\boldsymbol{\varepsilon}_i;\boldsymbol{\tau});\boldsymbol{\theta}^*)$, so that the second-order term of Equation~\ref{eq:misspec_expand} is $\frac{1}{2n}\sum_{i=1}^n\mathbf{s}'\mathbf{U}_i'\mathbf{A}_i(\widetilde{\boldsymbol{\theta}}_i)\mathbf{U}_i\mathbf{s}$. Let $\delta_n=Bn^{-1/4}$. Then,
\begin{align*}
\Big|\frac1n\sum_{i=1}^n\mathbf{s}'\mathbf{U}_i'\big[\mathbf{A}_i(\widetilde{\boldsymbol{\theta}}_i)-\mathbf{A}_i(\boldsymbol{\theta}^*)\big]\mathbf{U}_i\mathbf{s}\Big|\le B^{2}\frac1n\sum_{i=1}^n\sup_{\|\boldsymbol{\tau}-\boldsymbol{\theta}^*\|\le\delta_n}\|\mathbf{A}_i(\boldsymbol{\tau})-\mathbf{A}_i(\boldsymbol{\theta}^*)\|\xrightarrow{p}0.
\end{align*}
The inequality holds because $\|\widetilde{\boldsymbol{\theta}}_i-\boldsymbol{\theta}^*\|\le\|\mathbf{U}_i\mathbf{s}\|n^{-1/4}\le\delta_n$ for every $i$. For the convergence, the right side is nonnegative with expectation $B^{2}\EE\big[\sup_{\|\boldsymbol{\tau}-\boldsymbol{\theta}^*\|\le\delta_n}\|\mathbf{A}_i(\boldsymbol{\tau})-\mathbf{A}_i(\boldsymbol{\theta}^*)\|\big]$, which tends to zero by continuity of $\mathbf{A}_i$ in $\boldsymbol{\tau}$ (Assumption~\ref{ass:multi_smooth_general}) and dominated convergence (Assumption~\ref{ass:multi_regularity}\ref{ass:multi_regularity_tautau}). Markov's inequality then gives convergence in probability to zero. The weak law of large numbers gives $\frac1n\sum_{i=1}^n\mathbf{s}'\mathbf{U}_i'\mathbf{A}_i(\boldsymbol{\theta}^*)\mathbf{U}_i\mathbf{s}\xrightarrow{p}\EE[\mathbf{s}'\mathbf{U}_i'\mathbf{A}_i(\boldsymbol{\theta}^*)\mathbf{U}_i\mathbf{s}] <\infty$.

Then, Equation~\ref{eq:misspec_expand} can be written as $\frac{1}{\sqrt{n}} \sum_{i=1}^n g_r(\mathbf{x}_i,\mathbf{y}_i; \boldsymbol{\theta}^*) = \linebreak \frac{1}{\sqrt{n}} \sum_{i=1}^n g_r(\mathbf{x}_i, \mathbf{f}(\mathbf{x}_i, \boldsymbol{\varepsilon}_i; \boldsymbol{\theta}^*); \boldsymbol{\theta}^*) + \tfrac12\EE\left[\mathbf{s}' \mathbf{U}_i' \frac{\partial^2}{\partial \boldsymbol{\tau}\partial \boldsymbol{\tau}'}\Big[g_r(\mathbf{x}_i, \mathbf{f}(\mathbf{x}_i, \boldsymbol{\varepsilon}_i; \boldsymbol{\tau}); \boldsymbol{\theta}^*) \Big] \mathbf{U}_i \mathbf{s}|_{\boldsymbol{\tau} = \boldsymbol{\theta}^*} \right] + o_p(1).$ The second term of the preceding equation simplifies to $-\tfrac12\mathrm{tr}\Big(\EE\Big[\frac{\partial^2 g_r(\mathbf{x}_i, \mathbf{f}(\mathbf{x}_i, \boldsymbol{\varepsilon}_i; \boldsymbol{\theta}^*); \boldsymbol{\theta}^*)}{\partial \boldsymbol{\theta}\partial \boldsymbol{\theta}'} \Big] \boldsymbol{\Lambda}\Big).$ The simplification follows from the cyclicality of the trace operator, independence of $\mathbf{u}_i$ from $(\mathbf{x}_i', \boldsymbol{\varepsilon}_i')'$ (so that $\EE[\mathbf{U}_i\mathbf{s}\mathbf{s}'\mathbf{U}_i']=\boldsymbol{\Lambda}$), and applying \Cref{lemma:moment_chainrule}, whose cross-partial terms vanish under Assumption~\ref{ass:multi_smooth_general}\ref{ass:multi_smooth_general_crosspartial}. The desired result follows from stacking the moment functions $g_r$. By \Cref{lemma:moment_chainrule}, the $r$th entry of the stacked display equals $-\tfrac12\mathrm{tr}(\mathbf{H}_r\boldsymbol{\Lambda})$, the $r$th entry of $-\tfrac12\mathbf{H}\,\mathrm{vech}(\boldsymbol{\Lambda})$.
\end{proof}

\begin{proof}[Proof of \Cref{prop:gmm}]
Let $\widehat{\mathbf{G}}(\boldsymbol{\theta})$ be the sample Jacobian of \Cref{lemma:jacobian_uniform}. Throughout, Assumption~\ref{ass:multi_smooth_general} allows for differentiability of the moment function and generating model.

From the mean value theorem and the first-order condition (applying Assumption~\ref{ass:NM}\ref{ass:NM_GWG} and~\ref{ass:NM_cpt} and Assumption~\ref{ass:multi_smooth_general}), there exists $\bar{\boldsymbol{\theta}}$ between $\boldsymbol{\theta}^*$ and $\widehat{\boldsymbol{\theta}}$ such that $\sqrt{n}(\widehat{\boldsymbol{\theta}} - \boldsymbol{\theta}^*) = -[\widehat{\mathbf{G}}(\widehat{\boldsymbol{\theta}} )' \widehat{\mathbf{W}} \widehat{\mathbf{G}}(\bar{\boldsymbol{\theta}} ) ]^{-1} \widehat{\mathbf{G}}(\widehat{\boldsymbol{\theta}})' \widehat{\mathbf{W}} \frac{1}{\sqrt{n}} \sum_{i=1}^n \mathbf{g}(\mathbf{x}_i, \mathbf{y}_i; \boldsymbol{\theta}^*).$

\Cref{lemma:jacobian_uniform} gives $\sup_{\boldsymbol{\theta}\in\nn}\|\widehat{\mathbf{G}}(\boldsymbol{\theta})-\EE[\frac{\partial}{\partial\boldsymbol{\theta}'}\mathbf{g}(\mathbf{x},\mathbf{y}^0;\boldsymbol{\theta})]\|\xrightarrow{p}0$. Since $\widehat{\boldsymbol{\theta}}\xrightarrow{p}\boldsymbol{\theta}^*$ (\Cref{prop:multi_consistency}), $\widehat{\mathbf{G}}(\widehat{\boldsymbol{\theta}} ) \xrightarrow{p} \mathbf{G}$ and $\widehat{\mathbf{G}}(\bar{\boldsymbol{\theta}}) \xrightarrow{p} \mathbf{G}$, and $\widehat{\mathbf{W}}\xrightarrow{p}\mathbf{W}$ by Assumption~\ref{ass:NM}\ref{ass:NM_GWG}.

The desired result follows from combining with \Cref{lemma:multi_misspec},
{\begin{align*}
\sqrt{n}&(\widehat{\boldsymbol{\theta}} -\boldsymbol{\theta}^*) = -(\mathbf{G}'\mathbf{W}\mathbf{G})^{-1}\mathbf{G}'\mathbf{W} \frac{1}{\sqrt{n}} \sum_{i=1}^n\mathbf{g} (\mathbf{x}_i, \mathbf{y}_i; \boldsymbol{\theta}^*) + o_p(1)\\
&= -(\mathbf{G}'\mathbf{W}\mathbf{G})^{-1}\mathbf{G}'\mathbf{W} \Big[\frac{1}{\sqrt{n}}\sum_{i=1}^n\mathbf{g}(\mathbf{x}_i, \mathbf{f}(\mathbf{x}_i, \boldsymbol{\varepsilon}_i; \boldsymbol{\theta}^*);\boldsymbol{\theta}^*) - \tfrac12\mathbf{H}\,\mathrm{vech}(\boldsymbol{\Lambda})\Big] + o_p(1).
\end{align*}
} By Assumption~\ref{ass:NM}\ref{ass:NM_g2finite} and the central limit theorem, $\frac{1}{\sqrt{n}}\sum_{i=1}^n\mathbf{g}(\mathbf{x}_i,\mathbf{y}_i^0;\boldsymbol{\theta}^*)\xrightarrow{d}\nn(\mathbf{0},\boldsymbol{\Sigma})$. Slutsky's lemma gives the stated limit.
\end{proof}

\begin{proof}[Proof of \Cref{prop:moment}]

Throughout, Assumption~\ref{ass:multi_smooth_general} allows for differentiability of the moment function and generating model. A mean value theorem expansion about $\boldsymbol{\theta}^*$ implies there exists $\widetilde{\boldsymbol{\theta}}$ on the line segment between $\boldsymbol{\theta}^*$ and $\widehat{\boldsymbol{\theta}}$ such that
\begin{align*}
\frac{1}{\sqrt{n}} \sum_{i=1}^n \mathbf{g}(\mathbf{x}_i, \mathbf{y}_i; \widehat{\boldsymbol{\theta}}) &= \frac{1}{\sqrt{n}} \sum_{i=1}^n \mathbf{g}( \mathbf{x}_i,\mathbf{y}_i; \boldsymbol{\theta}^*) + \widehat{\mathbf{G}}(\widetilde{\boldsymbol{\theta}})\sqrt{n}(\widehat{\boldsymbol{\theta}} - \boldsymbol{\theta}^*) \\
&= \Big[\mathbf{I}_m-\mathbf{G}(\mathbf{G}'\mathbf{W}\mathbf{G})^{-1}\mathbf{G}'\mathbf{W}\Big]\frac{1}{\sqrt{n}} \sum_{i=1}^n \mathbf{g}( \mathbf{x}_i,\mathbf{y}_i; \boldsymbol{\theta}^*)+o_p(1)\\
&= \Big(\frac{1}{\sqrt{n}} \sum_{i=1}^n \mathbf{M}_{\mathbf{W}} \mathbf{g}( \mathbf{x}_i, \mathbf{f}(\mathbf{x}_i, \boldsymbol{\varepsilon}_i; \boldsymbol{\theta}^*); \boldsymbol{\theta}^*)\Big) - \tfrac12 \mathbf{M}_{\mathbf{W}}\mathbf{H}\,\mathrm{vech}(\boldsymbol{\Lambda}) + o_p(1).
\end{align*}
Here $\widehat{\mathbf{G}}(\cdot)$ is the sample Jacobian of \Cref{lemma:jacobian_uniform}, and $\widehat{\mathbf{G}}(\widetilde{\boldsymbol{\theta}})\xrightarrow{p}\mathbf{G}$ by that lemma since $\widetilde{\boldsymbol{\theta}}\xrightarrow{p}\boldsymbol{\theta}^*$ (\Cref{prop:multi_consistency}). The second equality substitutes the expansion $\sqrt{n}(\widehat{\boldsymbol{\theta}}-\boldsymbol{\theta}^*)=-(\mathbf{G}'\mathbf{W}\mathbf{G})^{-1}\mathbf{G}'\mathbf{W}\frac{1}{\sqrt{n}}\sum_{i=1}^n\mathbf{g}(\mathbf{x}_i,\mathbf{y}_i;\boldsymbol{\theta}^*)+o_p(1)$ from the proof of \Cref{prop:gmm}. The third equality applies \Cref{lemma:multi_misspec}. By Assumption~\ref{ass:NM}\ref{ass:NM_g2finite} and the central limit theorem, $\frac{1}{\sqrt{n}}\sum_{i=1}^n\mathbf{g}(\mathbf{x}_i,\mathbf{y}_i^0;\boldsymbol{\theta}^*)\xrightarrow{d}\nn(\mathbf{0},\boldsymbol{\Sigma})$, and Slutsky's lemma gives the stated limit.
\end{proof}

\begin{proof}[Proof of \Cref{thm:level}]
\Cref{lemma:multivar_consistency_H_Sigma} gives $\widehat{\mathbf{H}} \xrightarrow{p} \mathbf{H}$ and $\widehat{\boldsymbol{\Sigma}} \xrightarrow{p} \boldsymbol{\Sigma}$, and $\widehat{\mathbf{G}} \xrightarrow{p} \mathbf{G}$. Since $\boldsymbol{\Sigma}$ is positive definite and $\mathbf{G}'\boldsymbol{\Sigma}^{-1}\mathbf{G}$ is nonsingular, $\widehat{\mathbf{M}} \xrightarrow{p} \mathbf{M}$ and hence $\widehat{\boldsymbol{\Omega}} \xrightarrow{p} \boldsymbol{\Omega}$, which is positive semidefinite (\Cref{lemma:psd}).

Under $H_0$, \Cref{prop:moment} gives $\frac{1}{\sqrt{n}}\sum_{i=1}^n \mathbf{g}(\mathbf{x}_i, \mathbf{y}_i; \widehat{\boldsymbol{\theta}}) \xrightarrow{d} \mathbf{X} \sim \nn(\mathbf{0}, \mathbf{M}_{\mathbf{W}}\boldsymbol{\Sigma}\mathbf{M}_{\mathbf{W}}')$. Combining the preceding limits and Slutsky's lemma, $\mathbf{S}_n \xrightarrow{d} \mathbf{H}'\boldsymbol{\Sigma}^{-1}\mathbf{M}\mathbf{X} \sim \nn(\mathbf{0}, \boldsymbol{\Omega})$ where the final distribution follows from \Cref{prop:lm} with $\boldsymbol{\Lambda} = \mathbf{0}$ and $\mathbf{E}=\mathbf{I}$.

The result follows from \Cref{lemma:LRcrit} applied to $\mathbf{S}_n\xrightarrow{d}\mathbf{S}$ and $\widehat{\boldsymbol{\Omega}}\xrightarrow{p}\boldsymbol{\Omega}$ with $\mathbf{m}=\mathbf{0}$. Checking the required hypotheses, $\widehat{\boldsymbol{\Omega}}$ is positive semidefinite with probability approaching one from \Cref{lemma:psd} and since $\widehat{\boldsymbol{\Sigma}}\succ\mathbf{0}$ with probability approaching one. $\boldsymbol{\Omega}$ is cone-definite on $\mathrm{vech}(\mathcal{K})$ by \Cref{ass:cone_def}. Hence $\PP\big(\mathrm{LR}_{\mathrm{vech}(\mathcal{K})}(\mathbf{S}_n;\widehat{\boldsymbol{\Omega}})>c^{\mathcal{K}}_{1-\alpha}(\widehat{\boldsymbol{\Omega}})\big)\to\alpha$ under $H_0$.
\end{proof}

\subsection{Additional setup for the semiparametric model}
\label{subsec:semipar_appendix}

For what follows, $(\mathbf{x}, \boldsymbol{\varepsilon}) \sim P_{x\varepsilon}$ and $P_{x\varepsilon}$ admits a density $p_{x\varepsilon}(\mathbf{x}, \boldsymbol{\varepsilon})$ on $\mathcal{X} \times \mathcal{E} \subseteq \RR^{\dim(\mathbf{x}) + \dim(\boldsymbol{\varepsilon})}$ with $\dim(\boldsymbol{\varepsilon}) \ge \dim(\mathbf{y})$. For each $\boldsymbol{\theta}$, the joint distribution of $(\mathbf{x}, \mathbf{y})$ implied by the model is the law of $(\mathbf{x}, \mathbf{f}(\mathbf{x}, \boldsymbol{\varepsilon};\boldsymbol{\theta}))$ where $(\mathbf{x}, \boldsymbol{\varepsilon}) \sim P_{x\varepsilon}$. For any measurable~$\phi$, $\EE_{P_{xy,\boldsymbol{\theta}}}[\phi(\mathbf{x}, \mathbf{y})] = \EE_{P_{x\varepsilon}}\bigl[\phi(\mathbf{x}, \mathbf{f}(\mathbf{x}, \boldsymbol{\varepsilon}; \boldsymbol{\theta}))\bigr].$ The generating model of Section~\ref{subsec:framework} can be expressed as the semiparametric model $P_{\boldsymbol{\theta}^*, \mathbf{s}, \mathrm{vech}(\mathbf{C}), p_{x\varepsilon}, P_u}$.

\subsubsection{Rank and dominance conditions}

\begin{assumption}[Rank and dominance]
\label{ass:R}
Let $\nn$ be a neighborhood of $\boldsymbol{\theta}^*$. Then:
\begin{enumerate}[label=(\roman*), ref=(\roman*),widest=ii]
\item\label{ass:R_rank} There is a partition $\boldsymbol{\varepsilon} = (\boldsymbol{\varepsilon}_1, \boldsymbol{\varepsilon}_2)$ with $\dim(\boldsymbol{\varepsilon}_1) = \dim(\mathbf{y})$ such that, for every $\boldsymbol{\theta}\in\nn$ and $P_{x\varepsilon}$-almost every $(\mathbf{x}, \boldsymbol{\varepsilon})$, $\mathbf{J}_1(\mathbf{x}, \boldsymbol{\varepsilon};\boldsymbol{\theta}) = \frac{\partial \mathbf{f}(\mathbf{x}, \boldsymbol{\varepsilon};\boldsymbol{\theta})}{\partial \boldsymbol{\varepsilon}_1'} \in \RR^{\dim(\mathbf{y}) \times \dim(\mathbf{y})}$ is invertible, and the map $\boldsymbol{\varepsilon}_1 \mapsto \mathbf{f}(\mathbf{x}, (\boldsymbol{\varepsilon}_1, \boldsymbol{\varepsilon}_2);\boldsymbol{\theta})$ is injective on its domain.

\item\label{ass:R_dom} Writing $F(\mathbf{x},\mathbf{y},\boldsymbol{\varepsilon}_2;\boldsymbol{\theta})=p_{x\varepsilon}(\mathbf{x}, \boldsymbol{\varepsilon}_1(\mathbf{x}, \mathbf{y}, \boldsymbol{\varepsilon}_2;\boldsymbol{\theta}), \boldsymbol{\varepsilon}_2)|\det \mathbf{J}_1|^{-1}$ with $\boldsymbol{\varepsilon}_1(\mathbf{x}, \mathbf{y}, \boldsymbol{\varepsilon}_2;\boldsymbol{\theta})$ the inverse from Part~\ref{ass:R_rank}, $\iiint\big(1+\|\mathbf{g}(\mathbf{x},\mathbf{y};\boldsymbol{\theta}^*)\|\big)\sup_{\boldsymbol{\theta}\in\nn}\Big(\Big\|\frac{\partial F(\mathbf{x},\mathbf{y},\boldsymbol{\varepsilon}_2;\boldsymbol{\theta})}{\partial\boldsymbol{\theta}}\Big\|+\linebreak\Big\|\frac{\partial^2 F(\mathbf{x},\mathbf{y},\boldsymbol{\varepsilon}_2;\boldsymbol{\theta})}{\partial\boldsymbol{\theta}\partial\boldsymbol{\theta}'}\Big\|\Big)\,d\boldsymbol{\varepsilon}_2\,d\mathbf{x}\,d\mathbf{y}<\infty.$
\end{enumerate}

\end{assumption}

Under Assumptions~\ref{ass:multi_smooth_general} and~\ref{ass:R}, the density of $\mathbf{x}$ and $\mathbf{y}$ is (after changing variables)
\begin{align}
\label{eq:pxy_slicing} p_{xy}(\mathbf{x},\mathbf{y};\boldsymbol{\theta}) = \int p_{x\varepsilon}\bigl(\mathbf{x}, \boldsymbol{\varepsilon}_1(\mathbf{x}, \mathbf{y}, \boldsymbol{\varepsilon}_2; \boldsymbol{\theta}), \boldsymbol{\varepsilon}_2\bigr)\bigl|\det \mathbf{J}_1\bigl(\mathbf{x}, (\boldsymbol{\varepsilon}_1(\mathbf{x}, \mathbf{y}, \boldsymbol{\varepsilon}_2; \boldsymbol{\theta}), \boldsymbol{\varepsilon}_2); \boldsymbol{\theta}\bigr)\bigr|^{-1}\, d\boldsymbol{\varepsilon}_2
\end{align}
with $\boldsymbol{\varepsilon}_1(\mathbf{x}, \mathbf{y}, \boldsymbol{\varepsilon}_2; \boldsymbol{\theta}) = \mathbf{f}^{-1}_{(1)}(\mathbf{x}, \mathbf{y}, \boldsymbol{\varepsilon}_2; \boldsymbol{\theta})$. $\mathbf{f}^{-1}_{(1)}(\mathbf{x}, \mathbf{y}, \boldsymbol{\varepsilon}_2; \boldsymbol{\theta})$ is the inverse in $\boldsymbol{\varepsilon}_1$ from Assumption~\ref{ass:R}\ref{ass:R_rank}. When $\dim(\boldsymbol{\varepsilon}) = \dim(\mathbf{y})$, the $\boldsymbol{\varepsilon}_2$-coordinate is absent and Equation~\ref{eq:pxy_slicing} reduces to the closed form $p_{xy}(\mathbf{x},\mathbf{y};\boldsymbol{\theta}) = p_{x\varepsilon}(\mathbf{x}, \mathbf{f}^{-1}(\mathbf{x},\mathbf{y};\boldsymbol{\theta}))|\det \mathbf{J}|^{-1}$.

\begin{assumption}[Dominance for the parametric score]
\label{ass:score_dom}
Let $\bar{p}_{xy}(\mathbf{x},\mathbf{y})=\linebreak\sup_{\boldsymbol{\theta}\in\nn}\Big(\Big\|\frac{\partial p_{xy}(\mathbf{x},\mathbf{y};\boldsymbol{\theta})}{\partial\boldsymbol{\theta}}\Big\|+\Big\|\frac{\partial^2p_{xy}(\mathbf{x},\mathbf{y};\boldsymbol{\theta})}{\partial\boldsymbol{\theta}\partial\boldsymbol{\theta}'}\Big\|\Big).$ Then:
\begin{enumerate}[label=(\roman*), ref=(\roman*), widest=ii]
\item\label{ass:score_dom_smooth} For almost all $(\mathbf{x},\mathbf{y})$, $p_{xy}(\mathbf{x},\mathbf{y};\boldsymbol{\theta})$ is twice continuously differentiable in $\boldsymbol{\theta}$ on $\nn$.
\item\label{ass:score_dom_int} $\bar{p}_{xy}=0$ a.e.\ on $\{p_{xy}(\cdot;\boldsymbol{\theta}^*)=0\}$, and $\iint_{\{p_{xy}(\cdot;\boldsymbol{\theta}^*)>0\}}\frac{\bar{p}_{xy}(\mathbf{x},\mathbf{y})^2}{p_{xy}(\mathbf{x},\mathbf{y};\boldsymbol{\theta}^*)}\,d\mathbf{x}\,d\mathbf{y}<\infty.$
\end{enumerate}
\end{assumption}

\subsubsection{Submodels}

\noindent The local alternatives of Section~\ref{subsec:semipar_paths} are submodels in the following sense.

\begin{definition}[Submodel]
\label{def:submodel}
A submodel is indexed by $t\in[0,\delta)$ for some $\delta>0$ and satisfies the following:
\begin{enumerate}[label=(\roman*), ref=(\roman*), widest=iv]
\item\label{def:submodel_par} \emph{(Path)} For $\mathbf{c}\in\RR^{p}$, nonnegative scale vector $\mathbf{s}$, distributions $P_{u,t}$ of $\mathbf{u}$, and densities $p_{x\varepsilon,t}$ of $(\mathbf{x},\boldsymbol{\varepsilon})$, the paths for the parameter and the heterogeneity are $\boldsymbol{\theta}_t=\boldsymbol{\theta}^*+\mathbf{c}t$ and $\boldsymbol{\sigma}_t=\mathbf{s}\sqrt{t}$. $\delta$ is small enough so that $\boldsymbol{\theta}_t\in\nn$ for every $t\in[0,\delta)$. The data at index $t$ are $\big(\mathbf{x},\mathbf{f}(\mathbf{x},\boldsymbol{\varepsilon};\boldsymbol{\theta}_t+\mathbf{U}\boldsymbol{\sigma}_t)\big)$, where $\mathbf{U}=\mathrm{diag}(\mathbf{u})$, $(\mathbf{x},\boldsymbol{\varepsilon})$ has density $p_{x\varepsilon,t}$, and $\mathbf{u}\sim P_{u,t}$ is independent of $(\mathbf{x},\boldsymbol{\varepsilon})$.
\item\label{def:submodel_u} \emph{(Heterogeneity)} Each $P_{u,t}$ has mean zero, unit variances, correlation matrix $\mathbf{C}$, and bounded support not dependent on $t$.
\item\label{def:submodel_dqm} \emph{(Nuisance density)} $p_{x\varepsilon,0}=p_{x\varepsilon}$, $p_{x\varepsilon,t}(\mathbf{x},\boldsymbol{\varepsilon})=0$ whenever $p_{x\varepsilon}(\mathbf{x},\boldsymbol{\varepsilon})=0$, and $p_{x\varepsilon,t}$ is differentiable in quadratic mean at $t=0$ with a score $\eta_{x\varepsilon}\in L_2(P_{x\varepsilon})$:
\begin{align*}
\iint\Big[\frac{\sqrt{p_{x\varepsilon,t}(\mathbf{x},\boldsymbol{\varepsilon})}-\sqrt{p_{x\varepsilon}(\mathbf{x},\boldsymbol{\varepsilon})}}{t}-\tfrac12\eta_{x\varepsilon}(\mathbf{x},\boldsymbol{\varepsilon})\sqrt{p_{x\varepsilon}(\mathbf{x},\boldsymbol{\varepsilon})}\Big]^2\,d\mathbf{x}\,d\boldsymbol{\varepsilon}\to0\quad\text{as }t\downarrow0.
\end{align*}
\item\label{def:submodel_mom} \emph{(Moment condition)} The moments have mean zero at the parameter along the path $\mathbf{0}_{m\times1}=\iint\mathbf{g}\bigl(\mathbf{x},\mathbf{f}(\mathbf{x},\boldsymbol{\varepsilon};\boldsymbol{\theta}_t);\boldsymbol{\theta}_t\bigr)\,p_{x\varepsilon,t}(\mathbf{x},\boldsymbol{\varepsilon})\,d\mathbf{x}\,d\boldsymbol{\varepsilon}\quad\text{for every }t\in[0,\delta).$
\item\label{def:submodel_dom} \emph{(Dominance)} There is a function $\bar{h}(\mathbf{x},\boldsymbol{\varepsilon})$ with $\sup_{\boldsymbol{\theta}\in\nn}\|\mathbf{g}(\mathbf{x},\mathbf{f}(\mathbf{x},\boldsymbol{\varepsilon};\boldsymbol{\theta});\boldsymbol{\theta})\|\,\bar{h}(\mathbf{x},\boldsymbol{\varepsilon})$ integrable such that $|p_{x\varepsilon,t}(\mathbf{x},\boldsymbol{\varepsilon})-p_{x\varepsilon}(\mathbf{x},\boldsymbol{\varepsilon})|\le t\,\bar{h}(\mathbf{x},\boldsymbol{\varepsilon})$ for every $t\in(0,\delta)$.
\end{enumerate}
\end{definition}

\noindent Note that the law of $\mathbf{u}$ allows for $\mathbf{C}$ to be singular.

\subsubsection{Score and differentiability in quadratic mean}

Write the \emph{parametric score} as
\begin{align}
\label{eq:param_score} \dot{\boldsymbol{\ell}}(\mathbf{x}, \mathbf{y}) = \frac{1}{p_{xy}(\mathbf{x}, \mathbf{y}; \boldsymbol{\theta}^*)} \begin{bmatrix} \dfrac{\partial}{\partial \boldsymbol{\theta}'}p_{xy}(\mathbf{x}, \mathbf{y}; \boldsymbol{\theta}^*) & \dfrac{1}{2}\mathrm{vec}\Bigl(\dfrac{\partial^2}{\partial \boldsymbol{\theta}\partial \boldsymbol{\theta}'}p_{xy}(\mathbf{x}, \mathbf{y}; \boldsymbol{\theta}^*)\Bigr)'\mathbf{D} \end{bmatrix}'.
\end{align}%
Assumption~\ref{ass:score_dom}\ref{ass:score_dom_int} implies $\dot{\boldsymbol{\ell}}\in L_2(P)$.

\begin{definition}[Differentiability in quadratic mean]
\label{def:diffpath}
Let $q_t$ denote the Lebesgue density of the data at index $t$ of a submodel (Part~\ref{def:submodel_par} of \Cref{def:submodel}) for $t\ge0$ with $q_0=p_{xy}(\mathbf{x}, \mathbf{y};\boldsymbol{\theta}^*)$. The submodel is \emph{differentiable in quadratic mean} at $t = 0$ if, as $t \downarrow 0$, $\int \left[\frac{\sqrt{q_t} - \sqrt{q_0}}{t} - \tfrac12(\mathbf{a}' \dot{\boldsymbol{\ell}} + \eta)\sqrt{q_0}\right]^2 d(\mathbf{x},\mathbf{y}) \to 0$ where $\dot{\boldsymbol{\ell}}$ is the parametric score of Equation~\ref{eq:param_score}, and $\eta$ and $\mathbf{a}$ are as in Section~\ref{subsec:semipar_paths}. The score $\mathbf{a}'\dot{\boldsymbol{\ell}}+\eta$ of a submodel that is differentiable in quadratic mean at $t=0$ is a \emph{tangent direction}.
\end{definition}

\noindent For a submodel, $\bar{q}_t$ denotes the density $q_t$ of \Cref{def:diffpath} for the submodel with the same $\mathbf{c}$, $\mathbf{s}$, $\mathbf{C}$, and $P_{u,t}$ but with $p_{x\varepsilon,t}=p_{x\varepsilon}$ (a submodel since Part~\ref{def:submodel_dqm} of \Cref{def:submodel} holds with $\eta_{x\varepsilon}=0$). Then, $\bar{q}_t(\mathbf{x},\mathbf{y})=\int p_{xy}(\mathbf{x},\mathbf{y};\boldsymbol{\theta}_t+\mathbf{U}\mathbf{s}\sqrt{t})\,dP_{u,t}(\mathbf{u})$ so that $\bar{q}_0=q_0$.

\subsubsection{Tangent set and nuisance tangent space}

\noindent The \emph{tangent set} is the set of all tangent directions. The \emph{density tangent space} $\dot{\pp}_{\eta}$ is the closed linear span of the scores of the submodels that perturb the density $p_{x\varepsilon}$ alone ($\mathbf{c}=\mathbf{0}$ and $\mathbf{s}=\mathbf{0}$). Write $\mathcal{S}=\{\xi\in L_2(P):\EE_P[\xi]=0,\ \EE_P[\xi\,\mathbf{g}(\mathbf{x},\mathbf{y};\boldsymbol{\theta}^*)]=\mathbf{0}\}$, a closed linear subspace of $L_2(P)$.\footnote{The set $\mathcal{S}$ is the kernel of the linear map $\xi\mapsto\big(\EE_P[\xi],\EE_P[\xi\,\mathbf{g}(\mathbf{x},\mathbf{y};\boldsymbol{\theta}^*)']\big)'$ from $L_2(P)$ to $\RR^{m+1}$. By the Cauchy--Schwarz inequality and Assumption~\ref{ass:NM}\ref{ass:NM_g2finite}, the map is bounded, hence continuous, so its kernel is closed (the preimage of the closed set $\{\mathbf{0}\}$).} The tangent set is characterized as follows (and is proved in Appendix~\ref{subsubsec:tangent_proof}):

\begin{proposition}[Tangent set]
\label{prop:tangent}
Impose Assumptions~\ref{ass:multi_smooth_general}, \ref{ass:NM}, \ref{ass:multi_regularity}, \ref{ass:R}, and~\ref{ass:score_dom}. Then:
\begin{enumerate}[label=(\roman*), ref=(\roman*), widest=iii]
\item\label{prop:tangent_dqm} Every submodel is differentiable in quadratic mean at $t=0$, with score $\mathbf{a}'\dot{\boldsymbol{\ell}}+\eta$ for $\eta=\EE[\eta_{x\varepsilon}\mid\mathbf{x},\mathbf{y};\boldsymbol{\theta}^*]\in\mathcal{S}$.
\item\label{prop:tangent_attain} For every $\mathbf{c}\in\RR^{p}$, $\boldsymbol{\Lambda}\succeq\mathbf{0}$, and $\xi\in\mathcal{S}$, some submodel has score $(\mathbf{c}',\boldsymbol{\lambda}')\dot{\boldsymbol{\ell}}+\xi$.
\item\label{prop:tangent_set} The tangent set is $\{(\mathbf{c}',\boldsymbol{\lambda}')\dot{\boldsymbol{\ell}}+\xi:\mathbf{c}\in\RR^{p},\ \boldsymbol{\Lambda}\succeq\mathbf{0},\ \xi\in\mathcal{S}\}$, a convex cone, and the density tangent space is $\dot{\pp}_\eta=\mathcal{S}$.\footnote{\Cref{thm:rankdef} and \Cref{cor:power_envelope} depend on the heterogeneity coordinate $\boldsymbol{\lambda}$ of a tangent direction only through $\boldsymbol{\Omega}\boldsymbol{\lambda}$. Two tangent directions whose heterogeneity coordinates $\boldsymbol{\lambda}$ and $\boldsymbol{\lambda}_1$ satisfy $\boldsymbol{\Omega}(\boldsymbol{\lambda}-\boldsymbol{\lambda}_1)=\mathbf{0}$ therefore enter Part~\ref{thm:rankdef_power} of \Cref{thm:rankdef} in the same way, so $\pi^{\mathrm{het}}(\boldsymbol{\lambda})=\pi^{\mathrm{het}}(\boldsymbol{\lambda}_1)$. In particular, $\pi^{\mathrm{het}}(\boldsymbol{\lambda})=\alpha$ whenever $\boldsymbol{\Omega}\boldsymbol{\lambda}=\mathbf{0}$, so the test does not detect such heterogeneity.}
\end{enumerate}
\end{proposition}

Partition the parametric score $\dot{\boldsymbol{\ell}}$ as $\dot{\boldsymbol{\ell}}=(\dot{\boldsymbol{\ell}}_{\mathbf{c}}{}',\dot{\boldsymbol{\ell}}_{\boldsymbol{\lambda}}{}')'$. The \emph{nuisance tangent space} is $\dot{\mathcal{P}}_{\mathrm{nuis}}=\mathrm{lin}\{\dot{\boldsymbol{\ell}}_{\mathbf{c}},\dot{\pp}_{\eta}\}$. The nuisance tangent space is closed since $\dot{\pp}_{\eta}$ is closed (Part~\ref{prop:tangent_set} of \Cref{prop:tangent}) and the span of the components of $\dot{\boldsymbol{\ell}}_{\mathbf{c}}$ is finite-dimensional. Every element of the nuisance tangent space decomposes as $\mathbf{a}_0'\dot{\boldsymbol{\ell}}_{\mathbf{c}}+\eta$ with $\mathbf{a}_0\in\RR^{p}$ and $\eta\in\dot{\pp}_{\eta}$. The \emph{efficient score} for $\boldsymbol{\lambda}$ is $\widetilde{\boldsymbol{\ell}}_{\boldsymbol{\lambda}}=\dot{\boldsymbol{\ell}}_{\boldsymbol{\lambda}}-\Pi(\dot{\boldsymbol{\ell}}_{\boldsymbol{\lambda}}\mid\dot{\mathcal{P}}_{\mathrm{nuis}})$ and the \emph{efficient information} is $\widetilde{\mathbf{I}}=\EE_P[\widetilde{\boldsymbol{\ell}}_{\boldsymbol{\lambda}}\widetilde{\boldsymbol{\ell}}_{\boldsymbol{\lambda}}']$, where $\Pi(\,\cdot\mid\cdot\,)$ denotes the orthogonal projection in $L_2(P)$ and $P=P_{xy,\boldsymbol{\theta}^*}$ is the null law of $(\mathbf{x},\mathbf{y})$.

\subsection{Proofs for Section~\ref{sec:semipar}}
\label{subsec:semipar_proofs}

\begin{proof}[Proof of \Cref{lemma:gaussadmiss}]
Since $\boldsymbol{\Gamma}$ is positive definite, reparametrize $\mathbf{s}$ as $\boldsymbol{\zeta}=-2\boldsymbol{\Gamma}^{-1}\mathbf{s}\sim\nn(\boldsymbol{\delta},4\boldsymbol{\Gamma}^{-1})$ noting that $\mathrm{LR}_{\mathcal{D}}(\mathbf{s};\boldsymbol{\Gamma})=\tfrac14\big[\boldsymbol{\zeta}'\boldsymbol{\Gamma}\boldsymbol{\zeta}-\inf_{\boldsymbol{\nu}\in\mathcal{D}}(\boldsymbol{\zeta}-\boldsymbol{\nu})'\boldsymbol{\Gamma}(\boldsymbol{\zeta}-\boldsymbol{\nu})\big]$. Rescale $\boldsymbol{\zeta}$ as the Gaussian linear regression $\bar{\boldsymbol{\zeta}}=\tfrac12\boldsymbol{\Gamma}^{1/2}\boldsymbol{\delta}+\mathbf{e}$, $\mathbf{e}\sim\nn(\mathbf{0},\mathbf{I}_k)$. Then, the conditions of Theorem 1 of \citet{Andrews1996} hold. In particular, his Assumption 5 (no isolated rays) holds since $\mathcal{D}$ is a closed convex cone with a nonempty interior.

To obtain the display of Part~\ref{lemma:gaussadmiss_wap}, match Equation 2.2 of \citet{Andrews1996}. The regression $\bar{\boldsymbol{\zeta}}$ has design matrix $\tfrac12\boldsymbol{\Gamma}^{1/2}$, no nuisance regressors, and unit error variance, so $\mathcal{J}=\tfrac14\boldsymbol{\Gamma}$ and $\mathbf{A}=\mathbf{I}_k$. Matching his Assumption 6, $Q^{\rho}$ is the distribution of $\rho\mathbf{A}(\mathbf{A}'\mathcal{J}\mathbf{A})^{-1/2}\boldsymbol{\xi}=2\rho \boldsymbol{\Gamma}^{-1/2}\boldsymbol{\xi}$.

For Part~\ref{lemma:gaussadmiss_admiss}, let $\alpha\in(0,1/2)$ and let $\varphi$ be a level-$\alpha$ test. Write $d=\EE_{\mathbf{0}}[(1-\varphi)\mathbf{1}\{\varphi^{\mathrm{LR}}=1\}]$ and $e=\EE_{\mathbf{0}}[\varphi\mathbf{1}\{\varphi^{\mathrm{LR}}=0\}]$. Since $\varphi-\varphi^{\mathrm{LR}}=\varphi\mathbf{1}\{\varphi^{\mathrm{LR}}=0\}-(1-\varphi)\mathbf{1}\{\varphi^{\mathrm{LR}}=1\}$ and $\varphi^{\mathrm{LR}}$ has size $\alpha$ (Part~\ref{lemma:LRcrit_rejprob} of \Cref{lemma:LRcrit}), $\EE_{\mathbf{0}}[\varphi]=\alpha+e-d.$ The level constraint then implies $e\le d$. Consider two cases.

First, suppose $d=0$. Then $e=0$, so $\varphi=\varphi^{\mathrm{LR}}$ almost surely under $\boldsymbol{\delta}=\mathbf{0}$. Since $\boldsymbol{\Gamma}$ is positive definite, the laws of $\mathbf{s}$ under different values of $\boldsymbol{\delta}$ are mutually absolutely continuous, so $\varphi=\varphi^{\mathrm{LR}}$ almost surely under every $\boldsymbol{\delta}$ and the two tests have equal power. Second, suppose $d>0$. Using contradiction, also suppose $\EE_{\boldsymbol{\delta}}[\varphi]\ge\EE_{\boldsymbol{\delta}}[\varphi^{\mathrm{LR}}]$ for every $\boldsymbol{\delta}\in\mathcal{D}$. Integrating against $\mathbf{1}\{\boldsymbol{\delta}\in\mathcal{D}\}dQ^{\rho}(\boldsymbol{\delta})$ shows that the weighted average power of $\varphi$ is at least that of $\varphi^{\mathrm{LR}}$ for every $\rho>0$, which contradicts Part~\ref{lemma:gaussadmiss_wap}.
\end{proof}

\begin{proof}[Proof of \Cref{thm:rankdef}]

Let $\mathbf{E}$ and $\mathcal{K}_E$ be as in Section~\ref{subsec:semipar_limitexperiment} so that $\mathrm{vech}(\mathcal{K})=\mathbf{E}'\mathcal{K}_E$. Write $V=\mathrm{col}(\boldsymbol{\Omega})$ and $V^{E}=\mathrm{col}(\boldsymbol{\Omega}^{E})$.

Start with the first part. Under any tangent direction, \Cref{lemma:lan_limit} gives $\mathbf{S}_n\xrightarrow{d}\mathbf{S}\sim\nn(-\tfrac12\boldsymbol{\Omega}\boldsymbol{\lambda},\boldsymbol{\Omega})$, whose mean lies in $V$. Under $P^n_0$, $\widehat{\boldsymbol{\Omega}}\xrightarrow{p}\boldsymbol{\Omega}$ by \Cref{lemma:multivar_consistency_H_Sigma} and $\widehat{\boldsymbol{\Omega}}$ is positive semidefinite with probability approaching one by \Cref{lemma:psd}. By contiguity, \Cref{lemma:lan_limit} implies these properties hold under the local alternative. Since $\boldsymbol{\Omega}$ is cone-definite on $\mathrm{vech}(\mathcal{K})$ by \Cref{ass:cone_def}, the display of Part~\ref{thm:rankdef_power} follows from Part~\ref{lemma:LRcrit_rejprob} of \Cref{lemma:LRcrit}. Taking $\boldsymbol{\lambda}=\mathbf{0}$ gives $\pi^{\mathrm{het}}(\mathbf{0})=\alpha$.

For Part~\ref{thm:rankdef_admissibility}, only directed alternatives $\boldsymbol{\lambda}=\mathbf{E}'\boldsymbol{\nu}$ with $\boldsymbol{\nu}\in\mathcal{K}_E$ enter. At such $\boldsymbol{\lambda}$, the limit $\mathbf{S}$ of Part~\ref{thm:rankdef_power} gives $\mathbf{S}^{E}=\mathbf{E}\mathbf{S}\sim\nn\big(-\tfrac12\boldsymbol{\Omega}^{E}\boldsymbol{\nu},\boldsymbol{\Omega}^{E}\big)$, so $\mathbf{S}^{E}\in V^{E}$ almost surely. By \Cref{lemma:Ereduction}, $\mathrm{LR}_{\mathrm{vech}(\mathcal{K})}(\mathbf{S};\boldsymbol{\Omega})=\mathrm{LR}_{\mathcal{K}_E}(\mathbf{S}^{E};\boldsymbol{\Omega}^{E})$. Applying the same identity to the null draws $\mathbf{S}_0$ gives $c^{\mathcal{K}}_{1-\alpha}=c^{\mathcal{K}_E}_{1-\alpha}(\boldsymbol{\Omega}^{E})$, so $\pi^{\mathrm{het}}(\mathbf{E}'\boldsymbol{\nu})$ is the power at $\boldsymbol{\nu}$ of the reduced heterogeneity test, which rejects when $\mathrm{LR}_{\mathcal{K}_E}(\mathbf{S}^{E};\boldsymbol{\Omega}^{E})>c^{\mathcal{K}_E}_{1-\alpha}(\boldsymbol{\Omega}^{E})$. \Cref{ass:cone_def} implies $\boldsymbol{\nu}'\boldsymbol{\Omega}^{E}\boldsymbol{\nu}>0$ for nonzero $\boldsymbol{\nu}\in\mathcal{K}_E$ since $\mathbf{E}'\boldsymbol{\nu}$ is a nonzero element of $\mathrm{vech}(\mathcal{K})$ and $\boldsymbol{\nu}'\boldsymbol{\Omega}^{E}\boldsymbol{\nu}=(\mathbf{E}'\boldsymbol{\nu})'\boldsymbol{\Omega}(\mathbf{E}'\boldsymbol{\nu})$.

Admissibility is established first for tests of $\mathbf{E}_V\mathbf{S}^{E}$ (the coordinates of $\mathbf{S}^{E}$ in $V^{E}$), whose information $\boldsymbol{\Omega}^{E_V}$ is nonsingular. It is then transferred to tests of $\mathbf{S}^{E}$, to tests of the full score $\mathbf{S}$ (by sufficiency), and finally to level-$\alpha$ test sequences.

Let $\mathbf{E}_V$ be a matrix with orthonormal rows spanning $V^{E}$ so that $\mathbf{E}_V'\mathbf{E}_V$ is the orthogonal projector onto $V^{E}$. Write $\boldsymbol{\Omega}^{E_V}=\mathbf{E}_V\boldsymbol{\Omega}^{E}\mathbf{E}_V'$. Since $\mathbf{S}^{E}\in V^{E}$ almost surely, $\mathbf{E}_V\mathbf{S}^{E}\sim\nn\big(-\tfrac12\boldsymbol{\Omega}^{E_V}\mathbf{E}_V\boldsymbol{\nu},\boldsymbol{\Omega}^{E_V}\big)$ where $\boldsymbol{\Omega}^{E_V}$ is positive definite by Part~\ref{lemma:LRreduce_objects} of \Cref{lemma:LRreduce}. Thus $\mathbf{E}_V\mathbf{S}^{E}$ is a Gaussian shift with nonsingular information and parameter $\mathbf{E}_V\boldsymbol{\nu}$, the setting of \Cref{lemma:gaussadmiss}. Checking hypotheses, $\mathbf{E}_V\mathcal{K}_E$ is a closed convex cone (Part~\ref{lemma:LRreduce_cone} of \Cref{lemma:LRreduce}) with nonempty interior in $\RR^{\mathrm{rank}(\boldsymbol{\Omega}^{E})}$ (Part~\ref{lemma:coercivity_dim} of \Cref{lemma:coercivity}). Part~\ref{lemma:gaussadmiss_admiss} of \Cref{lemma:gaussadmiss} implies that no level-$\alpha$ test of $\mathbf{E}_V\mathbf{S}^{E}$ has power at least that of this test at every $\boldsymbol{\nu}\in\mathcal{K}_E$ with strict inequality at some $\boldsymbol{\nu}$.

Transferring to $\mathbf{S}^{E}$, \Cref{lemma:LRreduce}\ref{lemma:LRreduce_identity} gives $\mathrm{LR}_{\mathcal{K}_E}(\mathbf{S}^{E};\boldsymbol{\Omega}^{E})=\mathrm{LR}_{\mathbf{E}_V\mathcal{K}_E}(\mathbf{E}_V\mathbf{S}^{E};\boldsymbol{\Omega}^{E_V})$ almost surely so the two statistics share their null law and $1-\alpha$ quantile. Since $\mathbf{S}^{E}=\mathbf{E}_V'\mathbf{E}_V\mathbf{S}^{E}$ almost surely, any test $\varphi(\mathbf{S}^{E})$ is almost surely the test $\psi(\mathbf{E}_V\mathbf{S}^{E})$ with $\psi(\mathbf{w})=\varphi(\mathbf{E}_V'\mathbf{w})$ (which has the same level and power). Admissibility therefore holds among all level-$\alpha$ tests of $\mathbf{S}^{E}$.

The transfer from tests of $\mathbf{S}^{E}$ to tests of $\mathbf{S}$ relies on sufficiency of $\mathbf{S}^{E}$ for $\boldsymbol{\nu}$ in the family of laws of $\mathbf{S}$. Fix the alternative $\boldsymbol{\lambda}=\mathbf{E}'\boldsymbol{\nu}$. The law of $\mathbf{S}$ is $\nn(-\tfrac12\boldsymbol{\Omega}\mathbf{E}'\boldsymbol{\nu},\boldsymbol{\Omega})$ where the mean $-\tfrac12\boldsymbol{\Omega}\mathbf{E}'\boldsymbol{\nu}$ lies in $V$. The family is dominated by Lebesgue measure on $V$ with a density proportional to $\exp\big(-\tfrac12(\mathbf{s}+\tfrac12\boldsymbol{\Omega}\mathbf{E}'\boldsymbol{\nu})'\boldsymbol{\Omega}^{+}(\mathbf{s}+\tfrac12\boldsymbol{\Omega}\mathbf{E}'\boldsymbol{\nu})\big)$ for $\mathbf{s}\in V$. Expanding the exponent and using $\boldsymbol{\Omega}\boldsymbol{\Omega}^{+}\mathbf{s}=\mathbf{s}$ for $\mathbf{s}\in V$, $-\tfrac12\big(\mathbf{s}+\tfrac12\boldsymbol{\Omega}\mathbf{E}'\boldsymbol{\nu}\big)'\boldsymbol{\Omega}^{+}\big(\mathbf{s}+\tfrac12\boldsymbol{\Omega}\mathbf{E}'\boldsymbol{\nu}\big) =-\tfrac12\mathbf{s}'\boldsymbol{\Omega}^{+}\mathbf{s}-\tfrac12\boldsymbol{\nu}'\mathbf{E}\mathbf{s}-\tfrac18\boldsymbol{\nu}'\boldsymbol{\Omega}^{E}\boldsymbol{\nu}.$ The density therefore factors as $p_{\boldsymbol{\nu}}(\mathbf{s})\propto a_{\boldsymbol{\nu}}(\mathbf{E}\mathbf{s})\exp\big(-\tfrac12\mathbf{s}'\boldsymbol{\Omega}^{+}\mathbf{s}\big) \text{ where } a_{\boldsymbol{\nu}}(\mathbf{E}\mathbf{s})=\exp\big(-\tfrac12\boldsymbol{\nu}'\mathbf{E}\mathbf{s}-\tfrac18\boldsymbol{\nu}'\boldsymbol{\Omega}^{E}\boldsymbol{\nu}\big)$ and the constant of proportionality is free of $\boldsymbol{\nu}$. The factorization implies $\mathbf{S}^{E}$ is sufficient for $\boldsymbol{\nu}$.

Now let $\varphi(\mathbf{S})$ be an arbitrary level-$\alpha$ test of $\mathbf{S}$ and take $\bar{\varphi}(\mathbf{S}^{E})=\EE[\varphi(\mathbf{S})\mid\mathbf{S}^{E}]$. Then, $\bar{\varphi}$ is a test since $\bar{\varphi}$ has values in $[0,1]$ and is a function of $\mathbf{S}^{E}$ alone from sufficiency. By the law of iterated expectations, its power matches that of $\varphi$, $\EE_{{\boldsymbol{\lambda}}}\big[\varphi(\mathbf{S})\big]=\EE_{{\boldsymbol{\lambda}}}\big[\EE[\varphi(\mathbf{S})\mid\mathbf{S}^{E}]\big]=\EE_{{\boldsymbol{\lambda}}}\big[\bar{\varphi}(\mathbf{S}^{E})\big]\text{ at every }\boldsymbol{\lambda}=\mathbf{E}'\boldsymbol{\nu}.$ Applying the same identity at $\boldsymbol{\nu}=\mathbf{0}$ gives $\EE_{\mathbf{0}}[\bar{\varphi}]=\EE_{\mathbf{0}}[\varphi]\le\alpha$, so $\bar{\varphi}$ inherits the level of $\varphi$.

Consequently, no level-$\alpha$ test $\varphi(\mathbf{S})$ has power at least $\pi^{\mathrm{het}}$ on $\mathbf{E}'\mathcal{K}_E$ with strict inequality somewhere. Otherwise, since $\pi^{\mathrm{het}}(\mathbf{E}'\boldsymbol{\nu})$ is the power of the reduced heterogeneity test at $\boldsymbol{\nu}$ (shown above), $\bar{\varphi}$ would be a level-$\alpha$ test of $\mathbf{S}^{E}$ with power at least that of the reduced heterogeneity test at every $\boldsymbol{\nu}\in\mathcal{K}_E$ and strictly greater at some $\boldsymbol{\nu}$. This contradicts the admissibility just established.

The transfer to level-$\alpha$ sequences is \Cref{lemma:seqenlarge} with $T=\mathbf{E}'\mathcal{K}_E$ and $\pi^{*}=\pi^{\mathrm{het}}$.
\end{proof}

\begin{proof}[Proof of \Cref{cor:power_envelope}]
For any $\mathbf{s}$ and any positive semidefinite $\boldsymbol{\Gamma}$ with $\bar{\boldsymbol{\lambda}}'\boldsymbol{\Gamma}\bar{\boldsymbol{\lambda}}>0$,
\begin{align*}
\mathrm{LR}_{\mathrm{vech}(\mathcal{K})}(\mathbf{s};\boldsymbol{\Gamma})=-\inf_{\tau\ge0}\big[\tau\bar{\boldsymbol{\lambda}}'\mathbf{s}+\tfrac14\tau^{2}\bar{\boldsymbol{\lambda}}'\boldsymbol{\Gamma}\bar{\boldsymbol{\lambda}}\big]=\max\big(0,-\bar{\boldsymbol{\lambda}}'\mathbf{s}/(\bar{\boldsymbol{\lambda}}'\boldsymbol{\Gamma}\bar{\boldsymbol{\lambda}})^{1/2}\big)^{2}.
\end{align*}
For $\alpha<1/2$, the critical value is therefore $z_{1-\alpha}^{2}$, and the heterogeneity test is the one-sided test of Section~\ref{subsec:general_test} applied to $\bar{\boldsymbol{\lambda}}'\mathbf{S}_n$. Part~\ref{thm:rankdef_power} of \Cref{thm:rankdef} implies $\lim_{n\to\infty}\EE_{n^{-1/2},(\mathbf{c}',\boldsymbol{\lambda}')\dot{\boldsymbol{\ell}}+\eta}[\varphi_n^{\mathrm{het}}]=1-\Phi\big(z_{1-\alpha}-\tfrac12(\boldsymbol{\lambda}'\boldsymbol{\Omega}\boldsymbol{\lambda})^{1/2}\big).$

By \Cref{lemma:lf_representation} with $T=\{\kappa\bar{\boldsymbol{\lambda}}:\kappa\ge0\}$, the limsup of the power of any level-$\alpha$ sequence at a tangent direction is, along a subsequence, the power at $\boldsymbol{\lambda}$ of a level-$\alpha$ test of $\mathbf{S}$. By the Neyman--Pearson lemma, the most powerful such test rejects for large $-\boldsymbol{\lambda}'\mathbf{S}$, with power $1-\Phi\big(z_{1-\alpha}-\tfrac12(\boldsymbol{\lambda}'\boldsymbol{\Omega}\boldsymbol{\lambda})^{1/2}\big)$.
\end{proof}

\bibliographystyle{ecta}
\bibliography{references.bib}

@article{Ackerberg2015,
  title = {Identification {{Properties}} of {{Recent Production Function Estimators}}},
  author = {Ackerberg, Daniel A. and Caves, Kevin and Frazer, Garth},
  year = 2015,
  journal = {Econometrica},
  volume = {83},
  number = {6},
  pages = {2411--2451},
  issn = {0012-9682},
  doi = {10.3982/ECTA13408},
  urldate = {2025-03-22},
  copyright = {http://doi.wiley.com/10.1002/tdm\_license\_1.1},
  langid = {english}
}

@article{Ahn1995,
  title = {Efficient Estimation of Models for Dynamic Panel Data},
  author = {Ahn, Seung C. and Schmidt, Peter},
  year = 1995,
  month = jul,
  journal = {Journal of Econometrics},
  volume = {68},
  number = {1},
  pages = {5--27},
  issn = {03044076},
  doi = {10.1016/0304-4076(94)01641-C},
  urldate = {2024-10-18},
  copyright = {https://www.elsevier.com/tdm/userlicense/1.0/},
  langid = {english}
}

@article{Alan2018,
  title = {Income and {{Consumption}}: {{A Micro Semistructural Analysis}} with {{Pervasive Heterogeneity}}},
  shorttitle = {Income and {{Consumption}}},
  author = {Alan, Sule and Browning, Martin and Ejrn{\ae}s, Mette},
  year = 2018,
  month = oct,
  journal = {Journal of Political Economy},
  volume = {126},
  number = {5},
  pages = {1827--1864},
  issn = {0022-3808, 1537-534X},
  doi = {10.1086/699186},
  urldate = {2025-08-26},
  langid = {english}
}

@article{Andrews1987,
  title = {Asymptotic {{Results}} for {{Generalized Wald Tests}}},
  author = {Andrews, Donald W. K.},
  year = 1987,
  month = jun,
  journal = {Econometric Theory},
  volume = {3},
  number = {3},
  pages = {348--358},
  issn = {0266-4666, 1469-4360},
  doi = {10.1017/S0266466600010434},
  urldate = {2026-09-22},
  copyright = {https://www.cambridge.org/core/terms},
  langid = {english}
}

@article{Andrews1994a,
  title = {Optimal {{Tests}} When a {{Nuisance Parameter}} Is {{Present Only Under}} the {{Alternative}}},
  author = {Andrews, Donald W. K. and Ploberger, Werner},
  year = 1994,
  month = nov,
  journal = {Econometrica},
  volume = {62},
  number = {6},
  eprint = {2951753},
  eprinttype = {jstor},
  pages = {1383--1414},
  issn = {00129682},
  doi = {10.2307/2951753},
  urldate = {2024-11-04},
  langid = {english}
}

@article{Andrews1996,
  title = {Admissibility of the {{Likelihood Ratio Test}} When the {{Parameter Space}} Is {{Restricted}} under the {{Alternative}}},
  author = {Andrews, Donald W. K.},
  year = 1996,
  month = may,
  journal = {Econometrica},
  volume = {64},
  number = {3},
  eprint = {2171868},
  eprinttype = {jstor},
  pages = {705--718},
  issn = {00129682},
  doi = {10.2307/2171868},
  urldate = {2025-04-25},
  langid = {english}
}

@article{Andrews2001,
  title = {Testing {{When}} a {{Parameter}} Is on the {{Boundary}} of the {{Maintained Hypothesis}}},
  author = {Andrews, Donald W. K.},
  year = 2001,
  month = may,
  journal = {Econometrica},
  volume = {69},
  number = {3},
  pages = {683--734},
  issn = {0012-9682, 1468-0262},
  doi = {10.1111/1468-0262.00210},
  urldate = {2024-12-16},
  copyright = {http://doi.wiley.com/10.1002/tdm\_license\_1.1},
  langid = {english}
}

@article{Andrews2017,
  title = {Measuring the {{Sensitivity}} of {{Parameter Estimates}} to {{Estimation Moments}}},
  author = {Andrews, Isaiah and Gentzkow, Matthew and Shapiro, Jesse M.},
  year = 2017,
  month = nov,
  journal = {The Quarterly Journal of Economics},
  volume = {132},
  number = {4},
  pages = {1553--1592},
  issn = {0033-5533},
  doi = {10.1093/qje/qjx023},
  urldate = {2021-09-22}
}

@article{Arellano1991,
  title = {Some {{Tests}} of {{Specification}} for {{Panel Data}}: {{Monte Carlo Evidence}} and an {{Application}} to {{Employment Equations}}},
  shorttitle = {Some {{Tests}} of {{Specification}} for {{Panel Data}}},
  author = {Arellano, Manuel and Bond, Stephen},
  year = 1991,
  month = apr,
  journal = {The Review of Economic Studies},
  volume = {58},
  number = {2},
  pages = {277--297},
  issn = {00346527},
  doi = {10.2307/2297968},
  urldate = {2024-02-07},
  langid = {english}
}

@article{Arellano1995,
  title = {Another Look at the Instrumental Variable Estimation of Error-Components Models},
  author = {Arellano, Manuel and Bover, Olympia},
  year = 1995,
  month = jul,
  journal = {Journal of Econometrics},
  volume = {68},
  number = {1},
  pages = {29--51},
  issn = {03044076},
  doi = {10.1016/0304-4076(94)01642-D},
  urldate = {2024-11-13},
  copyright = {https://www.elsevier.com/tdm/userlicense/1.0/},
  langid = {english}
}

@article{Armstrong2021a,
  title = {Sensitivity Analysis Using Approximate Moment Condition Models},
  author = {Armstrong, Timothy B. and Koles{\'a}r, Michal},
  year = 2021,
  journal = {Quantitative Economics},
  volume = {12},
  number = {1},
  pages = {77--108},
  issn = {1759-7323},
  doi = {10.3982/QE1609},
  urldate = {2024-01-10},
  langid = {english}
}

@article{Bartholomew1959,
  title = {A {{Test}} of {{Homogeneity}} for {{Ordered Alternatives}}},
  author = {Bartholomew, D. J.},
  year = 1959,
  month = jun,
  journal = {Biometrika},
  volume = {46},
  number = {1/2},
  eprint = {2332806},
  eprinttype = {jstor},
  pages = {36--48},
  issn = {00063444},
  doi = {10.2307/2332806},
  urldate = {2025-10-01}
}

@article{Blundell1998a,
  title = {Initial Conditions and Moment Restrictions in Dynamic Panel Data Models},
  author = {Blundell, Richard and Bond, Stephen},
  year = 1998,
  journal = {Journal of Econometrics},
  volume = {87},
  number = {1},
  pages = {115--143},
  langid = {english}
}

@article{Blundell2000,
  title = {{{GMM Estimation}} with Persistent Panel Data: An Application to Production Functions},
  shorttitle = {{{GMM Estimation}} with Persistent Panel Data},
  author = {Blundell, Richard and Bond, Stephen},
  year = 2000,
  month = jan,
  journal = {Econometric Reviews},
  volume = {19},
  number = {3},
  pages = {321--340},
  issn = {0747-4938, 1532-4168},
  doi = {10.1080/07474930008800475},
  urldate = {2025-03-22},
  langid = {english}
}

@article{Bonhomme2015,
  title = {Grouped {{Patterns}} of {{Heterogeneity}} in {{Panel Data}}},
  shorttitle = {Grouped {{Patterns}} of {{Heterogeneity}} in {{Panel Data}}},
  author = {Bonhomme, St{\'e}phane and Manresa, Elena},
  year = 2015,
  month = may,
  journal = {Econometrica},
  volume = {83},
  number = {3},
  pages = {1147--1184},
  issn = {00129682},
  doi = {10.3982/ECTA11319},
  urldate = {2022-02-24},
  langid = {english}
}

@article{Bonhomme2019,
  title = {A {{Distributional Framework}} for {{Matched Employer Employee Data}}},
  author = {Bonhomme, St{\'e}phane and Lamadon, Thibaut and Manresa, Elena},
  year = 2019,
  journal = {Econometrica},
  volume = {87},
  number = {3},
  pages = {699--739},
  issn = {0012-9682},
  doi = {10.3982/ECTA15722},
  urldate = {2023-04-18},
  langid = {english}
}

@article{Bonhomme2022,
  title = {Minimizing Sensitivity to Model Misspecification},
  author = {Bonhomme, St{\'e}phane and Weidner, Martin},
  year = 2022,
  journal = {Quantitative Economics},
  volume = {13},
  number = {3},
  pages = {907--954},
  issn = {1759-7323},
  doi = {10.3982/QE1930},
  urldate = {2025-10-01},
  copyright = {http://creativecommons.org/licenses/by-nc/4.0/},
  langid = {english}
}

@incollection{Browning2007,
  title = {Heterogeneity and {{Microeconometrics Modeling}}},
  booktitle = {Advances in {{Economics}} and {{Econometrics}}},
  author = {Browning, Martin and Carro, Jesus},
  editor = {Blundell, Richard and Newey, Whitney and Persson, Torsten},
  year = 2007,
  pages = {47--74},
  publisher = {Cambridge University Press},
  address = {Cambridge},
  doi = {10.1017/CBO9780511607547.004},
  urldate = {2026-10-02},
  isbn = {978-0-511-60754-7},
  langid = {english}
}

@article{Browning2010,
  title = {Modelling {{Income Processes}} with {{Lots}} of {{Heterogeneity}}},
  author = {Browning, Martin and Ejrn{\ae}s, Mette and Alvarez, Javier},
  year = 2010,
  month = oct,
  journal = {The Review of Economic Studies},
  volume = {77},
  number = {4},
  pages = {1353--1381},
  issn = {00346527},
  doi = {10.1111/j.1467-937X.2010.00612.x},
  urldate = {2024-09-06},
  langid = {english}
}

@article{Carroll1997,
  title = {The Nature of Precautionary Wealth},
  author = {Carroll, Christopher D. and Samwick, Andrew A.},
  year = 1997,
  month = sep,
  journal = {Journal of Monetary Economics},
  volume = {40},
  number = {1},
  pages = {41--71},
  issn = {03043932},
  doi = {10.1016/S0304-3932(97)00036-6},
  urldate = {2025-10-07},
  langid = {english}
}

@article{Chant1974,
  title = {On Asymptotic Tests of Composite Hypotheses in Nonstandard Conditions},
  author = {Chant, D.},
  year = 1974,
  journal = {Biometrika},
  volume = {61},
  number = {2},
  pages = {291--298},
  issn = {0006-3444, 1464-3510},
  doi = {10.1093/biomet/61.2.291},
  urldate = {2025-10-01},
  langid = {english}
}

@article{Chernoff1954,
  title = {On the {{Distribution}} of the {{Likelihood Ratio}}},
  author = {Chernoff, Herman},
  year = 1954,
  month = sep,
  journal = {The Annals of Mathematical Statistics},
  volume = {25},
  number = {3},
  pages = {573--578},
  issn = {0003-4851},
  doi = {10.1214/aoms/1177728725},
  urldate = {2025-10-01},
  langid = {english}
}

@article{Chesher1984,
  title = {Testing for {{Neglected Heterogeneity}}},
  author = {Chesher, Andrew},
  year = 1984,
  month = jul,
  journal = {Econometrica},
  volume = {52},
  number = {4},
  eprint = {1911188},
  eprinttype = {jstor},
  pages = {865--872},
  issn = {00129682},
  doi = {10.2307/1911188},
  urldate = {2024-03-07},
  langid = {english}
}

@article{Conesa2009,
  title = {Taxing {{Capital}}? {{Not}} a {{Bad Idea After All}}!},
  shorttitle = {Taxing {{Capital}}?},
  author = {Conesa, Juan Carlos and Kitao, Sagiri and Krueger, Dirk},
  year = 2009,
  month = feb,
  journal = {American Economic Review},
  volume = {99},
  number = {1},
  pages = {25--48},
  issn = {0002-8282},
  doi = {10.1257/aer.99.1.25},
  urldate = {2025-08-18},
  langid = {english}
}

@article{Constantinides1996a,
  title = {Asset {{Pricing}} with {{Heterogeneous Consumers}}},
  author = {Constantinides, George M. and Duffie, Darrell},
  year = 1996,
  month = apr,
  journal = {Journal of Political Economy},
  volume = {104},
  number = {2},
  pages = {219--240},
  issn = {0022-3808, 1537-534X},
  doi = {10.1086/262023},
  urldate = {2025-08-18},
  langid = {english}
}

@article{Elliott1996,
  title = {Efficient {{Tests}} for an {{Autoregressive Unit Root}}},
  author = {Elliott, Graham and Rothenberg, Thomas J. and Stock, James H},
  year = 1996,
  journal = {Econometrica},
  volume = {64},
  number = {4},
  pages = {813--836},
  langid = {english}
}

@misc{Evdokimov2023,
  title = {Simple {{Estimation}} of {{Semiparametric Models}} with {{Measurement Errors}}},
  author = {Evdokimov, Kirill S. and Zeleneev, Andrei},
  year = 2023,
  publisher = {arXiv},
  doi = {10.48550/ARXIV.2306.14311},
  urldate = {2025-09-04},
  copyright = {arXiv.org perpetual, non-exclusive license},
  howpublished = {Working Paper, arXiv:2306.14311}
}

@article{Gandhi2020,
  title = {On the {{Identification}} of {{Gross Output Production Functions}}},
  author = {Gandhi, Amit and Navarro, Salvador and Rivers, David A.},
  year = 2020,
  month = aug,
  journal = {Journal of Political Economy},
  volume = {128},
  number = {8},
  pages = {2973--3016},
  issn = {0022-3808, 1537-534X},
  doi = {10.1086/707736},
  urldate = {2025-08-01},
  langid = {english}
}

@article{Gu2016,
  title = {Neyman's {{C}}({$\alpha$}) {{Test}} for {{Unobserved Heterogeneity}}},
  author = {Gu, Jiaying},
  year = 2016,
  month = dec,
  journal = {Econometric Theory},
  volume = {32},
  number = {6},
  pages = {1483--1522},
  issn = {0266-4666, 1469-4360},
  doi = {10.1017/S0266466615000249},
  urldate = {2024-09-03},
  copyright = {https://www.cambridge.org/core/terms},
  langid = {english}
}

@article{Gu2017,
  title = {Unobserved {{Heterogeneity}} in {{Income Dynamics}}: {{An Empirical Bayes Perspective}}},
  author = {Gu, Jiaying and Koenker, Roger},
  year = 2017,
  month = jan,
  journal = {Journal of Business \& Economic Statistics},
  volume = {35},
  number = {1},
  pages = {1--16},
  langid = {english}
}

@article{Guvenen2009,
  title = {An Empirical Investigation of Labor Income Processes},
  author = {Guvenen, Fatih},
  year = 2009,
  month = jan,
  journal = {Review of Economic Dynamics},
  volume = {12},
  number = {1},
  pages = {58--79},
  issn = {10942025},
  doi = {10.1016/j.red.2008.06.004},
  urldate = {2024-09-04},
  copyright = {https://www.elsevier.com/tdm/userlicense/1.0/},
  langid = {english}
}

@article{Guvenen2021a,
  title = {What {{Do Data}} on {{Millions}} of {{U}}.{{S}}. {{Workers Reveal About Lifecycle Earnings Dynamics}}?},
  author = {Guvenen, Fatih and Karahan, Fatih and Ozkan, Serdar and Song, Jae},
  year = 2021,
  journal = {Econometrica},
  volume = {89},
  number = {5},
  pages = {2303--2339},
  issn = {0012-9682},
  doi = {10.3982/ECTA14603},
  urldate = {2024-09-04},
  langid = {english}
}

@article{Hahn2014,
  title = {Neglected Heterogeneity in Moment Condition Models},
  author = {Hahn, Jinyong and Newey, Whitney K. and Smith, Richard J.},
  year = 2014,
  month = jan,
  journal = {Journal of Econometrics},
  volume = {178},
  pages = {86--100},
  issn = {03044076},
  doi = {10.1016/j.jeconom.2013.08.009},
  urldate = {2024-09-03},
  langid = {english}
}

@article{Hansen1994,
  title = {Autoregressive {{Conditional Density Estimation}}},
  author = {Hansen, Bruce E.},
  year = 1994,
  month = aug,
  journal = {International Economic Review},
  volume = {35},
  number = {3},
  eprint = {2527081},
  eprinttype = {jstor},
  pages = {705--730},
  issn = {00206598},
  doi = {10.2307/2527081},
  urldate = {2024-09-26},
  langid = {english}
}

@article{Heathcote2010a,
  title = {The {{Macroeconomic Implications}} of {{Rising Wage Inequality}} in the {{United States}}},
  author = {Heathcote, Jonathan and Storesletten, Kjetil and Violante, Giovanni L.},
  year = 2010,
  month = aug,
  journal = {Journal of Political Economy},
  volume = {118},
  number = {4},
  pages = {681--722},
  publisher = {The University of Chicago Press},
  issn = {0022-3808},
  doi = {10.1086/656632},
  urldate = {2021-09-01}
}

@article{Heckman2001,
  title = {Micro {{Data}}, {{Heterogeneity}}, and the {{Evaluation}} of {{Public Policy}}: {{Nobel Lecture}}},
  shorttitle = {Micro {{Data}}, {{Heterogeneity}}, and the {{Evaluation}} of {{Public Policy}}},
  author = {Heckman, James J.},
  year = 2001,
  month = aug,
  journal = {Journal of Political Economy},
  volume = {109},
  number = {4},
  pages = {673--748},
  issn = {0022-3808, 1537-534X},
  doi = {10.1086/322086},
  urldate = {2026-10-02},
  langid = {english}
}

@article{Hubbard1994,
  title = {The Importance of Precautionary Motives in Explaining Individual and Aggregate Saving},
  author = {Hubbard, R. Glenn and Skinner, Jonathan and Zeldes, Stephen P.},
  year = 1994,
  month = jun,
  journal = {Carnegie-Rochester Conference Series on Public Policy},
  volume = {40},
  pages = {59--125},
  issn = {01672231},
  doi = {10.1016/0167-2231(94)90004-3},
  urldate = {2025-10-07},
  langid = {english}
}

@article{Kitamura2013,
  title = {Robustness, {{Infinitesimal Neighborhoods}}, and {{Moment Restrictions}}},
  author = {Kitamura, Yuichi and Otsu, Taisuke and Evdokimov, Kirill S},
  year = 2013,
  journal = {Econometrica},
  volume = {81},
  number = {3},
  pages = {1185--1201},
  issn = {0012-9682},
  doi = {10.3982/ECTA8617},
  urldate = {2025-10-01},
  copyright = {http://doi.wiley.com/10.1002/tdm\_license\_1.1},
  langid = {english}
}

@article{Lee2026,
  title = {Identification and {{Estimation}} of {{Dynamic Random Coefficient Models}}},
  author = {Lee, Wooyong},
  year = 2026,
  month = apr,
  journal = {The Review of Economic Studies},
  eprint = {https://academic.oup.com/restud/advance-article-pdf/doi/10.1093/restud/rdag036/68191238/rdag036.pdf},
  issn = {0034-6527},
  doi = {10.1093/restud/rdag036}
}

@book{Lehmann2022,
  title = {Testing {{Statistical Hypotheses}}},
  author = {Lehmann, E.L. and Romano, Joseph P.},
  year = 2022,
  series = {Springer {{Texts}} in {{Statistics}}},
  edition = {4},
  publisher = {Springer Cham}
}

@article{Levinsohn2003,
  title = {Estimating {{Production Functions Using Inputs}} to {{Control}} for {{Unobservables}}},
  author = {Levinsohn, James and Petrin, Amil},
  year = 2003,
  month = apr,
  journal = {The Review of Economic Studies},
  volume = {70},
  number = {2},
  pages = {317--341},
  issn = {0034-6527, 1467-937X},
  doi = {10.1111/1467-937X.00246},
  urldate = {2025-08-06},
  langid = {english}
}

@article{Lindsay1995,
  title = {Mixture {{Models}}: {{Theory}}, {{Geometry}} and {{Applications}}},
  author = {Lindsay, Bruce G.},
  year = 1995,
  journal = {NSF-CBMS Regional Conference Series in Probability and Statistics},
  volume = {5},
  eprint = {4153184},
  eprinttype = {jstor},
  pages = {i-163},
  publisher = {Institute of Mathematical Statistics},
  issn = {19355920, 23290978},
  urldate = {2024-09-02}
}

@article{MaCurdy1982,
  title = {The Use of Time Series Processes to Model the Error Structure of Earnings in a Longitudinal Data Analysis},
  author = {MaCurdy, Thomas E.},
  year = 1982,
  month = jan,
  journal = {Journal of Econometrics},
  volume = {18},
  number = {1},
  pages = {83--114},
  issn = {03044076},
  doi = {10.1016/0304-4076(82)90096-3},
  urldate = {2024-09-17},
  copyright = {https://www.elsevier.com/tdm/userlicense/1.0/},
  langid = {english}
}

@article{Monahan1984,
  title = {A {{Note}} on {{Enforcing Stationarity}} in {{Autoregressive-Moving Average Models}}},
  author = {Monahan, John F},
  year = 1984,
  month = aug,
  journal = {Biometrika},
  volume = {71},
  number = {2},
  pages = {403--404},
  publisher = {Oxford University Press},
  langid = {english}
}

@incollection{Newey1994,
  title = {Large Sample Estimation and Hypothesis Testing},
  booktitle = {Handbook of {{Econometrics}}},
  author = {Newey, Whitney K. and McFadden, Daniel},
  year = 1994,
  month = jan,
  volume = {4},
  pages = {2111--2245},
  publisher = {Elsevier},
  doi = {10.1016/S1573-4412(05)80005-4},
  urldate = {2021-09-02},
  langid = {english}
}

@incollection{Neyman1959,
  title = {Optimal Asymptotic Tests of Composite Statistical Hypotheses},
  booktitle = {Probability and {{Statistics}}, the {{Harald Cram\'er Volume}}},
  author = {Neyman, Jerzy},
  editor = {Grenander, Ulf},
  year = 1959,
  pages = {213--234},
  publisher = {John Wiley \& Sons},
  address = {New York}
}

@article{Olley1996,
  title = {The {{Dynamics}} of {{Productivity}} in the {{Telecommunications Equipment Industry}}},
  author = {Olley, G. Steven and Pakes, Ariel},
  year = 1996,
  month = nov,
  journal = {Econometrica},
  volume = {64},
  number = {6},
  eprint = {2171831},
  eprinttype = {jstor},
  pages = {1263--1297},
  issn = {00129682},
  doi = {10.2307/2171831},
  urldate = {2025-05-13}
}

@article{Ottonello2020a,
  title = {Financial {{Heterogeneity}} and the {{Investment Channel}} of {{Monetary Policy}}},
  author = {Ottonello, Pablo and Winberry, Thomas},
  year = 2020,
  journal = {Econometrica},
  volume = {88},
  number = {6},
  pages = {2473--2502},
  issn = {0012-9682},
  doi = {10.3982/ECTA15949},
  urldate = {2024-01-25},
  langid = {english}
}

@article{Perlman1969,
  title = {One-{{Sided Testing Problems}} in {{Multivariate Analysis}}},
  author = {Perlman, Michael D.},
  year = 1969,
  month = apr,
  journal = {The Annals of Mathematical Statistics},
  volume = {40},
  number = {2},
  pages = {549--567},
  issn = {0003-4851},
  doi = {10.1214/aoms/1177697723},
  urldate = {2025-10-01},
  langid = {english}
}

@article{Pesaran1995,
  title = {Estimating Long-Run Relationships from Dynamic Heterogeneous Panels},
  author = {Pesaran, M.Hashem and Smith, Ron},
  year = 1995,
  month = jul,
  journal = {Journal of Econometrics},
  volume = {68},
  number = {1},
  pages = {79--113},
  issn = {03044076},
  doi = {10.1016/0304-4076(94)01644-F},
  urldate = {2024-01-11},
  langid = {english}
}

@article{Pesaran2024a,
  title = {Heterogeneous Autoregressions in Short {{T}} Panel Data Models},
  author = {Pesaran, M. Hashem and Yang, Liying},
  year = 2024,
  month = nov,
  journal = {Journal of Applied Econometrics},
  volume = {39},
  number = {7},
  pages = {1359--1378},
  issn = {0883-7252, 1099-1255},
  doi = {10.1002/jae.3085},
  urldate = {2026-12-18},
  langid = {english}
}

@incollection{Pollard2013,
  title = {A Note on Insufficiency and the Preservation of {{Fisher}} Information},
  booktitle = {From {{Probability}} to {{Statistics}} and {{Back}}: {{High-Dimensional Models}} and {{Processes}} -- {{A Festschrift}} in {{Honor}} of {{Jon A}}. {{Wellner}}},
  author = {Pollard, David},
  editor = {Banerjee, M. and Bunea, F. and Huang, J. and Koltchinskii, V. and Maathuis, M. H.},
  year = 2013,
  series = {Institute of {{Mathematical Statistics Collections}}},
  number = {9},
  pages = {266--275},
  publisher = {Institute of Mathematical Statistics},
  address = {Beachwood, Ohio, USA},
  doi = {10.1214/12-IMSCOLL919},
  urldate = {2026-11-04},
  isbn = {978-0-940600-83-6},
  langid = {english}
}

@article{Praestgaard2012,
  title = {A Note on the Power Superiority of the Restricted Likelihood Ratio Test},
  author = {Praestgaard, Jens},
  year = 2012,
  month = feb,
  journal = {Journal of Multivariate Analysis},
  volume = {104},
  number = {1},
  pages = {1--15},
  issn = {0047259X},
  doi = {10.1016/j.jmva.2011.04.004},
  urldate = {2026-11-06},
  copyright = {https://www.elsevier.com/tdm/userlicense/1.0/},
  langid = {english}
}

@article{Rao1972,
  title = {Generalized Inverse of a Matrix and Its Applications},
  author = {Rao, C Radhakrishna and Mitra, Sujit Kumar},
  year = 1972,
  journal = {Proceedings of the Sixth Berkeley Symposium on Mathematical Statistics and Probability},
  series = {Theory of {{Statistics}}},
  volume = {1},
  pages = {601--620},
  langid = {english}
}

@book{Robertson1988,
  title = {Order {{Restricted Statistical Inference}}},
  author = {Robertson, Tim and Wright, F.T. and Dykstra, Richard},
  year = 1988,
  publisher = {Wiley},
  isbn = {978-0-471-91787-8}
}

@article{Silvapulle1995,
  title = {A {{Score Test}} against {{One-Sided Alternatives}}},
  author = {Silvapulle, Mervyn J. and Silvapulle, Paramsothy},
  year = 1995,
  month = mar,
  journal = {Journal of the American Statistical Association},
  volume = {90},
  number = {429},
  pages = {342--349},
  issn = {0162-1459, 1537-274X},
  doi = {10.1080/01621459.1995.10476518},
  urldate = {2024-11-15},
  langid = {english}
}

@book{Silvapulle2001,
  title = {Constrained {{Statistical Inference}}: {{Inequality}}, {{Order}}, and {{Shape Restrictions}}},
  author = {Silvapulle, Mervyn J. and Sen, Pranab K.},
  year = 2005,
  series = {Wiley {{Series}} in {{Probability}} and {{Statistics}}},
  publisher = {John Wiley \& Sons}
}

@article{Staiger1997,
  title = {Instrumental {{Variables Regression}} with {{Weak Instruments}}},
  author = {Staiger, Douglas and Stock, James H.},
  year = 1997,
  journal = {Econometrica},
  volume = {65},
  number = {3},
  eprint = {2171753},
  eprinttype = {jstor},
  pages = {557--586},
  publisher = {[Wiley, Econometric Society]},
  issn = {0012-9682},
  urldate = {2022-01-30}
}

@book{vanderVaart1998,
  title = {Asymptotic {{Statistics}}},
  author = {{van der Vaart}, A.W.},
  year = 1998,
  publisher = {Cambridge University Press}
}

\clearpage
\section{Auxiliary results}
\label{sec:aux}

\subsection{Auxiliary results for Section~\ref{sec:testing}}
\label{subsec:matrix}

Appendix~\ref{subsubsec:pop} records algebraic properties of the population objects $\mathbf{M}$, $\boldsymbol{\Omega}$, $\mathbf{G}$, and $\mathbf{H}$. Appendix~\ref{subsubsec:consistency} establishes consistency of their sample analogues under local heterogeneity. Appendix~\ref{subsubsec:cone} collects results on the cone-constrained likelihood ratio statistic and its critical value. Appendix~\ref{subsubsec:power} compares the power of the heterogeneity, HNS, and $J$ tests in the limit experiment.

\subsubsection{Results on population objects}
\label{subsubsec:pop}

Throughout Appendix~\ref{subsubsec:pop}, $\mathbf{E}$ has full row rank, $\boldsymbol{\Sigma}\succ\mathbf{0}$, and $\mathbf{G}'\boldsymbol{\Sigma}^{-1}\mathbf{G}$ and $\mathbf{G}'\mathbf{W}\mathbf{G}$ are nonsingular, with $\mathbf{W}$ positive semidefinite.

\begin{lemma}
\label{lemma:psd}
$\boldsymbol{\Sigma}^{-1}\mathbf{M} = \mathbf{M}'\boldsymbol{\Sigma}^{-1}\mathbf{M}$, and consequently $\boldsymbol{\Omega}^{E}=\mathbf{E}\mathbf{H}'\boldsymbol{\Sigma}^{-1}\mathbf{M}\mathbf{H}\mathbf{E}'$ satisfies $\boldsymbol{\Omega}^{E}=(\mathbf{M}\mathbf{H}\mathbf{E}')'\boldsymbol{\Sigma}^{-1}\mathbf{M}\mathbf{H}\mathbf{E}'\succeq\mathbf{0}$.
\end{lemma}

\begin{proof}
Matrix $\mathbf{M}$ is idempotent and $\boldsymbol{\Sigma}^{-1}\mathbf{M} = \boldsymbol{\Sigma}^{-1} - \boldsymbol{\Sigma}^{-1}\mathbf{G}(\mathbf{G}'\boldsymbol{\Sigma}^{-1}\mathbf{G})^{-1}\mathbf{G}'\boldsymbol{\Sigma}^{-1}$ is symmetric. Then, $\mathbf{M}'\boldsymbol{\Sigma}^{-1}\mathbf{M} = (\boldsymbol{\Sigma}^{-1}\mathbf{M})'\mathbf{M} = \boldsymbol{\Sigma}^{-1}\mathbf{M}\mathbf{M} = \boldsymbol{\Sigma}^{-1}\mathbf{M}.$ Substituting yields the factorization, which is positive semidefinite since $\boldsymbol{\Sigma}\succ\mathbf{0}$.
\end{proof}

\begin{lemma}
$\boldsymbol{\Sigma}^{-1}\mathbf{M}$ is a reflexive $g$-inverse of $\mathbf{M}\boldsymbol{\Sigma}\mathbf{M}'$.
\label{lemma:ginverse_S}
\end{lemma}
\begin{proof}
$\mathbf{M}\boldsymbol{\Sigma} = \boldsymbol{\Sigma} - \mathbf{G}(\mathbf{G'}\boldsymbol{\Sigma}^{-1} \mathbf{G})^{-1}\mathbf{G}' = \mathbf{M}\boldsymbol{\Sigma}\mathbf{M}'$. Then, from idempotency of $\mathbf{M}$ and $\mathbf{M}'\boldsymbol{\Sigma}^{-1}\mathbf{M}=\boldsymbol{\Sigma}^{-1}\mathbf{M}$ (\Cref{lemma:psd}), the $g$-inverse and reflexive properties hold: $(\mathbf{M}\boldsymbol{\Sigma}\mathbf{M}')\boldsymbol{\Sigma}^{-1}\mathbf{M}(\mathbf{M}\boldsymbol{\Sigma}\mathbf{M}')=\mathbf{M}\boldsymbol{\Sigma}$ and $(\boldsymbol{\Sigma}^{-1}\mathbf{M})(\mathbf{M}\boldsymbol{\Sigma}\mathbf{M}')(\boldsymbol{\Sigma}^{-1}\mathbf{M})=\boldsymbol{\Sigma}^{-1}\mathbf{M}$.
\end{proof}

\begin{proposition}

$\mathbf{M}_{\mathbf{W}}'(\mathbf{M}_{\mathbf{W}}\boldsymbol{\Sigma}\mathbf{M}_{\mathbf{W}}')^{+}\mathbf{M}_{\mathbf{W}}$ is invariant to the choice of $\mathbf{W}$.

\label{prop:colMG}
\end{proposition}
\begin{proof}
Begin by showing $\mathrm{col}(\mathbf{M}_{\mathbf{W}}') = \mathrm{null}(\mathbf{G}')$, which would imply that the row space of $\mathbf{M}_{\mathbf{W}}$ does not depend on $\mathbf{W}$. Define the projection matrix $\mathbf{P_W} = \mathbf{G(G'WG)}^{-1}\mathbf{G'W}$. Then, $\mathbf{M}_{\mathbf{W}}'=\mathbf{I}-\mathbf{P_W}'$ with $\mathbf{P_W}'$ idempotent so $\mathrm{col}(\mathbf{M}_{\mathbf{W}}')=\mathrm{null}(\mathbf{P_W}')$. It suffices to show that $\mathrm{null}(\mathbf{P_W}')=\mathrm{null}(\mathbf{G}')$. Consider $\mathbf{x}$ such that $\mathbf{P_W'x} = \mathbf{0}$. Since $\mathbf{G'WG}$ is invertible, $\mathbf{WG(G'WG)}^{-1}\mathbf{G}' \mathbf{x} = \mathbf{0}$ so $\mathbf{G'x} = \mathbf{0}.$ Now consider $\mathbf{x}$ such that $\mathbf{G'x} = \mathbf{0}$. Then $\mathbf{P_W'x}=0$. Hence, $\mathrm{null}(\mathbf{P_W}') = \mathrm{null}(\mathbf{G}')$ and $\mathrm{col}(\mathbf{M}_{\mathbf{W}}') = \mathrm{null}(\mathbf{G}')$. Since $\mathrm{col}(\mathbf{M}_{\mathbf{W}}')$ is invariant to the choice of weight matrix, Theorem 4.8 of \citet{Rao1972} implies $\mathbf{M}_{\mathbf{W}}'(\mathbf{M}_{\mathbf{W}}\boldsymbol{\Sigma}\mathbf{M}_{\mathbf{W}}')^{+}\mathbf{M}_{\mathbf{W}}$ is invariant to $\mathbf{W}$.
\end{proof}

\begin{proposition}
\label{prop:lm}\emergencystretch=2em
For the matrix $\mathbf{H}$ of Section~\ref{subsec:setup} and a symmetric matrix $\boldsymbol{\Lambda}$, let $\mathbf{X} \sim \nn(-\tfrac12 \mathbf{M}_{\mathbf{W}} \mathbf{H} \mathrm{vech}(\boldsymbol{\Lambda}), \mathbf{M}_{\mathbf{W}}\boldsymbol{\Sigma}\mathbf{M}_{\mathbf{W}}')$. Then, with probability one, $\mathbf{E}(\mathbf{M_WH})'(\mathbf{M}_{\mathbf{W}}\boldsymbol{\Sigma}\mathbf{M}_{\mathbf{W}}')^{+}\mathbf{X}=\mathbf{E}\mathbf{H}'\boldsymbol{\Sigma}^{-1}\mathbf{M}\mathbf{X}\sim\nn(-\tfrac12\mathbf{E}\boldsymbol{\Omega}\mathrm{vech}(\boldsymbol{\Lambda}),\boldsymbol{\Omega}^{E})$, where $\boldsymbol{\Omega}=\mathbf{H}'\boldsymbol{\Sigma}^{-1}\mathbf{MH}$ and $\boldsymbol{\Omega}^{E}=\mathbf{E}\boldsymbol{\Omega}\mathbf{E}'$.

\end{proposition}
\begin{proof}
Two preliminary facts. First, $\mathbf{MG}=\mathbf{0}$ from the definition of $\mathbf{M}$, so $\mathbf{M}\mathbf{M}_{\mathbf{W}}=\mathbf{M}-\mathbf{MG}(\mathbf{G'WG})^{-1}\mathbf{G'W}=\mathbf{M}$. Second, the mean of $\mathbf{X}$ and the column space of $\mathbf{M}_{\mathbf{W}}\boldsymbol{\Sigma}\mathbf{M}_{\mathbf{W}}'$ both lie in $\mathrm{col}(\mathbf{M}_{\mathbf{W}})$, so $\mathbf{X}\in\mathrm{col}(\mathbf{M}_{\mathbf{W}})$ with probability one. Since $\mathbf{M}_{\mathbf{W}}$ is idempotent, $\mathbf{M}_{\mathbf{W}}\mathbf{X}=\mathbf{X}$ with probability one.

For the equality, substitute $\mathbf{X}=\mathbf{M}_{\mathbf{W}}\mathbf{X}$, so $(\mathbf{M_WH})'(\mathbf{M}_{\mathbf{W}}\boldsymbol{\Sigma}\mathbf{M}_{\mathbf{W}}')^{+}\mathbf{X} \linebreak= \mathbf{H}'\mathbf{M}_{\mathbf{W}}'(\mathbf{M}_{\mathbf{W}}\boldsymbol{\Sigma}\mathbf{M}_{\mathbf{W}}')^{+}\mathbf{M}_{\mathbf{W}}\mathbf{X}.$ By \Cref{prop:colMG}, the sandwiched matrix \linebreak$\mathbf{M}_{\mathbf{W}}'(\mathbf{M}_{\mathbf{W}}\boldsymbol{\Sigma}\mathbf{M}_{\mathbf{W}}')^{+}\mathbf{M}_{\mathbf{W}}$ does not depend on $\mathbf{W}$. In addition, $\mathbf{M}_{\mathbf{W}}'(\mathbf{M}_{\mathbf{W}}\boldsymbol{\Sigma}\mathbf{M}_{\mathbf{W}}')^{+}\mathbf{M}_{\mathbf{W}}$ is also invariant to the choice of generalized inverse. With $\mathbf{C}=\mathbf{M}_{\mathbf{W}}\boldsymbol{\Sigma}^{1/2}$, it equals $\boldsymbol{\Sigma}^{-1/2}\mathbf{C}'(\mathbf{C}\mathbf{C}')^{-}\mathbf{C}\boldsymbol{\Sigma}^{-1/2}$ where $\mathbf{C}'(\mathbf{C}\mathbf{C}')^{-}\mathbf{C}$ is invariant to the choice of $g$-inverse. Evaluating at $\mathbf{W}=\boldsymbol{\Sigma}^{-1}$ with the reflexive $g$-inverse $\boldsymbol{\Sigma}^{-1}\mathbf{M}$ of \Cref{lemma:ginverse_S} and using idempotency of $\mathbf{M}$ and \Cref{lemma:psd}, $\mathbf{M}'(\boldsymbol{\Sigma}^{-1}\mathbf{M})\mathbf{M} = \mathbf{M}'\boldsymbol{\Sigma}^{-1}\mathbf{M} = \boldsymbol{\Sigma}^{-1}\mathbf{M}.$ Premultiplying by $\mathbf{E}$ gives the equality with probability one. Thus, $\mathbf{E}\mathbf{H}'\boldsymbol{\Sigma}^{-1}\mathbf{M}\mathbf{X}$ is Gaussian with mean $-\tfrac12\mathbf{E}\boldsymbol{\Omega}\mathrm{vech}(\boldsymbol{\Lambda})$ and variance $\boldsymbol{\Omega}^{E}.$
\end{proof}

\begin{lemma}
\label{lemma:moment_chainrule}

Impose Assumptions~\ref{ass:multi_smooth_general}, \ref{ass:NM}, and \ref{ass:multi_regularity}. Then,
\begin{enumerate}[label=(\roman*), ref=(\roman*),widest=ii]
\item\label{lemma:moment_chainrule_grad} $\EE\Big[\frac{\partial g_r(\mathbf{x}_i, \mathbf{y}_i^0; \boldsymbol{\theta}^*)}{\partial \mathbf{y}'} \frac{\partial \mathbf{f} (\mathbf{x}_i, \boldsymbol{\varepsilon}_i; \boldsymbol{\theta}^*)}{\partial \boldsymbol{\theta}'}\Big] = -\EE\Big[\frac{\partial g_r(\mathbf{x}_i, \mathbf{y}_i^0;\boldsymbol{\theta}^*)}{\partial \boldsymbol{\theta}'} \Big]$.
\item\label{lemma:moment_chainrule_hess} $ \EE\Bigl[\frac{\partial^2}{\partial \boldsymbol{\tau} \partial \boldsymbol{\tau}'} g_r(\mathbf{x}_i, \mathbf{f}(\mathbf{x}_i, \boldsymbol{\varepsilon}_i; \boldsymbol{\tau}); \boldsymbol{\theta}^*) \Bigr]\Big|_{\boldsymbol{\tau} = \boldsymbol{\theta}^*}= -\Big\{ \EE\Bigl[\frac{\partial^2 g_r(\mathbf{x}_i, \mathbf{y}_i^0; \boldsymbol{\theta}^*)}{\partial \boldsymbol{\theta} \partial \boldsymbol{\theta}'}\Bigr] +$\newline\hspace*{\fill}$\EE\Bigl[\Big(\frac{\partial \mathbf{f}(\mathbf{x}_i, \boldsymbol{\varepsilon}_i; \boldsymbol{\theta}^*)}{\partial \boldsymbol{\theta}'}\Big)' \frac{\partial^2 g_r(\mathbf{x}_i, \mathbf{y}_i^0; \boldsymbol{\theta}^*)}{\partial \mathbf{y} \partial \boldsymbol{\theta}'} \Bigr] + \EE\Bigl[ \Big(\frac{\partial \mathbf{f}(\mathbf{x}_i, \boldsymbol{\varepsilon}_i; \boldsymbol{\theta}^*)}{\partial \boldsymbol{\theta}'}\Big)' \frac{\partial^2 g_r(\mathbf{x}_i, \mathbf{y}_i^0; \boldsymbol{\theta}^*)}{\partial \mathbf{y} \partial \boldsymbol{\theta}'} \Bigr]'\Big\}$.
\end{enumerate}

\end{lemma}
\begin{proof}

Fix $r$ and write $k_r(\boldsymbol{\tau},\boldsymbol{\theta})=g_r(\mathbf{x}_i,\mathbf{f}(\mathbf{x}_i,\boldsymbol{\varepsilon}_i;\boldsymbol{\tau});\boldsymbol{\theta})$, so that $h_r(\mathbf{x}_i,\boldsymbol{\varepsilon}_i;\boldsymbol{\theta})=k_r(\boldsymbol{\theta},\boldsymbol{\theta})$ with $h_r$ as in Assumption~\ref{ass:multi_regularity}\ref{ass:multi_regularity_dominance}. By Equation~\ref{eq:moment_conditions}, $\EE[h_r(\mathbf{x}_i,\boldsymbol{\varepsilon}_i;\boldsymbol{\theta})]=0$ for $\boldsymbol{\theta}\in\nn$. Differentiating once and twice under the integral sign (Assumption~\ref{ass:multi_regularity}\ref{ass:multi_regularity_dominance}) and evaluating at $\boldsymbol{\theta}=\boldsymbol{\theta}^*$, Assumption~\ref{ass:multi_smooth_general} and the chain rule give $\mathbf{0}_{1\times p}=\EE\big[\frac{\partial k_r}{\partial\boldsymbol{\tau}'}+\frac{\partial k_r}{\partial\boldsymbol{\theta}'}\big]$ and $\mathbf{0}_{p\times p}=\EE\big[\frac{\partial^2k_r}{\partial\boldsymbol{\tau}\partial\boldsymbol{\tau}'}+\frac{\partial^2k_r}{\partial\boldsymbol{\tau}\partial\boldsymbol{\theta}'}+\big(\frac{\partial^2k_r}{\partial\boldsymbol{\tau}\partial\boldsymbol{\theta}'}\big)'+\frac{\partial^2k_r}{\partial\boldsymbol{\theta}\partial\boldsymbol{\theta}'}\big]$. All derivatives above are evaluated at $(\boldsymbol{\theta}^*,\boldsymbol{\theta}^*)$. Part~\ref{lemma:moment_chainrule_grad} is the first identity, since $\partial k_r/\partial\boldsymbol{\tau}'=\frac{\partial g_r(\mathbf{x}_i,\mathbf{y}_i^0;\boldsymbol{\theta}^*)}{\partial\mathbf{y}'}\frac{\partial\mathbf{f}(\mathbf{x}_i,\boldsymbol{\varepsilon}_i;\boldsymbol{\theta}^*)}{\partial\boldsymbol{\theta}'}$ and $\partial k_r/\partial\boldsymbol{\theta}'=\partial g_r(\mathbf{x}_i,\mathbf{y}_i^0;\boldsymbol{\theta}^*)/\partial\boldsymbol{\theta}'$. Analogously, Part~\ref{lemma:moment_chainrule_hess} is the second.
\end{proof}

\subsubsection{Consistency of the sample analogues}
\label{subsubsec:consistency}

\begin{lemma}
\label{lemma:ulln_local}
Impose Assumptions~\ref{ass:local}, \ref{ass:multi_smooth_general}, and~\ref{ass:NM}. Let $\mathcal{T}$ be $\boldsymbol{\Theta}$ or $\nn$, and let $\boldsymbol{\psi}(\mathbf{x},\mathbf{y};\boldsymbol{\theta})$ be a vector- or matrix-valued function such that $\boldsymbol{\psi}(\mathbf{x},\mathbf{y}^0;\boldsymbol{\theta})$ is continuous in $\boldsymbol{\theta}$ and $\boldsymbol{\psi}(\mathbf{x},\mathbf{f}(\mathbf{x},\boldsymbol{\varepsilon};\boldsymbol{\tau});\boldsymbol{\theta})$ is continuously differentiable in $\boldsymbol{\tau}$ on $\nn$. Suppose \linebreak $\EE\Big[\sup_{\boldsymbol{\theta}\in\mathcal{T}}\|\boldsymbol{\psi}(\mathbf{x},\mathbf{y}^0;\boldsymbol{\theta})\|\Big]<\infty$ and $\quad\EE\Big[\sup_{\boldsymbol{\theta}\in\mathcal{T},\boldsymbol{\tau}\in\nn}\Big\|\frac{\partial}{\partial\boldsymbol{\tau}'}\boldsymbol{\psi}\big(\mathbf{x},\mathbf{f}(\mathbf{x},\boldsymbol{\varepsilon};\boldsymbol{\tau});\boldsymbol{\theta}\big)\Big\|\Big]<\infty.$ Then $\sup_{\boldsymbol{\theta}\in\mathcal{T}}\big\|\frac1n\sum_{i=1}^n\boldsymbol{\psi}(\mathbf{x}_i,\mathbf{y}_i;\boldsymbol{\theta})-\EE[\boldsymbol{\psi}(\mathbf{x},\mathbf{y}^0;\boldsymbol{\theta})]\big\|\xrightarrow{p}0$.
\end{lemma}
\begin{proof}
Since $\|\mathbf{U}_i\mathbf{s}\|\le B$ and $\nn$ is a closed ball around $\boldsymbol{\theta}^*$, the segment from $\boldsymbol{\theta}^*$ to $\boldsymbol{\theta}^*+\mathbf{U}_i\mathbf{s}n^{-1/4}$ lies in $\nn$ for every $i$ once $n$ is large. The fundamental theorem of calculus in $\boldsymbol{\tau}$ along this segment gives
\begin{align*}
&\sup_{\boldsymbol{\theta}\in\mathcal{T}}\Big\|\frac1n\sum_{i=1}^n\boldsymbol{\psi}(\mathbf{x}_i,\mathbf{y}_i;\boldsymbol{\theta})-\EE[\boldsymbol{\psi}(\mathbf{x},\mathbf{y}^0;\boldsymbol{\theta})]\Big\| \le\sup_{\boldsymbol{\theta}\in\mathcal{T}}\Big\|\frac1n\sum_{i=1}^n\boldsymbol{\psi}(\mathbf{x}_i,\mathbf{y}_i^0;\boldsymbol{\theta})-\EE[\boldsymbol{\psi}(\mathbf{x},\mathbf{y}^0;\boldsymbol{\theta})]\Big\|\\
&\qquad+n^{-1/4}B\,\frac1n\sum_{i=1}^n\sup_{\boldsymbol{\theta}\in\mathcal{T},\boldsymbol{\tau}\in\nn}\Big\|\frac{\partial}{\partial\boldsymbol{\tau}'}\boldsymbol{\psi}\big(\mathbf{x}_i,\mathbf{f}(\mathbf{x}_i,\boldsymbol{\varepsilon}_i;\boldsymbol{\tau});\boldsymbol{\theta}\big)\Big\|.
\end{align*}
The first term after the inequality is $o_p(1)$ by the uniform law of large numbers (from continuity, $\mathcal{T}$ compact, and dominance). The second term is $n^{-1/4}O_p(1)$ by the weak law of large numbers. Both averages are of i.i.d.\ functions of $(\mathbf{x}_i,\boldsymbol{\varepsilon}_i,\mathbf{u}_i)$, whose law does not depend on $n$.
\end{proof}

\begin{proposition}[Consistency of the GMM estimator]

Impose Assumptions~\ref{ass:local}, \ref{ass:multi_smooth_general}, \ref{ass:NM}, and \ref{ass:multi_regularity}. Then $\widehat{\boldsymbol{\theta}} \xrightarrow{p} \boldsymbol{\theta}^*$. \label{prop:multi_consistency}
\end{proposition}
\begin{proof}
Let $\mathbf{g}_0(\boldsymbol{\theta}) = \EE[\mathbf{g}(\mathbf{x}, \mathbf{y}^0; \boldsymbol{\theta})]$ and $Q_0(\boldsymbol{\theta}) = -\mathbf{g}_0(\boldsymbol{\theta})'\mathbf{W}\mathbf{g}_0(\boldsymbol{\theta})$. Throughout, Assumption~\ref{ass:multi_smooth_general} allows for differentiability of $\mathbf{g}$ and $\mathbf{f}$.

\Cref{lemma:ulln_local} with $\boldsymbol{\psi}=\mathbf{g}$ and $\mathcal{T}=\boldsymbol{\Theta}$ gives $\sup_{\boldsymbol{\theta}\in\boldsymbol{\Theta}}\|\frac1n\sum_{i=1}^n\mathbf{g}(\mathbf{x}_i,\mathbf{y}_i;\boldsymbol{\theta})-\mathbf{g}_0(\boldsymbol{\theta})\|\xrightarrow{p}0$. Its two conditions are Assumption~\ref{ass:NM}\ref{ass:NM_gfinite} and Assumption~\ref{ass:multi_regularity}\ref{ass:multi_regularity_tau}. Since $\boldsymbol{\Theta}$ is compact, the desired result follows from applying the arguments of Theorem 2.1 of \citet{Newey1994} with $\mathbf{g}_0(\boldsymbol{\theta})$.
\end{proof}

\begin{lemma}[Uniform convergence of the sample Jacobian]
\label{lemma:jacobian_uniform}
Impose Assumptions~\ref{ass:local}, \ref{ass:multi_smooth_general}, \ref{ass:NM}, and \ref{ass:multi_regularity}, and let $\widehat{\mathbf{G}}(\boldsymbol{\theta})=\frac{1}{n}\sum_{i=1}^n\frac{\partial}{\partial\boldsymbol{\theta}'}\mathbf{g}(\mathbf{x}_i,\mathbf{y}_i;\boldsymbol{\theta})$. Then $\sup_{\boldsymbol{\theta}\in\nn}\|\widehat{\mathbf{G}}(\boldsymbol{\theta})-\EE[\frac{\partial}{\partial\boldsymbol{\theta}'}\mathbf{g}(\mathbf{x},\mathbf{y}^0;\boldsymbol{\theta})]\|\linebreak\xrightarrow{p}0$. In particular, $\widehat{\mathbf{G}}(\check{\boldsymbol{\theta}})\xrightarrow{p}\mathbf{G}$ for any $\check{\boldsymbol{\theta}}\xrightarrow{p}\boldsymbol{\theta}^*$.
\end{lemma}
\begin{proof}

\Cref{lemma:ulln_local} with $\boldsymbol{\psi}=\partial g_r/\partial\boldsymbol{\theta}$ for each $r$ and $\mathcal{T}=\nn$ gives the uniform convergence. Its two conditions are Assumption~\ref{ass:NM}\ref{ass:NM_jac_finite} and Assumption~\ref{ass:multi_regularity}\ref{ass:multi_regularity_Dtau}. The final claim follows from the uniform convergence, continuity of $\EE[\frac{\partial}{\partial\boldsymbol{\theta}'}\mathbf{g}(\mathbf{x},\mathbf{y}^0;\boldsymbol{\theta})]$ in $\boldsymbol{\theta}$ on $\nn$ (dominated convergence under Assumption~\ref{ass:NM}\ref{ass:NM_jac_finite}), and $\check{\boldsymbol{\theta}}\in\nn$ with probability approaching one.
\end{proof}

\begin{lemma}
\label{lemma:multivar_consistency_H_Sigma}
Impose Assumptions~\ref{ass:local}, \ref{ass:multi_smooth_general}, \ref{ass:NM}, and \ref{ass:multi_regularity}. Then,
\begin{enumerate*}[label=(\roman*), itemjoin={{, }}, itemjoin*={{, and }}, align=inline]
\item\label{lemma:multivar_consistency_H_Sigma_H} $\widehat{\mathbf{H}} \xrightarrow{p} \mathbf{H}$
\item\label{lemma:multivar_consistency_H_Sigma_Sigma} $\widehat{\boldsymbol{\Sigma}} \xrightarrow{p} \boldsymbol{\Sigma}$
\item\label{lemma:multivar_consistency_H_Sigma_G} $\widehat{\mathbf{G}} \xrightarrow{p} \mathbf{G}$.
\end{enumerate*}
\end{lemma}
\begin{proof}
\Cref{prop:multi_consistency} implies $\widehat{\boldsymbol{\theta}} \xrightarrow{p} \boldsymbol{\theta}^*$, so it suffices to show uniform convergence over a neighborhood $\nn$ of $\boldsymbol{\theta}^*$ since the population expectations below are continuous in $\boldsymbol{\theta}$ on $\nn$. Throughout, Assumption~\ref{ass:multi_smooth_general} allows for differentiability of $\mathbf{g}$ and $\mathbf{f}$.

For Part~\ref{lemma:multivar_consistency_H_Sigma_H}, apply \Cref{lemma:ulln_local} with $\boldsymbol{\psi}=\partial^2g_r/\partial\boldsymbol{\theta}\partial\boldsymbol{\theta}'$ for each $r$ and $\mathcal{T}=\nn$. Its two conditions are Assumption~\ref{ass:NM}\ref{ass:NM_D2g} and Assumption~\ref{ass:multi_regularity}\ref{ass:multi_regularity_dtaud2theta}.

For Part~\ref{lemma:multivar_consistency_H_Sigma_Sigma}, apply \Cref{lemma:ulln_local} with $\boldsymbol{\psi}=\mathbf{g}\mathbf{g}'$ and $\mathcal{T}=\nn$. The first condition is Assumption~\ref{ass:NM}\ref{ass:NM_gg}. For the second, write $\mathbf{g}_{\boldsymbol{\tau}}=\mathbf{g}(\mathbf{x},\mathbf{f}(\mathbf{x},\boldsymbol{\varepsilon};\boldsymbol{\tau});\boldsymbol{\theta})$. The product rule bounds the derivative of $\mathbf{g}_{\boldsymbol{\tau}}\mathbf{g}_{\boldsymbol{\tau}}'$ by $2\|\mathbf{g}_{\boldsymbol{\tau}}\|\,\|\partial\mathbf{g}_{\boldsymbol{\tau}}/\partial\boldsymbol{\tau}'\|$, and the fundamental theorem of calculus in $\boldsymbol{\tau}$ gives $\|\mathbf{g}_{\boldsymbol{\tau}}\|\le\|\mathbf{g}(\mathbf{x},\mathbf{y}^0;\boldsymbol{\theta})\|+\mathrm{diam}(\nn)\sup_{\boldsymbol{\tau}\in\nn}\|\partial\mathbf{g}_{\boldsymbol{\tau}}/\partial\boldsymbol{\tau}'\|$. The second condition then follows from the Cauchy--Schwarz inequality under Assumption~\ref{ass:NM}\ref{ass:NM_gg} and Assumption~\ref{ass:multi_regularity}\ref{ass:multi_regularity_tau}.

Part~\ref{lemma:multivar_consistency_H_Sigma_G} is \Cref{lemma:jacobian_uniform} with $\check{\boldsymbol{\theta}}=\widehat{\boldsymbol{\theta}}$.
\end{proof}

\subsubsection{Cone-constrained likelihood ratio statistics}
\label{subsubsec:cone}

\begin{lemma}[Computing cone-definiteness]
\label{lemma:conemargin}
Let $\mathcal{K}\subseteq\RR^{k}$ be a nonempty closed convex cone with $\mathcal{K}\neq\{\mathbf{0}\}$. For a $k\times k$ positive semidefinite matrix $\boldsymbol{\Omega}$, define $\omega(\boldsymbol{\Omega})=\min\big\{\boldsymbol{\nu}'\boldsymbol{\Omega}\boldsymbol{\nu}:\boldsymbol{\nu}\in\mathcal{K},\ \|\boldsymbol{\nu}\|=1\big\}.$ Then:
\begin{enumerate}[label=(\roman*), ref=(\roman*),widest=ii]
\item\label{lemma:conemargin_iff} $\boldsymbol{\Omega}$ is cone-definite on $\mathcal{K}$ if and only if $\omega(\boldsymbol{\Omega})>0$.
\item\label{lemma:conemargin_lip} $|\omega(\boldsymbol{\Omega}_1)-\omega(\boldsymbol{\Omega}_2)|\le\|\boldsymbol{\Omega}_1-\boldsymbol{\Omega}_2\|$ for positive semidefinite $\boldsymbol{\Omega}_1,\boldsymbol{\Omega}_2$, so $\omega(\widehat{\boldsymbol{\Omega}})\xrightarrow{p}\omega(\boldsymbol{\Omega})$ whenever $\widehat{\boldsymbol{\Omega}}\xrightarrow{p}\boldsymbol{\Omega}$.
\end{enumerate}
\end{lemma}
\begin{proof}
Let $B=\mathcal{K}\cap\{\boldsymbol{\nu}:\|\boldsymbol{\nu}\|=1\}$. It is nonempty because $\mathcal{K}$ contains a nonzero vector, and compact, so the minimum defining $\omega(\boldsymbol{\Omega})$ is attained. For Part~\ref{lemma:conemargin_iff}, a nonzero $\boldsymbol{\nu}\in\mathcal{K}$ can be written as $\boldsymbol{\nu}=\|\boldsymbol{\nu}\|\mathbf{u}$ with $\mathbf{u}\in B$, so $\boldsymbol{\nu}'\boldsymbol{\Omega}\boldsymbol{\nu}=\|\boldsymbol{\nu}\|^{2}\mathbf{u}'\boldsymbol{\Omega}\mathbf{u}$. Positivity of the quadratic form on $B$, that is, $\omega(\boldsymbol{\Omega})>0$, is thus equivalent to its positivity on $\mathcal{K}\setminus\{\mathbf{0}\}$, which is cone-definiteness.

For Part~\ref{lemma:conemargin_lip}, Cauchy--Schwarz gives $|\boldsymbol{\nu}'(\boldsymbol{\Omega}_1-\boldsymbol{\Omega}_2)\boldsymbol{\nu}|\le\|\boldsymbol{\Omega}_1-\boldsymbol{\Omega}_2\|\,\|\boldsymbol{\nu}\|^{2}=\|\boldsymbol{\Omega}_1-\boldsymbol{\Omega}_2\|$ for any $\boldsymbol{\nu}\in B$. Since $|\min_{A}f-\min_{A}g|\le\sup_{A}|f-g|$, the bound follows. The convergence follows from the continuous mapping theorem.
\end{proof}

\begin{lemma}
\label{lemma:Ereduction}
For a full-row-rank $r\times k$ matrix $\mathbf{E}$, a closed convex cone $\mathcal{K}_E\subseteq\RR^{r}$, a symmetric $k\times k$ matrix $\boldsymbol{\Omega}$, and $\mathbf{s}\in\RR^{k}$, $\mathrm{LR}_{\mathbf{E}'\mathcal{K}_E}(\mathbf{s};\boldsymbol{\Omega})=\mathrm{LR}_{\mathcal{K}_E}(\mathbf{E}\mathbf{s};\mathbf{E}\boldsymbol{\Omega}\mathbf{E}').$
\end{lemma}
\begin{proof}
By \Cref{def:test_multi}, $\mathrm{LR}_{\mathbf{E}'\mathcal{K}_E}(\mathbf{s};\boldsymbol{\Omega})=-\inf_{\boldsymbol{\lambda}\in\mathbf{E}'\mathcal{K}_E}\big[\boldsymbol{\lambda}'\mathbf{s}+\tfrac14\boldsymbol{\lambda}'\boldsymbol{\Omega}\boldsymbol{\lambda}\big]$. The full row rank of $\mathbf{E}$ implies $\mathcal{K}_E$ and $\mathbf{E}'\mathcal{K}_E$ are isomorphic. Substituting $\boldsymbol{\lambda}=\mathbf{E}'\boldsymbol{\nu}$, $\mathrm{LR}_{\mathbf{E}'\mathcal{K}_E}(\mathbf{s};\boldsymbol{\Omega})=-\inf_{\boldsymbol{\nu}\in\mathcal{K}_E}\big[\boldsymbol{\nu}'\mathbf{E}\mathbf{s}+\tfrac14\boldsymbol{\nu}'\mathbf{E}\boldsymbol{\Omega}\mathbf{E}'\boldsymbol{\nu}\big]=\mathrm{LR}_{\mathcal{K}_E}(\mathbf{E}\mathbf{s};\mathbf{E}\boldsymbol{\Omega}\mathbf{E}').$
\end{proof}

\begin{lemma}
\label{lemma:raoscore}
Consider the generating model of Equation~\ref{eq:general_model} and the heterogeneity test of \Cref{def:test_multi}. Let $\mathbf{E}$ be full row rank.
\begin{enumerate}[label=(\roman*), ref=(\roman*), widest = ii]
\item\label{lemma:raoscore_parti} Suppose $\widehat{\boldsymbol{\Sigma}}\succ\mathbf{0}$ and $\widehat{\mathbf{G}}'\widehat{\boldsymbol{\Sigma}}^{-1}\widehat{\mathbf{G}}$ is nonsingular. Then, $\mathbf{S}_n\in\mathrm{col}(\widehat{\boldsymbol{\Omega}})$ and $\mathbf{S}_n^{E}\in\mathrm{col}(\widehat{\boldsymbol{\Omega}}^{E})$, with $\mathbf{S}_n$ and $\widehat{\boldsymbol{\Omega}}$ as in \Cref{def:test_multi} with any GMM estimator $\widehat{\boldsymbol{\theta}}$.

\item\label{lemma:raoscore_partii} For a closed convex cone $\mathcal{D}$, positive semidefinite $\boldsymbol{\Omega}$, and $\mathbf{s}\in\mathrm{col}(\boldsymbol{\Omega})$, $\mathrm{LR}_{\mathcal{D}}(\mathbf{s};\boldsymbol{\Omega})=\mathbf{s}'\boldsymbol{\Omega}^{+}\mathbf{s}-\inf_{\boldsymbol{\nu}\in\mathcal{D}}\big[\mathbf{s}+\tfrac12\boldsymbol{\Omega}\boldsymbol{\nu}\big]'\boldsymbol{\Omega}^{+}\big[\mathbf{s}+\tfrac12\boldsymbol{\Omega}\boldsymbol{\nu}\big]. $

\end{enumerate}

\end{lemma}
\begin{proof}
Before beginning, note the following: if $\mathbf{S}=\mathbf{A}\mathbf{w}$ and $\boldsymbol{\Omega}=\mathbf{A}\mathbf{A}'$ for some matrix $\mathbf{A}$ and vector $\mathbf{w}$, then $\mathbf{S}\in\mathrm{col}(\mathbf{A})=\mathrm{col}(\mathbf{A}\mathbf{A}')=\mathrm{col}(\boldsymbol{\Omega})$.

For Part~\ref{lemma:raoscore_parti}, by \Cref{def:test_multi}, write $\mathbf{S}_n$ and $\widehat{\boldsymbol{\Omega}}$ in terms of $\widehat{\mathbf{P}}=\widehat{\boldsymbol{\Sigma}}^{-1/2}\widehat{\mathbf{M}}\widehat{\boldsymbol{\Sigma}}^{1/2}$, $\mathbf{S}_n =\widehat{\mathbf{H}}'\widehat{\boldsymbol{\Sigma}}^{-1}\widehat{\mathbf{M}}\frac{1}{\sqrt{n}}\sum_{i=1}^n\mathbf{g}(\mathbf{x}_i,\mathbf{y}_i;\widehat{\boldsymbol{\theta}})=\big[\widehat{\mathbf{H}}'\widehat{\boldsymbol{\Sigma}}^{-1/2}\widehat{\mathbf{P}}\big]\widehat{\boldsymbol{\Sigma}}^{-1/2}\frac{1}{\sqrt{n}}\sum_{i=1}^n\mathbf{g}(\mathbf{x}_i,\mathbf{y}_i;\widehat{\boldsymbol{\theta}})$ and $ \widehat{\boldsymbol{\Omega}}=\widehat{\mathbf{H}}'\widehat{\boldsymbol{\Sigma}}^{-1}\widehat{\mathbf{M}}\widehat{\mathbf{H}}=\big[\widehat{\mathbf{H}}'\widehat{\boldsymbol{\Sigma}}^{-1/2}\widehat{\mathbf{P}}\big]\big[\widehat{\mathbf{H}}'\widehat{\boldsymbol{\Sigma}}^{-1/2}\widehat{\mathbf{P}}\big]'.$ Applying the opening observation with $\mathbf{A}=\widehat{\mathbf{H}}'\widehat{\boldsymbol{\Sigma}}^{-1/2}\widehat{\mathbf{P}}$ and $\mathbf{w}= \widehat{\boldsymbol{\Sigma}}^{-1/2}\tfrac{1}{\sqrt{n}}\sum_{i=1}^n\mathbf{g}(\mathbf{x}_i,\mathbf{y}_i;\widehat{\boldsymbol{\theta}})$ gives $\mathbf{S}_n\in\mathrm{col}(\widehat{\boldsymbol{\Omega}})$, and likewise for $\mathbf{S}_n^{E}$.

For Part~\ref{lemma:raoscore_partii}, let $\mathbf{s}\in\mathrm{col}(\boldsymbol{\Omega})$ so that $\boldsymbol{\Omega}\boldsymbol{\Omega}^{+}\mathbf{s}=\mathbf{s}$. With $\boldsymbol{\Omega}\boldsymbol{\Omega}^{+}\boldsymbol{\Omega}=\boldsymbol{\Omega}$, $\big[\mathbf{s}+\tfrac12\boldsymbol{\Omega}\boldsymbol{\nu}\big]'\boldsymbol{\Omega}^{+}\big[\mathbf{s}+\tfrac12\boldsymbol{\Omega}\boldsymbol{\nu}\big]=\mathbf{s}'\boldsymbol{\Omega}^{+}\mathbf{s}+\boldsymbol{\nu}'\mathbf{s}+\tfrac14\boldsymbol{\nu}'\boldsymbol{\Omega}\boldsymbol{\nu}.$ Part~\ref{lemma:raoscore_partii} follows after substituting.
\end{proof}

\begin{lemma}
\label{lemma:coercivity}
For $\mathbf{A}\in\RR^{r\times q}$ and a closed cone $\mathcal{K}\subseteq\RR^q$ with $\mathcal{K}\cap\ker\mathbf{A}=\{\mathbf{0}\}$:
\begin{enumerate}[label=(\roman*), ref=(\roman*), widest=iii]
\item\label{lemma:coercivity_bound} There is a constant $c>0$ with $\|\mathbf{A}\boldsymbol{\nu}\|\ge c\,\|\boldsymbol{\nu}\|$ for all $\boldsymbol{\nu}\in\mathcal{K}$.
\item\label{lemma:coercivity_closed} The image $\mathbf{A}\mathcal{K}=\{\mathbf{A}\boldsymbol{\nu}:\boldsymbol{\nu}\in\mathcal{K}\}$ is closed.
\item\label{lemma:coercivity_dim} If, in addition, $\mathcal{K}$ is convex with $\dim(\mathcal{K})=q$ and $\mathbf{A}$ has full row rank, then $\mathbf{A}\mathcal{K}$ is a convex cone with $\dim\mathbf{A}\mathcal{K}=r$.
\end{enumerate}

\end{lemma}
\begin{proof}
If $\mathcal{K}=\{\mathbf{0}\}$, Parts~\ref{lemma:coercivity_bound}--\ref{lemma:coercivity_closed} are trivial and Part~\ref{lemma:coercivity_dim} is vacuous. Assume $\mathcal{K}\neq\{\mathbf{0}\}$.

Begin with Part~\ref{lemma:coercivity_bound}. A slice of the cone $\mathcal{K}\cap\{\boldsymbol{\nu}:\|\boldsymbol{\nu}\|=1\}$ is nonempty and compact and $\boldsymbol{\nu}\mapsto\|\mathbf{A}\boldsymbol{\nu}\|$ is continuous. A minimum $c$ on the slice is therefore attained at some $\boldsymbol{\nu}^{\ast}$. Since $\mathcal{K}\cap\ker\mathbf{A}=\{\mathbf{0}\}$, $\mathbf{A}\boldsymbol{\nu}^{\ast}\neq\mathbf{0}$ and $c=\|\mathbf{A}\boldsymbol{\nu}^{\ast}\|>0$. Since $\mathcal{K}$ is a cone, any nonzero $\boldsymbol{\nu}\in\mathcal{K}$ satisfies $\boldsymbol{\nu}/\|\boldsymbol{\nu}\|\in\mathcal{K}\cap\{\|\boldsymbol{\nu}\|=1\}$, so $\|\mathbf{A}\boldsymbol{\nu}\|=\|\boldsymbol{\nu}\|\,\|\frac{\mathbf{A}\boldsymbol{\nu}}{\|\boldsymbol{\nu}\|}\|\ge c\|\boldsymbol{\nu}\|.$ Note that the preceding inequality holds trivially at $\boldsymbol{\nu}=\mathbf{0}$.

For Part~\ref{lemma:coercivity_closed}, let $\mathbf{A}\boldsymbol{\nu}_k\to\mathbf{w}$ with $\boldsymbol{\nu}_k\in\mathcal{K}$. Part~\ref{lemma:coercivity_bound} implies $\|\boldsymbol{\nu}_k\|\le \|\mathbf{A}\boldsymbol{\nu}_k\|/c$. Since $\boldsymbol{\nu}_k$ is a bounded sequence, the Bolzano--Weierstrass theorem and closedness of $\mathcal{K}$ imply there exists a subsequence $\boldsymbol{\nu}_{k_j}\to\boldsymbol{\nu}^{\star}\in\mathcal{K}$. Thus, the limit of $\mathbf{A}\boldsymbol{\nu}_k$ equals $\mathbf{A}\boldsymbol{\nu}^{\star}\in\mathbf{A}\mathcal{K}$.

For Part~\ref{lemma:coercivity_dim}, suppose $\mathbf{w}_1=\mathbf{A}\boldsymbol{\nu}_1$ and $\mathbf{w}_2=\mathbf{A}\boldsymbol{\nu}_2$ with $\boldsymbol{\nu}_1,\boldsymbol{\nu}_2\in\mathcal{K}$ and any $a,b\ge0$. Then, $a\mathbf{w}_1+b\mathbf{w}_2=\mathbf{A}(a\boldsymbol{\nu}_1+b\boldsymbol{\nu}_2)\in\mathbf{A}\mathcal{K}$ since $a\boldsymbol{\nu}_1+b\boldsymbol{\nu}_2\in\mathcal{K}$. For the rank claim, $\mathrm{int}\,\mathcal{K}$ is nonempty because a convex set of dimension $q$ in $\RR^{q}$ has a nonempty interior. The full row rank condition implies that $\mathbf{A}$ is a surjection of $\RR^q$ onto $\RR^r$ and is an open map. Therefore, $\mathbf{A}(\mathrm{int}\,\mathcal{K})$ is a nonempty open subset of $\mathbf{A}\mathcal{K}$, so $\dim\mathbf{A}\mathcal{K}=r$.
\end{proof}

\begin{lemma}
\label{lemma:LRreduce}
Let $\mathcal{K}\subseteq\RR^{k}$ be a nonempty closed convex cone and let $\boldsymbol{\Omega}$ be a $k\times k$ positive semidefinite matrix that is cone-definite on $\mathcal{K}$. Write $V=\mathrm{col}(\boldsymbol{\Omega})$ and let $\mathbf{E}_V$ be a matrix with orthonormal rows spanning $V$, and write $\boldsymbol{\Omega}^{E_V}=\mathbf{E}_V\boldsymbol{\Omega}\mathbf{E}_V'$. Then,
\begin{enumerate*}[label=(\roman*), itemjoin={{, }}, itemjoin*={{, and }}, align=inline] \item\label{lemma:LRreduce_objects} $\boldsymbol{\Omega}^{E_V}\succ\mathbf{0}$
\item\label{lemma:LRreduce_cone} $\mathbf{E}_V\mathcal{K}$ is a closed convex cone
\item\label{lemma:LRreduce_identity} for every $\mathbf{s}\in V$, $\mathrm{LR}_{\mathcal{K}}(\mathbf{s};\boldsymbol{\Omega})=\mathrm{LR}_{\mathbf{E}_V\mathcal{K}}(\mathbf{E}_V\mathbf{s};\boldsymbol{\Omega}^{E_V})$.

\end{enumerate*}
\end{lemma}
\begin{proof}
Begin with Part~\ref{lemma:LRreduce_objects}. Let the orthogonal projector onto $V$ be $P_V=\mathbf{E}_V'\mathbf{E}_V$. Since $\mathrm{col}(\boldsymbol{\Omega})=V$ with $\boldsymbol{\Omega}$ symmetric, $\boldsymbol{\Omega}=P_V\boldsymbol{\Omega}P_V'=\mathbf{E}_V'\boldsymbol{\Omega}^{E_V}\mathbf{E}_V$. For $\mathbf{w}\neq\mathbf{0}$, $\mathbf{E}_V'\mathbf{w}$ lies in $V$ and is nonzero (if $\mathbf{E}'_V \mathbf{w}= 0$, then $\mathbf{w} = \mathbf{E}_V \mathbf{E}_V' \mathbf{w} = \mathbf{E}_V \mathbf{0} = \mathbf{0}$). Then, since a positive semidefinite matrix is positive definite on its column space, $\mathbf{w}'\boldsymbol{\Omega}^{E_V}\mathbf{w}=(\mathbf{E}_V'\mathbf{w})'\boldsymbol{\Omega}(\mathbf{E}_V'\mathbf{w})>0$. Therefore, $\boldsymbol{\Omega}^{E_V}\succ\mathbf{0}$.

Continue to Part~\ref{lemma:LRreduce_cone}. For $a,b\ge0$ and $\boldsymbol{\nu}_1,\boldsymbol{\nu}_2\in\mathcal{K}$, $a\mathbf{E}_V\boldsymbol{\nu}_1+b\mathbf{E}_V\boldsymbol{\nu}_2=\mathbf{E}_V(a\boldsymbol{\nu}_1+b\boldsymbol{\nu}_2)\in\mathbf{E}_V\mathcal{K}.$ Thus, the set $\mathbf{E}_V\mathcal{K}$ is a convex cone. To show $\mathbf{E}_V\mathcal{K}$ is closed, apply Part~\ref{lemma:coercivity_closed} of \Cref{lemma:coercivity} with $\mathbf{A}=\mathbf{E}_V$. To do so, its hypothesis $\mathcal{K}\cap\ker\mathbf{E}_V=\{\mathbf{0}\}$ must hold. Now suppose $\boldsymbol{\nu}\in\mathcal{K}$ with $\mathbf{E}_V\boldsymbol{\nu}=\mathbf{0}$. The identity $\boldsymbol{\Omega}=\mathbf{E}_V'\boldsymbol{\Omega}^{E_V}\mathbf{E}_V$ of Part~\ref{lemma:LRreduce_objects} gives $\boldsymbol{\nu}'\boldsymbol{\Omega}\boldsymbol{\nu}=(\mathbf{E}_V\boldsymbol{\nu})'\boldsymbol{\Omega}^{E_V}(\mathbf{E}_V\boldsymbol{\nu})=0$. Cone-definiteness then forces $\boldsymbol{\nu}=\mathbf{0}$.

For Part~\ref{lemma:LRreduce_identity}, fix $\mathbf{s}\in V$. We have $\mathrm{LR}_{\mathcal{K}}(\mathbf{s};\boldsymbol{\Omega})=-\inf_{\boldsymbol{\nu}\in\mathcal{K}} [\boldsymbol{\nu}' \mathbf{s} + \tfrac14\boldsymbol{\nu}' \boldsymbol{\Omega} \boldsymbol{\nu}]=\mathrm{LR}_{P_V\mathcal{K}}(\mathbf{s};\boldsymbol{\Omega})=\mathrm{LR}_{\mathbf{E}_V\mathcal{K}}(\mathbf{E}_V\mathbf{s};\boldsymbol{\Omega}^{E_V}).$ The second equality replaces the cone $\mathcal{K}$ by its projection $P_V\mathcal{K}=\mathbf{E}_V'(\mathbf{E}_V\mathcal{K})$, which holds since $\boldsymbol{\nu}'\mathbf{s}=(P_V\boldsymbol{\nu})'\mathbf{s}$ and $\boldsymbol{\nu}'\boldsymbol{\Omega}\boldsymbol{\nu}=(P_V\boldsymbol{\nu})'\boldsymbol{\Omega}(P_V\boldsymbol{\nu})$. The third equality applies \Cref{lemma:Ereduction} with $\mathbf{E}=\mathbf{E}_V$.
\end{proof}

\begin{lemma}
\label{lemma:LRcont}
Let $\mathcal{K}\subseteq\RR^{k}$ be a nonempty closed convex cone. For $\mathbf{s}\in\RR^{k}$ and positive semidefinite $\boldsymbol{\Omega}$, the map $(\mathbf{s},\boldsymbol{\Omega})\mapsto\mathrm{LR}_{\mathcal{K}}(\mathbf{s};\boldsymbol{\Omega})$ is continuous at every point at which $\boldsymbol{\Omega}$ is cone-definite on $\mathcal{K}$.
\end{lemma}
\begin{proof}
If $\mathcal{K}=\{\mathbf{0}\}$, the statistic is identically zero, so assume $\mathcal{K}\neq\{\mathbf{0}\}$.

Fix $(\mathbf{s},\boldsymbol{\Omega})$ with $\boldsymbol{\Omega}$ cone-definite on $\mathcal{K}$. Write the objective as $h(\boldsymbol{\nu};\mathbf{s},\boldsymbol{\Omega})=\boldsymbol{\nu}'\mathbf{s}+\tfrac14\boldsymbol{\nu}'\boldsymbol{\Omega}\boldsymbol{\nu}$ so that $\mathrm{LR}_{\mathcal{K}}(\mathbf{s};\boldsymbol{\Omega})=-\inf_{\boldsymbol{\nu}\in\mathcal{K}}h(\boldsymbol{\nu};\mathbf{s},\boldsymbol{\Omega})$. Since the slice $\mathcal{K}\cap\{\|\boldsymbol{\nu}\|=1\}$ is nonempty and compact, the minimum $\delta=\min\{\boldsymbol{\nu}'\boldsymbol{\Omega}\boldsymbol{\nu}:\boldsymbol{\nu}\in\mathcal{K},\ \|\boldsymbol{\nu}\|=1\}$ is attained. Moreover, cone-definiteness implies $\delta>0$. $\delta$ fixes the neighborhood $U$ defined next.

Let $U$ denote the set of pairs $(\mathbf{s}^{*},\boldsymbol{\Omega}^{*})$ such that $\boldsymbol{\Omega}^{*}$ is positive semidefinite, $\|\mathbf{s}^{*}-\mathbf{s}\|\le1$, and $\|\boldsymbol{\Omega}^{*}-\boldsymbol{\Omega}\|\le\delta/2$. Let $R=8(\|\mathbf{s}\|+1)/\delta$. For what follows, we will show that for all $(\mathbf{s}_1,\boldsymbol{\Omega}_1)$ and $(\mathbf{s}_2,\boldsymbol{\Omega}_2)$ in $U$,
\begin{align}
\label{eq:LRcont_bound} \big|\mathrm{LR}_{\mathcal{K}}(\mathbf{s}_1;\boldsymbol{\Omega}_1)-\mathrm{LR}_{\mathcal{K}}(\mathbf{s}_2;\boldsymbol{\Omega}_2)\big|\le R\,\|\mathbf{s}_1-\mathbf{s}_2\|+\tfrac14R^{2}\,\|\boldsymbol{\Omega}_1-\boldsymbol{\Omega}_2\|,
\end{align}
from which continuity at $(\mathbf{s},\boldsymbol{\Omega})$ follows. The bound is established in three steps: (1) cone-definiteness holds on $U$ with margin $\delta/2$, (2) $\delta$ confines the minimizers to a ball of radius $R$ (so the minimization can be written as one over a compact set) and (3) on that set the two objectives differ by at most the right-hand side of Equation~\ref{eq:LRcont_bound}.

We first show that cone-definiteness carries over to $U$ with margin $\delta/2$. For $(\mathbf{s}^{*},\boldsymbol{\Omega}^{*})\in U$ and $\boldsymbol{\nu}\in\mathcal{K}$, scaling into the slice gives $\boldsymbol{\nu}'\boldsymbol{\Omega}\boldsymbol{\nu}\ge\delta\|\boldsymbol{\nu}\|^{2}$, and the Cauchy--Schwarz inequality gives $|\boldsymbol{\nu}'(\boldsymbol{\Omega}^{*}-\boldsymbol{\Omega})\boldsymbol{\nu}|\le\|\boldsymbol{\Omega}^{*}-\boldsymbol{\Omega}\|\,\|\boldsymbol{\nu}\|^{2}\le\tfrac{\delta}{2}\|\boldsymbol{\nu}\|^{2}$. Hence, $\boldsymbol{\nu}'\boldsymbol{\Omega}^{*}\boldsymbol{\nu} \ge\delta\|\boldsymbol{\nu}\|^{2}-\big|\boldsymbol{\nu}'(\boldsymbol{\Omega}^{*}-\boldsymbol{\Omega})\boldsymbol{\nu}\big| \ge\delta\|\boldsymbol{\nu}\|^{2}-\|\boldsymbol{\Omega}^{*}-\boldsymbol{\Omega}\|\,\|\boldsymbol{\nu}\|^{2} \ge\tfrac{\delta}{2}\|\boldsymbol{\nu}\|^{2}$.

Next, we show that on $U$, the infimum defining $\mathrm{LR}_{\mathcal{K}}$ may be taken over the compact set $\mathcal{K}_R=\mathcal{K}\cap\{\|\boldsymbol{\nu}\|\le R\}$. For $(\mathbf{s}^{*},\boldsymbol{\Omega}^{*})\in U$, the point $\boldsymbol{\nu}=\mathbf{0}$ is feasible with $h(\mathbf{0};\mathbf{s}^{*},\boldsymbol{\Omega}^{*})=0$. Then, the infimum is at most zero and it suffices to only consider $\boldsymbol{\nu}\in\mathcal{K}$ with $h(\boldsymbol{\nu};\mathbf{s}^{*},\boldsymbol{\Omega}^{*})\le0$.

For such $\boldsymbol{\nu}$, the Cauchy--Schwarz inequality and the margin give $0\ge h(\boldsymbol{\nu};\mathbf{s}^{*},\boldsymbol{\Omega}^{*})\ge-\|\boldsymbol{\nu}\|\,\|\mathbf{s}^{*}\|+\tfrac{\delta}{8}\|\boldsymbol{\nu}\|^{2}$, so $\|\boldsymbol{\nu}\|\le8\|\mathbf{s}^{*}\|/\delta\le8(\|\mathbf{s}\|+1)/\delta=R$. Since $h$ is continuous and $\mathcal{K}_R$ is compact, the minimum is attained, and $\mathrm{LR}_{\mathcal{K}}(\mathbf{s}^{*};\boldsymbol{\Omega}^{*})=-\min_{\boldsymbol{\nu}\in\mathcal{K}_R}h(\boldsymbol{\nu};\mathbf{s}^{*},\boldsymbol{\Omega}^{*})$.

Finally, for $(\mathbf{s}_1,\boldsymbol{\Omega}_1),(\mathbf{s}_2,\boldsymbol{\Omega}_2)\in U$ and $\boldsymbol{\nu}\in\mathcal{K}_R$, Cauchy--Schwarz and $\|\boldsymbol{\nu}\|\le R$ give $\big|h(\boldsymbol{\nu};\mathbf{s}_1,\boldsymbol{\Omega}_1)-h(\boldsymbol{\nu};\mathbf{s}_2,\boldsymbol{\Omega}_2)\big|=\big|\boldsymbol{\nu}'(\mathbf{s}_1-\mathbf{s}_2)+\tfrac14\boldsymbol{\nu}'(\boldsymbol{\Omega}_1-\boldsymbol{\Omega}_2)\boldsymbol{\nu}\big|\le R\,\|\mathbf{s}_1-\mathbf{s}_2\|+\tfrac14R^{2}\,\|\boldsymbol{\Omega}_1-\boldsymbol{\Omega}_2\|$. Since $|\min_{A}f-\min_{A}g|\le\sup_{A}|f-g|$ for any two functions on a common set $A$, taking $A=\mathcal{K}_R$ and using the preceding representation of $\mathrm{LR}_{\mathcal{K}}$ on $U$ yields Equation~\ref{eq:LRcont_bound}. Thus, the map is locally Lipschitz and therefore continuous.
\end{proof}

\begin{lemma}
\label{lemma:LRcrit}
Suppose $\mathcal{K}\subseteq\RR^{k}$ is a closed convex cone other than $\{\mathbf{0}\}$, $\boldsymbol{\Omega}$ is positive semidefinite and cone-definite on $\mathcal{K}$, and $\alpha\in(0,1/2)$. For positive semidefinite $\boldsymbol{\Omega}_0$, write $c^{\mathcal{K}}_{1-\alpha}(\boldsymbol{\Omega}_0)$ for the $1-\alpha$ quantile of $\mathrm{LR}_{\mathcal{K}}(\mathbf{S}_0;\boldsymbol{\Omega}_0)$ with $\mathbf{S}_0\sim\nn(\mathbf{0},\boldsymbol{\Omega}_0)$. Then:
\begin{enumerate}[label=(\roman*), ref=(\roman*), widest=iii]
\item\label{lemma:LRcrit_nulllaw} $\mathrm{LR}_{\mathcal{K}}(\mathbf{S}_0;\boldsymbol{\Omega})$ for $\mathbf{S}_0\sim\nn(\mathbf{0},\boldsymbol{\Omega})$ follows a chi-bar-square mixture distribution.
\item\label{lemma:LRcrit_dist} Suppose $\mathbf{S}_n\xrightarrow{d}\mathbf{S}\sim\nn(\mathbf{m},\boldsymbol{\Omega})$ for some $\mathbf{m}\in\mathrm{col}(\boldsymbol{\Omega})$ and $\widehat{\boldsymbol{\Omega}}_n\xrightarrow{p}\boldsymbol{\Omega}$, with $\widehat{\boldsymbol{\Omega}}_n$ positive semidefinite with probability approaching one. Then $\mathrm{LR}_{\mathcal{K}}(\mathbf{S}_n;\widehat{\boldsymbol{\Omega}}_n)\xrightarrow{d}\mathrm{LR}_{\mathcal{K}}(\mathbf{S};\boldsymbol{\Omega})$ and $c^{\mathcal{K}}_{1-\alpha}(\widehat{\boldsymbol{\Omega}}_n)\xrightarrow{p}c^{\mathcal{K}}_{1-\alpha}(\boldsymbol{\Omega})>0.$
\item\label{lemma:LRcrit_rejprob} Under the assumptions of Part~\ref{lemma:LRcrit_dist}, $\PP\big(\mathrm{LR}_{\mathcal{K}}(\mathbf{S}_n;\widehat{\boldsymbol{\Omega}}_n)>c^{\mathcal{K}}_{1-\alpha}(\widehat{\boldsymbol{\Omega}}_n)\big)\to\linebreak\PP\big(\mathrm{LR}_{\mathcal{K}}(\mathbf{S};\boldsymbol{\Omega})>c^{\mathcal{K}}_{1-\alpha}(\boldsymbol{\Omega})\big),$ and when $\mathbf{m}=\mathbf{0}$ the limit equals $\alpha$.
\end{enumerate}
\end{lemma}
\begin{proof}
Write $V=\mathrm{col}(\boldsymbol{\Omega})$. Begin with Part~\ref{lemma:LRcrit_nulllaw}. Let $\mathbf{E}_V$ be a matrix with orthonormal rows spanning $V$. Writing $\mathbf{S}_0$ as $\mathbf{S}_0=\boldsymbol{\Omega}^{1/2}\mathbf{z}$ with $\mathbf{z}\sim\nn(\mathbf{0},\mathbf{I}_k)$ shows that $\mathbf{S}_0 \in V$. Part~\ref{lemma:LRreduce_objects} of \Cref{lemma:LRreduce} implies $\boldsymbol{\Omega}^{E_V}\succ\mathbf{0}$ where $\mathbf{E}_V\mathbf{S}_0\sim\nn(\mathbf{0},\boldsymbol{\Omega}^{E_V})$. Let $\mathbf{Y}=-2(\boldsymbol{\Omega}^{E_V})^{-1}\mathbf{E}_V\mathbf{S}_0\sim\nn\big(\mathbf{0},4(\boldsymbol{\Omega}^{E_V})^{-1}\big)$. Then Part~\ref{lemma:LRreduce_identity} of \Cref{lemma:LRreduce} and Part~\ref{lemma:raoscore_partii} of \Cref{lemma:raoscore}, with the substitution $\mathbf{E}_V\mathbf{S}_0=-\tfrac12\boldsymbol{\Omega}^{E_V}\mathbf{Y}$, give $\mathrm{LR}_{\mathcal{K}}(\mathbf{S}_0;\boldsymbol{\Omega})=\tfrac14\Big[\mathbf{Y}'\boldsymbol{\Omega}^{E_V}\mathbf{Y}-\inf_{\boldsymbol{\nu}\in\mathbf{E}_V\mathcal{K}}(\mathbf{Y}-\boldsymbol{\nu})'\boldsymbol{\Omega}^{E_V}(\mathbf{Y}-\boldsymbol{\nu})\Big],$ the chi-bar-square statistic of $\mathbf{Y}$ with the closed convex cone $\mathbf{E}_V\mathcal{K}$ (Part~\ref{lemma:LRreduce_cone} of \Cref{lemma:LRreduce}). Theorem~3.4.2 of \citet{Silvapulle2001} implies the CDF of $\mathrm{LR}_{\mathcal{K}}(\mathbf{S}_0;\boldsymbol{\Omega})$ is $F(t)=\sum_{i=0}^{\dim(\mathbf{E}_V\mathcal{K})}w_i\PP(\chi^{2}_i\le t)$ where the weights $w_i$ are nonnegative and sum to one, $\chi^2_i$ is chi-squared with $i$ degrees of freedom, and $\chi^{2}_0\equiv0$.

Continue to Part~\ref{lemma:LRcrit_dist}. Replacing $\widehat{\boldsymbol{\Omega}}_n$ by $\boldsymbol{\Omega}$ on the event that $\widehat{\boldsymbol{\Omega}}_n$ is not positive semidefinite changes nothing in the limit (since that event has probability tending to zero) so take $\widehat{\boldsymbol{\Omega}}_n$ positive semidefinite. Slutsky's lemma implies $(\mathbf{S}_n,\widehat{\boldsymbol{\Omega}}_n)\xrightarrow{d}(\mathbf{S},\boldsymbol{\Omega})$. By \Cref{lemma:LRcont} the map $(\mathbf{s},\boldsymbol{\Omega}_0)\mapsto\mathrm{LR}_{\mathcal{K}}(\mathbf{s};\boldsymbol{\Omega}_0)$ is continuous at every point of the support of $(\mathbf{S},\boldsymbol{\Omega})$. The continuous mapping theorem gives $\mathrm{LR}_{\mathcal{K}}(\mathbf{S}_n;\widehat{\boldsymbol{\Omega}}_n)\xrightarrow{d}\mathrm{LR}_{\mathcal{K}}(\mathbf{S};\boldsymbol{\Omega})$.

A similar argument applies to the critical value. Since $c^{\mathcal{K}}_{1-\alpha}(\widehat{\boldsymbol{\Omega}}_n)$ is a function of $\widehat{\boldsymbol{\Omega}}_n$ alone, it suffices to show that $\boldsymbol{\Omega}_0\mapsto c^{\mathcal{K}}_{1-\alpha}(\boldsymbol{\Omega}_0)$ is continuous at $\boldsymbol{\Omega}$ on the positive semidefinite matrices. Write $\mathbf{S}_0=\boldsymbol{\Omega}_0^{1/2}\mathbf{z}$ with $\mathbf{z}\sim\nn(\mathbf{0},\mathbf{I}_k)$. For each fixed $\mathbf{z}$, $\mathrm{LR}_{\mathcal{K}}(\boldsymbol{\Omega}_0^{1/2}\mathbf{z};\boldsymbol{\Omega}_0)$ is continuous in $\boldsymbol{\Omega}_0$ at $\boldsymbol{\Omega}$ by \Cref{lemma:LRcont} and $\boldsymbol{\Omega}_0\mapsto\boldsymbol{\Omega}_0^{1/2}$ is continuous on the positive semidefinite matrices. Therefore, its law converges weakly to $F$ as $\boldsymbol{\Omega}_0\to\boldsymbol{\Omega}$, which implies convergence of quantiles at continuity points of $F^{-1}$. It remains to verify that $1-\alpha$ is a continuity point of the quantile function of $F$. Since $\mathcal{K}\neq\{\mathbf{0}\}$, $\mathbf{E}_V\mathcal{K}\neq\{\mathbf{0}\}$. By Part~\ref{lemma:LRcrit_nulllaw} above and Part~4 of Proposition~3.6.1 of \citet{Silvapulle2001}, the mixture's only atom is at zero (with mass at most $\tfrac12$) so $F$ is continuous and strictly increasing on $(0,\infty)$. Since $F(0)\le\tfrac12<1-\alpha$, the quantile $c=c^{\mathcal{K}}_{1-\alpha}(\boldsymbol{\Omega})$ is positive, $F(c)=1-\alpha$, and $F^{-1}$ is continuous at $1-\alpha$. Hence $c^{\mathcal{K}}_{1-\alpha}(\widehat{\boldsymbol{\Omega}}_n)\xrightarrow{p}c$.

Finally, close with Part~\ref{lemma:LRcrit_rejprob}. By Part~\ref{lemma:LRcrit_dist} and Slutsky's lemma, $\mathrm{LR}_{\mathcal{K}}(\mathbf{S}_n;\widehat{\boldsymbol{\Omega}}_n)-c^{\mathcal{K}}_{1-\alpha}(\widehat{\boldsymbol{\Omega}}_n)\xrightarrow{d}\mathrm{LR}_{\mathcal{K}}(\mathbf{S};\boldsymbol{\Omega})-c$. Both $\nn(\mathbf{m},\boldsymbol{\Omega})$ and $\nn(\mathbf{0},\boldsymbol{\Omega})$ concentrate on $V$, with everywhere-positive densities there. The two laws are therefore mutually absolutely continuous and share their null events. The event $\{\mathrm{LR}_{\mathcal{K}}(\,\cdot\,;\boldsymbol{\Omega})=c\}$ is null under $\nn(\mathbf{0},\boldsymbol{\Omega})$ (because $c>0$ and $F$ is continuous on $(0,\infty)$), and hence is null under $\nn(\mathbf{m},\boldsymbol{\Omega})$. Thus, $0$ is a continuity point of the law of $\mathrm{LR}_{\mathcal{K}}(\mathbf{S};\boldsymbol{\Omega})-c$, so $\PP\big(\mathrm{LR}_{\mathcal{K}}(\mathbf{S}_n;\widehat{\boldsymbol{\Omega}}_n)-c^{\mathcal{K}}_{1-\alpha}(\widehat{\boldsymbol{\Omega}}_n)>0\big)\to\PP\big(\mathrm{LR}_{\mathcal{K}}(\mathbf{S};\boldsymbol{\Omega})-c>0\big)$. In the special case $\mathbf{m}=\mathbf{0}$, the limiting rejection probability is $1-F(c)=\alpha$.
\end{proof}

\begin{lemma}[Invariance to the weight matrix]
\label{lemma:Winvariance}
Impose Assumptions~\ref{ass:local}, \ref{ass:multi_smooth_general}, \ref{ass:cone_def}, \ref{ass:NM}, and~\ref{ass:multi_regularity}, and let $\alpha\in(0,1/2)$. For a weight matrix estimator $\widehat{\mathbf{W}}$ satisfying the conditions of Assumption~\ref{ass:NM}, write $\widehat{\boldsymbol{\theta}}_{W}$ for the corresponding GMM estimator, and write $\mathbf{S}_{n,W}$, $\widehat{\boldsymbol{\Omega}}_{W}$, and $\widehat{c}^{\,\mathcal{K}}_{1-\alpha,W}$ for the score, information, and critical value of \Cref{def:test_multi} with every sample object evaluated at $\widehat{\boldsymbol{\theta}}_{W}$. The subscript $\mathrm{eff}$ denotes the efficient choice $\widehat{\mathbf{W}}=\widehat{\boldsymbol{\Sigma}}^{-1}$. Then,
\begin{enumerate*}[label=(\roman*), itemjoin={{, }}, itemjoin*={{, and }}, align=inline] \item\label{lemma:Winvariance_stat} $\mathrm{LR}_{\mathrm{vech}(\mathcal{K})}(\mathbf{S}_{n,W};\widehat{\boldsymbol{\Omega}}_{W})-\mathrm{LR}_{\mathrm{vech}(\mathcal{K})}(\mathbf{S}_{n,\mathrm{eff}};\widehat{\boldsymbol{\Omega}}_{\mathrm{eff}})=o_p(1)$
\item\label{lemma:Winvariance_cv} $\widehat{c}^{\,\mathcal{K}}_{1-\alpha,W}-\widehat{c}^{\,\mathcal{K}}_{1-\alpha,\mathrm{eff}}=o_p(1)$.
\end{enumerate*}
\end{lemma}
\begin{proof}
Before beginning, note two facts. First, $\mathbf{M}\mathbf{M}_{\mathbf{W}}=\mathbf{M}$ for any $\mathbf{W}$ with $\mathbf{G}'\mathbf{W}\mathbf{G}$ nonsingular since $\mathbf{M}\mathbf{M}_{\mathbf{W}}=\mathbf{M}-\mathbf{M}\mathbf{G}(\mathbf{G}'\mathbf{W}\mathbf{G})^{-1}\mathbf{G}'\mathbf{W}=\mathbf{M},$ which uses $\mathbf{M}\mathbf{G}=\mathbf{0}$. Second, the mean-value expansion establishing \Cref{prop:moment} yields $\frac{1}{\sqrt{n}}\sum_{i=1}^{n}\mathbf{g}(\mathbf{x}_i,\mathbf{y}_i;\widehat{\boldsymbol{\theta}}_{W})=\mathbf{M}_{\mathbf{W}}\frac{1}{\sqrt{n}}\sum_{i=1}^{n}\mathbf{g}(\mathbf{x}_i,\mathbf{y}_i;\boldsymbol{\theta}^*)+o_p(1)$.

Begin with Part~\ref{lemma:Winvariance_stat}. $\widehat{\mathbf{M}}\xrightarrow{p}\mathbf{M}$ since $\widehat{\boldsymbol{\Sigma}}\xrightarrow{p}\boldsymbol{\Sigma}$ and $\widehat{\mathbf{G}}\xrightarrow{p}\mathbf{G}$ (by \Cref{lemma:multivar_consistency_H_Sigma}). Combined with the two opening facts, $\widehat{\mathbf{M}}\frac{1}{\sqrt{n}}\sum_{i=1}^{n}\mathbf{g}(\mathbf{x}_i,\mathbf{y}_i;\widehat{\boldsymbol{\theta}}_{W})=\mathbf{M}\frac{1}{\sqrt{n}}\sum_{i=1}^{n}\mathbf{g}(\mathbf{x}_i,\mathbf{y}_i;\boldsymbol{\theta}^*)+o_p(1).$ The preceding equation is invariant to the choice of $\mathbf{W}$ so long as $\mathbf{G'WG}$ is nonsingular. Note that $\widehat{\boldsymbol{\Omega}}_{W}$ and $\widehat{\boldsymbol{\Omega}}_{\mathrm{eff}}$ converge to $\boldsymbol{\Omega}$ (which is cone-definite on the search cone) and $\mathbf{S}_{n,W}$ and $\mathbf{S}_{n,\mathrm{eff}}$ are $\widehat{\mathbf{H}}'\widehat{\boldsymbol{\Sigma}}^{-1}$ times the left side of the preceding equation at the respective estimators. Thus, the first part follows from continuity of the statistic in the score and information (\Cref{lemma:LRcont}), and the continuous mapping theorem.

For Part~\ref{lemma:Winvariance_cv}, the critical value is a function of the information matrix alone. Applying Part~\ref{lemma:LRcrit_dist} of \Cref{lemma:LRcrit} at both estimators' information matrices and differencing gives Part~\ref{lemma:Winvariance_cv}.
\end{proof}

\begin{lemma}[Dominating function for $\mathbf{h}$]
\label{lemma:hdom}
Impose Assumptions~\ref{ass:multi_smooth_general}, \ref{ass:NM}, and~\ref{ass:multi_regularity}. Then $\EE_{P_{x\varepsilon}}\big[\sup_{\boldsymbol{\theta}\in\nn}\|\mathbf{h}(\mathbf{x},\boldsymbol{\varepsilon};\boldsymbol{\theta})\|^2\big]<\infty$.
\end{lemma}
\begin{proof}\emergencystretch=2em
Let $\mathrm{diam}(\nn)=\sup\{\|\boldsymbol{\theta}-\boldsymbol{\theta}'\|:\boldsymbol{\theta},\boldsymbol{\theta}'\in\nn\}$. For every $\boldsymbol{\theta}\in\nn$, the fundamental theorem of calculus in $\boldsymbol{\tau}$ along the segment from $\boldsymbol{\theta}^*$ to $\boldsymbol{\theta}$ (Assumption~\ref{ass:multi_smooth_general}), with $\mathbf{f}(\mathbf{x},\boldsymbol{\varepsilon};\boldsymbol{\theta}^*)=\mathbf{y}^0$, gives $\|\mathbf{h}(\mathbf{x},\boldsymbol{\varepsilon};\boldsymbol{\theta})\|\le\sup_{\boldsymbol{\theta}\in\nn}\|\mathbf{g}(\mathbf{x},\mathbf{y}^0;\boldsymbol{\theta})\|+\mathrm{diam}(\nn)\sup_{\boldsymbol{\theta},\boldsymbol{\tau}\in\nn}\|\partial\mathbf{g}(\mathbf{x},\mathbf{f}(\mathbf{x},\boldsymbol{\varepsilon};\boldsymbol{\tau});\boldsymbol{\theta})/\partial\boldsymbol{\tau}'\|$. The segment lies in $\nn$ because $\nn$ is a closed ball around $\boldsymbol{\theta}^*$. The two suprema are square integrable by Assumption~\ref{ass:NM}\ref{ass:NM_gg} and Assumption~\ref{ass:multi_regularity}\ref{ass:multi_regularity_tau}, so the supremum is too.
\end{proof}

\subsubsection{Power comparisons in the limit experiment}
\label{subsubsec:power}

This subsection compares the heterogeneity test with the HNS test of \citet{Hahn2014} and the $J$ test in the limit experiment of Equation~\ref{eq:limit_fitted_gmm}. Write $\chi^2_k(\tau)$ for the noncentral chi-squared distribution with $k$ degrees of freedom and noncentrality $\tau\ge0$, $\chi^2_{k,1-\alpha}$ for the $1-\alpha$ quantile of $\chi^2_k=\chi^2_k(0)$, and $\pi_k(\tau)=\PP(\chi^2_k(\tau)>\chi^2_{k,1-\alpha})$. For the score $\mathbf{S}$ of Equation~\ref{eq:multi_score_teststat} and $d=\mathrm{rank}(\boldsymbol{\Omega})$, the $J$, HNS, and heterogeneity tests reject when $\mathbf{X}'\boldsymbol{\Sigma}^{-1}\mathbf{X}>\chi^2_{m-p,1-\alpha}$, $\mathbf{S}'\boldsymbol{\Omega}^{+}\mathbf{S}>\chi^2_{d,1-\alpha}$, and $\mathrm{LR}_{\mathrm{vech}(\mathcal{K})}(\mathbf{S};\boldsymbol{\Omega})>c^{\mathcal{K}}_{1-\alpha}$, respectively, and the last has power $\pi^{\mathrm{het}}(\boldsymbol{\lambda})$ as in \Cref{thm:rankdef}.

\begin{proposition}
\label{prop:power_comparison}
Take the limit experiment of Equation~\ref{eq:limit_fitted_gmm} with $\mathbf{W}=\boldsymbol{\Sigma}^{-1}$. Let $\mathcal{K}\subseteq\mathcal{C}$ satisfy \Cref{ass:cone_def} and let $\alpha\in(0,1/2)$. Then, for every nonzero $\boldsymbol{\lambda}\in\mathrm{vech}(\mathcal{K})$, $\pi^{\mathrm{het}}(\boldsymbol{\lambda})>\pi_d(\tfrac14\boldsymbol{\lambda}'\boldsymbol{\Omega}\boldsymbol{\lambda})\ge\pi_{m-p}(\tfrac14\boldsymbol{\lambda}'\boldsymbol{\Omega}\boldsymbol{\lambda})$, with strict second inequality when $d<m-p$.
\end{proposition}

\begin{proof}
Write $\tau=\tfrac14\boldsymbol{\lambda}'\boldsymbol{\Omega}\boldsymbol{\lambda}$, which is positive by \Cref{ass:cone_def}. Let $\mathbf{E}_V$ have orthonormal rows spanning $\mathrm{col}(\boldsymbol{\Omega})$ and write $\boldsymbol{\Omega}^{E_V}=\mathbf{E}_V\boldsymbol{\Omega}\mathbf{E}_V'$, which is positive definite. Since $\boldsymbol{\Omega}=\mathbf{E}_V'\boldsymbol{\Omega}^{E_V}\mathbf{E}_V$, $\mathbf{z}=(\boldsymbol{\Omega}^{E_V})^{-1/2}\mathbf{E}_V\mathbf{S}\sim\nn(\boldsymbol{\mu},\mathbf{I}_d)$, where $\boldsymbol{\mu}=-\tfrac12(\boldsymbol{\Omega}^{E_V})^{1/2}\mathbf{E}_V\boldsymbol{\lambda}$ and $\|\boldsymbol{\mu}\|^2=\tau$. The score $\mathbf{S}$ lies in $\mathrm{col}(\boldsymbol{\Omega})$ almost surely and $\boldsymbol{\Omega}^{+}=\mathbf{E}_V'(\boldsymbol{\Omega}^{E_V})^{-1}\mathbf{E}_V$, so the HNS statistic is $\mathbf{S}'\boldsymbol{\Omega}^{+}\mathbf{S}=\|\mathbf{z}\|^2\sim\chi^2_d(\tau)$.

Begin with the first inequality. Let $\mathcal{D}=-\tfrac12(\boldsymbol{\Omega}^{E_V})^{1/2}\mathbf{E}_V\,\mathrm{vech}(\mathcal{K})$, a closed convex cone (Part~\ref{lemma:LRreduce_cone} of \Cref{lemma:LRreduce}) that contains $\boldsymbol{\mu}$. By Equation~\ref{eq:limiting_score_LR} and Part~\ref{lemma:LRreduce_identity} of \Cref{lemma:LRreduce}, the heterogeneity test is the generalized likelihood ratio test of $\boldsymbol{\mu}=\mathbf{0}$ against $\boldsymbol{\mu}\in\mathcal{D}$ based on $\mathbf{z}$, and the HNS test is the unrestricted test. For $d\ge2$, the result follows from Theorem~1.1 of \citet{Praestgaard2012}  (noting that $\mathcal{D}$ is not all of $\RR^d$). For $d=1$, the result follows from the Neyman--Pearson lemma.

Turn to the second inequality. By \Cref{lemma:psd}, $\mathbf{X}'\boldsymbol{\Sigma}^{-1}\mathbf{X}\sim\chi^2_{m-p}(\tau)$ and $d\le m-p$. If $d<m-p$ (otherwise the powers coincide), write $\chi^2_{m-p}(\tau)$ as $Y+Z$ with independent $Y\sim\chi^2_d(\tau)$ and $Z\sim\chi^2_{m-p-d}$. For $\psi(y)=\EE[\mathbf{1}\{y+Z>\chi^2_{m-p,1-\alpha}\}]$, independence gives $\pi_{m-p}(\tau)=\EE_\tau[\EE[\mathbf{1}\{Y+Z>\chi^2_{m-p,1-\alpha}\}\mid Y]]=\EE_\tau[\psi(Y)]$. The $J$ test is therefore matched in power by the randomized level-$\alpha$ test of $Y$ that rejects with probability $\psi(Y)$, which lies in $(0,1)$ on $\{Y<\chi^2_{m-p,1-\alpha}\}$. Since $\chi^2_d(\tau)$ has strictly monotone likelihood ratio in $\tau$, the HNS test $\mathbf{1}\{Y>\chi^2_{d,1-\alpha}\}$ is almost surely the unique most powerful level-$\alpha$ test of $Y$ \citep[Theorems~3.2.1(iii) and 3.4.1 and Problem~7.4(i) of][]{Lehmann2022}, so $\pi_d(\tau)>\pi_{m-p}(\tau)$.
\end{proof}

\subsection{Auxiliary results for Section~\ref{sec:semipar}}
\label{subsec:aux4}

Appendix~\ref{subsubsec:scores} derives the scores of submodels from the setup of Appendix~\ref{subsec:semipar_appendix}. Appendix~\ref{subsubsec:tangent_proof} uses them to prove \Cref{prop:tangent}. Appendix~\ref{subsubsec:effscore} derives the efficient score and information. Appendix~\ref{subsubsec:limitexp} establishes local asymptotic normality, the limit experiment, and the transfer of admissibility from the limit experiment.

\subsubsection{Scores of submodels}
\label{subsubsec:scores}

\begin{lemma}[Envelopes]
\label{lemma:envelopes}
Impose Assumptions~\ref{ass:multi_smooth_general}, \ref{ass:NM}, \ref{ass:multi_regularity}, and~\ref{ass:R}, and let $F$ be as in Assumption~\ref{ass:R}\ref{ass:R_dom}. Then:
\begin{enumerate}[label=(\roman*), ref=(\roman*), widest=ii]
\item\label{lemma:envelopes_F} For almost every $(\mathbf{x},\mathbf{y})$, $\sup_{\boldsymbol{\theta}\in\nn}F(\mathbf{x},\mathbf{y},\boldsymbol{\varepsilon}_2;\boldsymbol{\theta})$ is integrable in $\boldsymbol{\varepsilon}_2$.
\item\label{lemma:envelopes_h} For every $\zeta\in L_2(P_{x\varepsilon})$, $\EE_{P_{x\varepsilon}}\big[\sup_{\boldsymbol{\theta}\in\nn}\|\mathbf{h}(\mathbf{x},\boldsymbol{\varepsilon};\boldsymbol{\theta})\|\,|\zeta(\mathbf{x},\boldsymbol{\varepsilon})|\big]<\infty$.
\end{enumerate}
\end{lemma}
\begin{proof}
For Part~\ref{lemma:envelopes_F}, the fundamental theorem of calculus along segments in the ball $\nn$ gives $\sup_{\boldsymbol{\theta}\in\nn}F(\cdot;\boldsymbol{\theta})\le F(\cdot;\boldsymbol{\theta}^*)+\mathrm{diam}(\nn)\sup_{\boldsymbol{\theta}\in\nn}\|\partial F(\cdot;\boldsymbol{\theta})/\partial\boldsymbol{\theta}\|$. The first term integrates in $\boldsymbol{\varepsilon}_2$ to $p_{xy}(\mathbf{x},\mathbf{y};\boldsymbol{\theta}^*)$ by Equation~\ref{eq:pxy_slicing}. The second is integrable in $\boldsymbol{\varepsilon}_2$ for almost every $(\mathbf{x},\mathbf{y})$ by Assumption~\ref{ass:R}\ref{ass:R_dom}. Part~\ref{lemma:envelopes_h} follows from the Cauchy--Schwarz inequality and \Cref{lemma:hdom}.
\end{proof}

\begin{lemma}[Parametric submodels]
\label{lemma:param_path}
Impose Assumptions~\ref{ass:multi_smooth_general}, \ref{ass:NM}, \ref{ass:R}, and~\ref{ass:score_dom}. Every submodel with $p_{x\varepsilon,t}=p_{x\varepsilon}$ is differentiable in quadratic mean at $t=0$ with score $\mathbf{a}'\dot{\boldsymbol{\ell}}$.
\end{lemma}
\begin{proof}
By \Cref{def:diffpath} with $\eta=0$, the claim is
\begin{equation}
\label{eq:param_goal} \iint\Big[\frac{\sqrt{\bar{q}_t}-\sqrt{q_0}}{t}-\tfrac12\mathbf{a}'\dot{\boldsymbol{\ell}}\sqrt{q_0}\Big]^2\,d\mathbf{x}\,d\mathbf{y}\to0\quad\text{as }t\downarrow0.
\end{equation}
The proof applies dominated convergence to Equation~\ref{eq:param_goal}'s integrand. We will show that the integrand tends to zero at almost every $(\mathbf{x},\mathbf{y})$ and is bounded by an integrable function not depending on $t$. Let $\mathbf{d}_t=\mathbf{c}t+\mathbf{U}\mathbf{s}\sqrt{t}$ so that, by the definition of $\bar{q}_t$, $\bar{q}_t=\int p_{xy}(\mathbf{x},\mathbf{y};\boldsymbol{\theta}^*+\mathbf{d}_t)\,dP_{u,t}(\mathbf{u}) \text{ and } q_0=p_{xy}(\mathbf{x},\mathbf{y};\boldsymbol{\theta}^*).$ By Part~\ref{def:submodel_u} of \Cref{def:submodel}, $\|\mathbf{d}_t\|\le t\|\mathbf{c}\|+\sqrt{t}B$ for every $\mathbf{u}$ in the support of $P_{u,t}$. Take $t\le1$ small enough that $\boldsymbol{\theta}^*+\mathbf{d}_t\in\nn$.

\noindent Since $P_{u,t}$ is a probability measure with mean zero, $q_0=\int p_{xy}(\mathbf{x},\mathbf{y};\boldsymbol{\theta}^*)\,dP_{u,t}(\mathbf{u})$ and $\int\mathbf{d}_t\,dP_{u,t}(\mathbf{u})=\mathbf{c}t$. Then,
\begin{equation}
\label{eq:param_taylor} \frac{\bar{q}_t-q_0}{t}=\mathbf{c}'\frac{\partial p_{xy}(\cdot;\boldsymbol{\theta}^*)}{\partial\boldsymbol{\theta}}+\int\frac1t\Big[p_{xy}(\cdot;\boldsymbol{\theta}^*+\mathbf{d}_t)-p_{xy}(\cdot;\boldsymbol{\theta}^*)-\frac{\partial p_{xy}(\cdot;\boldsymbol{\theta}^*)}{\partial\boldsymbol{\theta}'}\mathbf{d}_t\Big]\,dP_{u,t}(\mathbf{u}),
\end{equation}
which adds and subtracts $\int\big(\partial p_{xy}(\mathbf{x},\mathbf{y};\boldsymbol{\theta}^*)/\partial\boldsymbol{\theta}'\big)\mathbf{d}_t\,dP_{u,t}(\mathbf{u})=t\,\mathbf{c}'\partial p_{xy}(\mathbf{x},\mathbf{y};\boldsymbol{\theta}^*)/\partial\boldsymbol{\theta}$. Write $\ddot{p}(\boldsymbol{\theta})=\partial^2p_{xy}(\mathbf{x},\mathbf{y};\boldsymbol{\theta})/\partial\boldsymbol{\theta}\partial\boldsymbol{\theta}'$. By Taylor's theorem, the integrand of the integral in Equation~\ref{eq:param_taylor} equals $\tfrac12(\mathbf{c}\sqrt{t}+\mathbf{U}\mathbf{s})'\ddot{p}(\widetilde{\boldsymbol{\theta}})(\mathbf{c}\sqrt{t}+\mathbf{U}\mathbf{s})$ for some $\widetilde{\boldsymbol{\theta}}\in\nn$ with $\|\widetilde{\boldsymbol{\theta}}-\boldsymbol{\theta}^*\|\le t\|\mathbf{c}\|+\sqrt{t}B$. Since $\|\mathbf{c}\sqrt{t}+\mathbf{U}\mathbf{s}\|\le\|\mathbf{c}\|+B$ for $t\le1$, the integrand is bounded by $\tfrac12(\|\mathbf{c}\|+B)^2\bar{p}_{xy}$. It converges to $\tfrac12\mathbf{s}'\mathbf{U}'\ddot{p}(\boldsymbol{\theta}^*)\mathbf{U}\mathbf{s}$ uniformly in $\mathbf{u}$, because $\big|\tfrac12(\mathbf{c}\sqrt{t}+\mathbf{U}\mathbf{s})'\ddot{p}(\widetilde{\boldsymbol{\theta}})(\mathbf{c}\sqrt{t}+\mathbf{U}\mathbf{s})-\tfrac12\mathbf{s}'\mathbf{U}'\ddot{p}(\boldsymbol{\theta}^*)\mathbf{U}\mathbf{s}\big|\le\tfrac12(\|\mathbf{c}\|+B)^2\sup_{\|\boldsymbol{\theta}-\boldsymbol{\theta}^*\|\le t\|\mathbf{c}\|+\sqrt{t}B}\|\ddot{p}(\boldsymbol{\theta})-\ddot{p}(\boldsymbol{\theta}^*)\|+\big(\tfrac12t\|\mathbf{c}\|^2+\sqrt{t}\|\mathbf{c}\|B\big)\|\ddot{p}(\boldsymbol{\theta}^*)\|$ which tends to zero by Assumption~\ref{ass:score_dom}\ref{ass:score_dom_smooth} and $t\|\mathbf{c}\|+\sqrt{t}B\to0$. Since $\int\mathbf{U}\mathbf{s}\mathbf{s}'\mathbf{U}'\,dP_{u,t}(\mathbf{u})=\boldsymbol{\Lambda}$ for every $t$, the integral converges to $\tfrac12\mathrm{tr}\big(\boldsymbol{\Lambda}\ddot{p}(\boldsymbol{\theta}^*)\big)$. Therefore, $(\bar{q}_t-q_0)/t\to\mathbf{c}'\frac{\partial p_{xy}(\mathbf{x},\mathbf{y};\boldsymbol{\theta}^*)}{\partial\boldsymbol{\theta}}+\tfrac12\mathrm{tr}\big(\boldsymbol{\Lambda}\frac{\partial^2p_{xy}(\mathbf{x},\mathbf{y};\boldsymbol{\theta}^*)}{\partial\boldsymbol{\theta}\partial\boldsymbol{\theta}'}\big)=\mathbf{a}'\dot{\boldsymbol{\ell}}\,q_0$. This limit underlies the pointwise convergence condition of the integrand of Equation~\ref{eq:param_goal}.

Similarly, for $t\le1$ and $K=\|\mathbf{c}\|+\tfrac12(\|\mathbf{c}\|+B)^2$, $\frac{|\bar{q}_t-q_0|}{t}\le\|\mathbf{c}\|\,\bar{p}_{xy}+\tfrac12(\|\mathbf{c}\|+B)^2\,\bar{p}_{xy}=K\bar{p}_{xy}.$ The inequality takes Equation~\ref{eq:param_taylor} and bounds the first term by $\|\partial p_{xy}(\mathbf{x},\mathbf{y};\boldsymbol{\theta}^*)/\partial\boldsymbol{\theta}\|\le\bar{p}_{xy}$ and the integrand by $\tfrac12(\|\mathbf{c}\|+B)^2\bar{p}_{xy}$. This bound underlies the dominating function condition of the integrand of Equation~\ref{eq:param_goal}.

For a point $q_0>0$, $(\sqrt{\bar{q}_t}-\sqrt{q_0})/t=\{(\bar{q}_t-q_0)/t\}/(\sqrt{\bar{q}_t}+\sqrt{q_0})\to\mathbf{a}'\dot{\boldsymbol{\ell}}\,q_0/(2\sqrt{q_0})=\tfrac12\mathbf{a}'\dot{\boldsymbol{\ell}}\sqrt{q_0}$ and $|\sqrt{\bar{q}_t}-\sqrt{q_0}|/t\le K\bar{p}_{xy}/\sqrt{q_0}$.  The inequality bounds the numerator by $K\bar{p}_{xy}$ and the denominator uses $\sqrt{\bar{q}_t}\ge0$. Thus, the integrand of Equation~\ref{eq:param_goal} tends to zero. The integrand is bounded by $\big(2K^2+\tfrac12(\|\mathbf{c}\|+\tfrac12\mathrm{tr}(\boldsymbol{\Lambda}))^2\big)\bar{p}_{xy}^2/q_0$, by $(a-b)^2\le2a^2+2b^2$, the bound on the root density above, and $|\mathbf{a}'\dot{\boldsymbol{\ell}}\,q_0|\le(\|\mathbf{c}\|+\tfrac12\mathrm{tr}(\boldsymbol{\Lambda}))\bar{p}_{xy}$ (from the pointwise limit of $(\bar{q}_t-q_0)/t$). This envelope is integrable by Assumption~\ref{ass:score_dom}\ref{ass:score_dom_int}. Both requirements of dominated convergence for the integrand of Equation~\ref{eq:param_goal} therefore hold on $\{q_0>0\}$.

Now take a point with $q_0=0$. By Assumption~\ref{ass:score_dom}\ref{ass:score_dom_int}, $\bar{p}_{xy}=0$ at almost every such point. There the bound gives $\bar{q}_t=0$, and $\mathbf{a}'\dot{\boldsymbol{\ell}}\,q_0=0$, so the integrand of Equation~\ref{eq:param_goal} is zero.
\end{proof}

\begin{lemma}
\label{lemma:cont}
Impose Assumptions~\ref{ass:multi_smooth_general}, \ref{ass:NM}, \ref{ass:R}, and~\ref{ass:score_dom}. Fix a submodel and $\zeta\in L_2(P_{x\varepsilon})$. Let $\bar{\zeta}_t$ be the conditional expectation of $\zeta(\mathbf{x},\boldsymbol{\varepsilon})$ given the data at index $t$, $\big(\mathbf{x},\mathbf{f}(\mathbf{x},\boldsymbol{\varepsilon};\boldsymbol{\theta}_t+\mathbf{U}\mathbf{s}\sqrt{t})\big)$, where $(\mathbf{x},\boldsymbol{\varepsilon})\sim P_{x\varepsilon}$ and $\mathbf{u}\sim P_{u,t}$ are independent (so that the data have density $\bar{q}_t$), with $\bar{\zeta}_t=0$ where $\bar{q}_t=0$. Then $\bar{\zeta}_t\sqrt{\bar{q}_t}\to\bar{\zeta}_0\sqrt{\bar{q}_0}$ in $L_2(d\mathbf{x}\,d\mathbf{y})$ as $t\downarrow0$.
\end{lemma}

\begin{proof}
Write $\mathbf{y}^t=\mathbf{f}(\mathbf{x},\boldsymbol{\varepsilon};\boldsymbol{\theta}_t+\mathbf{U}\mathbf{s}\sqrt{t})$ and $\|\cdot\|$ for the norm of $L_2(d\mathbf{x}\,d\mathbf{y})$. Start from $\|\bar{\zeta}_t\sqrt{\bar{q}_t}-\bar{\zeta}_0\sqrt{\bar{q}_0}\|$. Let $\zeta_k$, $k=1,2,\dots$, be bounded continuous functions with $\zeta_k\to\zeta$ in $L_2(P_{x\varepsilon})$. Such functions exist because bounded continuous functions are dense in $L_2(P_{x\varepsilon})$. The proof shows the claim with $\zeta_k$ in place of $\zeta$ before letting $k\to\infty$. 

Let $\bar{\zeta}_{k,t}$ be the function of the lemma with $\zeta_k$ in place of $\zeta$. Then
\begin{align}
&\big\|\bar{\zeta}_t\sqrt{\bar{q}_t}-\bar{\zeta}_0\sqrt{\bar{q}_0}\big\| \le\big\|(\bar{\zeta}_t-\bar{\zeta}_{k,t})\sqrt{\bar{q}_t}\big\|+\big\|(\bar{\zeta}_{k,0}-\bar{\zeta}_0)\sqrt{\bar{q}_0}\big\|\notag +\big\|\bar{\zeta}_{k,t}\big(\sqrt{\bar{q}_t}-\sqrt{\bar{q}_0}\big)\big\|+ \\
&\big\|(\bar{\zeta}_{k,t}-\bar{\zeta}_{k,0})\sqrt{\bar{q}_0}\big\| \le2\,\EE_{P_{x\varepsilon}}\big[(\zeta-\zeta_k)^2\big]^{1/2}+\sup|\zeta_k|\,\big\|\sqrt{\bar{q}_t}-\sqrt{\bar{q}_0}\big\|+\big\|(\bar{\zeta}_{k,t}-\bar{\zeta}_{k,0})\sqrt{\bar{q}_0}\big\|.\label{eq:cont_chain}
\end{align}
The first inequality is the triangle inequality. The second inequality bounds the first term using the conditional Jensen inequality $\big\|(\bar{\zeta}_t-\bar{\zeta}_{k,t})\sqrt{\bar{q}_t}\big\|^2=\EE\Big[\EE\big[(\zeta-\zeta_k)(\mathbf{x},\boldsymbol{\varepsilon})\mid(\mathbf{x},\mathbf{y}^t)\big]^2\Big]\le\EE_{P_{x\varepsilon}}\big[(\zeta-\zeta_k)^2\big]$. The second term applies the same bound at $t=0$. The third term uses $|\bar{\zeta}_{k,t}|\le\sup|\zeta_k|$.

As $t\downarrow0$, the second term of the last line of Equation~\ref{eq:cont_chain} tends to zero by \Cref{lemma:param_path}. We use dominated convergence to show that the last term tends to zero. For the dominance condition, the squared integrand $(\bar{\zeta}_{k,t}-\bar{\zeta}_{k,0})^2\bar{q}_0$ is at most $(2\sup|\zeta_k|)^2\bar{q}_0$ since $|\bar{\zeta}_{k,t}|\le\sup|\zeta_k|$ for every $t$ (which follows because $\bar{\zeta}_{k,t}$ is a conditional expectation of $\zeta_k$, and $|\zeta_k|\le\sup|\zeta_k|$). This bound is integrable because $\bar{q}_0$ is a density. Since the integrand is zero when $\bar{q}_0=0$, the integrand tends to zero almost everywhere if
\begin{equation}
\label{eq:cont_pointwise} \bar{\zeta}_{k,t}\to\bar{\zeta}_{k,0}\quad\text{almost everywhere on }\{\bar{q}_0>0\}.
\end{equation}

It remains to prove Equation~\ref{eq:cont_pointwise}. Let $F$ and $\boldsymbol{\varepsilon}_1$ be as in Assumption~\ref{ass:R}\ref{ass:R_dom}. For every $t$,
\begin{align}
\bar{\zeta}_{k,t}\,\bar{q}_t&=\int\Big[\int\zeta_k\big(\mathbf{x},\boldsymbol{\varepsilon}_1(\mathbf{x},\mathbf{y},\boldsymbol{\varepsilon}_2;\boldsymbol{\theta}),\boldsymbol{\varepsilon}_2\big)\,F(\mathbf{x},\mathbf{y},\boldsymbol{\varepsilon}_2;\boldsymbol{\theta})\,d\boldsymbol{\varepsilon}_2\Big]_{\boldsymbol{\theta}=\boldsymbol{\theta}_t+\mathbf{U}\mathbf{s}\sqrt{t}}dP_{u,t}(\mathbf{u}),\label{eq:cont_bayes}\\
\bar{q}_t&=\int\Big[\int F(\mathbf{x},\mathbf{y},\boldsymbol{\varepsilon}_2;\boldsymbol{\theta})\,d\boldsymbol{\varepsilon}_2\Big]_{\boldsymbol{\theta}=\boldsymbol{\theta}_t+\mathbf{U}\mathbf{s}\sqrt{t}}dP_{u,t}(\mathbf{u}).\label{eq:cont_density}
\end{align}
Equation~\ref{eq:cont_density} is Equation~\ref{eq:pxy_slicing} integrated against $P_{u,t}$. Equation~\ref{eq:cont_bayes} holds because $F(\mathbf{x},\mathbf{y},\boldsymbol{\varepsilon}_2;\boldsymbol{\theta}_t+\mathbf{U}\mathbf{s}\sqrt{t})/\bar{q}_t(\mathbf{x},\mathbf{y})$ is the conditional density of $(\boldsymbol{\varepsilon}_2,\mathbf{u})$ given $(\mathbf{x},\mathbf{y}^t)=(\mathbf{x},\mathbf{y})$ with respect to $d\boldsymbol{\varepsilon}_2\,dP_{u,t}(\mathbf{u})$. The right side of Equation~\ref{eq:cont_density} is the right side of Equation~\ref{eq:cont_bayes} with $\zeta_k$ replaced by the constant $1$. It therefore suffices to show that the right side of Equation~\ref{eq:cont_bayes} converges to its value at $t=0$ for every bounded continuous $\zeta_k$. Then, dividing Equation~\ref{eq:cont_bayes} by Equation~\ref{eq:cont_density} gives Equation~\ref{eq:cont_pointwise}.

The inner integral on the right side of Equation~\ref{eq:cont_bayes}, denoted $I_k(\boldsymbol{\theta})$, is continuous in $\boldsymbol{\theta}$ at $\boldsymbol{\theta}^*$ by dominated convergence. Verifying, its integrand is continuous in $\boldsymbol{\theta}$ (Assumptions~\ref{ass:multi_smooth_general} and~\ref{ass:R}) and bounded by $\sup|\zeta_k|\,\sup_{\boldsymbol{\theta}\in\nn}F(\mathbf{x},\mathbf{y},\boldsymbol{\varepsilon}_2;\boldsymbol{\theta})$ (which is integrable in $\boldsymbol{\varepsilon}_2$) by Part~\ref{lemma:envelopes_F} of \Cref{lemma:envelopes}. On the support of $P_{u,t}$, $I_k(\boldsymbol{\theta})$ is evaluated at $\boldsymbol{\theta}_t+\mathbf{U}\mathbf{s}\sqrt{t}$, which satisfies $\|\boldsymbol{\theta}_t+\mathbf{U}\mathbf{s}\sqrt{t}-\boldsymbol{\theta}^*\|\le t\|\mathbf{c}\|+\sqrt{t}B$. At $t=0$, the right side of Equation~\ref{eq:cont_bayes} equals $I_k(\boldsymbol{\theta}^*)$. Since $P_{u,t}$ is a probability measure, the right side of Equation~\ref{eq:cont_bayes} differs from $I_k(\boldsymbol{\theta}^*)$ by at most $\sup_{\|\boldsymbol{\theta}-\boldsymbol{\theta}^*\|\le t\|\mathbf{c}\|+\sqrt{t}B}|I_k(\boldsymbol{\theta})-I_k(\boldsymbol{\theta}^*)|$, which tends to zero as $t\to 0$ by continuity of $I_k$ at $\boldsymbol{\theta}^*$.

Since Equation~\ref{eq:cont_pointwise} holds, the $\limsup$ of the left side of Equation~\ref{eq:cont_chain} is at most $2\,\EE_{P_{x\varepsilon}}\big[(\zeta-\zeta_k)^2\big]^{1/2}$ for every $k$. Letting $k\to\infty$, the left side tends to zero.
\end{proof}

\begin{lemma}[Exact moment correction]
\label{lemma:correction}
Impose Assumptions~\ref{ass:multi_smooth_general}, \ref{ass:NM}, and~\ref{ass:multi_regularity}. Fix $\mathbf{c}\in\RR^{p}$ and $\zeta\in L_2(P_{x\varepsilon})$, let $\boldsymbol{\theta}_t=\boldsymbol{\theta}^*+\mathbf{c}t$, and let $\widetilde{p}_t$, for $t\in[0,\delta_0)$, be densities of $(\mathbf{x},\boldsymbol{\varepsilon})$ with $\widetilde{p}_0=p_{x\varepsilon}$ such that $\delta_0>0$ is small enough so that $\boldsymbol{\theta}_t\in\nn$. Suppose:
\begin{enumerate}[label=(\alph*), ref=(\alph*), widest=a]
\item\label{lemma:correction_dqm} $\widetilde{p}_t$ is differentiable in quadratic mean at $t=0$ with score $\zeta$, as in Part~\ref{def:submodel_dqm} of \Cref{def:submodel}.
\item\label{lemma:correction_dom} $|\widetilde{p}_t-p_{x\varepsilon}|\le t\,\bar{h}$ for every $t\in(0,\delta_0)$ for some $\bar{h}$ such that $\sup_{\boldsymbol{\theta}\in\nn}\|\mathbf{h}(\cdot;\boldsymbol{\theta})\|\,\bar{h}$ is integrable.
\item\label{lemma:correction_mom} $\mathbf{m}_t=\iint\mathbf{h}(\cdot;\boldsymbol{\theta}_t)\,\widetilde{p}_t\,d\mathbf{x}\,d\boldsymbol{\varepsilon}$ satisfies $\mathbf{m}_t=o(t)$ as $t\downarrow0$.
\end{enumerate}
Then, there exist $\delta\in(0,\delta_0]$ and measurable functions $\rho_t$, for $t\in[0,\delta)$, such that the functions $p_t=\rho_t\widetilde{p}_t$ satisfy:
\begin{enumerate}[label=(\roman*), ref=(\roman*), widest = iii]
\item\label{lemma:correction_exact} $p_t$ is a density, $p_t=0$ whenever $\widetilde{p}_t=0$, and $\iint\mathbf{h}(\cdot;\boldsymbol{\theta}_t)\,p_t\,d\mathbf{x}\,d\boldsymbol{\varepsilon}=\mathbf{0}_{m\times1}$ for every $t\in[0,\delta)$.
\item\label{lemma:correction_dqm_out} $p_t$ is differentiable in quadratic mean at $t=0$ with score $\zeta$.
\item\label{lemma:correction_dom_out} Condition~\ref{lemma:correction_dom} holds for $p_t$ on $(0,\delta)$ with $2\bar{h}+p_{x\varepsilon}$ in place of $\bar{h}$.
\end{enumerate}
\end{lemma}
\begin{proof}
For \ref{lemma:correction_exact}, we choose $\rho_t$ so that $p_t$ integrates to one and satisfies the moment condition at $\boldsymbol{\theta}_t$. For $K>0$, define $\rho_t(\mathbf{x},\boldsymbol{\varepsilon})=c_t\big(1+\boldsymbol{\beta}_t'\boldsymbol{\chi}(\mathbf{x},\boldsymbol{\varepsilon})\big)$ where $\boldsymbol{\beta}_t=-\mathbf{R}_t^{-1}\mathbf{m}_t$, $c_t^{-1}=\iint\big(1+\boldsymbol{\beta}_t'\boldsymbol{\chi}\big)\widetilde{p}_t\,d\mathbf{x}\,d\boldsymbol{\varepsilon}$, $\mathbf{R}_t=\iint\mathbf{h}(\mathbf{x},\boldsymbol{\varepsilon};\boldsymbol{\theta}_t)\,\boldsymbol{\chi}(\mathbf{x},\boldsymbol{\varepsilon})'\,\widetilde{p}_t(\mathbf{x},\boldsymbol{\varepsilon})\,d\mathbf{x}\,d\boldsymbol{\varepsilon}$, and $\boldsymbol{\chi}(\mathbf{x},\boldsymbol{\varepsilon})=\mathbf{h}(\mathbf{x},\boldsymbol{\varepsilon};\boldsymbol{\theta}^*)\,\mathbf{1}\{\|\mathbf{h}(\mathbf{x},\boldsymbol{\varepsilon};\boldsymbol{\theta}^*)\|\le K\}.$

For small $t$, we will show $\mathbf{R}_t$ is invertible and $\boldsymbol{\beta}_t\to\mathbf{0}$ before verifying the properties in \ref{lemma:correction_exact}. Take $K$ large enough that $\mathbf{R}_0=\EE_{P_{x\varepsilon}}[\mathbf{h}(\mathbf{x},\boldsymbol{\varepsilon};\boldsymbol{\theta}^*)\boldsymbol{\chi}(\mathbf{x},\boldsymbol{\varepsilon})']$ is nonsingular. Dominated convergence implies that such a $K$ exists since $\mathbf{R}_0\to\boldsymbol{\Sigma}$ as $K\to\infty$ and $\boldsymbol{\Sigma}$ is positive definite by Assumption~\ref{ass:NM}\ref{ass:NM_g2finite}. Next, we will show that $\mathbf{R}_t\to\mathbf{R}_0$ as $t\downarrow0$ by dominated convergence. For pointwise convergence of the integrand, $\mathbf{h}(\mathbf{x},\boldsymbol{\varepsilon};\boldsymbol{\theta}_t)\,\boldsymbol{\chi}(\mathbf{x},\boldsymbol{\varepsilon})'\,\widetilde{p}_t(\mathbf{x},\boldsymbol{\varepsilon})\to\mathbf{h}(\mathbf{x},\boldsymbol{\varepsilon};\boldsymbol{\theta}^*)\,\boldsymbol{\chi}(\mathbf{x},\boldsymbol{\varepsilon})'\,p_{x\varepsilon}(\mathbf{x},\boldsymbol{\varepsilon})$ because $\mathbf{h}(\mathbf{x},\boldsymbol{\varepsilon};\boldsymbol{\theta}_t)\to\mathbf{h}(\mathbf{x},\boldsymbol{\varepsilon};\boldsymbol{\theta}^*)$ by continuity in $\boldsymbol{\theta}$ and $\widetilde{p}_t(\mathbf{x},\boldsymbol{\varepsilon})\to p_{x\varepsilon}(\mathbf{x},\boldsymbol{\varepsilon})$ by \ref{lemma:correction_dom}. For boundedness, \ref{lemma:correction_dom} implies $\widetilde{p}_t\le p_{x\varepsilon}+\delta_0\bar{h}$. Then, since $\boldsymbol{\theta}_t\in\nn$ and $\|\boldsymbol{\chi}\|\le K$, $\big\|\mathbf{h}(\mathbf{x},\boldsymbol{\varepsilon};\boldsymbol{\theta}_t)\,\boldsymbol{\chi}(\mathbf{x},\boldsymbol{\varepsilon})'\,\widetilde{p}_t(\mathbf{x},\boldsymbol{\varepsilon})\big\| \le K\sup_{\boldsymbol{\theta}\in\nn}\|\mathbf{h}(\mathbf{x},\boldsymbol{\varepsilon};\boldsymbol{\theta})\|\,\big(p_{x\varepsilon}(\mathbf{x},\boldsymbol{\varepsilon})+\delta_0\bar{h}(\mathbf{x},\boldsymbol{\varepsilon})\big).$ The right side is integrable by Part~\ref{lemma:envelopes_h} of \Cref{lemma:envelopes} (with $\zeta\equiv1$) and by \ref{lemma:correction_dom}. Hence, $\mathbf{R}_t\to\mathbf{R}_0$. By continuity of the determinant and of matrix inversion, $\mathbf{R}_t$ is nonsingular for small $t$ and $\mathbf{R}_t^{-1}\to\mathbf{R}_0^{-1}$, so $\boldsymbol{\beta}_t\to\mathbf{0}$ by \ref{lemma:correction_mom}.

Now, verify the properties in \ref{lemma:correction_exact}. Since $\|\boldsymbol{\chi}\|\le K$ and $\boldsymbol{\beta}_t\to\mathbf{0}$, there is $\delta\in(0,\delta_0]$ such that for $t\in[0,\delta)$, $\mathbf{R}_t$ is nonsingular and $1+\boldsymbol{\beta}_t'\boldsymbol{\chi}\ge\tfrac12$ everywhere, so $c_t^{-1}\ge\tfrac12$. Thus, $\rho_t>0$, $p_t$ is nonnegative, and is zero wherever $\widetilde{p}_t$ is zero. In addition, $p_t$ integrates to one by the definition of $c_t$. Since $\mathbf{R}_t\boldsymbol{\beta}_t=-\mathbf{m}_t$, $\iint\mathbf{h}(\mathbf{x},\boldsymbol{\varepsilon};\boldsymbol{\theta}_t)\,p_t\,d\mathbf{x}\,d\boldsymbol{\varepsilon}=c_t(\mathbf{m}_t+\mathbf{R}_t\boldsymbol{\beta}_t)=\mathbf{0}_{m\times1}$.

For Part~\ref{lemma:correction_dqm_out}, we first show that $\rho_t$ is uniformly within $o(t)$ of 1:
\begin{align}
\sup_{(\mathbf{x},\boldsymbol{\varepsilon})}\big|\rho_t(\mathbf{x},\boldsymbol{\varepsilon})-1\big| &\le|c_t-1|+c_t\sup_{(\mathbf{x},\boldsymbol{\varepsilon})}\big|\boldsymbol{\beta}_t'\boldsymbol{\chi}(\mathbf{x},\boldsymbol{\varepsilon})\big|=c_t\,\big|c_t^{-1}-1\big|+c_t\sup_{(\mathbf{x},\boldsymbol{\varepsilon})}\big|\boldsymbol{\beta}_t'\boldsymbol{\chi}(\mathbf{x},\boldsymbol{\varepsilon})\big|\notag\\
&\le2c_tK\|\boldsymbol{\beta}_t\| \le4K\,\|\mathbf{R}_t^{-1}\|\,\|\mathbf{m}_t\|=o(t).\label{eq:corr_rho_bound}
\end{align}
The inequalities use the triangle inequality, $\|\boldsymbol{\chi}\|\le K$, $c_t^{-1}\ge\tfrac12$, $\boldsymbol{\beta}_t=-\mathbf{R}_t^{-1}\mathbf{m}_t$, and $c_t^{-1}-1=\boldsymbol{\beta}_t'\iint\boldsymbol{\chi}\,\widetilde{p}_t\,d\mathbf{x}\,d\boldsymbol{\varepsilon}$. The final equality uses \ref{lemma:correction_mom} and $\mathbf{R}_t^{-1}\to\mathbf{R}_0^{-1}$.

Write $\|\cdot\|$ for the norm of $L_2(d\mathbf{x}\,d\boldsymbol{\varepsilon})$. Since $\sqrt{p_t}-\sqrt{\widetilde{p}_t}=(\sqrt{\rho_t}-1)\sqrt{\widetilde{p}_t}$, $|\sqrt{\rho}-1|\le|\rho-1|$ for $\rho\ge0$, and $\|\sqrt{\widetilde{p}_t}\|=1$, the triangle inequality gives $\big\|(\sqrt{p_t}-\sqrt{p_{x\varepsilon}})/t-\tfrac12\zeta\sqrt{p_{x\varepsilon}}\big\|\le\big\|(\sqrt{\widetilde{p}_t}-\sqrt{p_{x\varepsilon}})/t-\tfrac12\zeta\sqrt{p_{x\varepsilon}}\big\|+t^{-1}\sup_{(\mathbf{x},\boldsymbol{\varepsilon})}|\rho_t-1|=o(1)$. The first term after the inequality is $o(1)$ by \ref{lemma:correction_dqm}, and the second is $o(1)$ by Equation~\ref{eq:corr_rho_bound}.

For \ref{lemma:correction_dom_out}, first note that Equation~\ref{eq:corr_rho_bound} implies $\sup_{(\mathbf{x},\boldsymbol{\varepsilon})}|\rho_t-1|\le t$ for all small $t$. There exists some sufficiently small $\delta$ such that this bound holds on $(0,\delta)$ and $\delta\le1$, so  $\rho_t\le1+t\le2$. Then, for $t\in(0,\delta)$, $|p_t-p_{x\varepsilon}|\le\rho_t\,|\widetilde{p}_t-p_{x\varepsilon}|+|\rho_t-1|\,p_{x\varepsilon}\le2t\,\bar{h}+t\,p_{x\varepsilon}$. The second inequality uses $\rho_t\le2$, Condition~\ref{lemma:correction_dom}, and $\sup_{(\mathbf{x},\boldsymbol{\varepsilon})}|\rho_t-1|\le t$.
\end{proof}

\begin{lemma}[Nuisance scores]
\label{lemma:semipar_multi_nuisance_tangent}
Impose Assumptions~\ref{ass:multi_smooth_general}, \ref{ass:NM}, and~\ref{ass:R}. For every submodel, $\eta=\EE[\eta_{x\varepsilon}\mid\mathbf{x},\mathbf{y};\boldsymbol{\theta}^*]$ lies in $\mathcal{S}$.
\end{lemma}
\begin{proof}
Let $\eta_{x\varepsilon}$ be the nuisance score of the submodel. By definition, $\eta\in\mathcal{S}$ requires the following conditions to hold: $\eta\in L_2(P)$, $\EE_P[\eta]=0$, and $\EE_P[\eta\,\mathbf{g}(\mathbf{x},\mathbf{y};\boldsymbol{\theta}^*)]=\mathbf{0}_{m\times1}$. The first condition holds because $\EE_P[\eta^2]\le\EE_{P_{x\varepsilon}}[\eta_{x\varepsilon}^2]<\infty$ by conditional Jensen.

For the other two conditions, first note that the law of iterated expectations (under $P_{x\varepsilon}$, $(\mathbf{x},\mathbf{f}(\mathbf{x},\boldsymbol{\varepsilon};\boldsymbol{\theta}^*))$ has law $P$) gives $\EE_P[\eta]=\EE_{P_{x\varepsilon}}[\eta_{x\varepsilon}]$ and $\EE_{P}\bigl[\eta(\mathbf{x},\mathbf{y})\,\mathbf{g}(\mathbf{x},\mathbf{y};\boldsymbol{\theta}^*)\bigr] =\EE_{P_{x\varepsilon}}\bigl[\eta_{x\varepsilon}(\mathbf{x},\boldsymbol{\varepsilon})\,\mathbf{h}(\mathbf{x},\boldsymbol{\varepsilon};\boldsymbol{\theta}^*)\bigr].$ The right sides of these two equalities are the left sides of the two equations below. Hence, to prove the claim, it suffices to show that
\begin{equation}
\label{eq:nuis_target} \EE_{P_{x\varepsilon}}[\eta_{x\varepsilon}]=0,\qquad\EE_{P_{x\varepsilon}}\bigl[\mathbf{h}(\mathbf{x},\boldsymbol{\varepsilon};\boldsymbol{\theta}^*)\,\eta_{x\varepsilon}(\mathbf{x},\boldsymbol{\varepsilon})\bigr]=\mathbf{0}_{m\times1},
\end{equation}
which requires showing
\begin{equation}
\label{eq:nuis_L1} \iint\Big|\frac{p_{x\varepsilon,t}-p_{x\varepsilon}}{t}-\eta_{x\varepsilon}p_{x\varepsilon}\Big|\,d\mathbf{x}\,d\boldsymbol{\varepsilon}\to0\quad\text{as }t\downarrow0.
\end{equation}
To prove Equation~\ref{eq:nuis_L1}, suppress $(\mathbf{x},\boldsymbol{\varepsilon})$ for readability, write $w_t=(\sqrt{p_{x\varepsilon,t}}-\sqrt{p_{x\varepsilon}})/t$, and write $\|\cdot\|$ for the norm of $L_2(d\mathbf{x}\,d\boldsymbol{\varepsilon})$. Then $\iint\Big|\frac{p_{x\varepsilon,t}-p_{x\varepsilon}}{t}-\eta_{x\varepsilon}p_{x\varepsilon}\Big|\,d\mathbf{x}\,d\boldsymbol{\varepsilon} \le\big\|w_t-\tfrac12\eta_{x\varepsilon}\sqrt{p_{x\varepsilon}}\big\|\,\big\|\sqrt{p_{x\varepsilon,t}}+\sqrt{p_{x\varepsilon}}\big\|+\big\|\tfrac12\eta_{x\varepsilon}\sqrt{p_{x\varepsilon}}\big\|\,\big\|\sqrt{p_{x\varepsilon,t}}-\sqrt{p_{x\varepsilon}}\big\|\to0.$ The inequality follows from $p_{x\varepsilon,t}-p_{x\varepsilon}=(\sqrt{p_{x\varepsilon,t}}-\sqrt{p_{x\varepsilon}})(\sqrt{p_{x\varepsilon,t}}+\sqrt{p_{x\varepsilon}})$. The limit follows from differentiability in quadratic mean (Part~\ref{def:submodel_dqm} of \Cref{def:submodel}), since $\|\sqrt{p_{x\varepsilon,t}}+\sqrt{p_{x\varepsilon}}\|\le2$.

For the first equation of Equation~\ref{eq:nuis_target}, $\iint(p_{x\varepsilon,t}-p_{x\varepsilon})\,d\mathbf{x}\,d\boldsymbol{\varepsilon}=0$ for every $t$ because $p_{x\varepsilon,t}$ and $p_{x\varepsilon}$ are densities. Hence, $\big|\EE_{P_{x\varepsilon}}[\eta_{x\varepsilon}]\big| =\Big|\iint\Big(\eta_{x\varepsilon}p_{x\varepsilon}-\frac{p_{x\varepsilon,t}-p_{x\varepsilon}}{t}\Big)\,d\mathbf{x}\,d\boldsymbol{\varepsilon}\Big| \le\iint\Big|\frac{p_{x\varepsilon,t}-p_{x\varepsilon}}{t}-\eta_{x\varepsilon}p_{x\varepsilon}\Big|\,d\mathbf{x}\,d\boldsymbol{\varepsilon}\to0$ where the limit follows from Equation~\ref{eq:nuis_L1}.

Now consider the second equation of Equation~\ref{eq:nuis_target}. For sufficiently small $t$, $\boldsymbol{\theta}_t\in\nn$. Then $\iint\mathbf{h}(\cdot;\boldsymbol{\theta}_t)\,\frac{p_{x\varepsilon,t}-p_{x\varepsilon}}{t}\,d\mathbf{x}\,d\boldsymbol{\varepsilon}=\frac1t\big(\iint\mathbf{h}(\cdot;\boldsymbol{\theta}_t)\,p_{x\varepsilon,t}\,-\mathbf{h}(\cdot;\boldsymbol{\theta}_t)\,p_{x\varepsilon}\,d\mathbf{x}\,d\boldsymbol{\varepsilon}\big)=\mathbf{0}_{m\times1}$, where the second equality holds from \Cref{def:submodel}\ref{def:submodel_mom} and Equation~\ref{eq:moment_conditions} (evaluated at $\boldsymbol{\theta}_t$). Since convergence in $L_1$ implies convergence almost everywhere along a subsequence, Equation~\ref{eq:nuis_L1} implies that every sequence $t_n\downarrow0$ has a subsequence $t_{n_k}$ along which $(p_{x\varepsilon,t_{n_k}}-p_{x\varepsilon})/t_{n_k}\to\eta_{x\varepsilon}p_{x\varepsilon}$ almost everywhere. Subtracting $\iint\mathbf{h}(\cdot;\boldsymbol{\theta}_t)(p_{x\varepsilon,t}-p_{x\varepsilon})/t\,d\mathbf{x}\,d\boldsymbol{\varepsilon}$ (which equals 0 for sufficiently small $t$) at $t=t_{n_k}$ gives $\EE_{P_{x\varepsilon}}[\mathbf{h}(\cdot;\boldsymbol{\theta}^*)\eta_{x\varepsilon}]=\iint\big(\mathbf{h}(\cdot;\boldsymbol{\theta}^*)\eta_{x\varepsilon}p_{x\varepsilon}-\mathbf{h}(\cdot;\boldsymbol{\theta}_{t_{n_k}})(p_{x\varepsilon,t_{n_k}}-p_{x\varepsilon})/t_{n_k}\big)\,d\mathbf{x}\,d\boldsymbol{\varepsilon}$, which tends to zero by dominated convergence. Verifying, the integrand tends to zero almost everywhere because $\mathbf{h}$ is continuous in $\boldsymbol{\theta}$. Part~\ref{def:submodel_dom} of \Cref{def:submodel} gives $|p_{x\varepsilon,t}-p_{x\varepsilon}|\le t\bar{h}$, and hence (since $(p_{x\varepsilon,t_{n_k}}-p_{x\varepsilon})/t_{n_k}\to\eta_{x\varepsilon}p_{x\varepsilon}$ a.e.) $|\eta_{x\varepsilon}p_{x\varepsilon}|\le\bar{h}$ almost everywhere. The integrand is therefore bounded by $2\sup_{\boldsymbol{\theta}\in\nn}\|\mathbf{h}(\cdot;\boldsymbol{\theta})\|\,\bar{h}$, which is integrable.
\end{proof}

\subsubsection{Proof of Proposition~\ref{prop:tangent}}
\label{subsubsec:tangent_proof}

\begin{proof}[Proof of \Cref{prop:tangent}]
\noindent\emph{Part~\ref{prop:tangent_dqm}.} Fix a submodel, and write $\|\cdot\|$ for the norm of $L_2(d\mathbf{x}\,d\mathbf{y})$. By \Cref{def:diffpath}, it suffices to show $\big\|\sqrt{q_t}-\sqrt{q_0}-\tfrac12t\,(\mathbf{a}'\dot{\boldsymbol{\ell}}+\eta)\sqrt{q_0}\big\|=o(t).$ Let $\bar{\eta}_t$ be the function $\bar{\zeta}_t$ of \Cref{lemma:cont} with $\zeta=\eta_{x\varepsilon}$. Then
\begin{align*}
\sqrt{q_t}-\sqrt{q_0}-\tfrac12t\,(\mathbf{a}'\dot{\boldsymbol{\ell}}+\eta)\sqrt{q_0} &=\Big[\sqrt{q_t}-\sqrt{\bar{q}_t}-\tfrac12t\,\bar{\eta}_t\sqrt{\bar{q}_t}\Big] +\tfrac12t\Big[\bar{\eta}_t\sqrt{\bar{q}_t}-\bar{\eta}_0\sqrt{q_0}\Big]\\
&\quad+\Big[\sqrt{\bar{q}_t}-\sqrt{q_0}-\tfrac12t\,\mathbf{a}'\dot{\boldsymbol{\ell}}\sqrt{q_0}\Big].
\end{align*}
The equality uses $\bar{q}_0=q_0$ and $\bar{\eta}_0=\eta$, where the latter holds because at $t=0$ the data are $\big(\mathbf{x},\mathbf{f}(\mathbf{x},\boldsymbol{\varepsilon};\boldsymbol{\theta}^*)\big)$ whatever the value of $\mathbf{u}$. The first term after the equality in the preceding display is $o(t)$ from \Cref{lemma:image} (applied with $Y_1=(\mathbf{x},\boldsymbol{\varepsilon})$, $P_t=P_{x\varepsilon,t}$, $b=\eta_{x\varepsilon}$, $Y_2=\mathbf{u}$, $Q_t=P_{u,t}$, $\Psi_t(\mathbf{x},\boldsymbol{\varepsilon},\mathbf{u})=\big(\mathbf{x},\mathbf{f}(\mathbf{x},\boldsymbol{\varepsilon};\boldsymbol{\theta}_t+\mathbf{U}\mathbf{s}\sqrt{t})\big)$, and $\mu$ the Lebesgue measure on $(\mathbf{x},\mathbf{y})$). The second term is $o(t)$ by \Cref{lemma:cont}. The third term is $o(t)$ by \Cref{lemma:param_path}. This proves the claim and \Cref{lemma:semipar_multi_nuisance_tangent} implies that $\eta\in\mathcal{S}$.

\noindent\emph{Part~\ref{prop:tangent_attain}.} Fix $\mathbf{c}\in\RR^p$, $\boldsymbol{\Lambda}\succeq\mathbf{0}$, and $\xi\in\mathcal{S}$. Proceed in four steps. Step~\ref{prop:tangent_step1} fixes the parametric part. Step~\ref{prop:tangent_step2} builds a nuisance path that satisfies the moment condition (up to $o(t)$). Step~\ref{prop:tangent_step3} applies \Cref{lemma:correction} and shows the result gives a submodel. Step~\ref{prop:tangent_step4} computes the score.

\begin{enumerate}[label=Step~\arabic*., ref=\arabic*, wide=0pt, itemsep=0pt]
\item\label{prop:tangent_step1} Take $s_i=\Lambda_{ii}^{1/2}$ and $C_{ii}=1$. For $i\neq j$, take $C_{ij}=\Lambda_{ij}/(s_is_j)$ when $s_is_j>0$ and $C_{ij}=0$ otherwise. Let every $P_{u,t}$ be the law of $\mathbf{C}^{1/2}\mathbf{z}$, where the components of $\mathbf{z}$ are independent and bounded, with mean zero and unit variance. Then $\mathbf{s}\mathbf{s}'\odot\mathbf{C}=\boldsymbol{\Lambda}$, and Parts~\ref{def:submodel_par} and~\ref{def:submodel_u} of \Cref{def:submodel} hold.

\item\label{prop:tangent_step2}\emergencystretch=2em Under $P_{x\varepsilon}$, $(\mathbf{x},\mathbf{f}(\mathbf{x},\boldsymbol{\varepsilon};\boldsymbol{\theta}^*))$ has law $P$. Since $\xi\in\mathcal{S}$, $\xi\big(\mathbf{x},\mathbf{f}(\mathbf{x},\boldsymbol{\varepsilon};\boldsymbol{\theta}^*)\big)$ has mean zero and finite second moment under $P_{x\varepsilon}$, and $\EE_{P_{x\varepsilon}}\big[\mathbf{h}(\mathbf{x},\boldsymbol{\varepsilon};\boldsymbol{\theta}^*)\,\xi\big(\mathbf{x},\mathbf{f}(\mathbf{x},\boldsymbol{\varepsilon};\boldsymbol{\theta}^*)\big)\big]=\EE_P\big[\mathbf{g}(\mathbf{x},\mathbf{y};\boldsymbol{\theta}^*)\,\xi(\mathbf{x},\mathbf{y})\big]=\mathbf{0}_{m\times1}$. Let $\widetilde{p}_t(\mathbf{x},\boldsymbol{\varepsilon})=\widetilde{c}_t\,k\big(t\xi\big(\mathbf{x},\mathbf{f}(\mathbf{x},\boldsymbol{\varepsilon};\boldsymbol{\theta}^*)\big)\big)\,p_{x\varepsilon}(\mathbf{x},\boldsymbol{\varepsilon})$ for $k(v)=2(1+e^{-2v})^{-1},$ where $\widetilde{c}_t$ makes $\widetilde{p}_t$ integrate to one. $\widetilde{p}_t$ is the path of Example~25.16 of \citet{vanderVaart1998}. For this path, the moment condition need not hold exactly. Step~\ref{prop:tangent_step3} (to follow) will ``correct'' the path with \Cref{lemma:correction} applied with $\zeta=\xi\big(\mathbf{x},\mathbf{f}(\mathbf{x},\boldsymbol{\varepsilon};\boldsymbol{\theta}^*)\big)$. The rest of this step checks the lemma's three conditions.

Condition~\ref{lemma:correction_dqm} of \Cref{lemma:correction} holds by Example~25.16 of \citet{vanderVaart1998}.

For what follows, write $\xi$ for $\xi(\mathbf{x},\mathbf{f}(\mathbf{x},\boldsymbol{\varepsilon};\boldsymbol{\theta}^*))$. The verifications of Conditions~\ref{lemma:correction_dom} and~\ref{lemma:correction_mom} use $|\widetilde{c}_t^{-1}-1|\le t\,\EE_{P_{x\varepsilon}}|\xi|$, which follows from $|k(v)-1|\le|v|$ (as $k(0)=1$ and $0<k'\le1$) and is finite because $\xi$ is square integrable. Take $\delta_0>0$ with $\delta_0\,\EE_{P_{x\varepsilon}}|\xi|\le\tfrac12$ and $\boldsymbol{\theta}_t\in\nn$ for every $t\in[0,\delta_0)$. Then $\widetilde{c}_t^{-1}\ge\tfrac12$ and $\widetilde{c}_t\le2$ for $t\in[0,\delta_0)$.

For Condition~\ref{lemma:correction_dom}, write $\widetilde{p}_t-p_{x\varepsilon}=\widetilde{c}_t\big(k(t\xi)-1\big)p_{x\varepsilon}+(\widetilde{c}_t-1)p_{x\varepsilon}$. Since $|k(v)-1|\le|v|$, $\widetilde{c}_t\le2$, and $|\widetilde{c}_t-1|=\widetilde{c}_t|\widetilde{c}_t^{-1}-1|\le2t\,\EE_{P_{x\varepsilon}}|\xi|$, we have $|\widetilde{p}_t-p_{x\varepsilon}|\le2t|\xi|\,p_{x\varepsilon}+2t\,\EE_{P_{x\varepsilon}}|\xi|\,p_{x\varepsilon}=t\bar{h}$ with $\bar{h}=2\big(|\xi|+\EE_{P_{x\varepsilon}}|\xi|\big)p_{x\varepsilon}$. The integrability requirement of Condition~\ref{lemma:correction_dom} follows from \Cref{lemma:envelopes}\ref{lemma:envelopes_h} applied with $\zeta=\xi$ and $\zeta\equiv1$.

For Condition~\ref{lemma:correction_mom}, the definition of $\widetilde{p}_t$ gives $\mathbf{m}_t=\widetilde{c}_t\iint\mathbf{h}(\cdot;\boldsymbol{\theta}_t)\,k(t\xi)\,p_{x\varepsilon}\,d\mathbf{x}\,d\boldsymbol{\varepsilon}$. Since $\widetilde{c}_t\le2$, it suffices to show that the integral is $o(t)$. Let $r_t=k(t\xi)-1-t\xi$ so that $\iint\mathbf{h}(\cdot;\boldsymbol{\theta}_t)\,k(t\xi)\,p_{x\varepsilon}\,d\mathbf{x}\,d\boldsymbol{\varepsilon} = \iint\mathbf{h}(\cdot;\boldsymbol{\theta}_t)\,p_{x\varepsilon}\,d\mathbf{x}\,d\boldsymbol{\varepsilon} +t\iint\mathbf{h}(\cdot;\boldsymbol{\theta}_t)\,\xi\,p_{x\varepsilon}\,d\mathbf{x}\,d\boldsymbol{\varepsilon} +\iint\mathbf{h}(\cdot;\boldsymbol{\theta}_t)\,r_t\,p_{x\varepsilon}\,d\mathbf{x}\,d\boldsymbol{\varepsilon}$. The first integral is zero by Equation~\ref{eq:moment_conditions}. By dominated convergence, the second integral tends to $\EE_{P_{x\varepsilon}}[\mathbf{h}(\cdot;\boldsymbol{\theta}^*)\,\xi]$ (since $\mathbf{h}$ is continuous in $\boldsymbol{\theta}$ and the integrand is bounded by $\sup_{\boldsymbol{\theta}\in\nn}\|\mathbf{h}(\cdot;\boldsymbol{\theta})\|\,|\xi|\,p_{x\varepsilon}$, which is integrable by Part~\ref{lemma:envelopes_h} of \Cref{lemma:envelopes}). This limit is zero by the identity at the start of this step. For the third integral, $k(v)=1+\tanh(v)$ gives $|r_t|\le2t|\xi|\min\{1,t|\xi|\}$, so the third integral divided by $t$ is at most $2\iint\sup_{\boldsymbol{\theta}\in\nn}\|\mathbf{h}(\cdot;\boldsymbol{\theta})\|\,|\xi|\min\{1,t|\xi|\}\,p_{x\varepsilon}$. This tends to zero by dominated convergence with the same envelope.

\item\label{prop:tangent_step3} Now verify the requirements of \Cref{def:submodel}. Let $\rho_t$ and $\delta$ be as in \Cref{lemma:correction} for this $\widetilde{p}_t$. Set $p_{x\varepsilon,t}=\rho_t\widetilde{p}_t$ for $t\in[0,\delta)$. The submodel is indexed by $[0,\delta)$. Step~\ref{prop:tangent_step1} gives Parts~\ref{def:submodel_par} and~\ref{def:submodel_u}. Part~\ref{def:submodel_dqm} of \Cref{def:submodel} follows from Parts~\ref{lemma:correction_exact} and~\ref{lemma:correction_dqm_out} of \Cref{lemma:correction}. Part~\ref{def:submodel_mom} of \Cref{def:submodel} is the moment condition in Part~\ref{lemma:correction_exact} of \Cref{lemma:correction}. Part~\ref{def:submodel_dom} of \Cref{def:submodel} follows from Part~\ref{lemma:correction_dom_out} of \Cref{lemma:correction} with the dominating function $2\bar{h}+p_{x\varepsilon}$.

\item\label{prop:tangent_step4} By Step~\ref{prop:tangent_step3}, the nuisance score of the submodel is $\xi\big(\mathbf{x},\mathbf{f}(\mathbf{x},\boldsymbol{\varepsilon};\boldsymbol{\theta}^*)\big)$. By Part~\ref{prop:tangent_dqm} of the proposition, its score is therefore $\mathbf{a}'\dot{\boldsymbol{\ell}}+\EE\big[\xi\big(\mathbf{x},\mathbf{f}(\mathbf{x},\boldsymbol{\varepsilon};\boldsymbol{\theta}^*)\big)\mid\mathbf{x},\mathbf{y};\boldsymbol{\theta}^*\big]$. Under $P_{x\varepsilon}$, $\mathbf{y}=\mathbf{f}(\mathbf{x},\boldsymbol{\varepsilon};\boldsymbol{\theta}^*)$, so $\xi\big(\mathbf{x},\mathbf{f}(\mathbf{x},\boldsymbol{\varepsilon};\boldsymbol{\theta}^*)\big)=\xi(\mathbf{x},\mathbf{y})$ is a function of the data and the conditional expectation is $\xi$. The score is therefore $(\mathbf{c}',\boldsymbol{\lambda}')\dot{\boldsymbol{\ell}}+\xi$.
\end{enumerate}

\noindent\emph{Part~\ref{prop:tangent_set}.}  The tangent set is a convex cone because $\mathcal{C}$ is a convex cone and $\RR^{p}$ and $\mathcal{S}$ are linear spaces. Part~\ref{prop:tangent_dqm} places the score of every submodel with $\mathbf{c}=\mathbf{0}$ and $\mathbf{s}=\mathbf{0}$ in $\mathcal{S}$, which is closed, so $\dot{\pp}_\eta\subseteq\mathcal{S}$. Part~\ref{prop:tangent_attain} with $\mathbf{c}=\mathbf{0}$ and $\boldsymbol{\Lambda}=\mathbf{0}$ gives $\mathcal{S}\subseteq\dot{\pp}_\eta$.
\end{proof}

\subsubsection{Efficient score}
\label{subsubsec:effscore}

\begin{lemma}[Cross moments of the parametric score]
\label{lemma:score_crossmoments}
Impose Assumptions~\ref{ass:multi_smooth_general}, \ref{ass:NM}, \ref{ass:multi_regularity}, and~\ref{ass:R}, and let $\dot{\boldsymbol{\ell}}$ be as defined in Equation~\ref{eq:param_score}. Then $\EE_P\big[\dot{\boldsymbol{\ell}}(\mathbf{x},\mathbf{y})\mathbf{g}(\mathbf{x},\mathbf{y};\boldsymbol{\theta}^*)'\big]=\begin{bmatrix} -\mathbf{G} & -\tfrac12\mathbf{H} \end{bmatrix}'.$
\end{lemma}

\begin{proof}
Fix the moment function at $\boldsymbol{\theta}^*$. For $\boldsymbol{\theta}\in\nn$, the law of the unconscious statistician gives $\iint\mathbf{g}(\mathbf{x},\mathbf{y};\boldsymbol{\theta}^*)\,p_{xy}(\mathbf{x},\mathbf{y};\boldsymbol{\theta})\,d\mathbf{x}\,d\mathbf{y}=\EE_{P_{x\varepsilon}}\big[\mathbf{g}\big(\mathbf{x},\mathbf{f}(\mathbf{x},\boldsymbol{\varepsilon};\boldsymbol{\theta});\boldsymbol{\theta}^*\big)\big].$ Both blocks of $\EE_P[\dot{\boldsymbol{\ell}}\mathbf{g}']$ follow from differentiating the preceding equation in $\boldsymbol{\theta}$ at $\boldsymbol{\theta}^*$ (once for $\mathbf{c}$ and twice for $\boldsymbol{\lambda}$):
\begin{align*}
\iint\mathbf{g}(\cdot;\boldsymbol{\theta}^*)\frac{\partial p_{xy}(\cdot;\boldsymbol{\theta}^*)}{\partial\boldsymbol{\theta}'}\,d\mathbf{x}\,d\mathbf{y}=\EE_{P_{x\varepsilon}}\Big[\frac{\partial}{\partial\boldsymbol{\tau}'}\mathbf{g}\big(\mathbf{x},\mathbf{f}(\mathbf{x},\boldsymbol{\varepsilon};\boldsymbol{\tau});\boldsymbol{\theta}^*\big)\Big]_{\boldsymbol{\tau}=\boldsymbol{\theta}^*}&=-\mathbf{G},\\
\iint g_r(\cdot;\boldsymbol{\theta}^*)\frac{\partial^2p_{xy}(\cdot;\boldsymbol{\theta}^*)}{\partial\boldsymbol{\theta}\partial\boldsymbol{\theta}'}\,d\mathbf{x}\,d\mathbf{y}=\EE_{P_{x\varepsilon}}\Big[\frac{\partial^2}{\partial\boldsymbol{\tau}\partial\boldsymbol{\tau}'}g_r\big(\mathbf{x},\mathbf{f}(\mathbf{x},\boldsymbol{\varepsilon};\boldsymbol{\tau});\boldsymbol{\theta}^*\big)\Big]_{\boldsymbol{\tau}=\boldsymbol{\theta}^*}&=-\mathbf{H}_r.
\end{align*}
The exchanges of derivatives and integrals left of the first equality follow from Assumption~\ref{ass:R}\ref{ass:R_dom}. The exchanges of derivatives and integrals right of the first equality follow from Assumption~\ref{ass:multi_regularity}\ref{ass:multi_regularity_tautau} and~\ref{ass:multi_regularity_tau}. The final equalities are Parts~\ref{lemma:moment_chainrule_grad} and~\ref{lemma:moment_chainrule_hess} of \Cref{lemma:moment_chainrule}. For the bottom equation, the cross-partial terms vanish under Assumption~\ref{ass:multi_smooth_general}\ref{ass:multi_smooth_general_crosspartial}. Combining the above display with Equation~\ref{eq:param_score} gives $\EE_P[\dot{\boldsymbol{\ell}}\mathbf{g}']=\begin{bmatrix} -\mathbf{G} & -\tfrac12\mathbf{H} \end{bmatrix}'$.
\end{proof}

\begin{lemma}[Orthogonal complement]
\label{lemma:multi_nuisance_orthog_tangent}
Impose Assumptions~\ref{ass:multi_smooth_general}, \ref{ass:NM}, \ref{ass:multi_regularity}, \ref{ass:R}, and~\ref{ass:score_dom}. Within the Hilbert space of measurable, mean-zero, finite-variance functions of $(\mathbf{x},\mathbf{y})$, the orthogonal complement of the density tangent space is $\dot{\pp}_{\eta}^{\perp} = \bigl\{\mathbf{A}\mathbf{g}(\mathbf{x}, \mathbf{y}; \boldsymbol{\theta}^*) : \mathbf{A} \in \RR^{1 \times m}\bigr\}.$ For any measurable, mean-zero, finite-variance $h(\mathbf{x},\mathbf{y})$ and \\ $\boldsymbol{\Sigma}=\EE_P[\mathbf{g}(\mathbf{x},\mathbf{y};\boldsymbol{\theta}^*)\mathbf{g}(\mathbf{x},\mathbf{y};\boldsymbol{\theta}^*)']$, the projection onto $\dot{\pp}_{\eta}$ satisfies
\begin{align}
h - \Pi(h \mid \dot{\pp}_{\eta}) = \EE_{P}\big[h\mathbf{g}(\mathbf{x},\mathbf{y};\boldsymbol{\theta}^*)'\big]\boldsymbol{\Sigma}^{-1}\mathbf{g}(\mathbf{x},\mathbf{y};\boldsymbol{\theta}^*). \label{eq:multi_nuisance_orthog_tangent}
\end{align}

\end{lemma}

\begin{proof}

Take $\mathbf{A}\in\RR^{1\times m}$ and $\eta\in\dot{\pp}_{\eta}$. Then $\EE_{P}[\eta \mathbf{g}(\mathbf{x},\mathbf{y};\boldsymbol{\theta}^*)]=\mathbf{0}$ by Part~\ref{prop:tangent_set} of \Cref{prop:tangent}, so $\EE_{P}\bigl[\mathbf{A}\mathbf{g}(\mathbf{x},\mathbf{y};\boldsymbol{\theta}^*)\eta(\mathbf{x},\mathbf{y})\bigr]=\mathbf{A}\EE_{P}[\mathbf{g}\eta]=0.$ Therefore, $\{\mathbf{A}\mathbf{g}(\mathbf{x},\mathbf{y};\boldsymbol{\theta}^*):\mathbf{A}\in\RR^{1\times m}\}\subseteq\dot{\pp}_{\eta}^{\perp}$.

Now take any measurable, mean-zero, finite-variance $h(\mathbf{x},\mathbf{y})$. Set $\mathbf{A}=\linebreak \EE_{P_{x\varepsilon}}\bigl[h(\mathbf{x}, \mathbf{f}(\mathbf{x}, \boldsymbol{\varepsilon}; \boldsymbol{\theta}^*))\mathbf{g}(\mathbf{x}, \mathbf{f}(\mathbf{x}, \boldsymbol{\varepsilon}; \boldsymbol{\theta}^*); \boldsymbol{\theta}^*)'\bigr]\boldsymbol{\Sigma}^{-1}$ where $\boldsymbol{\Sigma}=\linebreak \EE_{P_{x\varepsilon}}[\mathbf{g}(\mathbf{x}, \mathbf{f}(\mathbf{x}, \boldsymbol{\varepsilon}; \boldsymbol{\theta}^*); \boldsymbol{\theta}^*)\mathbf{g}(\mathbf{x}, \mathbf{f}(\mathbf{x}, \boldsymbol{\varepsilon}; \boldsymbol{\theta}^*); \boldsymbol{\theta}^*)']$. Note that $\boldsymbol{\Sigma}$ is finite and positive definite by Assumption~\ref{ass:NM}\ref{ass:NM_g2finite}. The difference $h(\mathbf{x},\mathbf{y})-\mathbf{A}\mathbf{g}(\mathbf{x},\mathbf{y};\boldsymbol{\theta}^*)$ is measurable, has finite variance, and is mean zero, and it lies in $\dot{\pp}_{\eta}$ since $\EE_{P_{x\varepsilon}}\bigl[(h(\mathbf{x}, \mathbf{f}(\mathbf{x}, \boldsymbol{\varepsilon}; \boldsymbol{\theta}^*)) - \mathbf{A}\mathbf{g}(\mathbf{x}, \mathbf{f}(\mathbf{x}, \boldsymbol{\varepsilon}; \boldsymbol{\theta}^*); \boldsymbol{\theta}^*))\mathbf{g}(\mathbf{x}, \mathbf{f}(\mathbf{x}, \boldsymbol{\varepsilon}; \boldsymbol{\theta}^*); \boldsymbol{\theta}^*)'\bigr] = \mathbf{0}$. The left side equals $\EE_{P}[(h-\mathbf{A}\mathbf{g})\mathbf{g}']=\mathbf{0}$ by the change of variables, so the membership follows from Part~\ref{prop:tangent_set} of \Cref{prop:tangent}. Since $\mathbf{A}\mathbf{g}(\mathbf{x},\mathbf{y};\boldsymbol{\theta}^*)\in\dot{\pp}_{\eta}^{\perp}$ (from the previous paragraph), Equation~\ref{eq:multi_nuisance_orthog_tangent} follows from the Hilbert projection theorem noting that $\dot{\pp}_{\eta}$ is closed (Part~\ref{prop:tangent_set} of \Cref{prop:tangent}).

Now suppose $h(\mathbf{x},\mathbf{y})\in\dot{\pp}_{\eta}^{\perp}$, and let $\mathbf{A}$ be as above. Consider $h(\mathbf{x},\mathbf{y})-\mathbf{A}\mathbf{g}(\mathbf{x},\mathbf{y};\boldsymbol{\theta}^*).$ By the previous paragraph, this function lies in $\dot{\pp}_{\eta}$. Since both terms of the above display lie in $\dot{\pp}_\eta^\perp$ ($h$ by hypothesis and $\mathbf{A}\mathbf{g}$ by the first paragraph), the function also lies in $\dot{\pp}_{\eta}^{\perp}$ and is zero almost surely. Therefore, $h(\mathbf{x},\mathbf{y})=\mathbf{A}\mathbf{g}(\mathbf{x},\mathbf{y};\boldsymbol{\theta}^*)$ almost surely and $\{\mathbf{A}\mathbf{g}(\mathbf{x},\mathbf{y};\boldsymbol{\theta}^*):\mathbf{A}\in\RR^{1\times m}\}\supseteq\dot{\pp}_{\eta}^{\perp}$. Combined with the first part of the proof, $\{\mathbf{A}\mathbf{g}(\mathbf{x},\mathbf{y};\boldsymbol{\theta}^*):\mathbf{A}\in\RR^{1\times m}\}=\dot{\pp}_{\eta}^{\perp}$.
\end{proof}

\begin{lemma}[Efficient score and efficient information]
\label{lemma:semipar_influence}
Impose Assumptions~\ref{ass:multi_smooth_general}, \ref{ass:NM}, \ref{ass:multi_regularity}, \ref{ass:R}, and~\ref{ass:score_dom}. Then the efficient score for $\boldsymbol{\lambda}$ and the efficient information are $\widetilde{\boldsymbol{\ell}}_{\boldsymbol{\lambda}}=-\tfrac12\mathbf{H}'\boldsymbol{\Sigma}^{-1}\mathbf{M}\mathbf{g}(\mathbf{x},\mathbf{y};\boldsymbol{\theta}^*)$ and $\widetilde{\mathbf{I}}=\EE_P\big[\widetilde{\boldsymbol{\ell}}_{\boldsymbol{\lambda}}\widetilde{\boldsymbol{\ell}}_{\boldsymbol{\lambda}}'\big]=\boldsymbol{\Omega}/4$ respectively where $\widetilde{\mathbf{I}}$ is positive semidefinite and possibly singular.
\end{lemma}

\begin{proof}
Guess and verify. The displayed $\widetilde{\boldsymbol{\ell}}_{\boldsymbol{\lambda}}$ equals the efficient score $\dot{\boldsymbol{\ell}}_{\boldsymbol{\lambda}}-\Pi(\dot{\boldsymbol{\ell}}_{\boldsymbol{\lambda}}\mid\dot{\mathcal{P}}_{\mathrm{nuis}})$ if and only if (a) $\widetilde{\boldsymbol{\ell}}_{\boldsymbol{\lambda}}$ is orthogonal to $\dot{\mathcal{P}}_{\mathrm{nuis}}$ and (b) $\dot{\boldsymbol{\ell}}_{\boldsymbol{\lambda}}-\widetilde{\boldsymbol{\ell}}_{\boldsymbol{\lambda}}$ lies in $\dot{\mathcal{P}}_{\mathrm{nuis}}$.

Start with (a). Since $\dot{\mathcal{P}}_{\mathrm{nuis}}=\mathrm{lin}\{\dot{\boldsymbol{\ell}}_{\mathbf{c}},\dot{\pp}_{\eta}\}$, it suffices to show that $\widetilde{\boldsymbol{\ell}}_{\boldsymbol{\lambda}}$ is orthogonal to both $\dot{\pp}_{\eta}$ and $\dot{\boldsymbol{\ell}}_{\mathbf{c}}$. The first is immediate from \Cref{lemma:multi_nuisance_orthog_tangent}. For the second, \Cref{lemma:score_crossmoments} gives $\EE_P[\mathbf{g}\dot{\boldsymbol{\ell}}_{\mathbf{c}}']=-\mathbf{G}$, so $\EE_P\big[\widetilde{\boldsymbol{\ell}}_{\boldsymbol{\lambda}}\dot{\boldsymbol{\ell}}_{\mathbf{c}}'\big]=\tfrac12\mathbf{H}'\boldsymbol{\Sigma}^{-1}\mathbf{M}\mathbf{G}=\mathbf{0}$ since $\mathbf{M}\mathbf{G}=\mathbf{0}$.

Continue to (b). Since $\dot{\mathcal{P}}_{\mathrm{nuis}}=\mathrm{lin}\{\dot{\boldsymbol{\ell}}_{\mathbf{c}},\dot{\pp}_{\eta}\}$, it suffices to write $\dot{\boldsymbol{\ell}}_{\boldsymbol{\lambda}}-\widetilde{\boldsymbol{\ell}}_{\boldsymbol{\lambda}}$ as a linear combination of the components of $\dot{\boldsymbol{\ell}}_{\mathbf{c}}$ plus an element of $\dot{\pp}_{\eta}$. Let $\boldsymbol{\eta}_0=\dot{\boldsymbol{\ell}}_{\boldsymbol{\lambda}}-\widetilde{\boldsymbol{\ell}}_{\boldsymbol{\lambda}}-\tfrac12\mathbf{H}'\boldsymbol{\Sigma}^{-1}\mathbf{G}(\mathbf{G}'\boldsymbol{\Sigma}^{-1}\mathbf{G})^{-1}\dot{\boldsymbol{\ell}}_{\mathbf{c}}$, so that
\begin{align}
\label{eq:multi_nuisance_orthog_tangent_decomp} \dot{\boldsymbol{\ell}}_{\boldsymbol{\lambda}}-\widetilde{\boldsymbol{\ell}}_{\boldsymbol{\lambda}}=\tfrac12\mathbf{H}'\boldsymbol{\Sigma}^{-1}\mathbf{G}(\mathbf{G}'\boldsymbol{\Sigma}^{-1}\mathbf{G})^{-1}\dot{\boldsymbol{\ell}}_{\mathbf{c}}+\boldsymbol{\eta}_0.
\end{align}
The first term is a linear combination of $\dot{\boldsymbol{\ell}}_{\mathbf{c}}$. It remains to place $\boldsymbol{\eta}_0$ in $\dot{\pp}_{\eta}$.

The vector $\boldsymbol{\eta}_0$ is mean zero, since each component of $\dot{\boldsymbol{\ell}}$ is a score of a submodel that is differentiable in quadratic mean and $\EE_P[\mathbf{g}]=\mathbf{0}$. The vector $\boldsymbol{\eta}_0$ is also uncorrelated with $\mathbf{g}$. \Cref{lemma:score_crossmoments} gives $\EE_P[\dot{\boldsymbol{\ell}}_{\boldsymbol{\lambda}}\mathbf{g}']=-\tfrac12\mathbf{H}'$ and $\EE_P[\dot{\boldsymbol{\ell}}_{\mathbf{c}}\mathbf{g}']=-\mathbf{G}'$, and $\EE_P[\widetilde{\boldsymbol{\ell}}_{\boldsymbol{\lambda}}\mathbf{g}']=-\tfrac12\mathbf{H}'\boldsymbol{\Sigma}^{-1}\mathbf{M}\boldsymbol{\Sigma}=-\tfrac12\mathbf{H}'\mathbf{M}'$, so $\EE_P[\boldsymbol{\eta}_0\mathbf{g}']=-\tfrac12\mathbf{H}'(\mathbf{I}-\mathbf{M}')+\tfrac12\mathbf{H}'\boldsymbol{\Sigma}^{-1}\mathbf{G}(\mathbf{G}'\boldsymbol{\Sigma}^{-1}\mathbf{G})^{-1}\mathbf{G}'=\mathbf{0}$ because $\mathbf{I}-\mathbf{M}'=\boldsymbol{\Sigma}^{-1}\mathbf{G}(\mathbf{G}'\boldsymbol{\Sigma}^{-1}\mathbf{G})^{-1}\mathbf{G}'$. Thus, Equation~\ref{eq:multi_nuisance_orthog_tangent} of \Cref{lemma:multi_nuisance_orthog_tangent} implies $\boldsymbol{\eta}_0-\Pi(\boldsymbol{\eta}_0\mid\dot{\pp}_{\eta})=\EE_P[\boldsymbol{\eta}_0\mathbf{g}']\boldsymbol{\Sigma}^{-1}\mathbf{g}=\mathbf{0}$, so $\boldsymbol{\eta}_0\in\dot{\pp}_{\eta}$.

With (a) and (b), $\widetilde{\boldsymbol{\ell}}_{\boldsymbol{\lambda}}$ is the efficient score, and the information is $\widetilde{\mathbf{I}}=\EE_P\big[\widetilde{\boldsymbol{\ell}}_{\boldsymbol{\lambda}}\widetilde{\boldsymbol{\ell}}_{\boldsymbol{\lambda}}'\big]=\tfrac14\mathbf{H}'\boldsymbol{\Sigma}^{-1}\mathbf{M}\boldsymbol{\Sigma}\mathbf{M}'\boldsymbol{\Sigma}^{-1}\mathbf{H}=\tfrac14\mathbf{H}'\boldsymbol{\Sigma}^{-1}\mathbf{M}\mathbf{H} =\boldsymbol{\Omega}/4$. The last equality uses $\boldsymbol{\Sigma}^{-1}\mathbf{M}=\mathbf{M}'\boldsymbol{\Sigma}^{-1}\mathbf{M}$ from \Cref{lemma:psd}.
\end{proof}

\subsubsection{Limit experiments and admissibility}
\label{subsubsec:limitexp}

\begin{lemma}[Local asymptotic normality and the limit experiment of the efficient score]
\label{lemma:lan_limit}
Impose Assumptions~\ref{ass:multi_smooth_general}, \ref{ass:NM}, \ref{ass:multi_regularity}, \ref{ass:R}, and~\ref{ass:score_dom}. Let $\widetilde{\boldsymbol{\ell}}_{\boldsymbol{\lambda}}$ be the efficient score and $\widetilde{\mathbf{I}}=\boldsymbol{\Omega}/4$ be the efficient information of \Cref{lemma:semipar_influence}.

Then, for every $\mathbf{a}'\dot{\boldsymbol{\ell}}+\eta$ ($\mathbf{a}=(\mathbf{c}',\boldsymbol{\lambda}')'$) under $P^n_{1/\sqrt n,\mathbf{a}'\dot{\boldsymbol{\ell}}+\eta}$, $\mathbf{S}_n\xrightarrow{d}\mathbf{S}\sim\nn\big(-\tfrac12\boldsymbol{\Omega}\boldsymbol{\lambda},\boldsymbol{\Omega}\big),$ so $\mathbf{S}$ is supported on $V=\mathrm{col}(\boldsymbol{\Omega})$. Moreover, $P^n_{1/\sqrt n,\mathbf{a}'\dot{\boldsymbol{\ell}}+\eta}$ and $P^n_{0}$ are mutually contiguous, and under $P^n_0$, the log-likelihood ratio is locally asymptotically normal $\log\frac{dP^n_{1/\sqrt n,\mathbf{a}'\dot{\boldsymbol{\ell}}+\eta}}{dP^n_{0}}=\frac{1}{\sqrt n}\sum_{i=1}^n\big(\mathbf{a}'\dot{\boldsymbol{\ell}}+\eta\big)(\mathbf{x}_i,\mathbf{y}_i)-\tfrac12\EE_P\big[(\mathbf{a}'\dot{\boldsymbol{\ell}}+\eta)^{2}\big]+o_p(1).$

\end{lemma}
\begin{proof}
Write $\mathrm{LR}_n=\log\big(dP^n_{1/\sqrt n,\mathbf{a}'\dot{\boldsymbol{\ell}}+\eta}\big/dP^n_{0}\big)$ and $\sigma^{2}=\EE_P\big[(\mathbf{a}'\dot{\boldsymbol{\ell}}+\eta)^{2}\big]$. The main tool is Le Cam's third lemma \citep[Example~6.7]{vanderVaart1998}, which requires three conditions under $P^n_{0}$: (a)~$\mathrm{LR}_n=n^{-1/2}\sum_{i=1}^n\big(\mathbf{a}'\dot{\boldsymbol{\ell}}+\eta\big)(\mathbf{x}_i,\mathbf{y}_i)-\tfrac12\sigma^{2}+o_p(1)$; (b)~$\mathbf{S}_n=-2n^{-1/2}\sum_{i=1}^n\widetilde{\boldsymbol{\ell}}_{\boldsymbol{\lambda}}(\mathbf{x}_i,\mathbf{y}_i)+o_p(1)$, so that $\mathbf{S}_n\xrightarrow{d}\nn(\mathbf{0},\boldsymbol{\Omega})$; and (c)~$\Cov\big(-2\widetilde{\boldsymbol{\ell}}_{\boldsymbol{\lambda}},\mathbf{a}'\dot{\boldsymbol{\ell}}+\eta\big)=-\tfrac12\boldsymbol{\Omega}\boldsymbol{\lambda}$.

Condition (a) is local asymptotic normality. From Lemma 25.14 of \citet{vanderVaart1998} and Part~\ref{prop:tangent_dqm} of \Cref{prop:tangent}, $\mathrm{LR}_n=n^{-1/2}\sum_{i=1}^n\big(\mathbf{a}'\dot{\boldsymbol{\ell}}+\eta\big)(\mathbf{x}_i,\mathbf{y}_i)-\tfrac12\sigma^2+o_p(1).$ Under the null, the central limit theorem gives $\mathrm{LR}_n\xrightarrow{d}\nn(-\tfrac12\sigma^{2},\sigma^{2})$. Moreover, Le Cam's first lemma then gives mutual contiguity of $P^n_{1/\sqrt n,\mathbf{a}'\dot{\boldsymbol{\ell}}+\eta}$ and $P^n_{0}$.

Condition (b) writes the summand of $\mathbf{S}_n$ using $-2\widetilde{\boldsymbol{\ell}}_{\boldsymbol{\lambda}}$. By the mean-value expansion in the proof of \Cref{prop:moment}, under the null, $n^{-1/2}\sum_{i=1}^n\mathbf{g}(\mathbf{x}_i,\mathbf{y}_i;\widehat{\boldsymbol{\theta}})=\mathbf{M}_{\mathbf{W}}n^{-1/2}\sum_{i=1}^n\mathbf{g}(\mathbf{x}_i,\mathbf{y}_i;\boldsymbol{\theta}^*)+o_p(1)$. The result follows from the consistency of $\widehat{\mathbf{H}}$, $\widehat{\boldsymbol{\Sigma}}$, and $\widehat{\mathbf{M}}$ (\Cref{lemma:multivar_consistency_H_Sigma}) under the null. Then, $\mathbf{S}_n=\mathbf{H}'\boldsymbol{\Sigma}^{-1}\mathbf{M}n^{-1/2}\sum_{i=1}^n\mathbf{g}(\mathbf{x}_i,\mathbf{y}_i;\boldsymbol{\theta}^*)+o_p(1)$, and the summand equals $-2\widetilde{\boldsymbol{\ell}}_{\boldsymbol{\lambda}}$ by \Cref{lemma:semipar_influence}:
\begin{align}
\label{eq:lan_limit_score} \mathbf{S}_n=-2n^{-1/2}\sum_{i=1}^n\widetilde{\boldsymbol{\ell}}_{\boldsymbol{\lambda}}(\mathbf{x}_i,\mathbf{y}_i)+o_p(1),
\end{align}
with variance $4\EE_P[\widetilde{\boldsymbol{\ell}}_{\boldsymbol{\lambda}}\widetilde{\boldsymbol{\ell}}_{\boldsymbol{\lambda}}']=4\widetilde{\mathbf{I}}=\boldsymbol{\Omega}$. The central limit theorem gives $\mathbf{S}_n\xrightarrow{d}\nn(\mathbf{0},\boldsymbol{\Omega})$ under the null, supported on $V$ since its covariance is $\boldsymbol{\Omega}$.

For condition (c), the tangent direction is $\mathbf{a}'\dot{\boldsymbol{\ell}}+\eta=\mathbf{c}'\dot{\boldsymbol{\ell}}_{\mathbf{c}}+\boldsymbol{\lambda}'\dot{\boldsymbol{\ell}}_{\boldsymbol{\lambda}}+\eta$. The multivariate central limit theorem gives, under $P^n_0$, joint asymptotic normality of $(\mathbf{S}_n,\mathrm{LR}_n)$ with means $\mathbf{0}$ and $-\tfrac12\sigma^2$, variances $\boldsymbol{\Omega}$ and $\sigma^2$, and cross-covariance $\boldsymbol{\varrho}$ (the covariance of the summands). Compute $\boldsymbol{\varrho}$ as $\boldsymbol{\varrho}=-2\EE_P\big[\widetilde{\boldsymbol{\ell}}_{\boldsymbol{\lambda}}\big(\mathbf{c}'\dot{\boldsymbol{\ell}}_{\mathbf{c}}+\boldsymbol{\lambda}'\dot{\boldsymbol{\ell}}_{\boldsymbol{\lambda}}+\eta\big)\big]=-2\EE_P\big[\widetilde{\boldsymbol{\ell}}_{\boldsymbol{\lambda}}\dot{\boldsymbol{\ell}}_{\boldsymbol{\lambda}}'\big]\boldsymbol{\lambda}=-2\widetilde{\mathbf{I}}\boldsymbol{\lambda}=-\tfrac12\boldsymbol{\Omega}\boldsymbol{\lambda}$. The second equality holds because $\widetilde{\boldsymbol{\ell}}_{\boldsymbol{\lambda}}$ is orthogonal to $\mathbf{c}'\dot{\boldsymbol{\ell}}_{\mathbf{c}}+\eta\in \dot{\mathcal{P}}_{\mathrm{nuis}}$, since $\eta\in\mathcal{S}$ (\Cref{lemma:semipar_multi_nuisance_tangent}) and $\mathcal{S}=\dot{\pp}_{\eta}$ (Part~\ref{prop:tangent_set} of \Cref{prop:tangent}). The third equality holds because $\dot{\boldsymbol{\ell}}_{\boldsymbol{\lambda}}-\widetilde{\boldsymbol{\ell}}_{\boldsymbol{\lambda}}$ lies in $\dot{\mathcal{P}}_{\mathrm{nuis}}$ by definition of the efficient score, so $\EE_P[\widetilde{\boldsymbol{\ell}}_{\boldsymbol{\lambda}}\dot{\boldsymbol{\ell}}_{\boldsymbol{\lambda}}']=\EE_P[\widetilde{\boldsymbol{\ell}}_{\boldsymbol{\lambda}}\widetilde{\boldsymbol{\ell}}_{\boldsymbol{\lambda}}']=\widetilde{\mathbf{I}}=\boldsymbol{\Omega}/4$. With (a)--(c), Le Cam's third lemma implies $\mathbf{S}_n\xrightarrow{d}\nn(-\tfrac12\boldsymbol{\Omega}\boldsymbol{\lambda},\boldsymbol{\Omega})$ under the local alternative.
\end{proof}

\begin{lemma}
\label{lemma:lf_representation}
Impose Assumptions~\ref{ass:multi_smooth_general}, \ref{ass:NM}, \ref{ass:multi_regularity}, \ref{ass:R}, and~\ref{ass:score_dom}. Let $(\mathbf{c}_0',\boldsymbol{\lambda}_0')\dot{\boldsymbol{\ell}}+\xi_0$ (with $\xi_0\in\mathcal{S}$) be a tangent direction and let $T\subseteq\mathrm{vech}(\mathcal{C})$ contain $\boldsymbol{\lambda}_0$. For $\boldsymbol{\lambda}\in T\cup\{\mathbf{0}\}$, let $h_{\boldsymbol{\lambda}}=(\mathbf{c}_0',\boldsymbol{\lambda}_0')\dot{\boldsymbol{\ell}}+\xi_0+(\boldsymbol{\lambda}-\boldsymbol{\lambda}_0)'\widetilde{\boldsymbol{\ell}}_{\boldsymbol{\lambda}}$, where $\widetilde{\boldsymbol{\ell}}_{\boldsymbol{\lambda}}=-\tfrac12\mathbf{H}'\boldsymbol{\Sigma}^{-1}\mathbf{M}\mathbf{g}(\mathbf{x},\mathbf{y};\boldsymbol{\theta}^*)$ is the efficient score for $\boldsymbol{\lambda}$ (\Cref{lemma:semipar_influence}). Then:
\begin{enumerate}[label=(\roman*), ref=(\roman*), widest=ii]
\item\label{lemma:lf_representation_tangent} Every $h_{\boldsymbol{\lambda}}$ is a tangent direction.
\item\label{lemma:lf_representation_rep} For every sequence of tests with power functions $P\mapsto\pi_n(P)$, there exist a subsequence and a test $\check{\varphi}(\mathbf{S})$ in the limit experiment $\mathbf{S}\sim\nn(-\tfrac12\boldsymbol{\Omega}\boldsymbol{\lambda},\boldsymbol{\Omega})$ such that, along the subsequence, $\pi_n\big(P^n_{1/\sqrt n,h_{\boldsymbol{\lambda}}}\big)\to\check{\pi}(\boldsymbol{\lambda})=\EE_{\boldsymbol{\lambda}}\big[\check{\varphi}(\mathbf{S})\big]$ for every $\boldsymbol{\lambda}\in T\cup\{\mathbf{0}\}$. Neither the subsequence nor $\check{\varphi}$ depends on $\boldsymbol{\lambda}$.
\end{enumerate}
\end{lemma}
\begin{proof}
For Part~\ref{lemma:lf_representation_tangent}, Equation~\ref{eq:multi_nuisance_orthog_tangent_decomp} in the proof of \Cref{lemma:semipar_influence} implies $(\boldsymbol{\lambda}-\boldsymbol{\lambda}_0)'\widetilde{\boldsymbol{\ell}}_{\boldsymbol{\lambda}}=(\boldsymbol{\lambda}-\boldsymbol{\lambda}_0)'\dot{\boldsymbol{\ell}}_{\boldsymbol{\lambda}}+\mathbf{c}_1'\dot{\boldsymbol{\ell}}_{\mathbf{c}}-(\boldsymbol{\lambda}-\boldsymbol{\lambda}_0)'\boldsymbol{\eta}_0$ for $\mathbf{c}_1=-\tfrac12(\mathbf{G}'\boldsymbol{\Sigma}^{-1}\mathbf{G})^{-1}\mathbf{G}'\boldsymbol{\Sigma}^{-1}\mathbf{H}(\boldsymbol{\lambda}-\boldsymbol{\lambda}_0)$, where the vector $\boldsymbol{\eta}_0$ is constructed there. Substituting gives $h_{\boldsymbol{\lambda}}=\boldsymbol{\lambda}'\dot{\boldsymbol{\ell}}_{\boldsymbol{\lambda}}+(\mathbf{c}_0+\mathbf{c}_1)'\dot{\boldsymbol{\ell}}_{\mathbf{c}}+\big(\xi_0-(\boldsymbol{\lambda}-\boldsymbol{\lambda}_0)'\boldsymbol{\eta}_0\big)$. The final term lies in $\mathcal{S}$ since $\mathcal{S}$ is a linear space containing $\xi_0$ and each component of $\boldsymbol{\eta}_0$ (\Cref{lemma:semipar_influence} and Part~\ref{prop:tangent_set} of \Cref{prop:tangent}). Since $\boldsymbol{\lambda}\in T\cup\{\mathbf{0}\}\subseteq\mathrm{vech}(\mathcal{C})$, Part~\ref{prop:tangent_attain} of \Cref{prop:tangent} gives a submodel with score $h_{\boldsymbol{\lambda}}$, giving the first part.

For Part~\ref{lemma:lf_representation_rep}, note that $h_{\boldsymbol{\lambda}}=h_{\mathbf{0}}+\boldsymbol{\lambda}'\widetilde{\boldsymbol{\ell}}_{\boldsymbol{\lambda}}$. The family $\{h_{\boldsymbol{\lambda}}\}$ differs from $h_{\mathbf{0}}$ only in the direction of the efficient score. $h_{\mathbf{0}}$ has heterogeneity coordinate $\mathbf{0}$, so $P^n_{1/\sqrt n,h_{\mathbf{0}}}$ is a null law. We verify the likelihood ratio expansion of Theorem~9.4 of \citet{vanderVaart1998}, which gives local asymptotic normality. Under $P^n_{1/\sqrt n,h_{\mathbf{0}}}$ and for every $\boldsymbol{\lambda}\in T\cup\{\mathbf{0}\}$,
\begin{equation}
\label{eq:lf_lan} \log\frac{dP^n_{1/\sqrt n,h_{\boldsymbol{\lambda}}}}{dP^n_{1/\sqrt n,h_{\mathbf{0}}}}=-\tfrac12\boldsymbol{\lambda}'\mathbf{S}_n-\tfrac18\boldsymbol{\lambda}'\boldsymbol{\Omega}\boldsymbol{\lambda}+o_p(1) \text{ and } \mathbf{S}_n\xrightarrow{d}\nn(\mathbf{0},\boldsymbol{\Omega}).
\end{equation}
For the expansion in Equation~\ref{eq:lf_lan}, write $\mathrm{LR}_n(h)=\log\big(dP^n_{1/\sqrt n,h}/dP^n_0\big)$ for a tangent direction $h$ as in the proof of \Cref{lemma:lan_limit} (so the left side of the expansion in Equation~\ref{eq:lf_lan} is $\mathrm{LR}_n(h_{\boldsymbol{\lambda}})-\mathrm{LR}_n(h_{\mathbf{0}})$). Under $P^n_0$, subtracting the expansions of \Cref{lemma:lan_limit} for $h_{\boldsymbol{\lambda}}$ and $h_{\mathbf{0}}$ and substituting $h_{\boldsymbol{\lambda}}-h_{\mathbf{0}}=\boldsymbol{\lambda}'\widetilde{\boldsymbol{\ell}}_{\boldsymbol{\lambda}}$ gives $\mathrm{LR}_n(h_{\boldsymbol{\lambda}})-\mathrm{LR}_n(h_{\mathbf{0}})=\frac{1}{\sqrt n}\sum_{i=1}^n\boldsymbol{\lambda}'\widetilde{\boldsymbol{\ell}}_{\boldsymbol{\lambda}}(\mathbf{x}_i,\mathbf{y}_i)-\tfrac12\big(\EE_P[h_{\boldsymbol{\lambda}}^2]-\EE_P[h_{\mathbf{0}}^2]\big)+o_p(1)=-\tfrac12\boldsymbol{\lambda}'\mathbf{S}_n-\tfrac18\boldsymbol{\lambda}'\boldsymbol{\Omega}\boldsymbol{\lambda}+o_p(1)$. The second equality applies Equation~\ref{eq:lan_limit_score} and $\EE_P[h_{\boldsymbol{\lambda}}^2]-\EE_P[h_{\mathbf{0}}^2]=2\boldsymbol{\lambda}'\EE_P[\widetilde{\boldsymbol{\ell}}_{\boldsymbol{\lambda}}h_{\mathbf{0}}]+\boldsymbol{\lambda}'\widetilde{\mathbf{I}}\boldsymbol{\lambda}=\tfrac14\boldsymbol{\lambda}'\boldsymbol{\Omega}\boldsymbol{\lambda}$. The last equality of the preceding equation uses $\EE_P[\widetilde{\boldsymbol{\ell}}_{\boldsymbol{\lambda}}h_{\mathbf{0}}]=\mathbf{0}$. To see this, write $h_{\mathbf{0}}=\mathbf{c}_0'\dot{\boldsymbol{\ell}}_{\mathbf{c}}+\boldsymbol{\lambda}_0'(\dot{\boldsymbol{\ell}}_{\boldsymbol{\lambda}}-\widetilde{\boldsymbol{\ell}}_{\boldsymbol{\lambda}})+\xi_0$---each term lies in the nuisance tangent space $\dot{\mathcal{P}}_{\mathrm{nuis}}=\mathrm{lin}\{\dot{\boldsymbol{\ell}}_{\mathbf{c}},\dot{\pp}_\eta\}$ (the first by definition, the second because $\dot{\boldsymbol{\ell}}_{\boldsymbol{\lambda}}-\widetilde{\boldsymbol{\ell}}_{\boldsymbol{\lambda}}=\Pi(\dot{\boldsymbol{\ell}}_{\boldsymbol{\lambda}}\mid\dot{\mathcal{P}}_{\mathrm{nuis}})$, and the third because $\xi_0\in\mathcal{S}=\dot{\pp}_\eta$ by Part~\ref{prop:tangent_set} of \Cref{prop:tangent}), and $\widetilde{\boldsymbol{\ell}}_{\boldsymbol{\lambda}}$ is orthogonal to $\dot{\mathcal{P}}_{\mathrm{nuis}}$ by its definition. Since $P^n_{1/\sqrt n,h_{\mathbf{0}}}$ and $P^n_0$ are mutually contiguous (\Cref{lemma:lan_limit}), a term that is $o_p(1)$ under $P^n_0$ is also $o_p(1)$ under $P^n_{1/\sqrt n,h_{\mathbf{0}}}$, which gives the expansion in Equation~\ref{eq:lf_lan}. The law of $\mathbf{S}_n$ in Equation~\ref{eq:lf_lan} follows from \Cref{lemma:lan_limit} applied to the direction $h_{\mathbf{0}}$ (whose heterogeneity coordinate is $\mathbf{0}$).

Next, Theorem~15.1 of \citet{vanderVaart1998} requires two conditions. First, the experiments $\big(P^n_{1/\sqrt n,h_{\boldsymbol{\lambda}}}:\boldsymbol{\lambda}\in T\cup\{\mathbf{0}\}\big)$ must converge to a dominated experiment. By Equation~\ref{eq:lf_lan} and Theorem~9.4 of \citet{vanderVaart1998}, they converge to $\big(\nn(-\tfrac12\boldsymbol{\Omega}\boldsymbol{\lambda},\boldsymbol{\Omega}):\boldsymbol{\lambda}\in T\cup\{\mathbf{0}\}\big)$, which is dominated by $\nn(\mathbf{0},\boldsymbol{\Omega})$ because each mean lies in the column space of $\boldsymbol{\Omega}$. Second, the power functions must converge for every $\boldsymbol{\lambda}$. Let $\varphi_n$ be the tests. Under $P^n_{1/\sqrt n,h_{\mathbf{0}}}$, $(\varphi_n,\mathbf{S}_n)$ is tight, so Prohorov's theorem implies that it converges jointly in law along a subsequence. Along this subsequence, Le Cam's third lemma and Equation~\ref{eq:lf_lan} give convergence of $\pi_n\big(P^n_{1/\sqrt n,h_{\boldsymbol{\lambda}}}\big)$ for every $\boldsymbol{\lambda}\in T\cup\{\mathbf{0}\}$. Theorem~15.1, applied along the subsequence, gives a limit-experiment test $\check{\varphi}(\mathbf{S})$ whose power at every $\boldsymbol{\lambda}$ equals the limit. Neither the subsequence nor $\check{\varphi}$ depends on $\boldsymbol{\lambda}$ (Part~\ref{lemma:lf_representation_rep}).
\end{proof}

\begin{lemma}
\label{lemma:seqenlarge}
Impose Assumptions~\ref{ass:multi_smooth_general}, \ref{ass:NM}, \ref{ass:multi_regularity}, \ref{ass:R}, and~\ref{ass:score_dom}. Let $T\subseteq\mathrm{vech}(\mathcal{C})$ be a set of alternatives and let $\pi^{*}\colon T\to[0,1]$ be a benchmark power function. Suppose no level-$\alpha$ test $\varphi(\mathbf{S})$ in the limit experiment $\mathbf{S}\sim\nn(-\tfrac12\boldsymbol{\Omega}\boldsymbol{\lambda},\boldsymbol{\Omega})$ satisfies $\EE_{\boldsymbol{\lambda}}[\varphi(\mathbf{S})]\ge\pi^{*}(\boldsymbol{\lambda})$ for all $\boldsymbol{\lambda}\in T$ with strict inequality for some $\boldsymbol{\lambda}\in T$. Let $\mathcal{P}_T$ denote the set of tangent directions $(\mathbf{c}',\boldsymbol{\lambda}')\dot{\boldsymbol{\ell}}+\eta$ with $\boldsymbol{\lambda}\in T$. Then no level-$\alpha$ sequence $P\mapsto\pi_n(P)$ satisfies $\liminf_{n\to\infty}\pi_n\big(P_{n^{-1/2},(\mathbf{c}',\boldsymbol{\lambda}')\dot{\boldsymbol{\ell}}+\eta}\big)\ge\pi^{*}(\boldsymbol{\lambda})\text{ for every direction in }\mathcal{P}_T$ with strict inequality for at least one direction in $\mathcal{P}_T$.
\end{lemma}

\begin{proof}
The proof proceeds by contradiction. Suppose that some level-$\alpha$ sequence $P\mapsto\pi_n(P)$ satisfies the display in the lemma's statement with strict inequality for some direction $(\mathbf{c}_0',\boldsymbol{\lambda}_0')\dot{\boldsymbol{\ell}}+\xi_0$ in $\mathcal{P}_T$. Apply \Cref{lemma:lf_representation} to this direction, and let $\check{\varphi}(\mathbf{S})$ and $\check{\pi}$ be the resulting test and its power function.

Taking $\boldsymbol{\lambda}=\mathbf{0}$, the path with score $h_{\mathbf{0}}$ is a null path, so $\EE_{\mathbf{0}}[\check{\varphi}]=\check{\pi}(\mathbf{0})\le\limsup_n\pi_n\le\alpha$ and $\check{\varphi}$ is level $\alpha$. Taking $\boldsymbol{\lambda}\in T$, the direction $h_{\boldsymbol{\lambda}}$ lies in $\mathcal{P}_T$, so $\pi^{*}(\boldsymbol{\lambda})\le\liminf_n\pi_n\big(P^n_{1/\sqrt n,h_{\boldsymbol{\lambda}}}\big)\le\check{\pi}(\boldsymbol{\lambda})=\EE_{\boldsymbol{\lambda}}\big[\check{\varphi}(\mathbf{S})\big]$. The first inequality is the supposed dominance. It is strict at $\boldsymbol{\lambda}_0$ because $h_{\boldsymbol{\lambda}_0}=(\mathbf{c}_0',\boldsymbol{\lambda}_0')\dot{\boldsymbol{\ell}}+\xi_0$ is the direction of strict improvement. The equality is Part~\ref{lemma:lf_representation_rep} of \Cref{lemma:lf_representation}. Thus, $\check{\varphi}$ is a level-$\alpha$ test of $\mathbf{S}$ with power at least $\pi^{*}$ on $T$ and strictly greater at $\boldsymbol{\lambda}_0$, a contradiction.
\end{proof}

\subsection{Differentiability in quadratic mean of images}
\label{subsec:image}

\Cref{prop:tangent} uses the following lemma. This section's notation is local to this appendix.

\begin{lemma}
\label{lemma:image}
For $t\ge0$, let $P_t$ and $Q_t$ be probability laws with $P_t\muchless P_0$. Write $\EE$ for the expectation when $Y_1\sim P_0$ and $Y_2\sim Q_t$ are independent, and $\EE_t$ for the expectation when $Y_1\sim P_t$ and $Y_2\sim Q_t$ are independent. Variances and probabilities without a subscript are under the same law as $\EE$. Suppose:
\begin{enumerate}[label=(\alph*), ref=(\alph*), widest=a]
\item\label{lemma:image_dqm} With $L_t=dP_t/dP_0$, there is a function $b$ with $\EE[b(Y_1)^2]<\infty$ such that $\EE[r_t^2]=o(t^2)$ as $t\downarrow0$, where $r_t=\sqrt{L_t}-1-\tfrac12t\,b(Y_1)$.
\item\label{lemma:image_map} $X_t=\Psi_t(Y_1,Y_2)$ for measurable maps $\Psi_t$, and a $\sigma$-finite measure $\mu$ dominates the law of $X_t$ under $\EE$, hence also under $\EE_t$.
\end{enumerate}
Let $q_t$ and $\bar{q}_t$ be the $\mu$-densities of $X_t$ under $\EE_t$ and under $\EE$, and let $\bar{b}_t(x)=\EE[b(Y_1)\mid X_t=x]$. Then $\int\Big[\sqrt{q_t}-\sqrt{\bar{q}_t}-\tfrac12t\,\bar{b}_t\sqrt{\bar{q}_t}\Big]^2d\mu=o(t^2)$ as $t\downarrow0$.
\end{lemma}

\noindent Condition~\ref{lemma:image_dqm} is differentiability in quadratic mean of $\{P_t\}$ at $t=0$ with score $b$ written with $P_0$ as the dominating measure \citep[Section~7.2]{vanderVaart1998}. The proof closely follows that of Theorem~7(i) of \citet{Pollard2013}.

\begin{proof}
The proof rewrites the lemma in terms of conditional expectations given $X_t$ before bounding the gap between $\sqrt{\EE[L_t\mid X_t]}$ and $\EE[\sqrt{L_t}\mid X_t]$.

Let $\ell_t(x)=\EE[L_t\mid X_t=x]$. For bounded measurable $\phi$, independence of $Y_1$ and $Y_2$ and $L_t=dP_t/dP_0$ give $\EE_t[\phi(X_t)]=\EE[L_t\,\phi(X_t)]=\int\phi\,\ell_t\,\bar{q}_t\,d\mu$. Therefore $q_t=\ell_t\bar{q}_t$ $\mu$-almost everywhere. Write $\bar{L}_t=\ell_t(X_t)=\EE[L_t\mid X_t]$. Then $\int\Big[\sqrt{q_t}-\sqrt{\bar{q}_t}-\tfrac12t\,\bar{b}_t\sqrt{\bar{q}_t}\Big]^2d\mu=\int\big(\sqrt{\ell_t}-1-\tfrac12t\,\bar{b}_t\big)^2\,\bar{q}_t\,d\mu=\EE\Big[\big(\sqrt{\bar{L}_t}-1-\tfrac12t\,\EE[b\mid X_t]\big)^2\Big].$ The first equality substitutes $q_t=\ell_t\bar{q}_t$. The lemma is therefore equivalent to
\begin{equation}
\label{eq:image_target} \EE\Big[\big(\sqrt{\bar{L}_t}-1-\tfrac12t\,\EE[b\mid X_t]\big)^2\Big]=o(t^2).
\end{equation}

Define $M_t=\EE[\sqrt{L_t}\mid X_t]$ and $D_t=\sqrt{\bar{L}_t}-M_t$. Rearranging the definition of $r_t$ gives $\sqrt{L_t}=1+\tfrac12t\,b+r_t$. Substituting into $M_t$ gives $M_t=\EE[\sqrt{L_t}\mid X_t]=1+\tfrac12t\,\EE[b\mid X_t]+\EE[r_t\mid X_t]$. The conditional expectation $\EE[r_t\mid X_t]$ exists because $r_t$ is square integrable ($\EE[L_t]=1$ and $\EE[b^2]<\infty$). Since $M_t=\sqrt{\bar{L}_t}-D_t$, rearranging gives $\sqrt{\bar{L}_t}-1-\tfrac12t\,\EE[b\mid X_t]=\EE[r_t\mid X_t]+D_t$. Hence, by $(a+c)^2\le2a^2+2c^2$ and the conditional Jensen inequality, the left side of Equation~\ref{eq:image_target} is at most $2\,\EE\big[\EE[r_t\mid X_t]^2\big]+2\,\EE[D_t^2]\le2\,\EE[r_t^2]+2\,\EE[D_t^2]$. The first term after the preceding inequality is $o(t^2)$ by Condition~\ref{lemma:image_dqm}. It remains to show $\EE[D_t^2]=o(t^2)$.

Let $V_t=\Var(\sqrt{L_t}\mid X_t)$. Then,  $V_t=\bar{L}_t-M_t^2=D_t(2M_t+D_t)$. Since $M_t$ and $D_t$ are both nonnegative (the latter since $\bar{L}_t=M_t^2+V_t\ge M_t^2$), we have bounds $D_t^2\le V_t$ and $D_t\le V_t/(2M_t)$ for $M_t>0$.

Since $\sqrt{L_t}=1+\tfrac12t\,b+r_t$, the bounds $\Var(Z+W\mid X_t)\le2\Var(Z\mid X_t)+2\Var(W\mid X_t)$ and $\Var(Z\mid X_t)\le\EE[Z^2\mid X_t]$ give the first inequality below, and the law of iterated expectations gives the second:
\begin{align}
V_t&\le\tfrac12t^2\,\EE[b^2\mid X_t]+2\,\EE[r_t^2\mid X_t],\notag\\
\EE[V_t]&\le\tfrac12t^2\,\EE[b^2]+2\,\EE[r_t^2]=O(t^2).\label{eq:image_Vbound}
\end{align}
Thus the conditional variance is of order $t^2$.

To show $\EE[D_t^2]=o(t^2)$, fix $\epsilon\in(0,1]$ and split on the event $A_t=\{M_t\ge\tfrac12,\ V_t\le\epsilon^2\}$, which is determined by $X_t$. At every point of $A_t$, $D_t^2\le(V_t/2M_t)^2\le V_t^2\le\epsilon^2V_t$. For points not in $A_t$,  $D_t^2\le V_t$. Hence $D_t^2\le\epsilon^2V_t+V_t\mathbf{1}_{A_t^c}$. Taking expectations, Equation~\ref{eq:image_Vbound} and the law of iterated expectations (with $\mathbf{1}_{A_t^c}$ a function of $X_t$) give $\EE[D_t^2]\le\epsilon^2\,\EE[V_t]+\tfrac12t^2\,\EE\big[b^2\,\mathbf{1}_{A_t^c}\big]+2\,\EE[r_t^2]$.

Dividing by $t^2$, $\EE[D_t^2]/t^2$ is at most the sum of $\epsilon^2\,\EE[V_t]/t^2$, $\tfrac12\EE\big[b^2\,\mathbf{1}_{A_t^c}\big]$, and $2\,\EE[r_t^2]/t^2$. The third term tends to zero by Condition~\ref{lemma:image_dqm}. The first term is at most $\epsilon^2\big(\tfrac12\EE[b^2]+2\EE[r_t^2]/t^2\big)$ by Equation~\ref{eq:image_Vbound}, which converges to $\tfrac12\epsilon^2\EE[b^2]$ (because $\EE[r_t^2]/t^2\to0$). Hence the first term has $\limsup$ at most $\tfrac12\epsilon^2\EE[b^2]$. 

We now show that the second term $\tfrac12\EE\big[b^2\,\mathbf{1}_{A_t^c}\big]$ tends to zero because $A_t^c$ has vanishing probability. The union bound gives $\PP(A_t^c)\le \PP(M_t<\tfrac12)+\PP(V_t>\epsilon^2)$. Then, $\PP(M_t<\tfrac12)\le \PP(|M_t-1|>\tfrac12)\le2\,\EE|M_t-1| \le2\,\EE|\sqrt{L_t}-1|\le2\,\EE\big[(\sqrt{L_t}-1)^2\big]^{1/2} \le t\,\EE[b^2]^{1/2}+2\,\EE[r_t^2]^{1/2}.$ The inequalities use $\{M_t<\tfrac12\}\subseteq\{|M_t-1|>\tfrac12\}$, Markov's inequality, and $\sqrt{L_t}-1=\tfrac12t\,b+r_t$. Thus, the right side of the preceding chain of inequalities tends to zero. Markov's inequality and Equation~\ref{eq:image_Vbound} imply $\PP(V_t>\epsilon^2)\le\EE[V_t]/\epsilon^2\to0$, so $\PP(A_t^c)\to0$. For every $K>0$, $\EE[b^2\mathbf{1}_{A_t^c}]\le K\,\PP(A_t^c)+\EE[b^2\mathbf{1}\{b^2>K\}]$, where the second term does not depend on $t$ and vanishes as $K\to\infty$ by dominated convergence. Letting $t\downarrow0$ and $K\to\infty$ implies $\EE[b^2\mathbf{1}_{A_t^c}]$ tends to zero. Hence $\limsup_{t\downarrow0}\EE[D_t^2]/t^2\le\tfrac12\epsilon^2\,\EE[b^2]$ for every $\epsilon\in(0,1]$, so $\EE[D_t^2]=o(t^2)$, which proves Equation~\ref{eq:image_target} and hence the lemma.
\end{proof}

\section{Additional results for Section~\ref{sec:simulations}}
\label{sec:additional}

\noindent\textsc{Drawing the autoregressive coefficients.}\label{sec:AR2draws} Adapting \citet{Monahan1984}, we parametrize $\boldsymbol{\phi}_i$ by its partial autocorrelations. Let $\mathcal{L}$ denote the Levinson--Durbin recursion, which gives a one-to-one map from partial autocorrelations $\boldsymbol{\pi}\in(-1,1)^{2}$ to the stationary region of the AR(2) model. For each $\delta$: (1) choose $(\boldsymbol{\mu},\mathbf{V})$ so that $\boldsymbol{\phi} = \mathcal{L}(\tanh(\mathbf{z}))$ with $\mathbf{z}\sim\nn(\boldsymbol{\mu},\mathbf{V})$ (for componentwise $\tanh$) satisfies $\EE[\boldsymbol{\phi}]=\boldsymbol{\phi}_0=(0.5,0.3)'$ and $\Var(\boldsymbol{\phi})=\delta^{2}\mathbf{I}_{2}$ (where both moments are evaluated as averages over $\boldsymbol{\mu}+\mathbf{V}^{1/2}\mathbf{u}_s$ for a fixed sample of $10^6$ standard normal vectors $\mathbf{u}_s$); (2) for each $i$, draw $\mathbf{z}_i\sim\nn(\boldsymbol{\mu},\mathbf{V})$ independently across units; and (3) set $\boldsymbol{\pi}_i=\tanh(\mathbf{z}_i)\in(-1,1)^{2}$ and $\boldsymbol{\phi}_i=\mathcal{L}(\boldsymbol{\pi}_i)$.

\noindent\textsc{Cone-definiteness.}\label{sec:AR2design} Here $\boldsymbol{\theta}=(\phi_1,\phi_2,\sigma^2)'$, so $p=3$ and $\mathrm{vech}(\boldsymbol{\Lambda})\in\RR^{6}$. Let $\mathbf{E}$ be the selection matrix extracting the $(\phi_1,\phi_2)$-block coordinates $(\Lambda_{11},\Lambda_{21},\Lambda_{22})'$ of $\mathrm{vech}(\boldsymbol{\Lambda})$, and let $\mathcal{K}_E=\{\boldsymbol{\nu}\in\RR^{3}:\mathrm{vech}^{-1}(\boldsymbol{\nu})\succeq\mathbf{0}\}$.

The simulations implement the heterogeneity test of \Cref{def:test_multi} at this $\mathbf{E}$ with search cone $\mathcal{K}_E$, directing power at heterogeneity in the autoregressive coefficients. \Cref{thm:rankdef} applies to the pair $(\boldsymbol{\Omega}^{E},\mathcal{K}_E)$, so what remains is to verify cone-definiteness of this pair, which is equivalent to Assumption~\ref{ass:cone_def}. In this design, $\mathrm{rank}(\boldsymbol{\Omega})=2$. We proceed by verifying cone-definiteness numerically through \Cref{lemma:conemargin}. Across all Monte Carlo repetitions and specifications, the minimum cone margin given in the display of \Cref{lemma:conemargin} was computed to be 0.21.\footnote{Alternatively, cone-definiteness, for candidate parameter values, can be verified analytically after taking the first and second derivatives of the Yule--Walker equations.}

\end{document}